\documentclass[submission, Phys]{SciPost}
\usepackage[T1]{fontenc}
\usepackage{booktabs}
\usepackage{graphicx}
\usepackage{xspace}
\usepackage{multirow}
\usepackage{amssymb,amsmath}
\usepackage{mathtools}
\usepackage{cleveref}
\usepackage{xstring}
\usepackage{tikz}
\usepackage[compat=1.1.0]{tikz-feynman}
\tikzfeynmanset{warn luatex=false}
\usetikzlibrary{decorations.pathmorphing,shapes.geometric,calc,shapes,backgrounds,positioning}
\usepackage{graphicx}
\usepackage[utf8]{inputenc}
\usepackage{cite}
\usepackage{makecell}
\usepackage{pgfplotstable}
\usepackage{algorithm}
\usepackage{algpseudocode}
\usepackage{enumitem}

\usepackage{pgfplots}
\pgfplotsset{compat=1.18}
\pgfkeys{/pgf/number format/sci times/.style={sci generic={mantissa sep=\times,exponent={10^{##1}}}}}
\usepgfplotslibrary{fillbetween}

\ExplSyntaxOn
\seq_new:N \l__fram_matrix_labels_seq
\seq_new:N \l__fram_eigen_labels_seq
\cs_new_protected:Npn \fram_matrix_print_number:nn #1#2
{
    \fp_compare:nNnTF {#2} = {0}
    {0}
    {
        \tl_if_blank:nTF {#1}
        {\pgfmathprintnumber{#2}}
        {\pgfmathprintnumber[#1]{#2}}
    }
}
\cs_new_protected:Npn \fram_matrix_table_from_dat:nnnn #1#2#3#4
{
    \pgfplotstableread[col~sep=space]{#1}\matrixdatatable
    \seq_set_from_clist:Nn \l__fram_matrix_labels_seq {#3}
    \rotatebox{90}{$\begin{array}{c|*{#2}{c}}
    &
    \int_step_inline:nn {#2} {
        \seq_item:Nn \l__fram_matrix_labels_seq {##1}
        \int_compare:nNnTF {##1} < {#2} { & } { \\\hline }
    }
    \int_step_inline:nn {#2} {
        \seq_item:Nn \l__fram_matrix_labels_seq {##1} &
        \int_step_inline:nn {#2} {
            \pgfplotstablegetelem{\int_eval:n{(##1-1)*#2 + (####1-1)}}{z}\of\matrixdatatable
            \fram_matrix_print_number:nn {#4}{\pgfplotsretval}
            \int_compare:nNnTF {####1} < {#2} { & } { \\ }
        }
    }
    \end{array}$}
}
\cs_new_protected:Npn \fram_eigen_table_from_dat:nnnnn #1#2#3#4#5
{
    \pgfplotstableread[col~sep=space]{#1}\eigendatatable
    \seq_set_from_clist:Nn \l__fram_eigen_labels_seq {#3}
    \rotatebox{90}{$\begin{array}{c|*{#2}{c}}
    &
    \int_step_inline:nn {#2} {
        \pgfplotstablegetelem{\int_eval:n{(##1-1)*#2}}{eigenvalue}\of\eigendatatable
        \tl_set:Nx \l_tmpa_tl {\fram_matrix_print_number:nn {#5}{\pgfplotsretval}}
        \begin{matrix}\text{e.val.}\\ \l_tmpa_tl \end{matrix}
        \int_compare:nNnTF {##1} < {#2} { & } { \\\hline }
    }
    \int_step_inline:nn {#2} {
        \seq_item:Nn \l__fram_eigen_labels_seq {##1} &
        \int_step_inline:nn {#2} {
            \pgfplotstablegetelem{\int_eval:n{(####1-1)*#2 + (##1-1)}}{z}\of\eigendatatable
            \fram_matrix_print_number:nn {#4}{\pgfplotsretval}
            \int_compare:nNnTF {####1} < {#2} { & } { \\ }
        }
    }
    \end{array}$}
}
\NewDocumentCommand{\MatrixTableFromDat}{mmm}
{
    \fram_matrix_table_from_dat:nnnn {#1}{#2}{#3}{}
}
\NewDocumentCommand{\MatrixTableFromDatFmt}{mmmm}
{
    \fram_matrix_table_from_dat:nnnn {#1}{#2}{#3}{#4}
}
\NewDocumentCommand{\MeansMatrixTableFromDat}{m}
{
    \MatrixTableFromDat{#1}{20}{\pi^\pm,\pi^0,K^\pm,\eta,\eta',\rho^\pm,\rho^0,K^{*\pm},\omega,\phi,p,\Lambda,\Sigma^\pm,\Sigma^0,\Delta^{++},\Sigma^{*\pm},\Xi^-,\Xi^{*0},\Omega^-,\mathrm{ch.}}
}
\NewDocumentCommand{\MeansMatrixTableFromDatFmt}{mm}
{
    \MatrixTableFromDatFmt{#1}{20}{\pi^\pm,\pi^0,K^\pm,\eta,\eta',\rho^\pm,\rho^0,K^{*\pm},\omega,\phi,p,\Lambda,\Sigma^\pm,\Sigma^0,\Delta^{++},\Sigma^{*\pm},\Xi^-,\Xi^{*0},\Omega^-,\mathrm{ch.}}{#2}
}
\NewDocumentCommand{\RatioMatrixTableFromDat}{m}
{
    \MatrixTableFromDat{#1}{25}{\pi^\pm/\mathrm{ch.},\pi^0/\mathrm{ch.},K^\pm/\mathrm{ch.},\eta/\mathrm{ch.},\eta'/\mathrm{ch.},\rho^\pm/\mathrm{ch.},\rho^0/\mathrm{ch.},K^{*\pm}/\mathrm{ch.},\omega/\mathrm{ch.},\phi/\mathrm{ch.},K^{*\pm}/K^\pm,\phi/K^{*\pm},\phi/K^\pm,\phi/\pi^\pm,p/\mathrm{ch.},\Lambda/\mathrm{ch.},\Lambda/p,\Lambda/K^\pm,\Sigma^\pm/\mathrm{ch.},\Sigma^0/\mathrm{ch.},\Delta^{++}/\mathrm{ch.},\Sigma^{*\pm}/\mathrm{ch.},\Xi^-/\mathrm{ch.},\Xi^{*0}/\mathrm{ch.},\Omega^-/\mathrm{ch.}}
}
\NewDocumentCommand{\RatioMatrixTableFromDatFmt}{mm}
{
    \MatrixTableFromDatFmt{#1}{25}{\pi^\pm/\mathrm{ch.},\pi^0/\mathrm{ch.},K^\pm/\mathrm{ch.},\eta/\mathrm{ch.},\eta'/\mathrm{ch.},\rho^\pm/\mathrm{ch.},\rho^0/\mathrm{ch.},K^{*\pm}/\mathrm{ch.},\omega/\mathrm{ch.},\phi/\mathrm{ch.},K^{*\pm}/K^\pm,\phi/K^{*\pm},\phi/K^\pm,\phi/\pi^\pm,p/\mathrm{ch.},\Lambda/\mathrm{ch.},\Lambda/p,\Lambda/K^\pm,\Sigma^\pm/\mathrm{ch.},\Sigma^0/\mathrm{ch.},\Delta^{++}/\mathrm{ch.},\Sigma^{*\pm}/\mathrm{ch.},\Xi^-/\mathrm{ch.},\Xi^{*0}/\mathrm{ch.},\Omega^-/\mathrm{ch.}}{#2}
}
\NewDocumentCommand{\EigenTableFromDat}{mmm}
{
    \fram_eigen_table_from_dat:nnnnn {#1}{#2}{#3}{sci,sci~zerofill,precision=2,showpos,sci~times}{sci,sci~zerofill,precision=2,sci~times}
}
\NewDocumentCommand{\MeansEigenTableFromDat}{m}
{
    \EigenTableFromDat{#1}{20}{\pi^\pm,\pi^0,K^\pm,\eta,\eta',\rho^\pm,\rho^0,K^{*\pm},\omega,\phi,p,\Lambda,\Sigma^\pm,\Sigma^0,\Delta^{++},\Sigma^{*\pm},\Xi^-,\Xi^{*0},\Omega^-,\mathrm{ch.}}
}
\NewDocumentCommand{\RatioEigenTableFromDat}{m}
{
    \EigenTableFromDat{#1}{25}{\pi^\pm/\mathrm{ch.},\pi^0/\mathrm{ch.},K^\pm/\mathrm{ch.},\eta/\mathrm{ch.},\eta'/\mathrm{ch.},\rho^\pm/\mathrm{ch.},\rho^0/\mathrm{ch.},K^{*\pm}/\mathrm{ch.},\omega/\mathrm{ch.},\phi/\mathrm{ch.},K^{*\pm}/K^\pm,\phi/K^{*\pm},\phi/K^\pm,\phi/\pi^\pm,p/\mathrm{ch.},\Lambda/\mathrm{ch.},\Lambda/p,\Lambda/K^\pm,\Sigma^\pm/\mathrm{ch.},\Sigma^0/\mathrm{ch.},\Delta^{++}/\mathrm{ch.},\Sigma^{*\pm}/\mathrm{ch.},\Xi^-/\mathrm{ch.},\Xi^{*0}/\mathrm{ch.},\Omega^-/\mathrm{ch.}}
}
\ExplSyntaxOff

\DeclareRobustCommand{\ccite}[1]{\IfSubStr{#1}{,}{references~}{reference~}\cite{#1}}
\DeclareRobustCommand{\Ccite}[1]{\IfSubStr{#1}{,}{References~}{Reference~}\cite{#1}}

\newcommand{\stringname}{Lund-string\xspace}
\newcommand{\stringmodel}{\stringname model\xspace}
\newcommand{\clustername}{cluster-fragmentation\xspace}
\newcommand{\clustermodel}{\clustername model\xspace}
\newcommand{\pythia}[1][8]{\textsc{Pythia}\xspace#1\xspace}
\newcommand{\rivet}{\textsc{Rivet}\xspace}
\newcommand{\cernroot}{\textsc{ROOT}\xspace}
\newcommand{\migrad}{\textsc{Migrad}\xspace}
\newcommand{\minos}{\textsc{Minos}\xspace}
\newcommand{\minuit}{\textsc{Minuit}\xspace}
\newcommand{\numpy}{\textsc{NumPy}\xspace}
\newcommand{\eg}{\textit{e.g.},~}
\newcommand{\qqbar}{\ensuremath{\q\qbar}\xspace}
\newcommand{\methodspelled}{\textbf{F}requentist (re)interpretation/\textbf{R}eweighting of \textbf{A}lgorithmic  \textbf{M}odels\xspace}
\newcommand{\methodname}{\textsc{Fram}\xspace}
\newcommand{\themethod}{the \methodname method\xspace}
\newcommand{\Themethod}{The \methodname method\xspace}
\newcommand{\avgchisq}{\ensuremath{\langle \chi^2_{5\%} \rangle}\xspace}
\newcommand{\corrtchisq}{\ensuremath{\chi^2_t}\xspace}
\newcommand{\meanw}{\ensuremath{\hat\mu}\xspace}  
\newcommand{\neff}{\ensuremath{\hat n_\mathrm{eff}}\xspace}  

\newcommand{\sect}[1]{section~#1\xspace}  
\newcommand{\uncertainty}{uncertainty\xspace}
\newcommand{\uncertainties}{uncertainties\xspace}
\newcommand{\normal}{Gaussian\xspace}
\newcommand{\normally}{Gaussian\xspace}
\newcommand{\ie}{\textit{i.e.},~}
\newcommand{\etc}{\textit{etc.}}
\newcommand{\q}{\ensuremath{q}\xspace}
\renewcommand{\u}{\ensuremath{u}\xspace}
\renewcommand{\d}{\ensuremath{d}\xspace}
\newcommand{\s}{\ensuremath{s}\xspace}
\newcommand{\qbar}{\ensuremath{\bar{\q}}\xspace}
\newcommand{\ubar}{\ensuremath{\bar{\u}}\xspace}
\newcommand{\dbar}{\ensuremath{\bar{\d}}\xspace}
\newcommand{\sbar}{\ensuremath{\bar{\s}}\xspace}
\newcommand{\ssbar}{\ensuremath{\s\sbar}\xspace}
\newcommand{\ddbar}{\ensuremath{\d\dbar}\xspace}
\newcommand{\uubar}{\ensuremath{\u\ubar}\xspace}

\newcommand{\ximonash}{\ensuremath{0.081}\xspace}
\newcommand{\rhomonash}{\ensuremath{0.217}\xspace}
\newcommand{\xmonash}{\ensuremath{0.915}\xspace}
\newcommand{\ymonash}{\ensuremath{0.0275}\xspace}
\newcommand{\eqmonash}{\ensuremath{\xi=\ximonash,\rho=\rhomonash,x=\xmonash,y=\ymonash}\xspace}
\newcommand{\tbeta}{\ensuremath{68.27\%}\xspace}  
\newcommand{\nCoverage}{\ensuremath{75}\xspace}  
\newcommand{\nConfidence}{\ensuremath{50}\xspace}  
\newcommand{\nReplica}{\ensuremath{20}\xspace}  
\newcommand{\nSevtsExampleOne}{10,000\xspace}  
\newcommand{\nSevtsExample}{100,000\xspace}  
\newcommand{\nSevtsData}{500,000\xspace}  
\newcommand{\nTevts}{10,000\xspace}  
\newcommand{\nTevtsOne}{400\xspace}  
\newcommand{\nTevtsSmeared}{10,000,000\xspace}  
\newcommand{\parOne}{\ensuremath{x}\xspace}  
\newcommand{\valOne}{\ensuremath{\xmonash}\xspace}
\newcommand{\obsOne}{\ensuremath{\langle n_{\Sigma^0 +\bar{\Sigma}^0} \rangle / \langle n_\mathrm{ch.} \rangle}\xspace}  
\newcommand{\setL}{\ensuremath{3.36}\xspace}  
\newcommand{\minL}{\ensuremath{0.59}\xspace}
\newcommand{\xires}{\ensuremath{0.078}\xspace}
\newcommand{\rhores}{\ensuremath{0.190}\xspace}
\newcommand{\xres}{\ensuremath{1.000}\xspace}
\newcommand{\yres}{\ensuremath{0.0681}\xspace}
\newcommand{\xici}{\ensuremath{[0.076,0.081]}\xspace}
\newcommand{\rhoci}{\ensuremath{[0.182,0.198]}\xspace}
\newcommand{\xci}{\ensuremath{[0.955,1.000]}\xspace}
\newcommand{\yci}{\ensuremath{[0.0602,0.0769]}\xspace}
\newcommand{\eqminL}{\ensuremath{\widehat{\avgchisq}=\minL}\xspace}
\newcommand{\eqsetL}{\ensuremath{\avgchisq=\setL}\xspace}
\newcommand{\eqxires}{\ensuremath{\xi=\xires}\xspace}
\newcommand{\eqrhores}{\ensuremath{\rho=\rhores}\xspace}
\newcommand{\eqxres}{\ensuremath{x=\xres}\xspace}
\newcommand{\eqyres}{\ensuremath{y=\yres}\xspace}
\newcommand{\eqres}{\ensuremath{\eqxires,\eqrhores,\eqxres,\eqyres}\xspace}
\newcommand{\ci}{\ensuremath{\xici,\rhoci,\xci,\yci}\xspace}
\newcommand{\setLalt}{\ensuremath{2181}\xspace}  
\newcommand{\minLalt}{\ensuremath{107}\xspace}
\newcommand{\xiresalt}{\ensuremath{0.084}\xspace}
\newcommand{\rhoresalt}{\ensuremath{0.200}\xspace}
\newcommand{\xresalt}{\ensuremath{0.803}\xspace}
\newcommand{\yresalt}{\ensuremath{0.0731}\xspace}
\newcommand{\xicialt}{\ensuremath{[0.083,0.085]}\xspace}
\newcommand{\rhocialt}{\ensuremath{[0.197,0.204]}\xspace}
\newcommand{\xcialt}{\ensuremath{[0.768,0.838]}\xspace}
\newcommand{\ycialt}{\ensuremath{[0.0699,0.0766]}\xspace}
\newcommand{\eqminLalt}{\ensuremath{\widehat{\corrtchisq}=\minLalt}\xspace}
\newcommand{\eqsetLalt}{\ensuremath{\corrtchisq=\setLalt}\xspace}
\newcommand{\eqxiresalt}{\ensuremath{\xi=\xiresalt}\xspace}
\newcommand{\eqrhoresalt}{\ensuremath{\rho=\rhoresalt}\xspace}
\newcommand{\eqxresalt}{\ensuremath{x=\xresalt}\xspace}
\newcommand{\eqyresalt}{\ensuremath{y=\yresalt}\xspace}
\newcommand{\eqresalt}{\ensuremath{\eqxiresalt,\eqrhoresalt,\eqxresalt,\eqyresalt}\xspace}
\newcommand{\cialt}{\ensuremath{\xicialt,\rhocialt,\xcialt,\ycialt}\xspace}

\def\beq{\begin{equation}}
\def\eeq{\end{equation}}

\hypersetup{colorlinks, linkcolor={red!50!black}, citecolor={blue!50!black},
  urlcolor={blue!80!black}}

\allowdisplaybreaks

\AddToHookNext{shipout/background}{%
    \put(\dimexpr\paperwidth-2in\relax,-0.5in){\makebox(0,0){\footnotesize\sffamily\reportnumber}}}

\setlist{nosep}

\newcommand{\reportnumber}{FERMILAB-PUB-26-0831-CSAID-T, MCNET-26-40}

\begin{document}

\begin{center}
    \textbf{\Large \Themethod: frequentist parameter \uncertainties via reweighting, applied to hadronization flavor}
\end{center}

\begin{center}
    Beno\^{i}t Assi\textsuperscript{1,2$\spadesuit$},
    Christian Bierlich\textsuperscript{3$\clubsuit$},
    Rikab Gambhir\textsuperscript{4$\diamond$},
    Phil Ilten\textsuperscript{4$\dagger$},
    Tony Menzo\textsuperscript{5,6$\star$},
    Stephen Mrenna\textsuperscript{4,7$\maltese$},
    Subhojit Roy\textsuperscript{4$\ddagger$},
    Manuel Szewc\textsuperscript{8$\parallel$},
    Michael K. Wilkinson\textsuperscript{4,9$\perp$},
    and
    Jure Zupan\textsuperscript{4$\mathsection$}
\end{center}

\begin{center}
    \textbf{\textsuperscript{1}} Perimeter Institute for Theoretical Physics, Waterloo, ON, Canada \\
    \textbf{\textsuperscript{2}} Department of Physics, University of Toronto and Vector Institute, Toronto, ON, Canada \\
    \textbf{\textsuperscript{3}} Department of Physics, Lund University, Box 118, SE-221 00 Lund, Sweden \\
    \textbf{\textsuperscript{4}} Department of Physics, University of Cincinnati, Cincinnati, Ohio 45221, USA \\
    \textbf{\textsuperscript{5}} Department of Physics and Astronomy, University of Alabama, Tuscaloosa, AL 35487, USA\\
    \textbf{\textsuperscript{6}} Fermi National Accelerator Laboratory, Batavia, IL 60510, USA\\
    \textbf{\textsuperscript{7}} Computational Science and AI Directorate, Fermilab, Batavia, Illinois, USA \\
    \textbf{\textsuperscript{8}} International Center for Advanced Studies (ICAS), ICIFI and ECyT-UNSAM, 25 de Mayo y Francia, (1650) San Mart\'{i}n, Buenos Aires, Argentina \\
    \textbf{\textsuperscript{9}} Homer L. Dodge Department of Physics and Astronomy, University of Oklahoma, Norman, OK 73019, USA \\
    ${}^\spadesuit${\textsf{\small{assibt@ucmail.uc.edu}}},
    ${}^\clubsuit${\textsf{\small{christian.bierlich@fysik.lu.se}}},
    ${}^\diamond${\small \sf gambhirb@ucmail.uc.edu},
    ${}^\dagger${\textsf{\small{philten@cern.ch}}},
    ${}^\star${\textsf{\small{amenzo@ua.edu}}},
    ${}^\maltese${\textsf{\small{mrenna@fnal.gov}}},
    ${}^\ddagger${\textsf{\small{subhotheory@gmail.com}}},
    ${}^\parallel${\textsf{\small{mszewc@unsam.edu.ar}}},
    ${}^\perp${\textsf{\small{michael.k.wilkinson@ou.edu}}},
    ${}^\mathsection${\textsf{\small{zupanje@ucmail.uc.edu}}}
\end{center}

\begin{center}
    \includegraphics[width=0.4\textwidth]{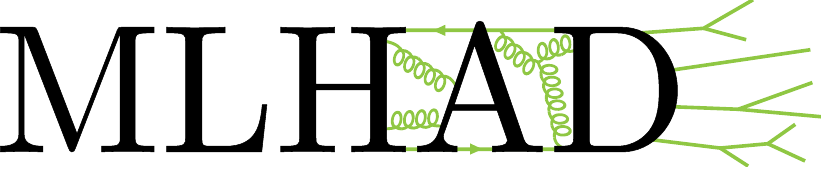}
\end{center}

\section*{Abstract}
We introduce \themethod for automatic tuning of model parameters based on post-hoc reweighting. Combined with further numerical optimization, it allows efficient determination of profile likelihoods and extraction of frequentist confidence intervals without the need for a surrogate model. As an example, we apply \themethod to the \pythia hadronization-flavor parameters, performing the first fully frequentist determination of these parameters using the Feldman-Cousins Unified Approach. We use the same experimental inputs and test-statistic as the widely used ``Monash tune'' but with a simplified model. Unlike the original Monash tune, our results include estimates of the \uncertainties on the flavor parameters, as well as maps of the profiled test-statistic as a function of the parameters. The efficiency of \themethod also makes coverage tests feasible, and we discuss the potential impact of correlations in real data on the results.
Accompanying code is available at \url{https://gitlab.com/uchep/fram-method}.

\vspace{10pt}
\noindent\rule{\textwidth}{1pt}
\tableofcontents\thispagestyle{fancy}
\noindent\rule{\textwidth}{1pt}
\vspace{10pt}

\section{Introduction}
\label{sec:introduction}
Robust \uncertainty estimation for parameters in models implemented as Monte Carlo (MC) event generators can be computationally prohibitive. Parameter tuning exercises therefore typically either neglect the \uncertainties or employ methods to reduce the number of generated samples needed to estimate \uncertainties. For instance, in ``hand-tuning'', the parameter values are inferred by model-based reasoning, then checked for goodness-of-fit after the fact with minimal sample generation. Parameter \uncertainties are typically ignored, as in, \eg \ccite{Skands:2014pea}.
An alternative is to generate a series of samples according to a sparse grid of parameter values, then fit a surrogate model, often a polynomial, to interpolate between them, allowing the goodness-of-fit to be optimized; the \uncertainties are then extracted by assuming a \normal likelihood, as in, \eg \ccite{Buckley:2009bj,Krishnamoorthy:2021nwv,Wang:2021gdl,Lazzarin:2020uvv}.
Another possibility, on which we focus in this manuscript, is to make use of \textit{reweighting} to optimize the extraction of best-fit values and the determination of robust and flexible \uncertainties.\footnote{
    See, \eg \ccite{Ilten:2016csi,Andreassen:2019nnm,Bellm:2019owc,LaCagnina:2023yvi,AlKadhim:2025npf,Iskauskas:2026rxi}, for additional alternative approaches to tuning that do not focus on frequentist maximum likelihood estimates of the parameters and their derived \uncertainties.
} In the reweighting approach, a sample of MC events, generated with one set of parameter values, is used to represent alternative sets by assigning to each event a weight, equal to the ratio of event probability densities given the corresponding parameter values~\cite{Bierlich:2023fmh}.
This approach is simple in principle, but its application in high energy MC event generators has been limited by the difficulty, in practice, of implementing efficient reweighting algorithms for many parameters of interest;
for instance, while reweighting for parton shower parameters has been implemented in MC event generators for nearly a decade~\cite{Mrenna:2016sih,Bellm:2016voq,Bothmann:2016nao,Mattelaer:2016gcx,Bern:2013zja,Giele:2011cb}, some hadronization parameters have been made reweightable only recently~\cite{Bierlich:2023fmh,Assi:2025gog}.

In this paper, we present \themethod, a general method that uses post-hoc reweighting to carry out the full chain of frequentist inference (best-fit values, profiled test-statistic maps, and confidence intervals) directly using the MC model without a surrogate.
Fitting parameters by reweighting a fixed MC sample is by itself not new~\cite{Heller:2024onk,Pabst:2026pwv}, nor is the reuse of pseudo-experiments in Feldman-Cousins constructions when the likelihood of the observables is known in closed form~\cite{Berns:2023dmi,Newton:1994}.
The new element of \themethod is that the pseudo-experiments entering the Neyman construction of confidence intervals are also reweighted, event by event: a single set of samples, generated once at the base parameter values, provides the confidence belt at every scanned parameter point.
The resulting intervals rely neither on Wilks' theorem nor on a \normal approximation to the likelihood. In our implementation, they are cheap enough to obtain such that their coverage can be tested directly on independent artificial datasets.
To our knowledge, this is the first time that reweighting has been used to obtain confidence intervals with explicitly verified coverage for the parameters of an MC event generator.
\Themethod is applicable to any model whose parameters of interest can be reweighted, within the region of parameter space supported by the base sample.
As an illustrative example, we apply \themethod to extract best-fit values \textit{as well as \uncertainties} for a set of reweightable hadronization parameters in \pythia; this example both showcases the practical utility of \themethod and is of physical interest for a variety of collider physics applications.

Hadronization, the process by which quarks and gluons (partons) become hadrons, is one of the least understood ingredients in the simulation of particle collisions, and \themethod can be used to improve our understanding of it.
While the behavior of partons at high energies can be described somewhat satisfactorily by perturbative Quantum Chromodynamics (QCD), such perturbative calculations break down at the energy scale of hadronization, occurring below a few times $\Lambda_{\rm QCD}$ at roughly $1\,$GeV~\cite{Buckley:2011ms,ParticleDataGroup:2012pjm}.
Event generators must therefore rely on phenomenological models, such as the \stringmodel~\cite{Andersson:1983ia,Andersson:1997xwk} (our focus in this paper) or the \clustermodel~\cite{Field:1982dg,Gottschalk:1983fm,Webber:1983if}, to describe hadronization when simulating collisions. These models aim to encode an understanding of parton dynamics while providing sufficient flexibility to accurately reproduce the hadronic behavior observed in experimental data; they must therefore be \emph{tuned} to align predictions with experimental observations. \Themethod returns not only the central values, but also \uncertainty estimates for tuned parameters, which is an essential ingredient to being able to gauge the fidelity of hadronization models and target possible improvements.

The application of \themethod to a set of
hadronization model parameters in our numerical study is enabled by our recently-developed method for post-hoc event reweighting~\cite{Assi:2025gog}.
Via reweighting, the effect of changed parameter values on the observables is evaluated at a rate about 1,500$\times$ faster than regenerating events.
For ease of comparison, we use in the numerical example the same observables and test-statistic as in the ``Monash tune''~\cite{Skands:2014pea},
the premier tune of \stringmodel parameters performed in 2014, which still sets the default parameter values in the \pythia MC event generator~\cite{Bierlich:2022pfr}.
A wide number of parameter values, including those related to hadronization, were there set manually, while demonstrating that these values lead to improved agreement with the selected observables compared to previous default values. An acknowledged limitation of the Monash tune is its lack of \uncertainty estimation; only central values for the parameters were provided.

In the following, we explain how \themethod can be used to estimate central values and \uncertainties on model parameters in general (\cref{sec:method}) before describing the details of its application to hadronization-flavor parameters (\cref{sec:hadmethod}).
We then validate the success of \themethod using simulated samples (\cref{sec:demo}),
and present our main results when applied to real data (\cref{sec:results}). We conclude with a summary and some considerations for future work (\cref{sec:conclusion}).
Several appendices contain supporting material. Details of the numerical implementation and of the simulation settings are given in appendices~\ref{app:numerical} and~\ref{app:sim}, respectively, while additional results for the multi-parameter closure tests and for the fits to real data are collected in appendix~\ref{app:additional}.
The correlations among particle multiplicities and their ratios in \pythia samples are calculated in appendix~\ref{app:pythiacorr}. In appendix~\ref{app:monashcov} we reproduce the combination of experimental data used in the Monash tune and estimate its covariance matrix, while in appendix~\ref{app:cholesky} we describe the Cholesky smearing used to generate correlated artificial data and pseudo-experiments.
Finally, appendix~\ref{app:popcorn} discusses the impact of the popcorn model, which is turned off in our analysis.

\section{\Themethod}
\label{sec:method}

Reweighting can replace repeated event generation when scanning over model parameters, thus drastically reducing the dominant numerical cost of inference in an MC model. In this way, one can then apply
statistical procedures that would otherwise be computationally prohibitive: iterative minimization of a test-statistic, profiling over nuisance parameters, Neyman constructions built from pseudo-experiments, and coverage tests of the resulting intervals.
In this section we first give a brief overview of reweighting (\cref{sec:reweighting}). We then describe three steps, each building on the previous one: determination of central values (\cref{sec:tuning}), mapping of the profiled test-statistic (\cref{sec:mapping}), and extraction of frequentist confidence intervals (\cref{sec:uncertainties}).
The first two steps use reweighting for tasks to which it has been applied before; the third, in which the pseudo-experiments of the Feldman-Cousins construction are themselves reweighted (\cref{sec:quantiles}), is the main new ingredient.
Collectively, we refer to these steps as the \methodspelled (\methodname) method.
Further details on our numerical implementation of \themethod are given in appendix~\ref{app:numerical}.

\subsection{Review of event reweighting}
\label{sec:reweighting}
Let us assume that the probability density $p(x_n|\theta)$ of generating an MC event $n$, characterized by features $x_n$ (\eg the momenta and flavors of final state particles), is known as a function of the model parameters $\theta$. An ensemble generated at ``base'' parameter values $\theta'$ can then be reinterpreted as one generated at values $\theta$ by assigning each event a weight $w_n$ that equals the ratio of the two probability densities,
\begin{equation}
    \label{eq:wi}
    w_n \equiv w(x_n; \theta) = \frac{p(x_n|\theta)}{p(x_n|\theta')}.
\end{equation}
For the base case $\theta=\theta'$, the weight $w_n=1$ for all events.
The value of any observable for parameter values $\theta$ can then be calculated from the MC sample that was obtained using the base parameter values $\theta'$, but now assigning each event a weight $w_n$.
In general, the weights $w_n$ are more likely to differ significantly from one the further the parameter values $\theta$ are from their
base values $\theta'$. Note that the weights are normalized such that $\int p(x|\theta')\,  w(x; \theta) \, dx = 1$; \ie both the base $p(x|\theta')$ and modified $p(x|\theta)=w(x; \theta) p(x|\theta')$ are properly normalized probability densities.

\Themethod leverages reweighting
to obtain robust estimates for parameter values and \uncertainties. It assumes that one has access
to an efficient reweighting algorithm that acts \textit{after} event generation (``post-hoc'') and that faithfully reproduces observable distributions under non-trivial parameter variations.
In the numerical examples below, we will focus on the hadronization-flavor parameters in \pythia, for which such a reweighting algorithm was
recently developed and implemented in~\ccite{Assi:2025gog}.

Inherent to the concept of reweighting is the need for the base sample to support alternative parameter values, \ie \textit{one cannot reweight nothing to something.} That is, if in the base sample certain events are very rare, but are much more probable for new parameter values $\theta$, so that $p(x_n|\theta')\ll p(x_n|\theta)$, the reweighting procedure can be problematic. There are two diagnostics that can be used to identify such issues. The first is the estimator for the mean weight
\begin{equation}
    \label{eq:mu:def}
    \meanw \equiv \sum_{n=1}^N \frac{w_n}{N},
\end{equation}
where $N$ is the number of events.
The second diagnostic is provided by
the effective sample size
\begin{equation}
    \label{eq:neff:def}
    \neff \equiv \frac{\left(\sum_{n=1}^N w_n\right)^2}{\sum_{n=1}^N w_n^{2}},
\end{equation}
which is a useful proxy for the statistical power of the reweighted sample.
The further $\meanw$ and/or $\neff/N$ are from one, the worse the reweighted sample will approximate an ensemble of size $N$ that was generated directly using the alternative values~\cite{Bierlich:2023fmh}, and we consider both when evaluating the results presented in \cref{sec:demo,sec:results}, below.
Generally, alternative parameter values $\theta$ that are ``close'' to the base values $\theta'$ result in metrics $\meanw$ and $\neff/N$ close to one. A base sample can therefore generally be expected to faithfully represent only ``small'' deviations in parameter values $\theta$ from the baseline $\theta'$.

\subsection{Central value determination}
\label{sec:tuning}

The aim of an MC ``tune'' is generally to find central values of parameters $\hat \theta$ to be used as the default in the MC event generator. Central values should be chosen such that the simulated values of the observables, $s$, best approximate the experimental values $t$. This is achieved by finding the minimum of the test-statistic $\psi(s,t)$, which measures a discrepancy between $s$ and $t$.\footnote{Here and below, the predicted values of observables $s$ will also be referred to as the ``source'' and the measured values of observables $t$ as the ``target''.}
Such a tune of MC model parameters
can in principle be performed by brute force, looping over updated parameter values $\theta$, each time generating a new MC sample, as outlined in \cref{alg:egtune}.

\begin{algorithm}[tp]
    \caption{Parameter Optimization via Generation (not used in \themethod)}
    \label{alg:egtune}
    \begin{algorithmic}[1]
        \State Select initial parameter values $\theta'$
        \Repeat \label{step:egrepeat}
        \State \parbox[t]{\dimexpr\linewidth-\algorithmicindent}{Generate a source
            dataset $X$ from the model using the current parameter values $\theta$ (using, \eg \pythia)} \label{step:eggenerate}
        \State Calculate observables $s(X)$ from the newly generated source dataset $X$
        \State \parbox[t]{\dimexpr\linewidth-\algorithmicindent}{Compute test-statistic $\psi(s, t)$ comparing source $s$ and target
            $t$ observables}
        \State Select new parameter values $\theta$ (determined by, \eg \migrad)
        \Until{no improvement in the test-statistic can be found (by, \eg \migrad)}
    \end{algorithmic}
\end{algorithm}

This approach can be quite computationally expensive, however, depending on the time required to generate a sufficient number of events such that statistical fluctuations are small.
Numerically efficient approaches to MC tuning therefore either
avoid the loop in step~\ref{step:egrepeat} of \cref{alg:egtune}
or replace step~\ref{step:eggenerate} with a faster computation.
The Monash tune, for instance, avoided the loop in step~\ref{step:egrepeat} by
selecting parameter values based on independent considerations, and only generated a few samples to check that the results were sensible~\cite{Skands:2014pea}. Tools like \textsc{Professor}~\cite{Buckley:2009bj} or \textsc{Apprentice}~\cite{Krishnamoorthy:2021nwv}, on the other hand, use surrogate models that can be rapidly evaluated.

\Themethod,
by contrast,
generates a single representative ``base'' MC sample, then iteratively reweights it using alternative parameter values to minimize the test-statistic, as shown in \cref{alg:retune}.\footnote{For sufficiently broad parameter-value scans, multiple base samples may be required to ensure sufficient support for reweighting; see \cref{sec:reweighting}.}
In this approach, the test-statistic is thus optimized \textit{using the model itself without relying on a surrogate}.
Reweighting
makes the parameter inference tractable. For instance, in the case of hadronization flavor, reweighting is roughly 1,500$\times$ faster than generating new events~\cite{Assi:2025gog}, which makes a non-surrogate approach tractable.

\begin{algorithm}[tp]
    \caption{Parameter Optimization via Reweighting (used in \themethod)}
    \label{alg:retune}
    \begin{algorithmic}[1]
        \State Generate (using, \eg \pythia) the base source dataset $X$ with initial parameter values $\theta'$ \label{step:generate}
        \Repeat \label{step:repeat}
        \State \parbox[t]{\dimexpr\linewidth-\algorithmicindent}{Reweight base dataset $X$ with weights $w(\theta)$ to reflect current parameter values $\theta$ \label{step:reweight}}
        \State \parbox[t]{\dimexpr\linewidth-\algorithmicindent}{Calculate observables $s(X|w)$ from the reweighted source dataset \label{step:observables}}
        \State \parbox[t]{\dimexpr\linewidth-\algorithmicindent}{Compute test-statistic $\psi(s, t)$ comparing source $s$ and target $t$ observables}
        \State Select new parameter values $\theta$ (determined by, \eg \migrad) \label{step:newvals}
        \Until{no improvement in the test-statistic can be found (by, \eg \migrad)} \label{step:stop}
    \end{algorithmic}
\end{algorithm}

Every iteration of step~\ref{step:repeat} in \cref{alg:retune} necessitates a loop over all the events in the source dataset in order to calculate the per-event weights. This is still the main computational bottleneck of \themethod, and care is needed when implementing it. For the particular case of hadronization, we give details on optimizing the computation in appendix~\ref{app:numerical}.

\subsection{Profile likelihood mapping}
\label{sec:mapping}

A likelihood map (or a confidence hyper-interval) for more than two parameters of interest
becomes difficult to visualize.
It is therefore desirable to map the \textit{profile} test-statistic, reducing the full parameter space to one or two dimensions.
Those parameters not being visualized are treated as nuisance parameters: at each scanned point their values are profiled over using \cref{alg:retune}, yielding the test-statistic minimized over the nuisance parameter directions. This approximates the likelihood of each parameter of interest \textit{regardless of the values of the other parameters}~\cite{Murphy:2000,Cowan:2010js,Chuang:2000tba,Bodhisattva:2009uba}.
The profile test-statistic is also useful for determining \uncertainties on individual parameters in complex correlated-parameter spaces, as described for \themethod
in \cref{sec:uncertainties}, below.
These properties are only guaranteed in the limit of infinite statistics, however, so closure tests, such as those presented for hadronization in \cref{sec:demo}, are essential for demonstrating the reliability of \themethod in any given application.

Note that for parameter values far from the base $\theta'$, the likelihood is less reliably estimated due to the limitations of reweighting, see \cref{sec:reweighting} above.
To reliably map the full parameter space, one could generate multiple base datasets at strategically chosen parameter values, using the one generated closest to the scan parameter point in \themethod.
Since we are primarily interested in exploring the test-statistic space near the best-fit parameter values, we did not implement any such base-dataset swapping here.
For illustrative purposes, we will nonetheless show in \cref{sec:demo,sec:results} profile test-statistic maps over a larger parameter range, even in areas with poor reweighting support, alongside the corresponding $\meanw$ and $\neff/N$ metrics to quantify reliability.

\subsection{Frequentist \uncertainty extraction}
\label{sec:uncertainties}

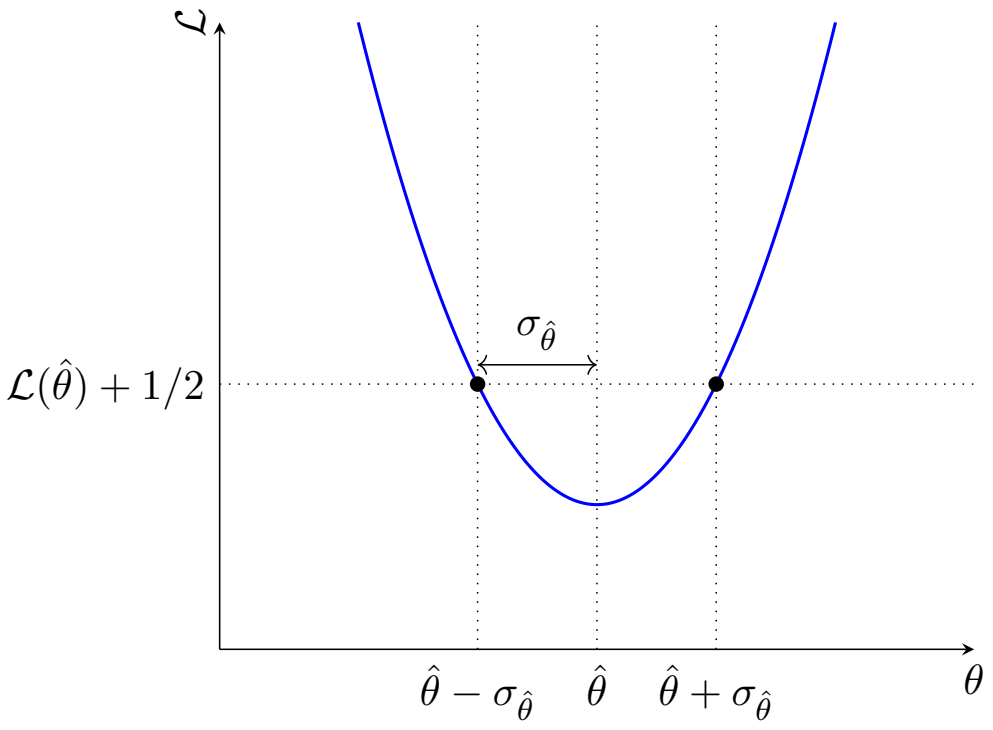
\begin{figure}[tp]
    \centering
    \resizebox{0.45\linewidth}{!}{\begin{tikzpicture}

    \begin{axis}[
            axis lines=middle,
            xlabel={$\theta$},
            xlabel style={anchor=north},
            ylabel={$\mathcal{L}$},
            ylabel style={rotate=90, anchor=south},
            xmin=0, xmax=10,
            ymin=0.4, ymax=3.0,
            xtick=\empty,
            ytick=\empty,
            enlargelimits=false,
            clip=false,
        ]

        \def\thetahat{5.0}
        \def\Lmin{1.0}
        \def\curv{0.2}
        \pgfmathsetmacro{\Lhalf}{\Lmin + 0.5}
        \pgfmathsetmacro{\sigmatheta}{sqrt(0.5/\curv)}
        \pgfmathsetmacro{\thetaminus}{\thetahat - \sigmatheta}
        \pgfmathsetmacro{\thetaplus}{\thetahat + \sigmatheta}
        \pgfmathsetmacro{\sigmay}{\Lhalf + 0.08}
        \pgfmathsetmacro{\xleftplot}{\thetahat - sqrt((3.0 - \Lmin)/\curv)}
        \pgfmathsetmacro{\xrightplot}{\thetahat + sqrt((3.0 - \Lmin)/\curv)}

        \addplot[
            domain=\xleftplot:\xrightplot,
            samples=200,
            thick,
            blue
        ]
        {\Lmin + \curv*(x - \thetahat)^2};

        \draw[dotted] (axis cs:\thetahat,0.4) -- (axis cs:\thetahat,3.0);
        \node[below] at (axis cs:\thetahat,0.4) {$\hat{\theta}$};
        \node[below] at (axis cs:\thetaminus,0.4) {$\hat{\theta}-\sigma_{\hat{\theta}}$};
        \node[below] at (axis cs:\thetaplus,0.4) {$\hat{\theta}+\sigma_{\hat{\theta}}$};

        \draw[dotted] (axis cs:0,\Lhalf) -- (axis cs:10,\Lhalf);
        \node[left] at (axis cs:0,\Lhalf) {$\mathcal{L}(\hat{\theta}) + 1/2$};

        \draw[dotted] (axis cs:\thetaminus,0.4) -- (axis cs:\thetaminus,3.0);
        \draw[dotted] (axis cs:\thetaplus,0.4) -- (axis cs:\thetaplus,3.0);

        \fill (axis cs:\thetaminus,\Lhalf) circle (2pt);
        \fill (axis cs:\thetaplus,\Lhalf) circle (2pt);

        \draw[<->] (axis cs:\thetaminus,\sigmay) -- (axis cs:\thetahat,\sigmay)
        node[midway, above] {$\sigma_{\hat{\theta}}$};

    \end{axis}

\end{tikzpicture}}
    \caption{Illustration of the Hessian method for a single parameter, where the best-fit value $\hat{\theta}$ is at the minimum of a negative--log-likelihood $\mathcal{L}$ and the one-sigma \uncertainty $\sigma_{\hat{\theta}}$ is defined by the crossing at $\mathcal{L}(\hat{\theta})+1/2$ under the assumption that $\mathcal{L}(\theta)$ is parabolic.}
    \label{fig:hessian_method}
\end{figure}

Perhaps the most common approach to \uncertainty estimation in particle physics is the Hessian method~\cite{Pumplin:2000vx,Pumplin:2001ct,Martin:2002aw}, which relies on Wilks' theorem~\cite{Wilks:1938dza}.\footnote{
    For a pedagogical introduction to the Hessian method and Wilks' theorem, see, \eg
    \sect{9.3.1} in \ccite{James:1019859}.
}
In the Hessian method,
the negative--log-likelihood $\mathcal{L}$ is assumed to be a parabolic function of the model parameters.\footnote{Note that often in HEP negative log-likelihood is defined with an extra factor of two, \ie $\mathcal{L}(\theta|\phi) = -2 \ln p(\phi|\theta)$, while we follow the normalization more common in statistics literature.}
For a single parameter $\theta$, the best-fit value $\hat\theta$ lies at the minimum, and the \uncertainty $\sigma_{\hat\theta}$ is defined by the values of $\theta$ at which $\mathcal{L}$ increases by $\tfrac{1}{2}$ from its minimum, see
\cref{fig:hessian_method}.
For multiple parameters,
the appropriate contour level in $\mathcal{L}$ is governed by the chi-square distribution with the corresponding number of degrees of freedom~\cite{Wilks:1938dza}.
The parabolic assumption holds exactly when the observables are drawn from a \normal distribution.
Wilks' theorem, however, can be used even in cases where the likelihood is not \normal as long as the parameters can
be transformed to variables whose likelihood is \normal, even without actually performing the transformation;\footnote{
    For a pedagogical explanation of how to map non-parabolic likelihoods to parabolic ones, see, \eg
    \sect{9.3.2} in \ccite{James:1019859}.
}
this property is exploited by the ubiquitous \minos routine in \minuit to find asymmetric \uncertainties, including in multiple dimensions~\cite{James:1975dr}.

It is desirable to avoid depending on the Hessian method, since observables are not guaranteed in general to be subject to Wilks' theorem.
While generalizations exist that account for, \eg physical boundaries~\cite{Cowan:2010js}, these rely on asymptotic approximations that we prefer to avoid. Below, we first provide a brief pedagogical introduction to \uncertainties in frequentist statistics, going beyond the Hessian method, focusing instead on the Feldman-Cousins Unified Approach (\cref{sec:frequentist}); we then present \themethod of extracting \uncertainties (\cref{sec:quantiles}), which extends the Unified Approach by exploiting reweighting to improve computation speed.

\subsubsection{Frequentist confidence intervals}
\label{sec:frequentist}

We work within the frequentist interpretation of probability, where parameters have a single true value
and only its estimate is uncertain.\footnote{
    By contrast, in the Bayesian interpretation, model parameters are random variables that carry some \uncertainty based on the (subjective) prior belief held by the observer. For a pedagogical introduction to interval estimation in both frequentist and Bayesian frameworks,
    see, \eg \sect{9} in \ccite{James:1019859}.
}
To express a frequentist \uncertainty on a parameter, a confidence interval $[\theta_a, \theta_b]$ is chosen such that there is a set probability $\beta$ that the true parameter value $\theta_0$ falls within it. That is, if one were to repeat the same experiment many times and each time construct the interval $[\theta_a, \theta_b]$,
a fraction $\beta$ of the experiments would contain the true value $\theta_0$ within the interval $[\theta_a, \theta_b]$.

\begin{figure}[tp]
    \centering
    \begin{minipage}{0.45\linewidth}
        \resizebox{\linewidth}{!}{\begin{tikzpicture}

\begin{axis}[
    axis lines=middle,
    xlabel={$\phi$},
    xlabel style={anchor=north},
    ylabel={$\theta$},
    ylabel style={rotate=90, anchor=south},
    xmin=0, xmax=15,
    ymin=0, ymax=3.2,
    xtick=\empty,
    ytick=\empty,
    enlargelimits=false,
    clip=false,
    legend pos=south east,
]

\pgfmathdeclarefunction{tone}{1}{%
    \pgfmathparse{0.1 + 2*(#1)^0.5}%
}
\pgfmathdeclarefunction{ttwo}{1}{%
    \pgfmathparse{3 + 1.2*(#1)^2}%
}

\addplot[
    name path=t1curve,
    domain=0:3,
    samples=200,
    thick,
    blue
]
    ({tone(x)}, x);
\addlegendentry{$\phi_1(\theta)$}

\addplot[
    name path=t2curve,
    domain=0:3,
    samples=200,
    thick,
    red,
    dashed
]
    ({ttwo(x)}, x);
\addlegendentry{$\phi_2(\theta)$}

\addplot[
    fill=gray!30,
    opacity=0.7
] fill between[
    of=t1curve and t2curve
];

\def\thone{0.5}
\def\thtwo{1.5}
\def\ththree{2.5}

\coordinate (t1a) at (axis cs:{tone(\thone)},\thone);
\coordinate (t2a) at (axis cs:{ttwo(\thone)},\thone);

\draw[dotted] (axis cs:0,\thone) -- (axis cs:15,\thone);

\fill (t1a) circle (2pt);
\fill (t2a) circle (2pt);

\coordinate (t1b) at (axis cs:{tone(\thtwo)},\thtwo);
\coordinate (t2b) at (axis cs:{ttwo(\thtwo)},\thtwo);

\draw[dotted] (axis cs:0,\thtwo) -- (axis cs:15,\thtwo);

\fill (t1b) circle (2pt);
\fill (t2b) circle (2pt);

\node[above left] at (t1b) {$\phi_1(\theta_2)$};
\node[below right] at (t2b) {$\phi_2(\theta_2)$};

\coordinate (t1c) at (axis cs:{tone(\ththree)},\ththree);
\coordinate (t2c) at (axis cs:{ttwo(\ththree)},\ththree);

\draw[dotted] (axis cs:0,\ththree) -- (axis cs:15,\ththree);

\fill (t1c) circle (2pt);
\fill (t2c) circle (2pt);

\node[left] at (axis cs:0,\thone) {$\theta_1$};
\node[left] at (axis cs:0,\thtwo) {$\theta_2$};
\node[left] at (axis cs:0,\ththree) {$\theta_3$};

\end{axis}

\end{tikzpicture}}
    \end{minipage}
    \begin{minipage}{0.45\linewidth}
        \resizebox{\linewidth}{!}{\begin{tikzpicture}

\begin{axis}[
    axis lines=middle,
    xlabel={$\phi$},
    xlabel style={anchor=north},
    ylabel={$\theta$},
    ylabel style={rotate=90, anchor=south},
    xmin=0, xmax=15,
    ymin=0, ymax=3.2,
    xtick=\empty,
    ytick=\empty,
    enlargelimits=false,
    clip=false,
    legend pos=south east,
]

\pgfmathdeclarefunction{thetaU}{1}{%
    \pgfmathparse{0.1 + 2*(#1)^0.5}%
}
\pgfmathdeclarefunction{thetaL}{1}{%
    \pgfmathparse{3 + 1.2*(#1)^2}%
}

\addplot[
    domain=0:3,
    samples=200,
    thick,
    blue
]
    ({thetaU(x)}, x);
\addlegendentry{$\theta_b(\phi)$}

\addplot[
    domain=0:3,
    samples=200,
    thick,
    red,
    dashed
]
    ({thetaL(x)}, x);
\addlegendentry{$\theta_a(\phi)$}

\def\phizero{3.12}


\pgfmathsetmacro{\thetaL}{((\phizero - 0.1)/2)^2}

\pgfmathsetmacro{\thetaU}{sqrt((\phizero - 3)/1.2)}

\draw[dotted] (axis cs:\phizero,0) -- (axis cs:\phizero,3.2);

\draw[line width=2pt] (axis cs:\phizero,\thetaL) -- (axis cs:\phizero,\thetaU);

\draw[dotted] (axis cs:0,\thetaL) -- (axis cs:\phizero,\thetaL);
\draw[dotted] (axis cs:0,\thetaU) -- (axis cs:\phizero,\thetaU);

\node[left] at (axis cs:0,\thetaL) {$\theta_b(\phi_0)$};
\node[left] at (axis cs:0,\thetaU) {$\theta_a(\phi_0)$};

\node[below] at (axis cs:\phizero,0) {$\phi_0$};

\end{axis}

\end{tikzpicture}}
    \end{minipage}
    \caption{
        Confidence belt (left) in the Neyman construction, defined by lower $\phi_1$ (blue solid line) and upper $\phi_2$ (red dashed line) limits as functions of parameter $\theta$, and confidence interval $[\theta_a,\theta_b]$ (right) for a particular observable value $\phi_0$ in the Neyman construction.
        Plots inspired by Figs. 9.5 and 9.6 in \ccite{James:1019859}.
    }
    \label{fig:confidence}
\end{figure}
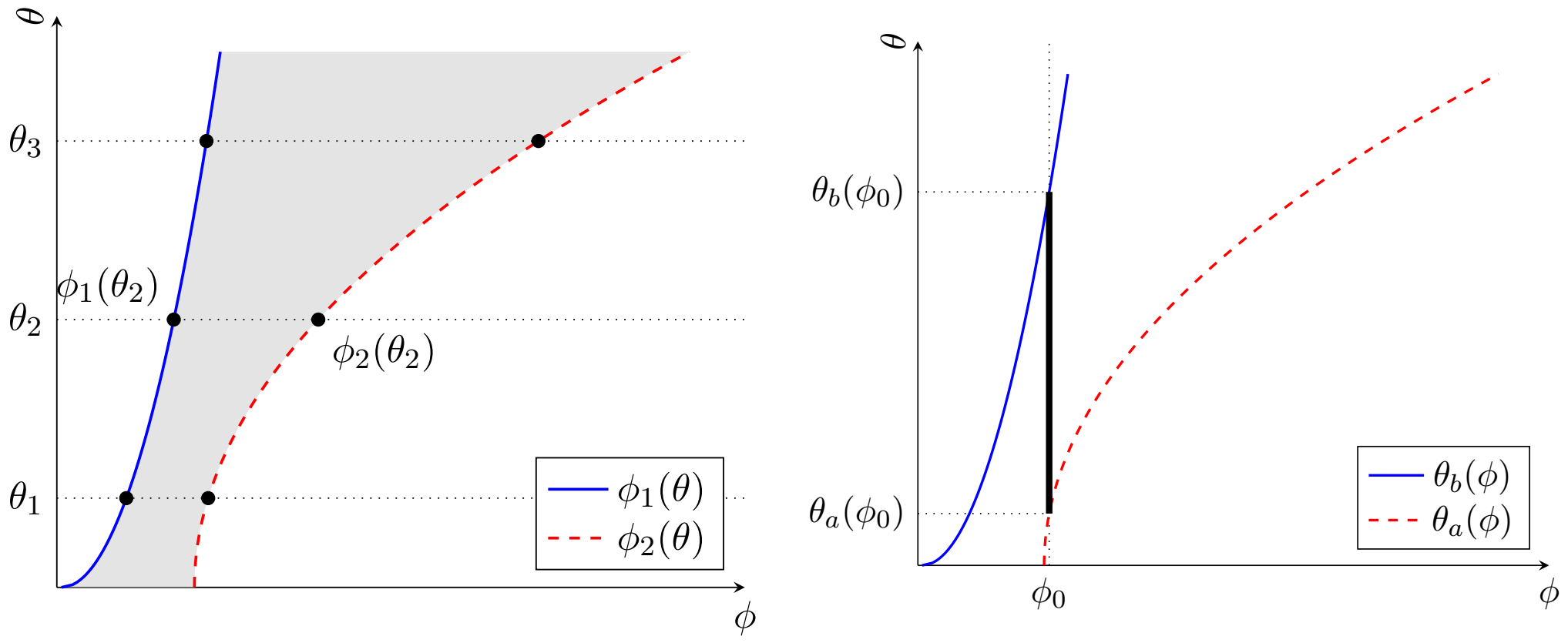

In the Neyman construction~\cite{Neyman:1937uhy}, one computes an observable $\phi(X)$ from the observed data $X$,\footnote{
    Throughout this manuscript,
    $\phi$ denotes a quantity computed from the entire dataset $X$, \ie an \textit{ensemble} of events; in the literature it is also called a ``statistic''. In the numerical example in \cref{sec:demo}, the observable $\phi$ will be the vector containing ratios of various mean particle multiplicities, $\phi=\{\langle n_{\pi^\pm}\rangle/\langle n_\mathrm{ch.}\rangle, \langle n_{\pi^0}\rangle/\langle n_\mathrm{ch.}\rangle,\ldots \}$ (see \cref{tab:monash_data}), or, in the one-dimensional example, one of these ratios.
} and finds the limits in the $\phi$--$\theta$ space corresponding to probability intervals of size $\beta$.
As a simple example, take $\theta$ to be the expected (theoretical) mean number of particles produced per event; then, $X$ is a list of particle counts across many events, and $\phi(X)$ the sample mean of those counts.
For each value of $\theta$, one finds an interval $[\phi_1, \phi_2]$ such that
\begin{equation}
    \label{eq:confidencebelt}
    \int_{\phi_1}^{\phi_2} p(\phi|\theta)\,d\phi = \beta,
\end{equation}
where $p(\phi|\theta)$ is the probability density for observing $\phi$ given $\theta$;
that is, one determines the range of $\phi$ values likely to be observed if the true parameter were $\theta$.
The range $[\phi_1, \phi_2]$ is called the ``confidence belt'' for a given value of $\theta$, and can be read off horizontally from the confidence belt plot illustrated in \cref{fig:confidence} (left).\footnote{Discontinuous confidence belts are technically possible but are neglected here for simplicity.}
Having constructed the confidence belts horizontally, one then reads off the \textit{confidence interval} vertically based on the observed value $\phi=\phi_0$, as shown in \cref{fig:confidence} (right). That is to say, one calculates, for some level of consistency $\beta$, the range of parameter values $[\theta_a, \theta_b]$ that are consistent with the observation $\phi_0$. This satisfies the above definition of a confidence interval by construction.

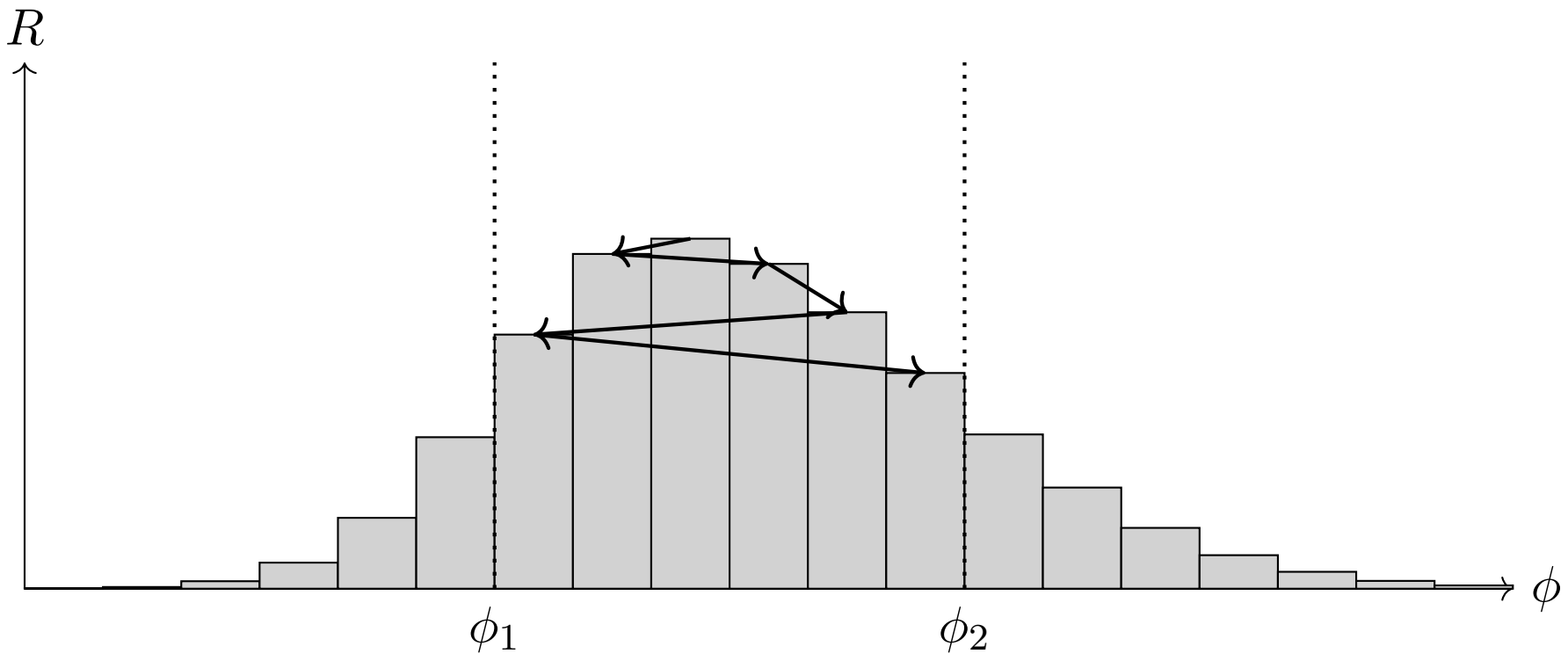
\begin{figure}[tp]
    \centering
    \makebox[\linewidth][c]{\hspace*{-4.0cm}\begin{tikzpicture}[
    x=1.6cm,
    y=18cm,
    baseline=(current bounding box.center),
    shift={(0.6,0)}
]


\def\nbins{19}
\def\xmin{0}
\def\xmax{7}

\pgfmathtruncatemacro{\maxbin}{\nbins-1}
\pgfmathtruncatemacro{\maxbinplusone}{\nbins}

\pgfmathsetmacro{\binw}{(\xmax-\xmin)/\nbins}

\def\mu{3}
\def\sigmaL{0.75}
\def\sigmaR{1.25}
\def\target{0.68}


\pgfmathdeclarefunction{skewgauss}{1}{
    \pgfmathparse{
        (#1 < \mu) *
        exp(-((#1-\mu)^2)/(2*\sigmaL^2))
        +
        (#1 >= \mu) *
        exp(-((#1-\mu)^2)/(2*\sigmaR^2))
    }
}


\xdef\total{0}

\foreach \i in {0,...,\maxbin} {
    \pgfmathsetmacro{\xC}{\xmin + (\i+0.5)*\binw}
    \pgfmathsetmacro{\hraw}{skewgauss(\xC)}
    \expandafter\xdef\csname hraw\i\endcsname{\hraw}
    \pgfmathparse{\total + \hraw}
    \xdef\total{\pgfmathresult}
}

\foreach \i in {0,...,\maxbin} {
    \pgfmathparse{\csname hraw\i\endcsname / \total}
    \expandafter\xdef\csname h\i\endcsname{\pgfmathresult}
}


\foreach \i in {0,...,\maxbin} {
    \expandafter\xdef\csname used\i\endcsname{0}
}

\xdef\coverage{0}
\xdef\lastsel{-1}

\foreach \i in {0,...,\maxbin} {
    \expandafter\xdef\csname sel\i\endcsname{-1}
}

\foreach \rank in {0,...,\maxbin} {

    \xdef\besth{-1}
    \xdef\besti{0}

    \foreach \i in {0,...,\maxbin} {

        \edef\u{\csname used\i\endcsname}
        \edef\hh{\csname h\i\endcsname}

        \pgfmathparse{(\u==0) && (\hh>\besth)}

        \ifnum\pgfmathresult=1
            \xdef\besth{\hh}
            \xdef\besti{\i}
        \fi
    }

    \expandafter\xdef\csname used\besti\endcsname{1}
    \expandafter\xdef\csname sel\rank\endcsname{\besti}

    \pgfmathparse{\coverage + \besth}
    \xdef\coverage{\pgfmathresult}

    \xdef\lastsel{\rank}

    \pgfmathparse{\coverage < \target}
    \ifnum\pgfmathresult=0
        \breakforeach
    \fi
}


\pgfmathsetmacro{\minbin}{\maxbin}
\pgfmathsetmacro{\maxbinphi}{0}

\foreach \r in {0,...,\lastsel} {

    \edef\bina{\csname sel\r\endcsname}

    \pgfmathparse{min(\minbin,\bina)}
    \xdef\minbin{\pgfmathresult}

    \pgfmathparse{max(\maxbinphi,\bina)}
    \xdef\maxbinphi{\pgfmathresult}
}

\pgfmathsetmacro{\phione}{\xmin + (\minbin)*\binw}
\pgfmathsetmacro{\phitwo}{\xmin + (\maxbinphi+1)*\binw}


\draw[->] (0,0) -- (\xmax,0)
    node[right] {$\phi$};

\draw[->] (0,0) -- (0,0.22)
    node[above] {$R$};

\foreach \i in {0,...,\maxbin} {

    \pgfmathsetmacro{\xL}{\xmin + \i*\binw}
    \pgfmathsetmacro{\xR}{\xL + \binw}

    \edef\hh{\csname h\i\endcsname}

    \filldraw[fill=gray!35]
        (\xL,0)
        rectangle
        (\xR,\hh);
}


\foreach \r in {0,...,\lastsel} {

    \pgfmathtruncatemacro{\next}{\r+1}

    \ifnum\next<\numexpr\lastsel+1\relax

        \edef\bina{\csname sel\r\endcsname}
        \edef\binb{\csname sel\next\endcsname}

        \pgfmathsetmacro{\xa}{\xmin + (\bina+0.5)*\binw}
        \pgfmathsetmacro{\xb}{\xmin + (\binb+0.5)*\binw}

        \edef\ya{\csname h\bina\endcsname}
        \edef\yb{\csname h\binb\endcsname}

        \draw[->,thick,overlay]
            (\xa,\ya) --
            (\xb,\yb);

    \fi
}


\draw[dotted,thick,overlay]
    (\phione,0) -- (\phione,0.22);

\node[below,overlay] at (\phione,0) {$\phi_1$};

\draw[dotted,thick,overlay]
    (\phitwo,0) -- (\phitwo,0.22);

\node[below,overlay] at (\phitwo,0) {$\phi_2$};

\end{tikzpicture}}
    \caption{
        The likelihood-ratio ordering principle used to construct confidence belts in the Feldman-Cousins Unified Approach, as explained in \cref{sec:frequentist}, applied to an arbitrary binned observable $\phi$ at a given parameter value $\theta$ (corresponding to a single horizontal line in the left panel of \cref{fig:confidence}).
        The arrows indicate the order in which values of $\phi$ are added, and the interval $[\phi_1,\phi_2]$ contains a fraction $\beta$ of the probability, as described in \cref{eq:confidencebelt}.
    }
    \label{fig:ratio_ordering}
\end{figure}

Note that the integration limits in \cref{eq:confidencebelt} are not unique, and thus the construction of a confidence belt requires an additional choice.
A robust choice for how to draw the boundaries $\phi_1(\theta), \phi_2(\theta)$ is the ``likelihood ratio ordering principle'' articulated by Feldman and Cousins~\cite{Feldman:1997qc}, according to which the boundaries for a particular value of $\theta$ are chosen such that integral of the likelihood ratio
\begin{equation}
    \label{eq:R:definition}
    R \equiv \frac{p(\phi|\theta)}{p(\phi|\hat{\theta}_\phi)},
\end{equation}
where
$\hat{\theta}_\phi$ is the maximum-likelihood (best-fit) value of parameter $\theta$ for observed value $\phi$,
is maximized over the chosen interval.
Visually, the confidence belt is obtained, starting from the maximum value of $R$, by adding to the belt additional observable values $\phi$ in order of decreasing $R$ until \cref{eq:confidencebelt} is satisfied; see \cref{fig:ratio_ordering}.

Instead of working directly with probability densities $p(\phi|\theta)$, it is often convenient to define a \emph{test-statistic} $\psi(\phi, \theta)$, such that minimizing $\psi$ over $\theta$ is equivalent to maximizing the likelihood. A common choice is the negative log-likelihood
\begin{equation}
    \psi(\phi, \theta) = \mathcal{L}(\theta|\phi) = -\ln p(\phi|\theta).
\end{equation}
The likelihood ratio $R$ is maximized when its negative log-value is minimized. Defining
\beq
\begin{split}
    \label{eq:Delta:psi}
    -\ln R(\phi|\theta) & =
    -\ln p(\phi|\theta) + \ln p(\phi|\hat{\theta}_\phi) =
    \psi(\phi, \theta) - \psi(\phi, \hat{\theta}_\phi) \equiv \Delta \psi(\phi, \theta),
\end{split}
\eeq
the lowest test-statistic offset value $\Delta \psi(\phi, \theta)$ thus corresponds to the largest likelihood ratio $R$ for a given parameter value $\theta$, and $\Delta \psi(\phi, \theta)$ can also be used in the construction of confidence belts with a trivial change: ordering the corresponding offsets $\Delta \psi(\phi, \theta)$ from smallest to largest.
Instead of a negative log-likelihood one can also use a different test-statistic---we will, for instance, introduce several alternatives in \cref{sec:hadmethod}.

Calculation of confidence belts often requires simulating
pseudo-experiments~\cite{Feldman:1997qc}. That is, for each of the $N_\mathrm{par}$
different parameter values $\theta_j$, $j=1,\ldots, N_\mathrm{par}$, one first generates
$M$ independent MC
datasets (``pseudo-experiments'') $X_{j,m}$, $m=1, \dots, M$, and then calculates the corresponding values of the observable $\phi_{j,m} \equiv \phi(X_{j,m})$ and the test-statistic $\psi_{j,m} \equiv \psi(\phi_{j,m}, \theta_j)$.
With these, one can construct the confidence belt in \cref{fig:confidence} and the corresponding confidence intervals:
\begin{enumerate}
    \item at fixed $\phi_{j,m}$ find $\hat \theta_{\phi_{j,m}}$ that minimizes the test-statistic $\psi(\phi_{j,m},\theta)$,
          denoting the minimum as $\hat\psi_{j,m}\equiv \psi(\phi_{j,m}, \hat \theta_{\phi_{j,m}})$;
    \item for each $j,m,$ construct the test-statistic difference $\Delta \psi_{j,m} \equiv \psi_{j,m} - \hat\psi_{j,m}$;
    \item build the $\beta$-quantile confidence belt for fixed $\theta_j$ (and thus fixed $j$)
          by determining the value $\Delta \psi_j^\beta$ below which a fraction $\beta$ of the offset values $\Delta \psi_{j,m}$ fall when sorted lowest to highest. A value of the observable $\phi$ falls inside the confidence belt for a fixed parameter value $\theta_j$ if its offset is less than the quantile cut-off, $\Delta \psi_j^\beta > \psi(\phi, \theta_j) - \psi(\phi, \hat\theta_\phi)$~\cite{Feldman:1997qc}.
\end{enumerate}
The above construction of the confidence intervals is known as the ``Feldman-Cousins Unified Approach''~\cite{Feldman:1997qc} and is, \eg often used in neutrino experiments~\cite{NOvA:2022wnj}, where Wilks' theorem routinely does not hold.
A few points are worth highlighting:
\begin{itemize}
    \item
          {\bf The observable should be sufficiently constraining.} To obtain maximally informative frequentist confidence intervals for $\theta$,
          the observable $\phi$ should contain all the information relevant to constraining $\theta$ using dataset $X$.
          This is the case, for instance, if $\phi$ is a direct \textit{estimator} of $\theta$ (\eg
          the observed mean number of particles per event
          is a direct estimator of the theoretical mean number of particles produced per event). If the observable $\phi$ is completely independent of the parameter $\theta$, the likelihood ratio $R$ will be flat as a function of the observable $\phi$, and the ordering principle will break down.
    \item
          {\bf The pseudo-experiments must be representative.}
          That is, the pseudo-experiments need to capture the expected statistical fluctuations in the observables. This can be done at the level
          of
          unfolded measurements, thus bypassing the need to repeat detector simulations.
    \item
          {\bf The test-statistic does not have to equal the probability density.}
          As long as the test-statistic $\psi$ is a monotonic function of the probability density $p$, substituting $\psi$ for $p$ in \cref{eq:R:definition} yields the same confidence intervals.
          Even in cases where the test-statistic is \textit{not} a monotonic function of the probability density,
          the Neyman construction can still yield appropriate confidence intervals, though the ordering may lead to confidence intervals with different properties than those obtained using $R$.
    \item
          {\bf The Unified Approach works in multiple dimensions}
          with confidence belts obtained via $R$ sorting as in one dimension. It is often convenient, though, to project the results
          down to one-dimensional confidence intervals by \textit{profiling}; see \cref{sec:mapping}.
    \item
          {\bf Closure tests should be performed.}
          Coverage checks ensure that the assumptions made in constructing the confidence intervals are self-consistent. To perform such a closure test, one generates many samples of artificial data\footnote{
              Following \ccite{Costantini:2024wby}, we distinguish between ``artificial data'', which are simulated data used as targets in coverage checks, and
              ``pseudo-experiments'', which are used to extract confidence intervals. Often, though, ``artificial data'' and ``pseudo-experiments'' are generated in exactly the same way (and may even be the same datasets).
          } for a particular parameter value $\theta_0$, then constructs confidence intervals of size $\beta$ for each and checks that $\theta_0$ lies inside the interval a fraction $\beta$ of time (``proper coverage'').
\end{itemize}

\subsubsection{Confidence interval estimation with reweighted simulations}
\label{sec:quantiles}

In \themethod, we use reweighting to avoid
generating separate pseudo-experiments for each parameter value
in the Feldman-Cousins Unified Approach.
First, $M$ independent pseudo-experiment data samples are generated using
base parameter values $\theta'$ (chosen to be close to the expected best-fit values).
When constructing the confidence belts, the data samples are then reweighted to give predictions for parameter values $\theta_j$. A potential caveat is that while each pseudo-experiment is independent of the others for a given $\theta_j$, it is not independent across different parameter values.
The closure tests, performed in \cref{sec:demo} below, demonstrate that this caveat has no significant impact on the results of using \themethod for hadronization.

\Themethod for profiled \uncertainty extraction is outlined in \cref{alg:confidenceinterval}.
In this paper, we confine ourselves to mapping one- and two-dimensional profiled test-statistics for each parameter. We quote confidence intervals only in one dimension, reserving boundary-finding to extract multidimensional hyper-intervals for future work.

\begin{algorithm}[tp]
    \caption{Profiled Confidence Interval Extraction Algorithm (used in \themethod) }
    \label{alg:confidenceinterval}
    \begin{algorithmic}[1]
        \State
        Prepare needed input values: Calculate the minimum test-statistic value $\hat{\psi}$ by fitting the source dataset to the target observables
        $\phi_0$ using \cref{alg:retune}; select $N_\mathrm{par}$ different parameter of interest values $\theta_j$ and find corresponding best-fit nuisance parameter values $\hat{\nu}_j$ by performing the profiled--test-statistic mapping described in \cref{sec:mapping}
        \State Generate $M$ pseudo-experiments with base parameter values $\theta'$
        \For{$j=1$ to $N_\mathrm{par}$}
        \State \parbox[t]{\dimexpr\linewidth-\algorithmicindent}{Calculate the test-statistic difference $\Delta \psi_j \equiv \psi(\phi_0; \theta_j, \hat{\nu}_j)-\hat{\psi}$
        }
        \For{$m=1$ to $M$}
        \State \parbox[t]{\dimexpr\linewidth-\algorithmicindent-\algorithmicindent}{Reweight pseudo-experiment $m$ to parameter values $\theta_j$ and $\hat{\nu}_j$ and extract reweighted pseudo-experiment observables ${\phi}_{j,m}$}
        \State \parbox[t]{\dimexpr\linewidth-\algorithmicindent-\algorithmicindent}{Calculate the minimized test-statistic
        $\hat{\psi}_{j,m} \equiv \psi \big( \phi_{j,m}; \hat{\theta}_{\phi_{j,m}}, \hat{\nu}_{j,m,1} \big),$
        where $\hat{\theta}_{\phi_{j,m}}, \hat{\nu}_{j,m,1}$ are the best-fit parameter values for observables $\phi_{j,m}$.
        }
        \State \parbox[t]{\dimexpr\linewidth-\algorithmicindent-\algorithmicindent}{Calculate the minimized test-statistic
            $\psi_{j,m} \equiv \psi \left( \phi_{j,m}; \theta_j, \hat{\nu}_{j,m,2} \right),$
            where $\hat{\nu}_{j,m,2}$ are the best-fit nuisance parameter values for observables $\phi_{j,m}$ with parameter values of interest ${\theta}_j$ fixed.
        }
        \State Calculate the test-statistic difference $\Delta \psi_{j,m} \equiv \psi_{j,m} - \hat\psi_{j,m}$
        \EndFor
        \State Calculate the $\beta$ quantile of the $\Delta \psi_{j,m}$ values, finding $\Delta\psi_j^\beta$ (using, \eg \numpy) \label{step:quantile}
        \State \parbox[t]{\dimexpr\linewidth-\algorithmicindent}{If $\Delta \psi_j < \Delta\psi_j^\beta$, the observed data is within the confidence belt for ${\theta}_j$}
        \EndFor
    \end{algorithmic}
\end{algorithm}

The precision of the confidence interval extraction is governed by the distance between the scanned parameter values. To improve accuracy in the one-dimensional case, we perform a linear interpolation between the last parameter value within the confidence belt and the first outside it
(in either direction) and find its intersection with the linear interpolation between the $\beta$-quantile value at each point; these intersections are treated as the confidence interval boundaries.
In the case that there is no pre-set parameter value
that falls outside the confidence belt below/above the best-fit parameter value, the boundary is extended to the minimum/maximum of the parameter range.
This is shown to work for hadronization-flavor parameters in \cref{sec:demo}, below.

\section{Hadronization and the Monash tune}
\label{sec:hadmethod}

In the next sections, we apply \themethod to a sample problem---the extraction of hadronization-flavor parameters and their \uncertainties from data. Below, we first introduce the parameters to be extracted from data
(\cref{sec:model}), then the observables and the test-statistics that will be used in the numerical examples of \themethod (\cref{sec:metrics}).

\subsection{\stringmodel parameters in \texorpdfstring{\pythia}{Pythia 8}}
\label{sec:model}

In the \stringmodel of hadronization~\cite{Andersson:1983ia}, color singlets are formed by connecting colored and anti-colored objects, \eg \qqbar pairs, with strings whose tension approximates the energy density of the color-electric field. As the system evolves, the strings break via quantum tunneling into new objects, such as new \qqbar or diquark--anti-diquark pairs connected by strings, and hadrons are emitted from either the left or the right endpoint of the string.
The probabilities of emitting different types (flavors) of hadrons in the string breaks are determined by tunable model parameters that cannot be set from first-principles and must be determined by comparisons with experimental data. In this work we will vary:\vspace{\dimexpr\baselineskip-3mm\relax}
\begin{itemize}
    \item[$\xi$:] the overall suppression of diquark--anti-diquark splittings relative to \qqbar splittings;
          \vspace{\dimexpr\baselineskip-3mm\relax}
    \item[$\rho$:] the suppression of \ssbar string breaks relative to \uubar or \ddbar string breaks;
          \vspace{\dimexpr\baselineskip-3mm\relax}
    \item[$x$:] the suppression of diquarks with strange quark content \textit{in addition} to the normal suppression from $\rho$;
          and
          \vspace{\dimexpr\baselineskip-3mm\relax}
    \item[$y$:] the suppression of spin-1 diquarks relative to spin-0 diquarks, in addition to the factor of 3 due to spin counting.\footnote{
              In \pythia, $\xi \in [0,1]$ is set by the \texttt{StringFlav:probQQtoQ} parameter; $\rho\in [0,1]$ by the \texttt{StringFlav:probStoUD} parameter; $x\in[0,1]$ by the \texttt{StringFlav:probSQtoQQ} parameter; and $y\in[0,1]$ by the \texttt{StringFlav:probQQ1toQQ0} parameter.
          }
          \vspace{\dimexpr\baselineskip-3mm\relax}
\end{itemize}
The above ``hadronization-flavor'' parameters govern the probability with which various hadron species will be produced in a sample of MC events produced using \pythia, \eg the relative production rate of $\Lambda$ baryons (quark content $uds$) to $\pi^+$ mesons (quark content $u \bar d$) in a particle collision event. Note that the four parameters $\xi,\rho,x,y$ are not the only ones that influence the rate of hadron production in \pythia. We focus on these in our numerical examples because we recently presented a highly efficient post-hoc reweighting algorithm for them~\cite{Assi:2025gog}, making them suitable for use with \themethod.
A more detailed introduction to the \stringmodel can be found, \eg in \sect{2} of~\ccite{Assi:2025gog}.
For a complete description of the \pythia hadronization parameters, including those related to string kinematics, see~\ccite{Bierlich:2022pfr}.

\subsection{Observables and test-statistics for hadronization-flavor tuning}
\label{sec:metrics}

In the numerics
we will use
several test-statistics, enumerated below.
In each case, however, we will use the same observables
as the ones that were used in the Monash tune
of the hadronization-flavor parameters~\cite{Skands:2014pea}, see \cref{tab:monash_data}. The motivation behind this
choice
is that the Monash tune is the most recent global tune of \pythia parameters, and
its values are still used as the default \pythia ones.

\begin{table}[tp]
    \centering
    \setlength{\tabcolsep}{4pt}
    \begin{tabular}{r@{$/$}l r@{$.$}l@{${}\pm{}($}r@{$.$}l@{$,\,$}r@{$.$}l@{$)$\hspace{\tabcolsep}} r@{$/$}l r@{$.$}l@{${}\pm{}($}r@{$.$}l@{$,\,$}r@{$.$}l@{$)$\hspace{\tabcolsep}}}
        \hline\hline
        \multicolumn{8}{c}{\textbf{mesons} [\%]}                  &
        \multicolumn{8}{c}{\textbf{baryons} [\%]}                                                                                     \\
        \hline

        $\langle n_{\pi^\pm} \rangle$                             & $\langle n_\mathrm{ch.} \rangle$  &
        $82$                                                      & $3$                               & $0$ & $8$    & $2$ & $4$    &
        $\langle n_{p + \bar{p}} \rangle$                         & $\langle n_\mathrm{ch.} \rangle$  &
        $5$                                                       & $05$                              & $0$ & $12$   & $0$ & $16$     \\

        $\langle n_{\pi^0} \rangle$                               & $\langle n_\mathrm{ch.} \rangle$  &
        $47$                                                      & $2$                               & $1$ & $3$    & $1$ & $0$    &
        $\langle n_{\Lambda + \bar{\Lambda}} \rangle$             & $\langle n_\mathrm{ch.} \rangle$  &
        $1$                                                       & $81$                              & $0$ & $049$  & $0$ & $062$    \\

        $\langle n_{K^\pm} \rangle$                               & $\langle n_\mathrm{ch.} \rangle$  &
        $10$                                                      & $8$                               & $0$ & $2$    & $0$ & $3$    &
        $\langle n_{\Lambda + \bar{\Lambda}} \rangle$             & $\langle n_{p + \bar{p}} \rangle$ &
        $35$                                                      & $7$                               & $1$ & $0$    & $1$ & $2$      \\

        $\langle n_\eta \rangle$                                  & $\langle n_\mathrm{ch.} \rangle$  &
        $4$                                                       & $90$                              & $0$ & $38$   & $0$ & $30$   &
        $\langle n_{\Lambda + \bar{\Lambda}} \rangle$             & $\langle n_{K^\pm} \rangle$       &
        $16$                                                      & $71$                              & $0$ & $46$   & $0$ & $46$     \\

        $\langle n_{\eta'} \rangle$                               & $\langle n_\mathrm{ch.} \rangle$  &
        $0$                                                       & $80$                              & $0$ & $23$   & $0$ & $22$   &
        $\langle n_{\Sigma^\pm + \bar{\Sigma}^\pm} \rangle$       & $\langle n_\mathrm{ch.} \rangle$  &
        $0$                                                       & $942$                             & $0$ & $085$  & $0$ & $074$    \\

        $\langle n_{\rho^\pm} \rangle$                            & $\langle n_\mathrm{ch.} \rangle$  &
        $11$                                                      & $6$                               & $2$ & $1$    & $2$ & $0$    &
        $\langle n_{\Sigma^0 + \bar{\Sigma}^0} \rangle$           & $\langle n_\mathrm{ch.} \rangle$  &
        $0$                                                       & $459$                             & $0$ & $096$  & $0$ & $093$    \\

        $\langle n_{\rho^0} \rangle$                              & $\langle n_\mathrm{ch.} \rangle$  &
        $5$                                                       & $98$                              & $0$ & $48$   & $0$ & $39$   &
        $\langle n_{\Delta^{++} + \bar{\Delta}^{--}} \rangle$     & $\langle n_\mathrm{ch.} \rangle$  &
        $0$                                                       & $449$                             & $0$ & $086$  & $0$ & $080$    \\

        $\langle n_{K^{*\pm}} \rangle$                            & $\langle n_\mathrm{ch.} \rangle$  &
        $3$                                                       & $45$                              & $0$ & $25$   & $0$ & $21$   &
        $\langle n_{\Sigma^{*\pm} + \bar{\Sigma}^{*\pm}} \rangle$ & $\langle n_\mathrm{ch.} \rangle$  &
        $0$                                                       & $242$                             & $0$ & $029$  & $0$ & $024$    \\

        $\langle n_\omega \rangle$                                & $\langle n_\mathrm{ch.} \rangle$  &
        $4$                                                       & $95$                              & $0$ & $28$   & $0$ & $22$   &
        $\langle n_{\Xi^- + \bar{\Xi}^+} \rangle$                 & $\langle n_\mathrm{ch.} \rangle$  &
        $0$                                                       & $127$                             & $0$ & $0040$ & $0$ & $0036$   \\

        $\langle n_\phi \rangle$                                  & $\langle n_\mathrm{ch.} \rangle$  &
        $0$                                                       & $49$                              & $0$ & $034$  & $0$ & $027$  &
        $\langle n_{\Xi^{*0} + \bar{\Xi}^{*0}} \rangle$           & $\langle n_\mathrm{ch.} \rangle$  &
        $0$                                                       & $0285$                            & $0$ & $0058$ & $0$ & $0052$   \\

        $\langle n_{K^{*\pm}} \rangle$                            & $\langle n_{K^\pm} \rangle$       &
        $32$                                                      & $0$                               & $2$ & $3$    & $2$ & $1$    &
        $\langle n_{\Omega^- + \bar{\Omega}^+} \rangle$           & $\langle n_\mathrm{ch.} \rangle$  &
        $0$                                                       & $0079$                            & $0$ & $0014$ & $0$ & $0013$   \\

        $\langle n_\phi \rangle$                                  & $\langle n_{K^{*\pm}} \rangle$    &
        $14$                                                      & $12$                              & $0$ & $98$   & $0$ & $77$   &
        \multicolumn{2}{c}{}                                      &
        \multicolumn{6}{c}{}                                                                                                          \\

        $\langle n_\phi \rangle$                                  & $\langle n_{K^\pm} \rangle$       &
        $4$                                                       & $51$                              & $0$ & $31$   & $0$ & $25$   &
        \multicolumn{2}{c}{}                                      &
        \multicolumn{6}{c}{}                                                                                                          \\

        $\langle n_\phi \rangle$                                  & $\langle n_{\pi^\pm} \rangle$     &
        $0$                                                       & $593$                             & $0$ & $041$  & $0$ & $037$  &
        \multicolumn{2}{c}{}                                      &
        \multicolumn{6}{c}{}                                                                                                          \\

        \hline\hline
    \end{tabular}
    \caption{
        Mean particle multiplicities $\langle n_i\rangle$ in $Z$-boson decays relative to the mean total number of charged particles $\langle n_\mathrm{ch.} \rangle$ (or normalized to other multiplicities, as indicated), determined from real experimental data analogously to the Monash tune, see appendix~\ref{app:monash_reproduction} for details.
        Two \uncertainties are given: for the first the denominator is treated as exact (as in the Monash tune~\cite{Skands:2014pea}), the second includes
        the correlations between the numerator and denominator
        as described in appendix~\ref{app:monash_correlations}; note that the second uncertainty may be smaller than the first due to these correlations.
        The values are shown in percent.
    }
    \label{tab:monash_data}
\end{table}

To validate the selected \pythia
parameter values, the Monash tune compared the measured and simulated predictions for various ratios of hadron-production rates in $Z$-boson decays.\footnote{
    Comparisons to various momentum spectra are also shown to demonstrate the success of the Monash tune~\cite{Skands:2014pea}, specifically in figure~6 and appendix~B.2, but these are provided for ``further information'' and are not given as much weight in the text as the ratios in table~1 and figure~5. We therefore neglect these additional distributions.
}
This comparison was quantified via the following test-statistic
\begin{equation}
    \label{eq:avgchisq}
    \avgchisq \equiv \frac{1}{N_\mathrm{obs}} \sum^{N_\mathrm{obs}}_{i=1} \frac{(s_i - t_i)^2}{\sigma^2_{t_i} + (0.05 \times s_i)^2},
\end{equation}
where $N_\mathrm{obs}$ is the number of observables, $t_i$ is the experimental value of the $i$-th observable,
$s_i$ is the corresponding value predicted by \pythia,
and $\sigma_{t_i}$ the experimental \uncertainty on $t_i$.
The model \uncertainty is included as a squared sum with $\sigma_{t_i}$ and taken to be 5\% of $s_i$. In the numerics below we either have $N_\mathrm{obs}=25$ (the complete set of ratios of multiplicities in \cref{tab:monash_data}) or $N_\mathrm{obs}=1$ when limiting the discussion to just a single observable.

In the Monash tune, $\avgchisq$ was used only to demonstrate the relative success of the tune, with values less than one considered desirable. That is, the authors of~\ccite{Skands:2014pea} did not attempt to minimize $\avgchisq$, but rather selected model-parameter values based on other considerations. In contrast, we will use \themethod to minimize the value of the \avgchisq test-statistic, map the \avgchisq space, and extract confidence intervals for the hadronization-flavor parameters.

In the cases where the observables carry significant correlations, we will also use the following test-statistic
\begin{equation}
    \label{eq:corrtchisq}
    \corrtchisq \equiv \sum^{N_\mathrm{obs}}_{i=1} \sum^{N_\mathrm{obs}}_{i'=1} (s_i - t_i)\left(\Sigma_t^+\right)_{ii'}(s_{i'} - t_{i'}).
\end{equation}
Here, $\Sigma_t^{+}$ is the pseudoinverse of the covariance matrix $\Sigma_{t}$, which accounts for correlations among target observables.\footnote{We use the pseudoinverse $\Sigma_t^{+}$ instead of the inverse $\Sigma_t^{-1}$ for the reasons given in appendix~\ref{app:covariance_inversion}.}
In the Monash tune, the experimental results that were used likely carry non-negligible correlations across observables, since these are often measured by the same experiment, whose systematic effects influence multiple measurements in similar ways. These correlations were not reported, but we estimate them in appendix~\ref{app:monashcov}; we use the covariance matrix reported in appendix~\ref{app:monash_correlations} as $\Sigma_t$ in \cref{sec:correlationdemo,sec:results}, below, where we also discuss the effects of these correlations on the extracted confidence intervals.\footnote{See appendix~\ref{app:pythiacorr} for a discussion of the correlations between the observables in \pythia simulation.}

\section{Closure tests of \themethod}
\label{sec:demo}

In the following, we present coverage checks demonstrating that \themethod can be used to extract accurate confidence intervals for hadronization-flavor parameters. The target coverage in all cases is $\beta=\tbeta$, corresponding to $1\sigma$ confidence intervals in the \normal limit.

\subsection{Closure test with one parameter and one observable}
\label{sec:oneexample}

We begin with a one-dimensional problem: determination of a single parameter, chosen to be \parOne, from measurements of one observable, taken to be the ratio \obsOne, \ie the average number of $\Sigma^0 + \bar{\Sigma}^0$ baryons relative to the average number of charged particles in an event.
Since \parOne strongly influences the relative strange baryon production rate,
\obsOne is expected to be sufficient to constrain it.
In the remainder of this subsection we show how one can use \themethod to determine
the central value, map the test-statistic, and extract the confidence interval for \parOne.

\begin{figure}[tp]
    \centering
    \includegraphics[width=0.45\linewidth]{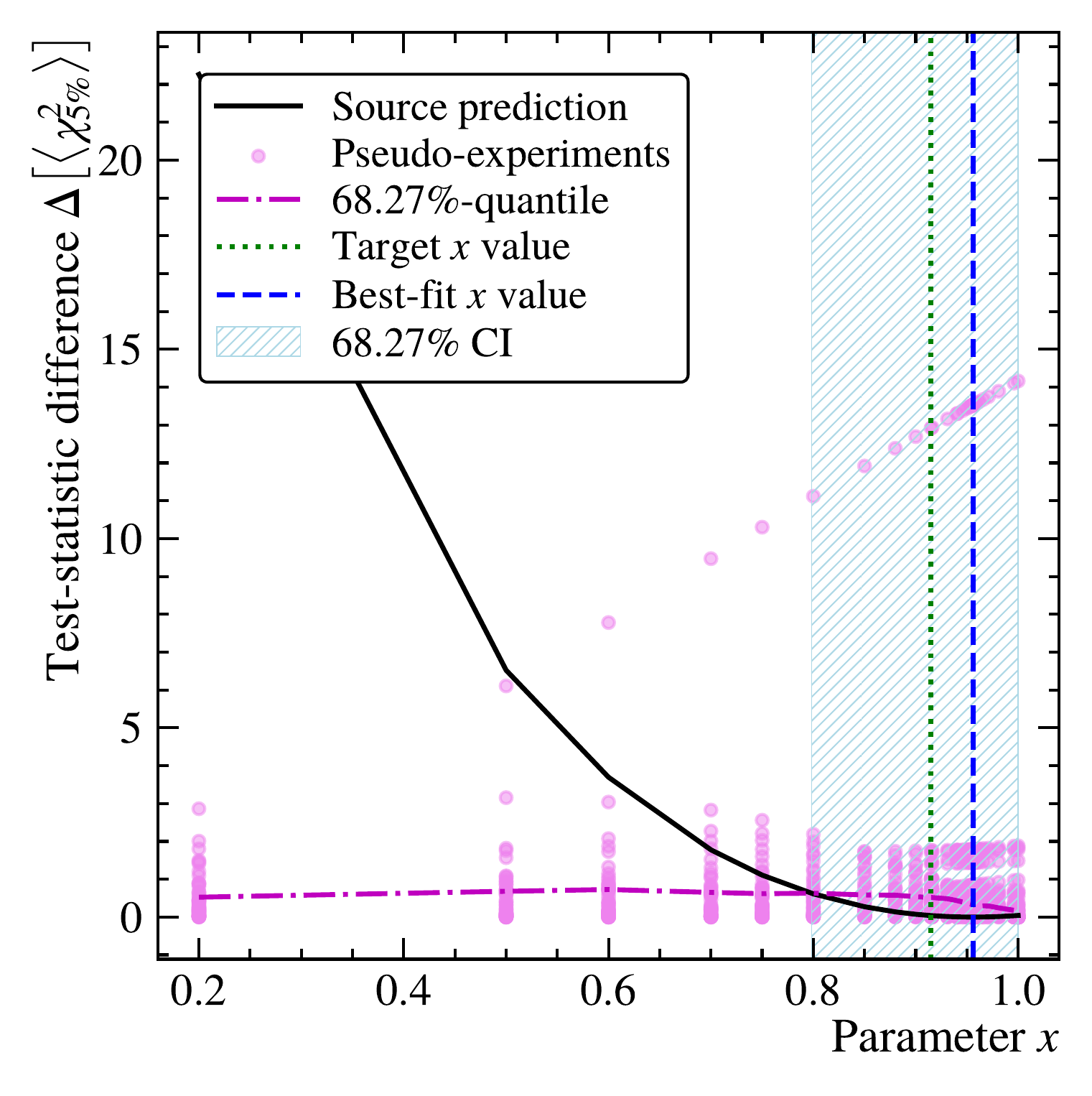}
    \includegraphics[width=0.45\linewidth]{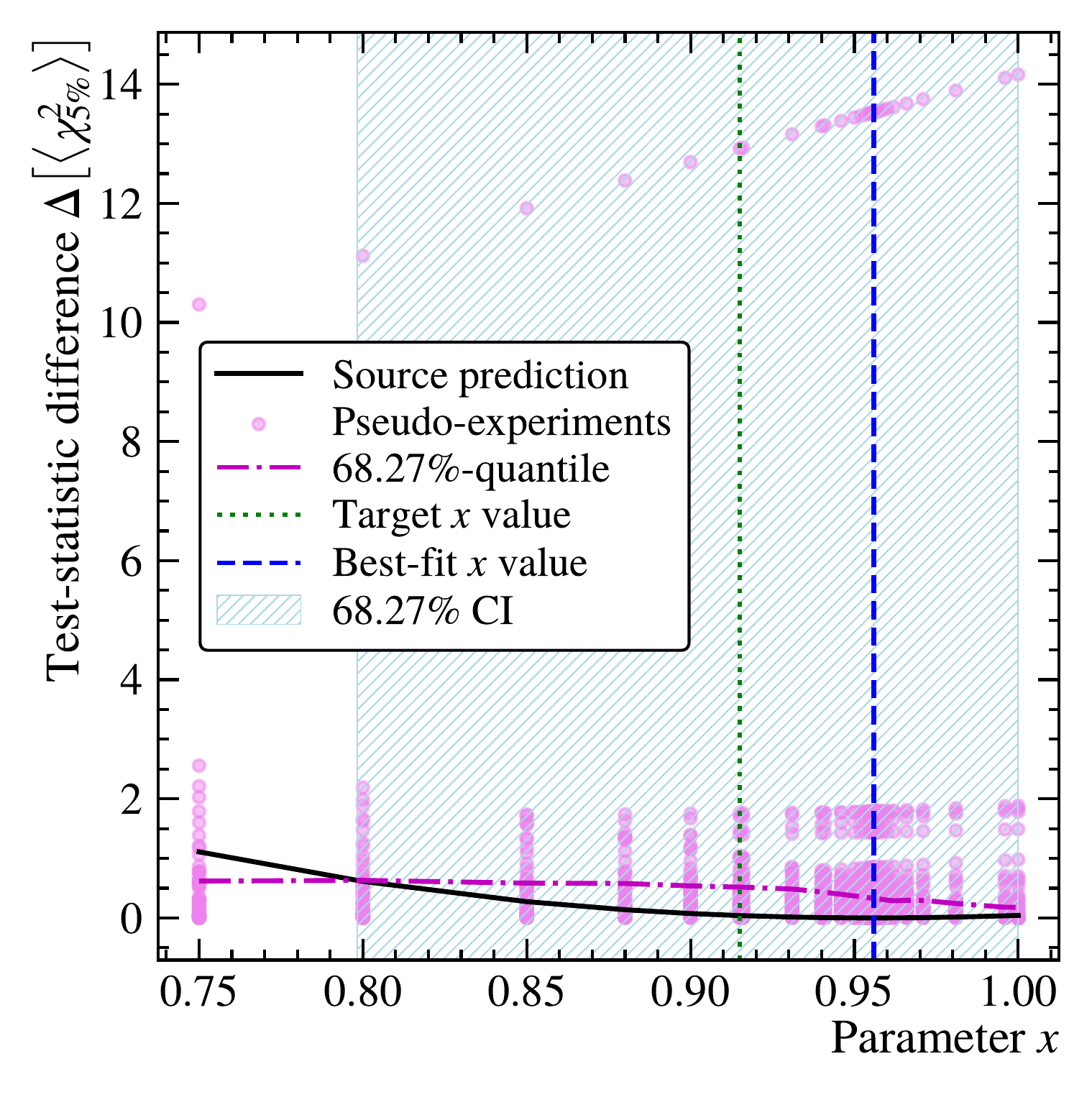}
    \caption{
        The extraction of a confidence interval for a single parameter \parOne from a fit to a single observable \obsOne using artificial data, shown over the full range (left) and zoomed in (right).
        The black lines show the test-statistic difference $\Delta[\avgchisq]$, \cref{eq:Delta:psi,eq:avgchisq}, as a function of \parOne.
        For several pre-determined \parOne values,
        the violet dots show $\Delta[\avgchisq]$ for \nConfidence
        pseudo-experiments;
        the dash-dotted violet line shows the derived \tbeta-quantile.
        The target \parOne value is denoted with the dotted green vertical line, the best-fit value with the dashed blue vertical line, while the hatched region denotes the \tbeta confidence interval.
    }
    \label{fig:example_1d_quantiles}
\end{figure}

We first generate a target sample of \nTevtsOne \pythia events with input value $\parOne = \valOne$ (for parameter values and other simulation details, see appendix~\ref{app:sim}). From this we construct the target value of \obsOne, treating the denominator as exact (see appendix~\ref{app:covariance:ratios}).\footnote{
    For the (simulated) target sample size of \nTevtsOne
    the expected statistical
    fluctuations in \obsOne are comparable to the \uncertainty quoted in \cref{tab:monash_data}; see also appendix~\ref{app:simsamples}.
}
In addition, we generate an independent sample of \nSevtsExampleOne events using the same input value for \parOne and the same simulation settings.
This additional sample is used to obtain the source value of \obsOne with negligible statistical uncertainty.
It is then promoted to a function of \parOne by appropriately reweighting the events (see \cref{sec:reweighting}).
The best-fit value of \parOne is calculated by minimizing
the test-statistic \avgchisq in \cref{eq:avgchisq} with $N_\mathrm{obs}=1$, see
\cref{sec:tuning}.
In this numerical example, the best-fit parameter value that we obtain is $\hat \parOne = 0.956$, denoted with a blue dashed vertical line in \cref{fig:example_1d_quantiles}, while the corresponding minimum test-statistic value is effectively zero, $\widehat{\avgchisq} \approx 10^{-10}$, since for a single observable one can always find a value of $x$ that describes the data perfectly.

Next, we
calculate the test-statistic \avgchisq at the pre-defined set of \parOne values,
by reweighting the source sample,
as described in \cref{sec:mapping}. The result is shown as a solid black line in \cref{fig:example_1d_quantiles}.
A \tbeta confidence interval on \parOne is then determined using the Feldman-Cousins Unified Approach,
as described in \cref{sec:quantiles}. We first generate, using the base \parOne value, the pseudo-experiments---\nConfidence independent samples of \nTevtsOne events each. For each of the pseudo-experiments we then calculate $\Delta[\avgchisq]$ at the pre-defined set of \parOne values, using reweighting.\footnote{
    To obtain $\Delta[\avgchisq] = \avgchisq - \widehat{\avgchisq}$ one needs to calculate in each case
    the best-fit parameter value $\hat \parOne$, which minimizes the test-statistic \avgchisq, giving $\widehat{\avgchisq}$. However, since in this case a value of $\parOne$ can always be found such that the predicted value of \obsOne matches the observed one, $\widehat{\avgchisq}$ is effectively zero, and for all practical purposes $\Delta[\avgchisq] = \avgchisq$.
}
These are shown in \cref{fig:example_1d_quantiles} as \nConfidence violet dots at each pre-defined \parOne value.
The confidence belt is then constructed at each pre-defined \parOne value, using the ordering in $\Delta [\avgchisq]$; in \cref{fig:example_1d_quantiles} the resulting \tbeta-quantile is shown with a dash-dotted violet line. The upper and lower boundaries of the \tbeta confidence interval for \parOne (the hatched region in \cref{fig:example_1d_quantiles}) lie at the intersections of the solid black and dash-dotted violet lines.

Notice that:
\begin{enumerate}
    \item The pseudo-experiment
          $\Delta[\avgchisq]$ values (violet dots) are randomly distributed within a given column but do not vary independently across columns, since the same samples are reweighted
          at each pre-defined value of \parOne.
          The statistical fluctuations therefore get
          propagated between different \parOne values,
          visible in \cref{fig:example_1d_quantiles} as a smooth deformation from left to right of points whose positions are roughly aligned horizontally.
    \item The target-sample difference in test-statistic $\Delta[\avgchisq]$ (the solid black curve in \cref{fig:example_1d_quantiles}) looks roughly like a parabola, as
          in a case where Wilks' theorem applies, but truncated on the right-hand side, leading to an asymmetric confidence interval.
\end{enumerate}
Similar observations will hold for the more complicated examples in subsequent sections.

\begin{figure}[tp]
    \centering
    \includegraphics[width=0.45\linewidth]{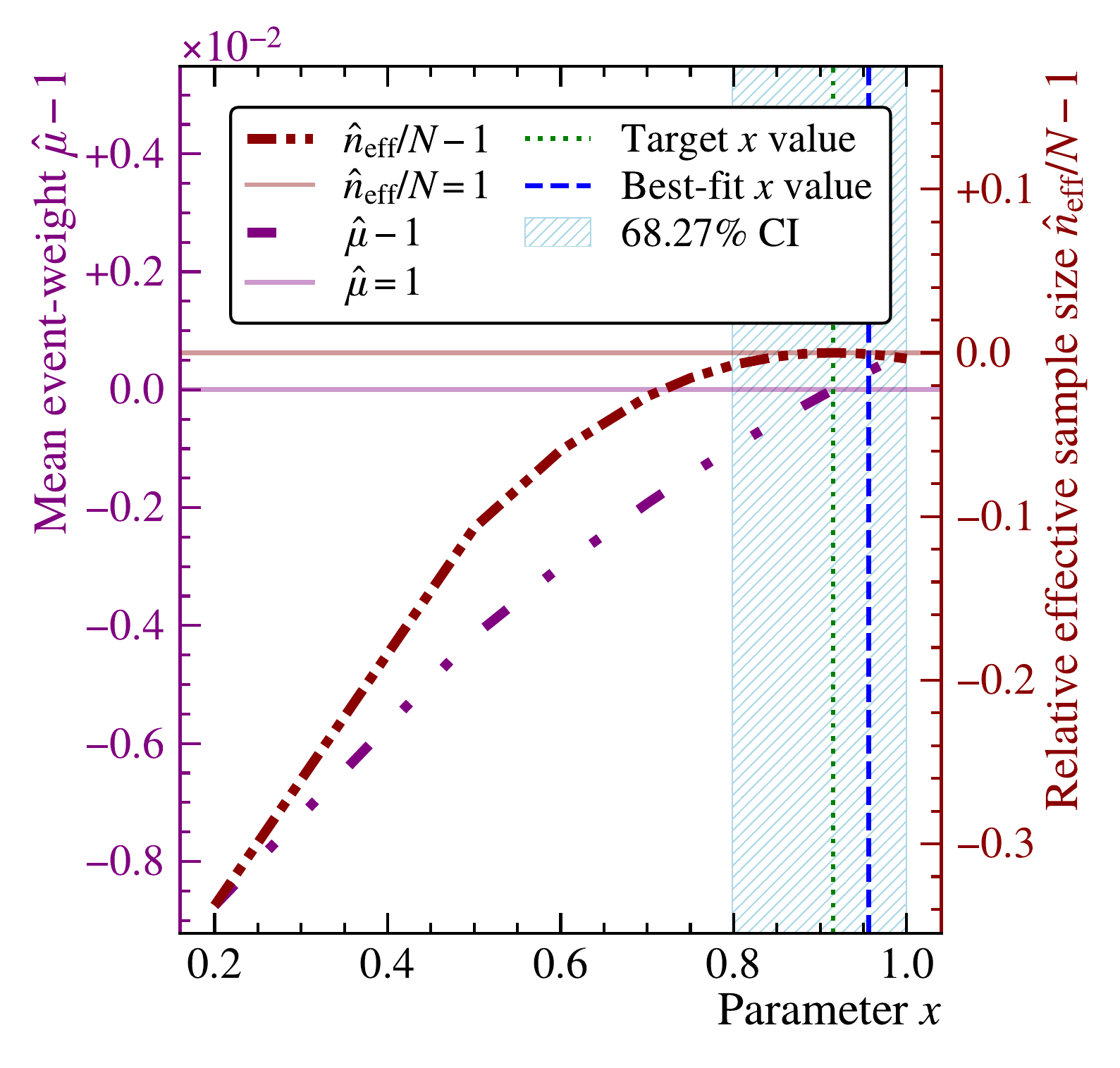}
    \includegraphics[width=0.42\linewidth]{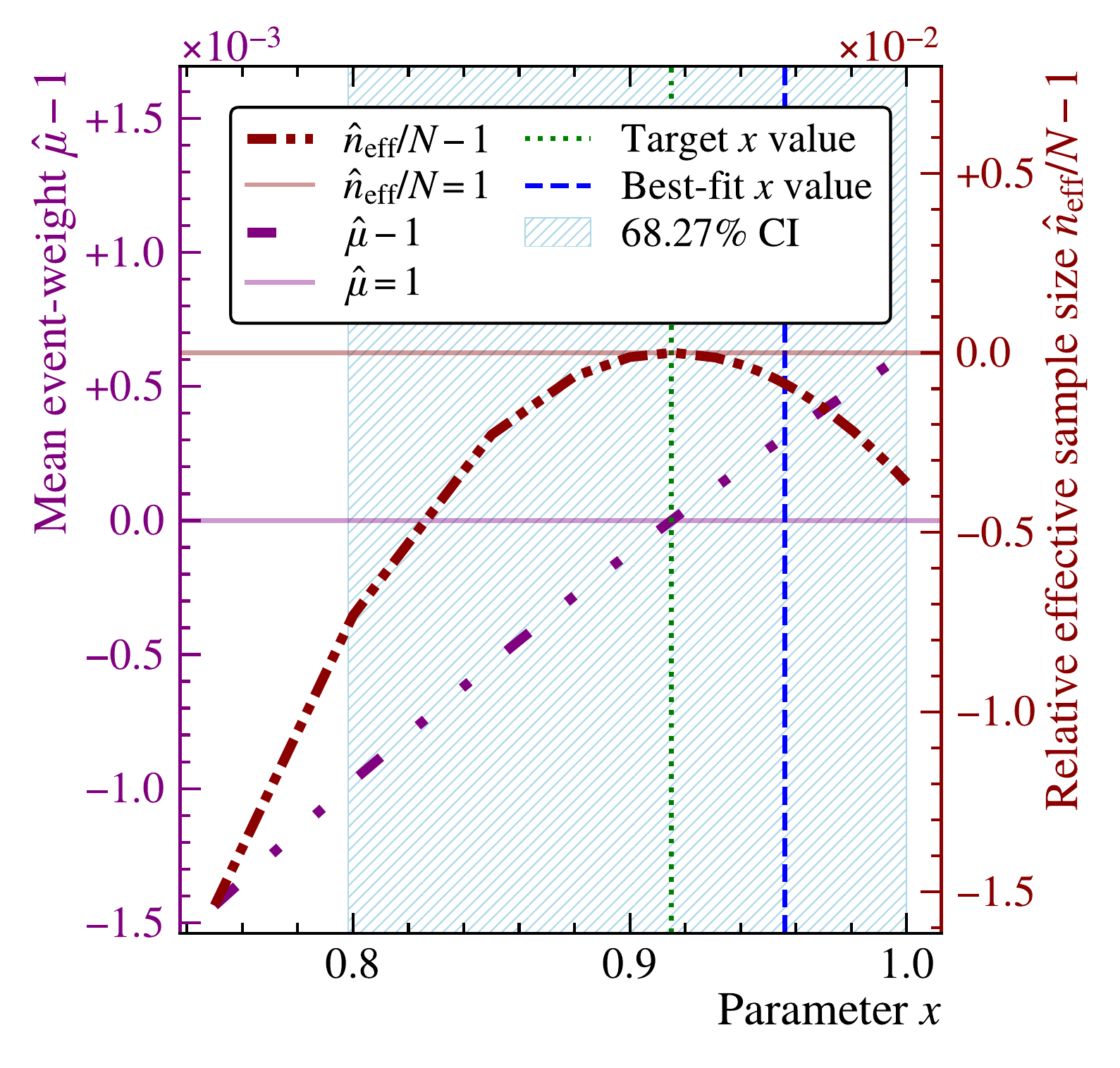}
    \caption{
        Reweighting support for the fit in \cref{fig:example_1d_quantiles}, shown in full (left) and zoomed in (right).
        The difference $\meanw-1$ of the mean weight $\meanw$ from its ideal value 1 is shown using the sparse dash-dotted purple line with reference to the left axis, with $\meanw=1$ shown as a solid horizontal purple line. The difference $\neff/N-1$ of the ratio $\neff/N$ of the effective number of events to the number of generated events from its ideal value 1 is shown using the dense dash-dotted red line with reference to the right axis; $\neff/N=1$ is shown as a solid horizontal red line.
        The other elements are identical to those in \cref{fig:example_1d_quantiles}.
    }
    \label{fig:example_1d_reweighting}
\end{figure}

\Cref{fig:example_1d_reweighting} shows the reweighting quality metrics $\meanw$ and $\neff/N$, defined in \cref{eq:mu:def,eq:neff:def}, respectively.
These are both exactly 1 at the base value $\parOne = \valOne$.
For small deviations from this value, of the size of the allowed \tbeta confidence level range, both $\neff/N$ and $\meanw$ remain very close to 1, as shown in \cref{fig:example_1d_reweighting} (right), and thus the reweighting procedure and \themethod are numerically trustworthy. In \cref{fig:example_1d_reweighting} (left) we show for illustrative purposes the reweighting quality metrics over an extremely wide range of \parOne values---when $\neff/N$ and $\meanw$ start to deviate significantly from 1, \eg for values of $\parOne$ close to the edge of the scanned range $\parOne \approx 0.2$. For such extreme values of $\parOne$ \themethod could only be reliably applied if
new base data samples closer to the parameter value of interest were to be generated.

\begin{figure}[tp]
    \centering
    \includegraphics[width=0.45\linewidth]{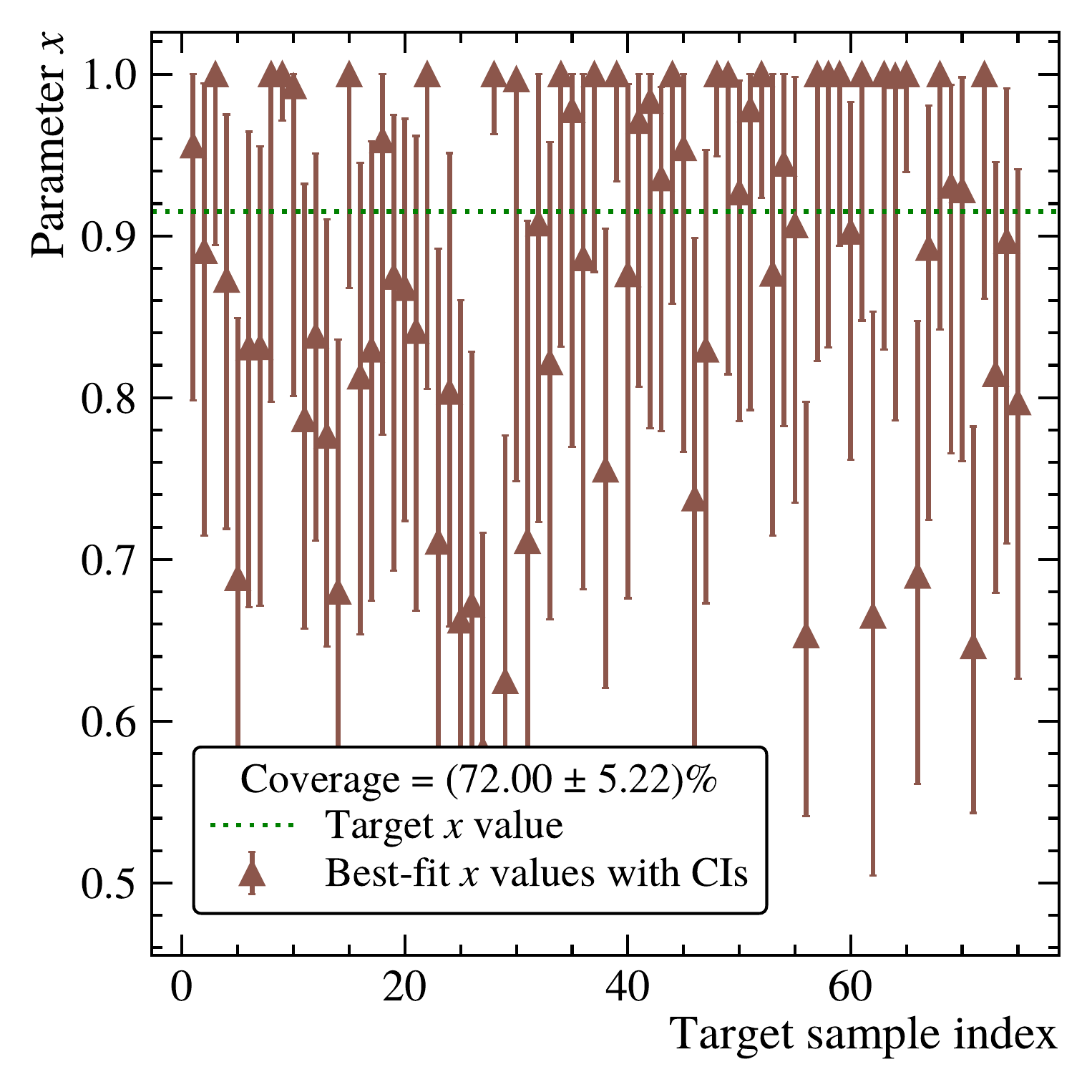}
    \caption{
        The coverage when repeating the fit in \cref{fig:example_1d_quantiles} on \nCoverage independently generated artificial data samples, each time using the same source sample but an independent set of \nConfidence pseudo-experiments.
        The central value and confidence interval from each fit are shown as a triangle and \uncertainty bars, respectively.
        The dotted green line shows the \parOne value used to generate the target samples.
        The legend shows the fraction of fits where the generated parameter value falls within the confidence interval (the coverage), together with the \uncertainty from only using \nCoverage target artificial data samples.
    }
    \label{fig:example_1d_coverage}
\end{figure}

The results of a coverage check are shown in \cref{fig:example_1d_coverage}. To perform the test, we repeat the procedure of finding the best-fit \parOne value and the \tbeta confidence interval on a total of \nCoverage independently generated artificial data samples, each time repeating the procedure that led to \cref{fig:example_1d_quantiles} using the same source sample but independent pseudo-experiments.
We find that the true value $\parOne = \valOne$ falls within the \tbeta confidence interval 72.00\% of the time, with a 5.22\% \uncertainty on this fraction due to the use of a finite number of samples.
This demonstrates that \themethod leads to proper coverage when determining the \parOne parameter from measurements of \obsOne using test-statistic \avgchisq.

\begin{figure}[tp]
    \centering
    \includegraphics[width=0.45\linewidth]{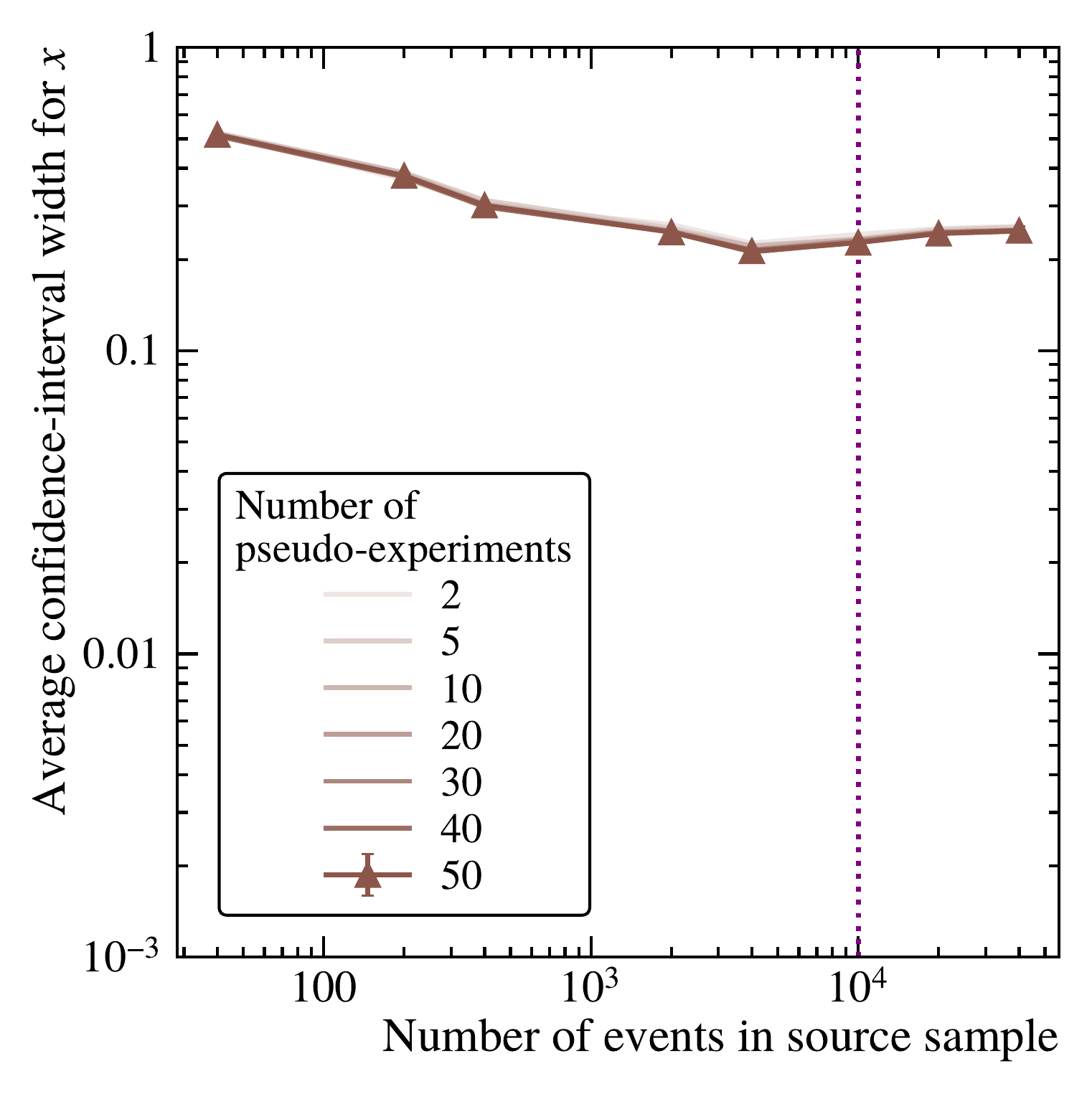}
    \includegraphics[width=0.45\linewidth]{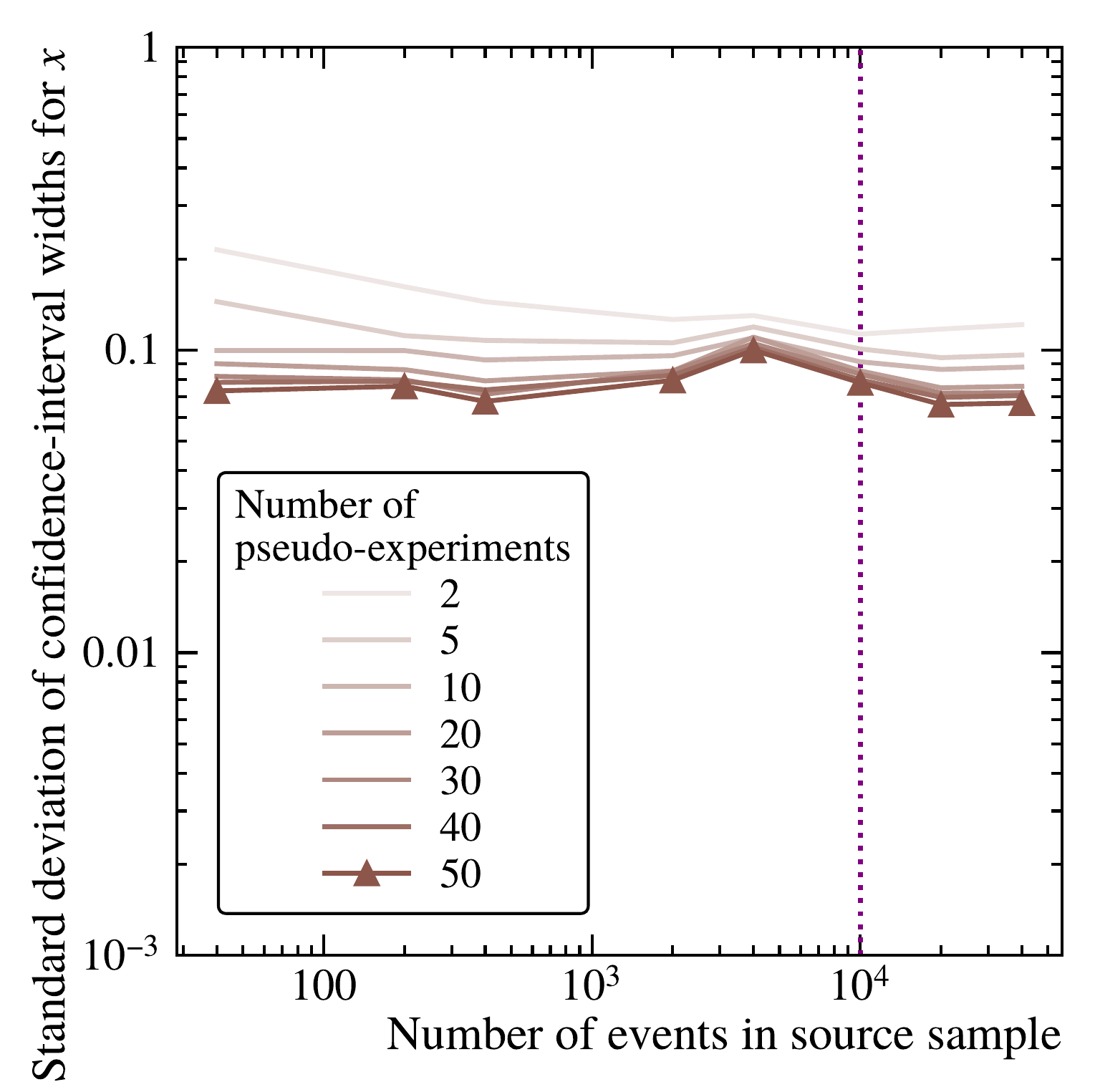}
    \includegraphics[width=0.45\linewidth]{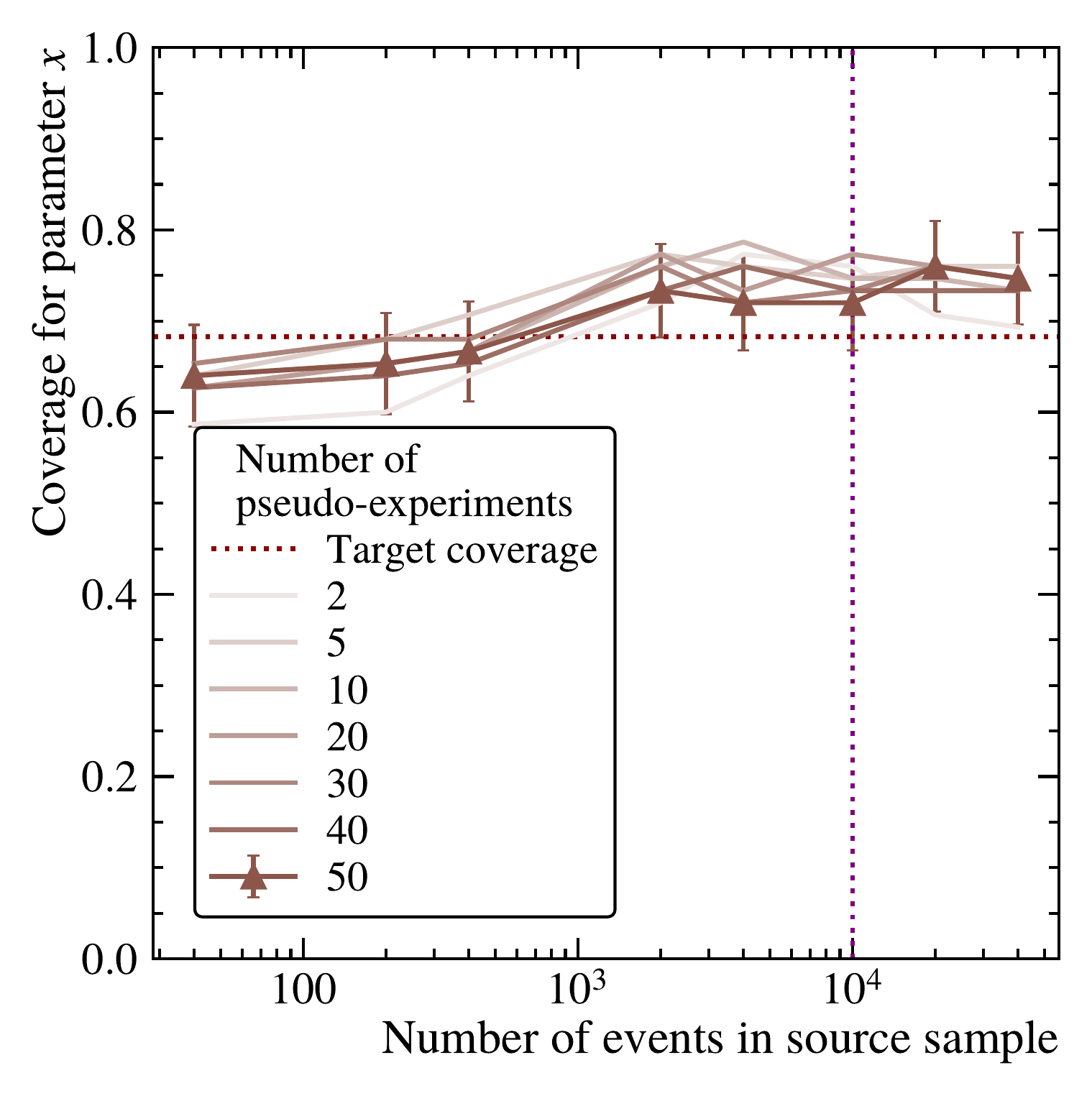}
    \caption{
        The mean (top left) and standard deviation (top right) of the confidence interval width, as well as the coverage (bottom) when applying \themethod to the same \nCoverage independent target samples as in \cref{fig:example_1d_coverage}, shown as a function of source sample size, and for various numbers of pseudo-experiments used to extract the confidence belts.
        At each point, a source sample is fit to an independent artificial data sample and a confidence interval is determined using a subset of \nConfidence independent pseudo-experiments; this is repeated \nCoverage times, each time using an independent artificial data sample and an additional \nConfidence independent pseudo-experiments (for a total of $\nCoverage \times \nConfidence =$~3,750 pseudo-experiments).
        For a given curve, the same artificial data samples and pseudo-experiments are used. Larger samples of source events also contain
        events from the smaller source sample.
        The pseudo-experiments are always drawn from the same ordered set;
        curves with greater numbers of pseudo-experiments contain the ones for
        the curves with fewer pseudo-experiments.
        Points are not, therefore, completely statistically independent from one another.
        The horizontal dotted red line in the bottom panel shows the target coverage of \tbeta, and the vertical dotted purple lines show the number of events in the source sample used in \cref{fig:example_1d_quantiles,fig:example_1d_reweighting,fig:example_1d_coverage}.
    }
    \label{fig:example_1d_source_averages}
\end{figure}

\begin{figure}[tp]
    \centering
    \includegraphics[width=0.45\linewidth]{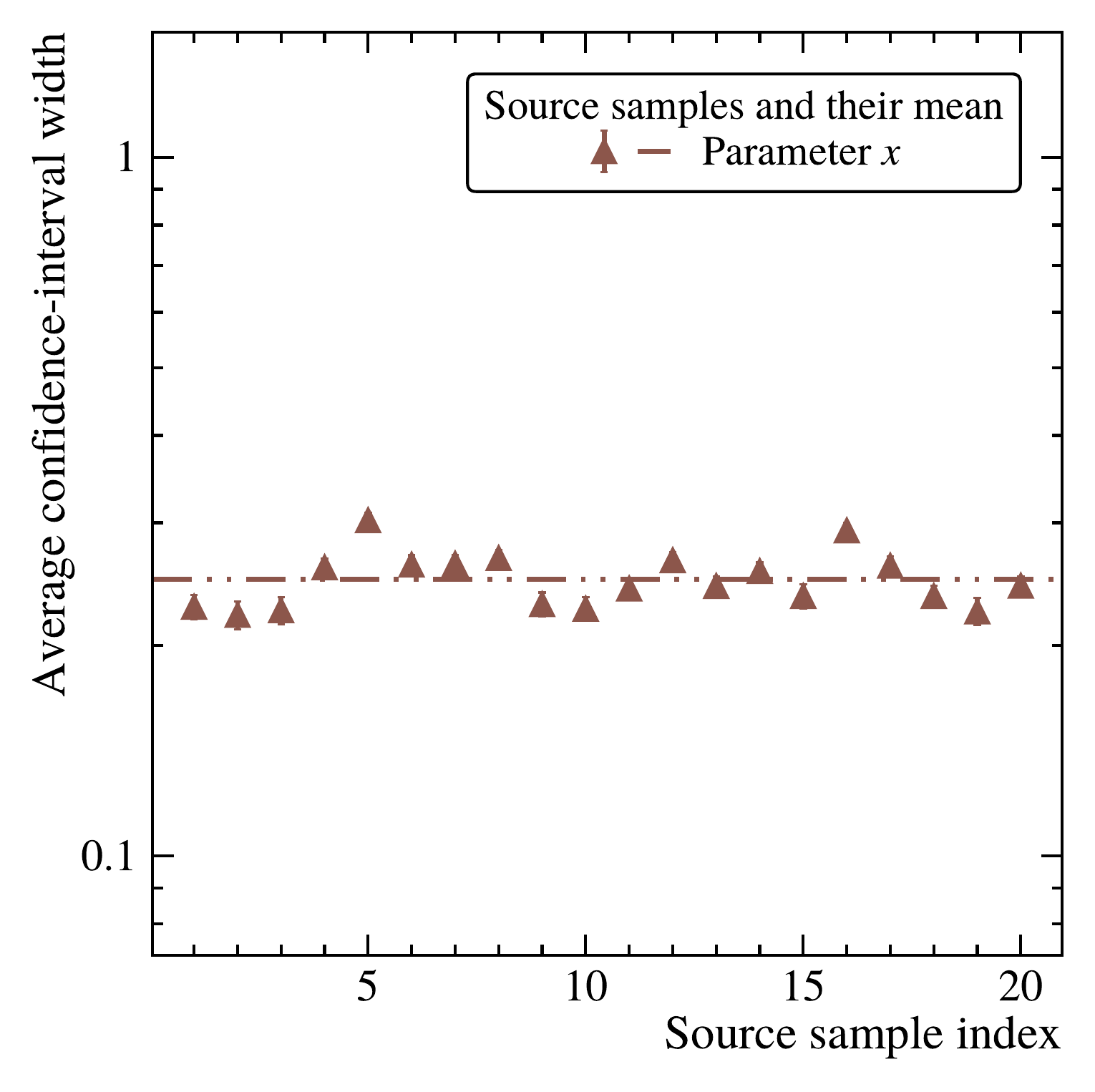}
    \includegraphics[width=0.45\linewidth]{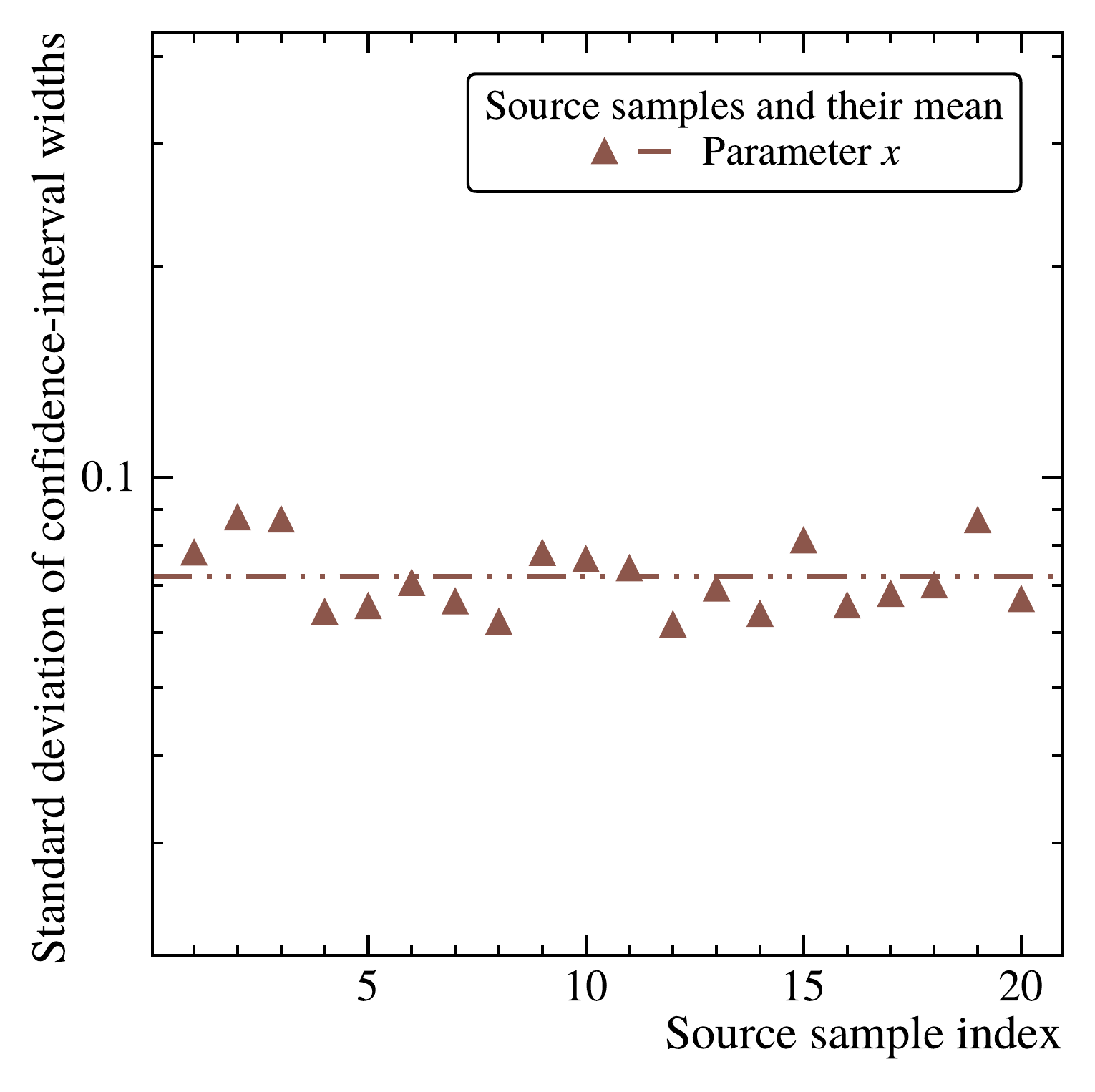}
    \includegraphics[width=0.45\linewidth]{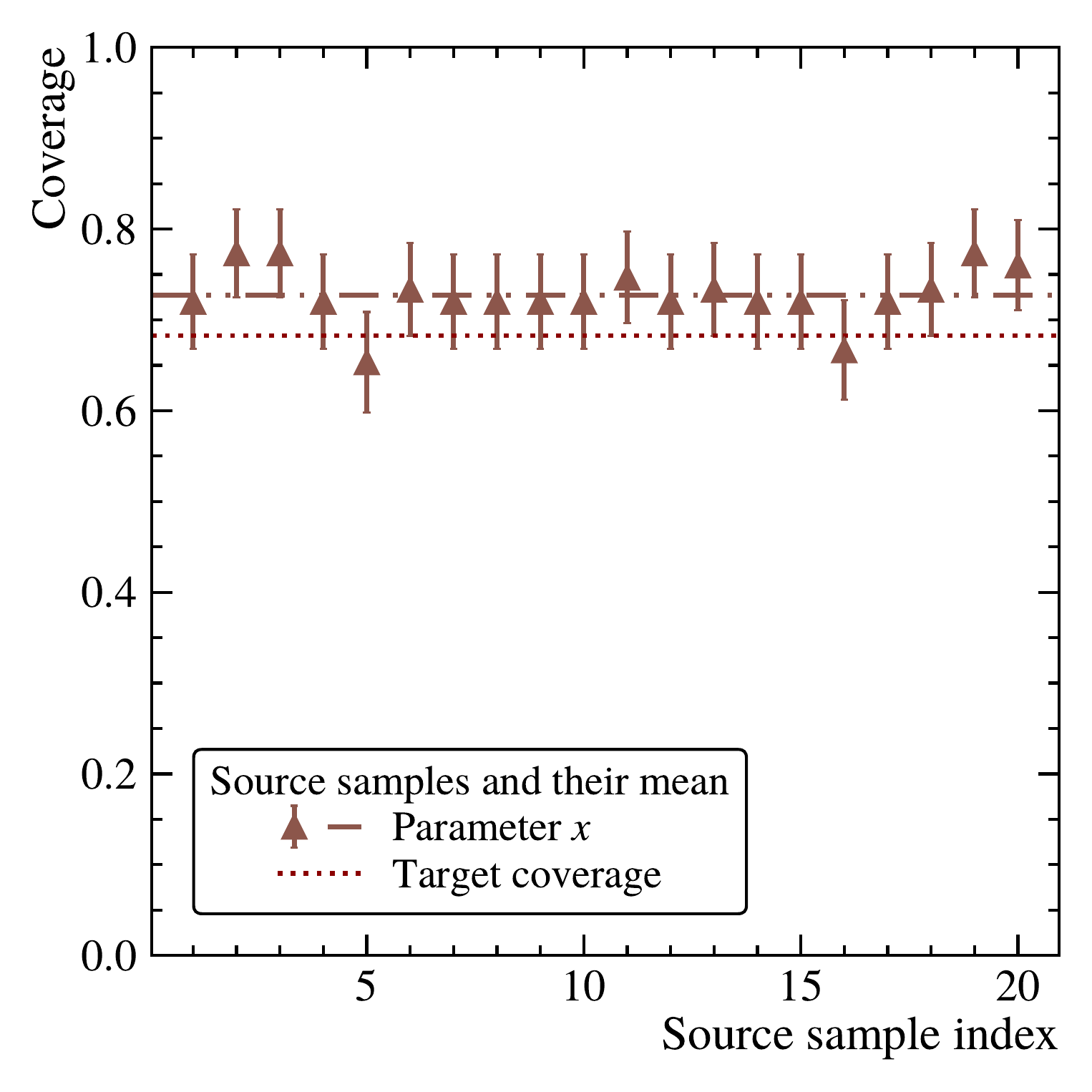}
    \caption{
        The mean (top left) and standard deviation (top right) of the confidence interval width, as well as the coverage (bottom) across applications of \themethod to the same \nCoverage independent target samples as in \cref{fig:example_1d_coverage}, shown with their means (horizontal dash-dotted lines), fitting \nReplica independent source samples of \nSevtsExampleOne events each to an identical \nCoverage target samples and using an identical \nConfidence pseudo-experiments, such that the only statistical variation between the points comes from the set of source events.
        The first (leftmost) source sample is that used in \cref{fig:example_1d_quantiles,fig:example_1d_reweighting,fig:example_1d_coverage}.
        The horizontal dotted red line in the bottom panel shows the target coverage of \tbeta.
    }
    \label{fig:example_1d_replicas}
\end{figure}

When using \themethod, one must make choices about the number of pseudo-experiments and the size of the source sample to use.
It is important to select a sufficiently large source sample such that the effects of its finite sample size on the confidence intervals are minimized. For our example,
\cref{fig:example_1d_source_averages} shows that the mean and standard deviation of the confidence interval widths as well as their coverage do not change much
after source sample sizes reach about 1,000 events.
Similarly, a sufficient number of pseudo-experiments must be conducted to minimize fluctuations in the distributions of the test-statistic difference quantiles $\Delta\psi_j^\beta$ (see \cref{sec:quantiles}).
\Cref{fig:example_1d_source_averages} shows that, in our example,
stability is achieved by about 20 pseudo-experiments.
In the numerical results in \cref{fig:example_1d_quantiles,fig:example_1d_reweighting,fig:example_1d_coverage}
we have used \nSevtsExampleOne source-sample events and \nConfidence pseudo-experiments,
out of an abundance of caution. The stability of this choice is illustrated in \cref{fig:example_1d_replicas}.

\begin{figure}[tp]
    \centering
    \includegraphics[width=0.45\linewidth]{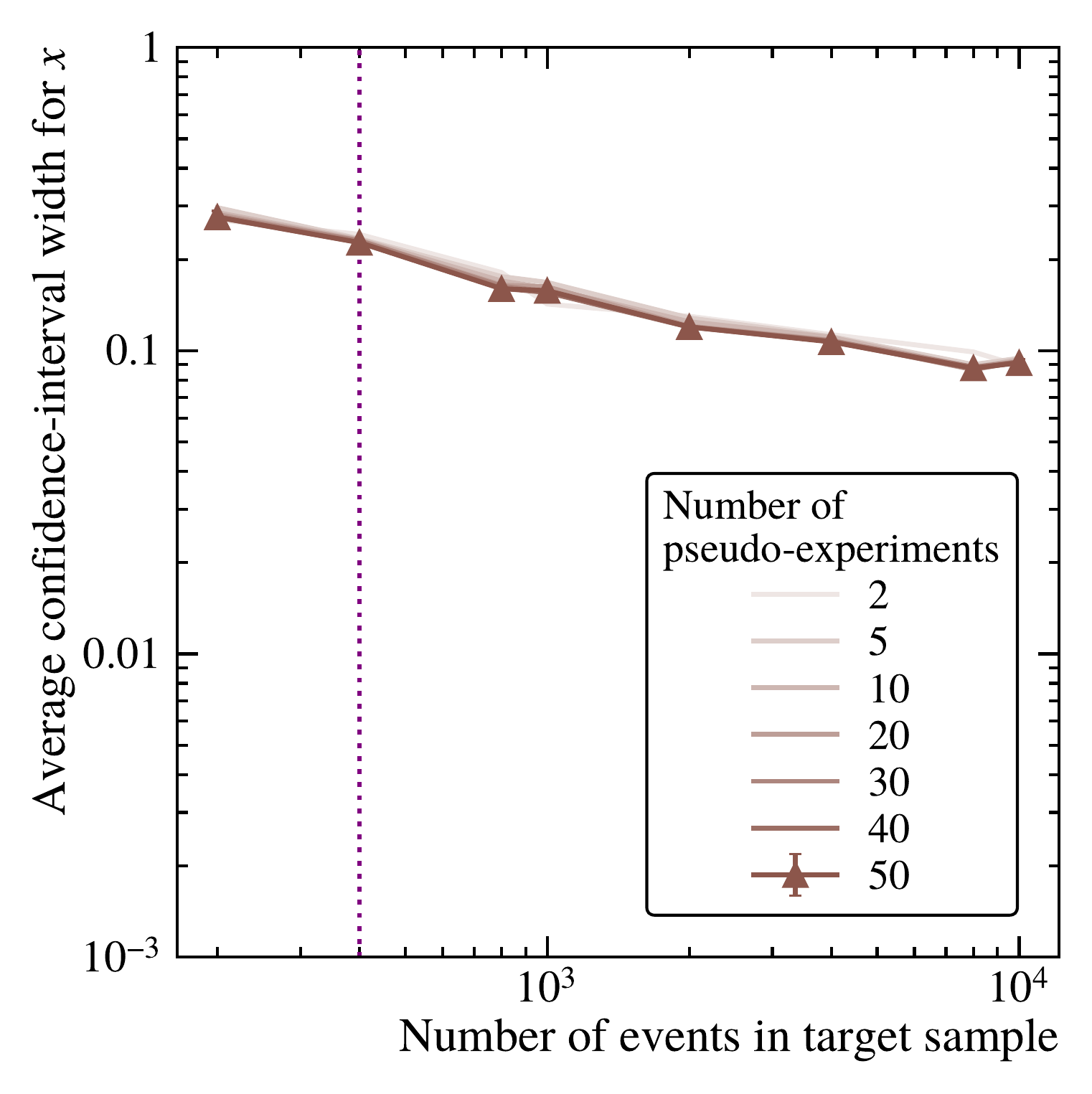}
    \includegraphics[width=0.45\linewidth]{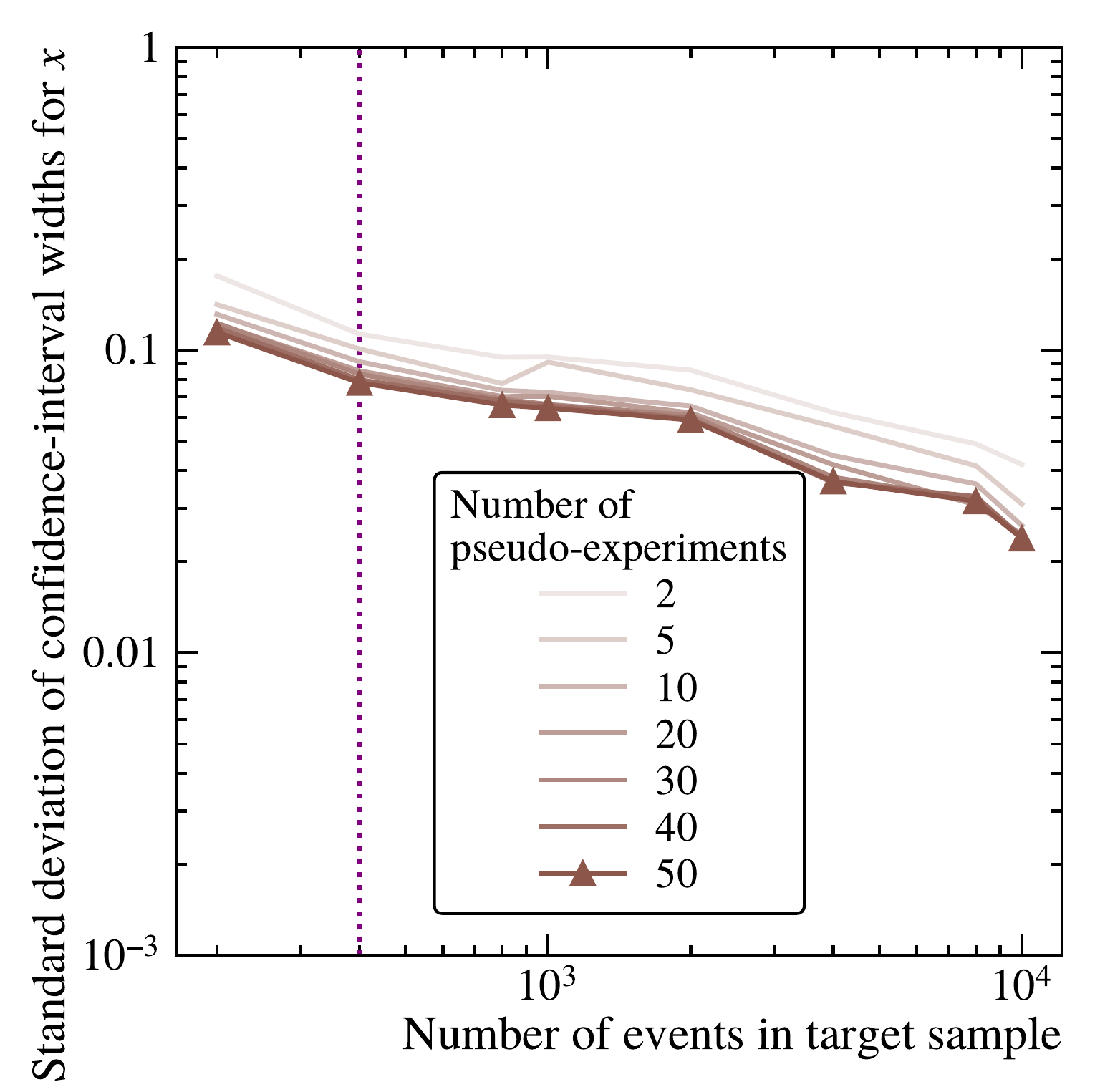}
    \includegraphics[width=0.45\linewidth]{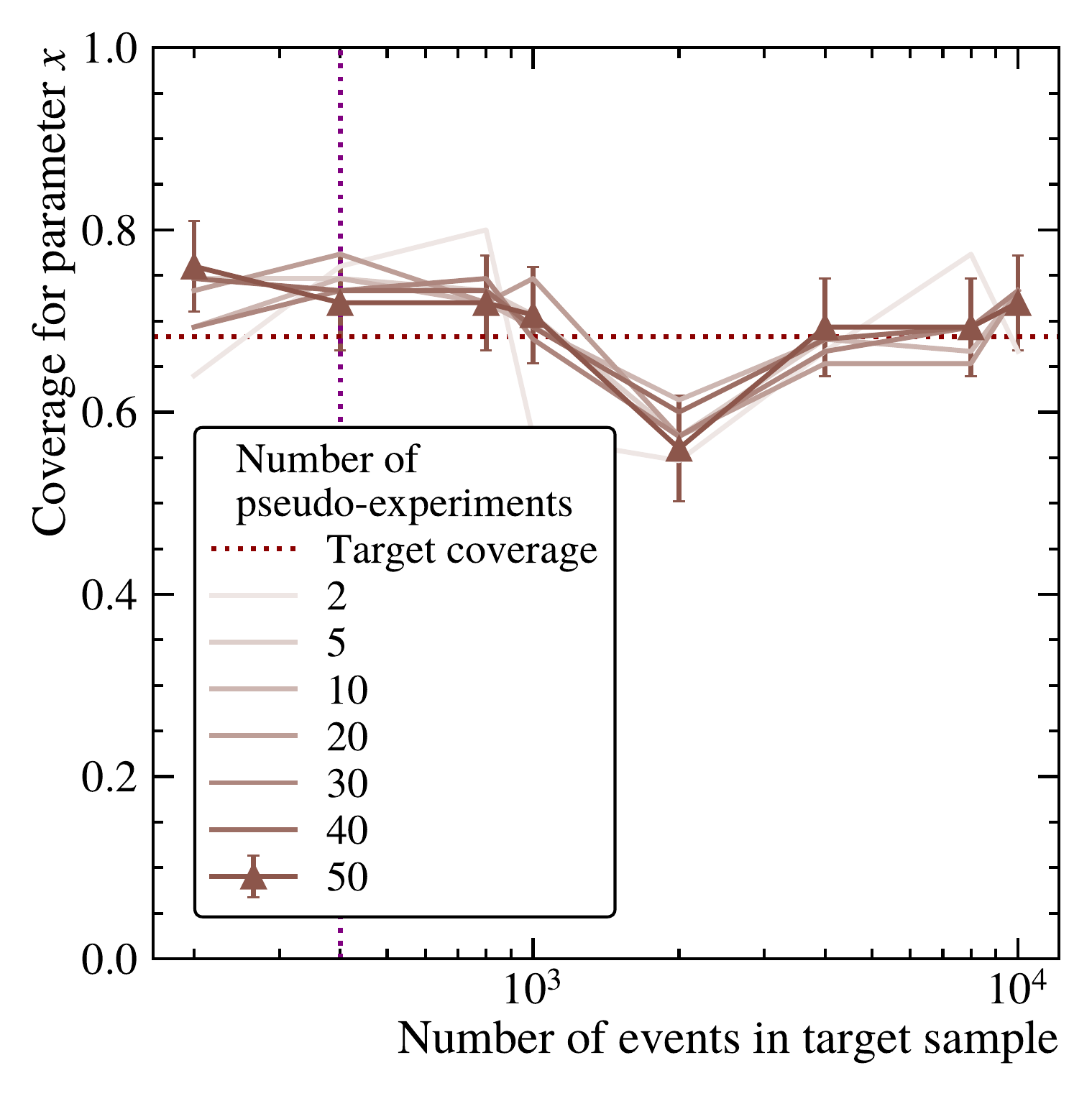}
    \caption{Same as \cref{fig:example_1d_source_averages}, but now as a function of target sample size with the vertical dotted purple lines show the number of events in the target sample used in \cref{fig:example_1d_quantiles,fig:example_1d_reweighting,fig:example_1d_coverage}.
        Between points on a given curve, the same source sample is used, while each artificial data sample, and each set of \nConfidence pseudo-experiments used to extract its confidence interval, is generated independently, in contrast to
        \cref{fig:example_1d_source_averages}.
    }
    \label{fig:example_1d_target_averages}
\end{figure}

Note that the coverage of \themethod is independent of the target sample size, as illustrated in \cref{fig:example_1d_target_averages}. As expected, the mean and standard deviation of the extracted confidence intervals decrease as the number of events in the target samples increases while the coverage remains constant, though some statistical fluctuation is evident from our use of just \nCoverage artificial datasets to perform the coverage checks.

\clearpage

\subsection{Closure test with multiple parameters and observables}
\label{sec:fourexample}

We now repeat the exercise, but fitting all four hadronization-flavor parameters, $\xi,\rho,x,y$, using the complete set of twenty-five observables
in \cref{tab:monash_data}.

The analysis follows closely the procedure in the previous section.
We first generate a target sample (artificial data) of \nTevts \pythia events with the base parameter values listed in appendix~\ref{app:sim}. From this we calculate the target values of the twenty-five observables in \cref{tab:monash_data}, treating the denominators as exact, see appendix~\ref{app:covariance:ratios}.
In addition, a larger independent source sample of \nSevtsExample events, generated for the same input parameter values and simulation settings, is
used to calculate the source values of the twenty-five observables. Due to its larger size, its statistical fluctuations are negligible.
The twenty-five source values of observables are promoted to functions of parameters $\xi,\rho,x,y$ by appropriately reweighting the events (see \cref{sec:reweighting}).

\begin{figure}[tp]
    \centering
    \includegraphics[width=0.45\linewidth]{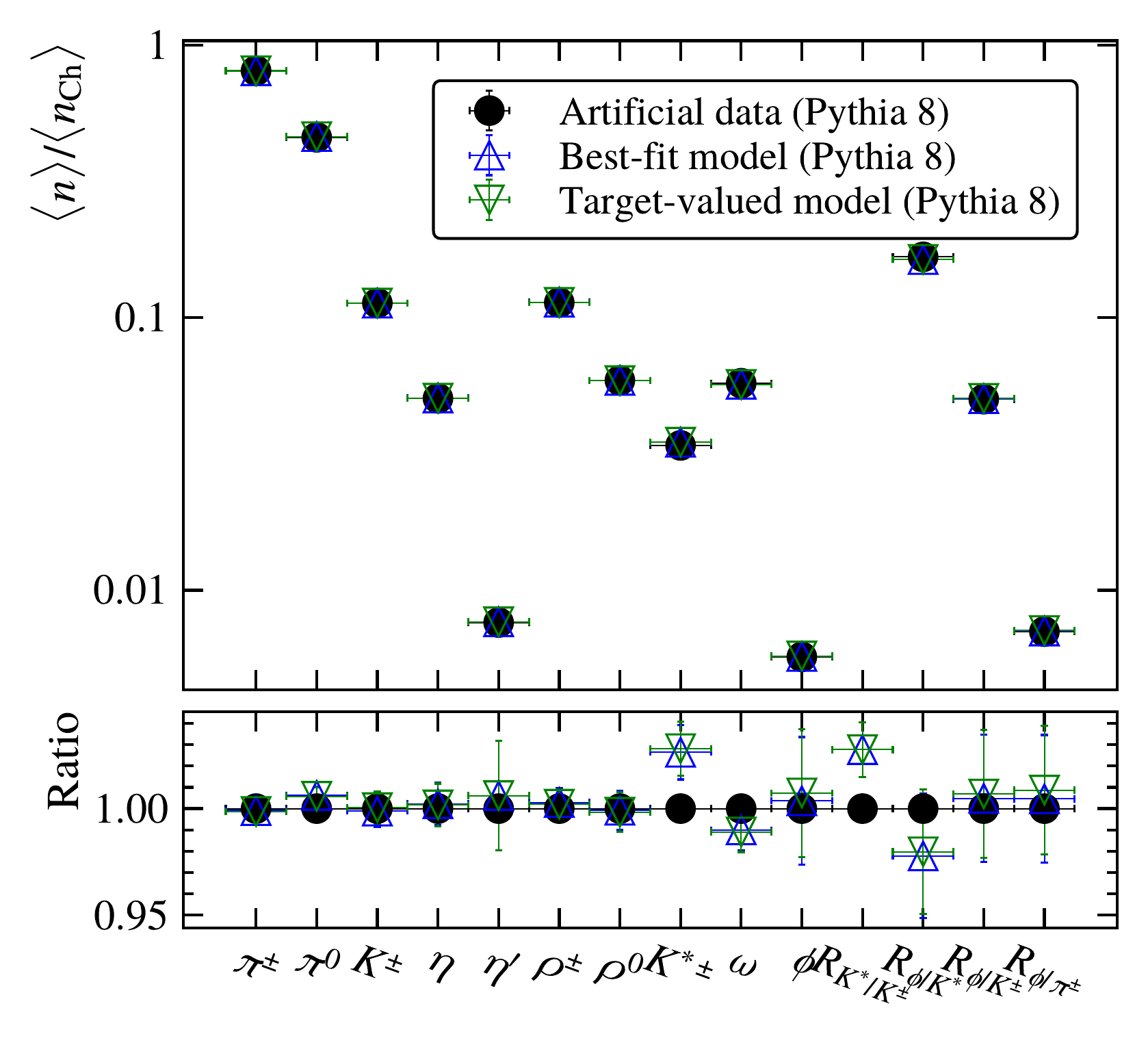}
    \includegraphics[width=0.45\linewidth]{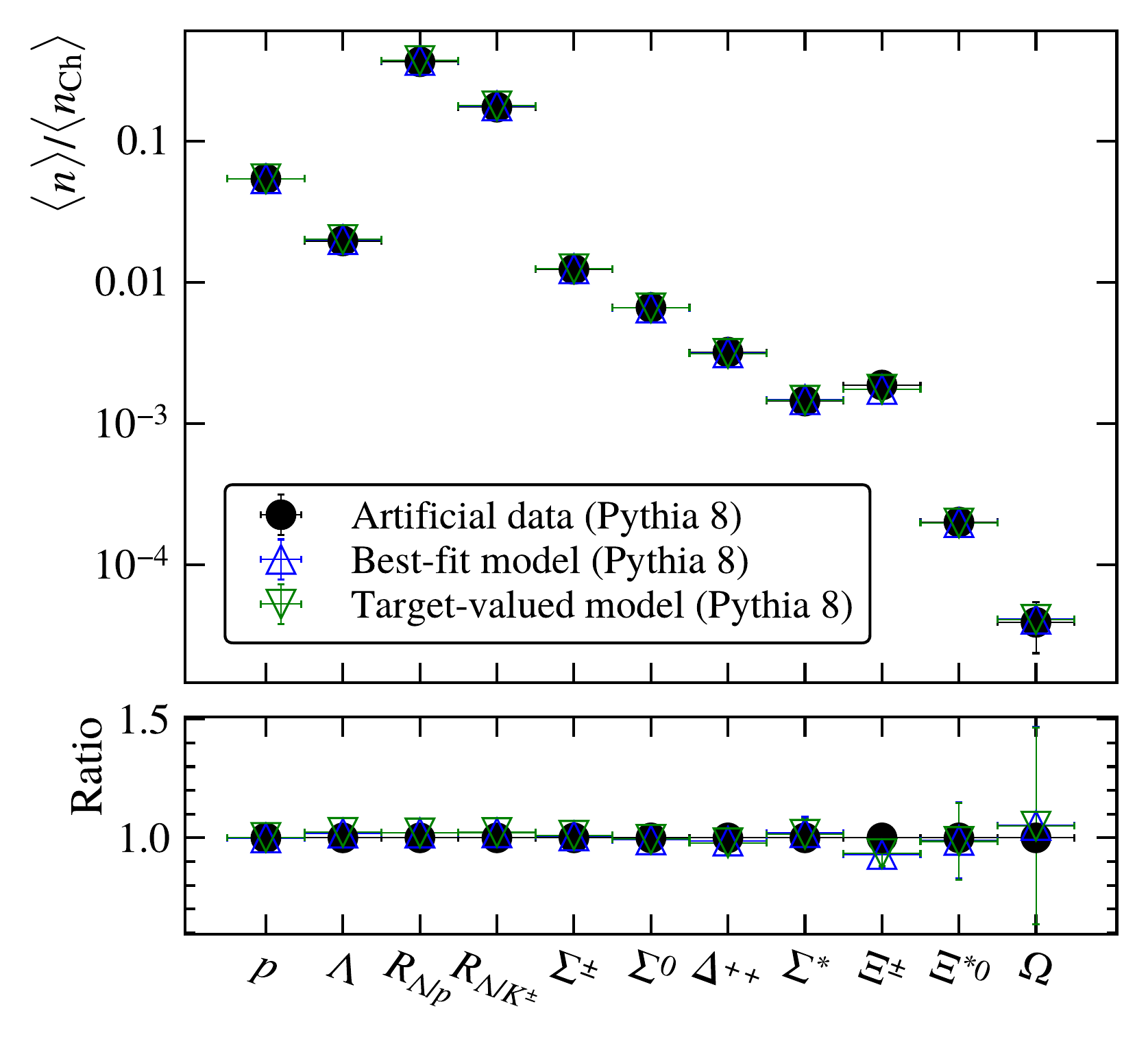}
    \caption{
        The results for a single fit of all four hadronization-flavor parameters $\xi$, $\rho$, $x$, $y$ to all twenty-five observables in \cref{tab:monash_data}, with the meson (left) and baryon (right) multiplicity ratios shown separately.
        The target observable values (artificial data generated with \pythia) are shown as solid black circles; those calculated from the source sample via reweighting
        with the parameters set to their best-fit values (target values) are shown as hollow blue triangles (hollow green inverted triangles).
        The ratio of each to the target sample is shown in the bottom panels.
        The \uncertainties shown on each point are calculated as described in appendix~\ref{app:covariance:ratios}, treating the denominators as exact.
    }
    \label{fig:example_fit}
\end{figure}

The best-fit $\xi,\rho,x,y$ parameter values are then calculated by minimizing the test-statistic \avgchisq in \cref{eq:avgchisq} for $N_\mathrm{obs}=25$,
see \cref{sec:tuning}. Note that \cref{eq:avgchisq} ignores correlations, which we revisit below. The best-fit parameter values in our numerical example are $\hat \xi=0.081,\hat \rho=0.216,\hat x=0.919,\hat y=0.0278$; the corresponding minimum test-statistic value is $\widehat{\avgchisq} = 0.092$.
The results are shown in \cref{fig:example_fit}, where the best-fit source sample (hollow blue triangles) can be seen to align better with the target artificial data (solid black circles) than when the true parameter values are used in the source sample (hollow green inverted triangles). This highlights that the spread between the artificial data and the target-valued source sample is purely due to statistical fluctuations. The minimizer has re-optimized the parameter values around these fluctuations to get the best-fit (reweighted) source sample, though in this case the agreement in both cases is quite good ($\widehat{\avgchisq} = 0.094$ at the generator values).

\begin{figure}[tp]
    \centering
    \includegraphics[width=0.9\linewidth]{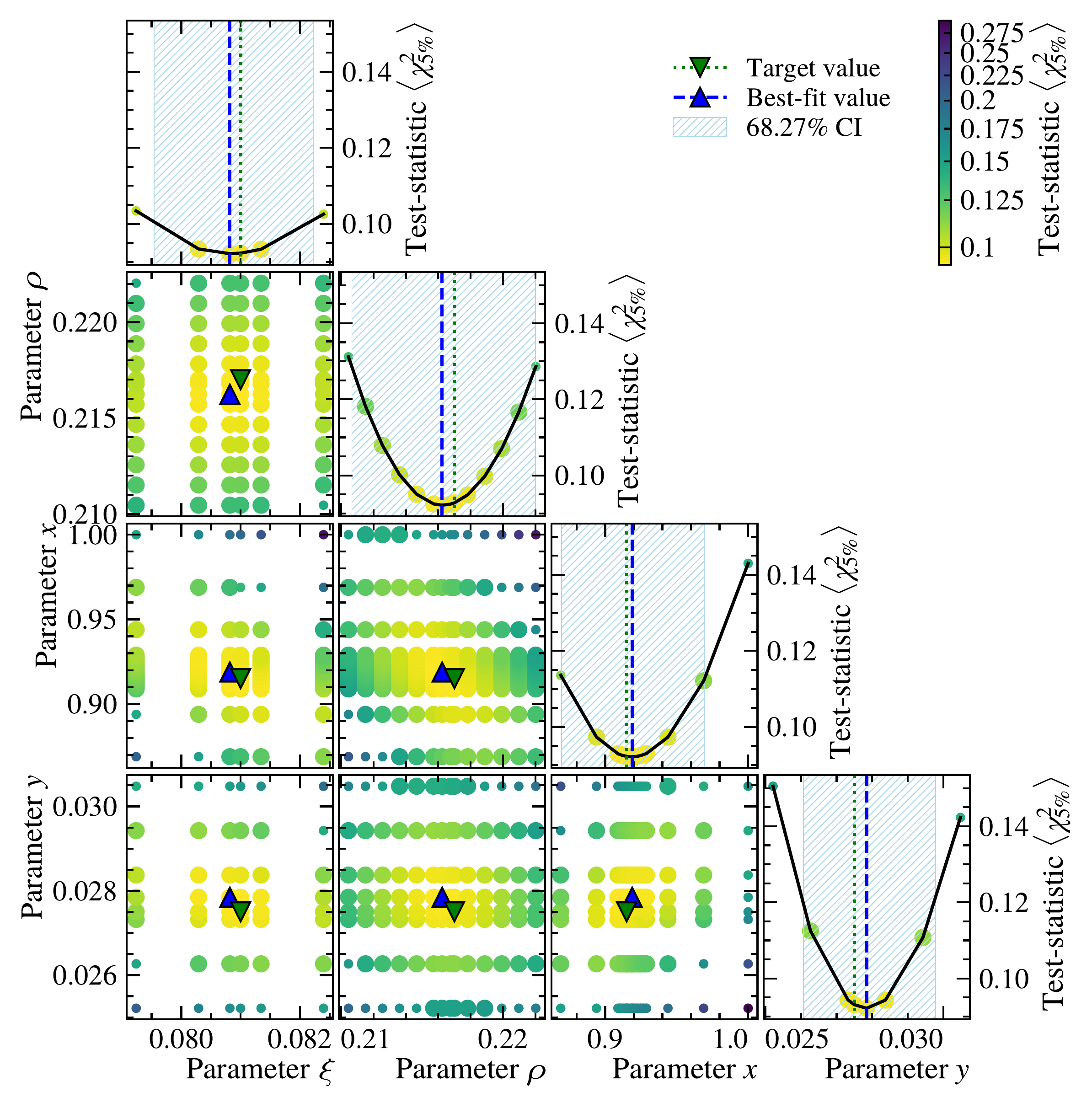}
    \caption{
        The profiled value of the test-statistic \avgchisq, for all twenty-five observables in \cref{tab:monash_data}, as a function of either each of the parameters $\xi,\rho,x,y$ (on the diagonal), or for each pair of parameters (off-diagonal entries), for the fit shown in \cref{fig:example_fit}.
        Points marked with large (small) circles are inside (outside) the \tbeta confidence belt.
        The dotted green (dashed blue) vertical lines and green inverted triangles (blue triangles) show the parameter values used to generate the target artificial data (the best-fit parameter values).
        The hatched regions
        give the one-dimensional profiled \tbeta confidence intervals for each parameter; their extraction is illustrated in \cref{fig:example_quantiles} in appendix \ref{app:fourexample}.
    }
    \label{fig:example_map}
\end{figure}

Using reweighting, we map the profiled test-statistic \avgchisq as a function of each of the parameters $\xi,\rho,x,y$, as well as each pair of parameters, as described in \cref{sec:mapping}. The results are shown in \cref{fig:example_map}, with one (two)-dimensional profiled test-statistic maps given on (off) the diagonal. That is, for each value of, \eg parameter $\xi$, the \avgchisq test-statistic value shown has been minimized over parameters $\rho,x,y$, and the others are obtained similarly.

In \cref{fig:example_map} the hatched bands show the \tbeta one-dimensional profiled confidence intervals for each of the parameters $\xi,\rho,x,y$, extracted using the procedure described in \cref{sec:quantiles}.
In the two-dimensional profiled test-statistic maps in \cref{fig:example_map}, the larger (smaller) size of the points indicates that they are within (outside) the \tbeta confidence belt.
As in \cref{sec:oneexample},
we check the coverage of the one-dimensional profiled confidence intervals by repeating the procedure targeting \nCoverage independently generated artificial data samples,
using the same source sample and $\nCoverage \times \nConfidence=$~3,750 independent pseudo-experiments.
The results are consistent with proper coverage for all four parameters, illustrating that \themethod is effective in multi-parameter cases as well.
Additional results,
including coverage details, reweighting-quality metrics, and sample-size scans, are collected in appendix~\ref{app:fourexample}.

Note that the observables that were used in this example are correlated due to the physics involved (and captured by \pythia); for instance, a larger $\pi^\pm$ production also implies a larger production of $\pi^0$, see appendix~\ref{app:pythiacorr}. The test-statistic \avgchisq used in this section ignores any such correlations. In general, the experimental measurements of the observables may not be correlated in the same way as in the \pythia simulation, \eg due to the additional experimental considerations such as the systematic \uncertainties, and the averaging of different uncorrelated measurements. In the next two sections, we explore two limiting cases, {\em i)} that the measurements of multiplicities are completely uncorrelated (\cref{sec:combinationdemo}), and {\em ii)} that the observables are correlated, with the effects of correlations properly accounted for (\cref{sec:correlationdemo}).

\clearpage

\subsection{Closure test with independently estimated mean multiplicities}
\label{sec:combinationdemo}

In this subsection we work out an example where the target data consist of twenty uncorrelated multiplicities $\langle n_i\rangle$, which are then used to construct the twenty-five ratios in \cref{tab:monash_data}.\footnote{Since the $\langle n_i\rangle$ are not correlated, we will refer to the observables as ``uncorrelated target data'' for short, even though the ratios $\langle n_i\rangle/\langle n_j\rangle$ are correlated, \eg the same $\langle n_\mathrm{ch.}\rangle$ appears in many ratios.} Uncorrelated target data can be a useful proxy for real experimental data, where the measurements of observables come from measurements of many different experiments with different sensitivities to various hadron species. This assumption will thus also be used in one of the two approaches in \cref{sec:results}, below, when applying \themethod to actual experimental data.

The uncorrelated artificial data and pseudo-experiments used in the closure tests can be generated in two ways.
In the first approach,
the multiplicities are sampled from \normal distributions with means calculated using a \pythia sample and with variances equal to those in \cref{tab:nmc} of appendix~\ref{app:simsamples} (such that they reproduce the variances for the multiplicity ratios in \cref{tab:monash_data} when the denominators are treated as exact).\footnote{
    Smearing the multiplicities using independent \normal distributions is a special case (a diagonal covariance matrix) of the general Cholesky smearing procedure described in appendix~\ref{app:cholesky}.
} This approach was used to generate the target artificial data, where the expectation values for the multiplicities $\langle n_i \rangle$ were calculated from a single \pythia sample of \nTevtsSmeared events, large enough that the statistical errors on the means can be neglected.
In the second approach,
one uses a different \pythia sample to calculate each multiplicity $\langle n_i\rangle$ (both its value and \uncertainty); this approach was used to generate the pseudo-experiments (whose \uncertainties vary at each scanned parameter value in the reweighting). The sizes of individual \pythia samples vary, chosen such that the expected variance of the corresponding $\langle n_i\rangle$ matches that of the target artificial data at the base parameter values of the samples.
The two approaches should be equivalent in the limit of large sample sizes thanks to the Central Limit Theorem, by which means calculated from sufficiently large samples will be \normally distributed.\footnote{
    For a pedagogical introduction to the Central Limit Theorem, see, \eg \sect{3.3.2} of \ccite{James:1019859}.
} Since the pseudo-experiments may or may not reach the \normal limit themselves when the target artificial data carry large \uncertainties, which results in smaller \pythia samples being used in the pseudo-experiments, using both for two different parts of the closure test is a nontrivial check that \pythia samples can be used for the observables at hand to set accurate confidence intervals when fitting to \normally distributed target data.

For the test-statistic we use \avgchisq, and we treat the denominators of the ratios as exact; we use a source sample of \nSevtsExample \pythia events. In this case, we find coverage $(76 \pm 5)\%$ for $\xi$, $(65 \pm 6)\%$ for $\rho$, $(71 \pm 5)\%$ for $x$, and $(71 \pm 5)\%$ for $y$, demonstrating the success of this approach.
To the extent that combinations of unfolded real data can be treated as \normally distributed, therefore, we would expect to be able to capture its \uncertainties using appropriate samples of \pythia events.

\subsection{Closure tests with correlated observables}
\label{sec:correlationdemo}

When confronted with real experimental data,
accounting for correlations between observables can be important. We characterize the size of this effect for several examples that differ in how the artificial data and pseudo-experiments are generated and in which test-statistic is used. The summary of the results is given in \cref{tab:correlation_coverage}. In all cases, the parameter set consists of the four hadronization-flavor parameters, and the observables are the multiplicity ratios $\langle n_i \rangle / \langle n_j \rangle$ listed in \cref{tab:monash_data} with the denominators treated as inexact, \ie carrying \uncertainties, and with the appropriate covariance matrix propagated between numerator and denominator. The first row in \cref{tab:correlation_coverage} shows the results for the case of uncorrelated multiplicities (diagonal covariance matrix), as in \cref{sec:combinationdemo} but with inexact denominators. For all the other (correlated) examples in \cref{tab:correlation_coverage}, \nSevtsExample source \pythia events were fit to \nCoverage artificial data samples to determine the coverage (target \tbeta), with \nConfidence pseudo-experiments to calculate the confidence intervals.

Multiplicities $\langle n_i \rangle$ in the target artificial data are either uncorrelated (first row in \cref{tab:correlation_coverage}) or are correlated as in appendix~\ref{app:monash_correlations} (the last three rows in \cref{tab:correlation_coverage}). Similarly, the pseudo-experiments either have uncorrelated multiplicities $\langle n_i \rangle$ calculated from independent \pythia samples (first two rows in \cref{tab:correlation_coverage}), as in \cref{sec:combinationdemo}, or have correlated multiplicities $\langle n_i \rangle$ generated using the same procedure and correlation matrix as the target artificial data (the last two rows in \cref{tab:correlation_coverage}).

Any sample in \cref{tab:correlation_coverage} not labeled ``independent'' was generated using the Cholesky smearing method described in appendix~\ref{app:cholesky}. In this approach, the twenty mean particle multiplicities $\langle n_i \rangle$ are first determined using a large sample of \pythia events (here, \nTevtsSmeared events), then smeared according to a multivariate \normal distribution with the desired covariance matrix, and finally combined into the twenty-five target ratios $\langle n_i \rangle / \langle n_j \rangle$ listed in \cref{tab:monash_data}. The covariance matrix used derives from an estimate of the correlations present in the real experimental data used in the Monash tune; see appendix~\ref{app:monash_correlations} for details. Note that the Cholesky smearing generates samples with the desired covariance but cannot reproduce any non-trivial higher moments that may be present in real data. In the examples we thus limit ourselves to the simplest case, where the correlated behavior can be represented by a multivariate \normal distribution.

\begin{table}[tp]
    \centering
    \setlength{\tabcolsep}{4pt}
    \begin{tabular}{llccccc}
        \hline\hline
        Artificial data & Pseudo-e.   & Stat.       & \multicolumn{4}{c}{Coverage [\%] / mean width}                                  \\
                        &             &             & $\xi$                                          & $\rho$   & $x$      & $y$      \\
        \hline
        Uncorrelated    & Independent & \avgchisq   & $71\pm5$                                       & $65\pm6$ & $69\pm5$ & $71\pm5$ \\
                        &             &             & $0.006$                                        & $0.019$  & $0.117$  & $0.013$  \\
        Correlated      & Independent & \avgchisq   & $85\pm4$                                       & $71\pm5$ & $83\pm4$ & $48\pm6$ \\
                        &             &             & $0.005$                                        & $0.017$  & $0.119$  & $0.012$  \\
        Correlated      & Correlated  & \avgchisq   & $64\pm6$                                       & $60\pm6$ & $72\pm5$ & $67\pm5$ \\
                        &             &             & $0.004$                                        & $0.015$  & $0.102$  & $0.016$  \\
        Correlated      & Correlated  & \corrtchisq & $68\pm5$                                       & $73\pm5$ & $69\pm5$ & $59\pm6$ \\
                        &             &             & $0.002$                                        & $0.005$  & $0.060$  & $0.003$  \\
        \hline\hline
    \end{tabular}
    \caption{
        Coverage for each hadronization-flavor parameter with various treatments of observable correlations, together with the \uncertainty from only using \nCoverage target artificial data samples, as well as the mean width of the confidence intervals determined from those same samples.
        The columns list how the artificial data are correlated (with the appendix describing the correlation matrix), whether the pseudo-experiments (``Pseudo-e.'') contain multiplicities $\langle n_i \rangle$ calculated using ``independent'' samples of \pythia events (obtained as in \cref{sec:combinationdemo}) or contain ``correlated'' multiplicities $\langle n_i \rangle$ derived by Cholesky smearing (described in appendix~\ref{app:cholesky}), and the test-statistic used (``Stat.'').
        ``Correlated'' samples carry the covariance matrix estimated in appendix~\ref{app:monash_correlations}.
        The coverage values are shown in percent; the target coverage is \tbeta.
        The first row is similar to the coverage check in \cref{sec:combinationdemo} but with the ratio denominators treated as inexact (carrying an \uncertainty) rather than exact; it is shown here for comparison.
    }
    \label{tab:correlation_coverage}
\end{table}

The first row in \cref{tab:correlation_coverage} contains the results for the case where both artificial data and pseudo-experiments contain uncorrelated multiplicities $\langle n_i \rangle$---this is similar to the case worked out in \cref{sec:combinationdemo}, but with the denominators treated as inexact. We see that proper coverage is obtained. The second row in \cref{tab:correlation_coverage}, however, contains the results for the case where artificial data contain highly correlated multiplicities $\langle n_i \rangle$, while the pseudo-experiments used to estimate confidence intervals are generated as in \cref{sec:combinationdemo}, \ie under the assumption that all multiplicities $\langle n_i \rangle$ are independent.
Here, we find evidence of over-coverage for parameters $\xi,x$ and of under-coverage for parameter $y$.
This suggests that a naive tune, treating the multiplicities $\langle n_i \rangle$ used to calculate the ratios in \cref{tab:monash_data} as independent when they actually carry the correlation matrix in appendix~\ref{app:monashcov}, would lead to improper coverage.

The above example illustrates that ignoring the correlation structure in the data can lead to confidence intervals with improper coverage.
Once the pseudo-experiments are generated with the same correlation structure as the target data,\footnote{
    The correlated pseudo-experiments in \cref{tab:correlation_coverage} are generated by independently Cholesky smearing the same sample of \nTevtsSmeared events (reweighted to represent the appropriate parameter values) as used to generate the target artificial data.
} however, the results are consistent with proper coverage for all four parameters using either test-statistic \avgchisq or \corrtchisq, as shown in the last two rows of \cref{tab:correlation_coverage}.
Given the large degree of correlation in the target data,
we consider a more prudent approach
to use the test-statistic \corrtchisq, which explicitly accounts for correlations, rather than \avgchisq, which does not; this leads to smaller confidence interval widths on average while retaining proper coverage.

\section{Results with the real data used in the Monash tune}
\label{sec:results}

As the final illustration of \themethod we extract hadronization-flavor parameters from the real data that was used in the Monash tune~\cite{Skands:2014pea}, given in \cref{tab:monash_data}. It is important to note that the best-fit values and confidence intervals for $\xi, \rho, x, y$ quoted below should not be used as new preferred values in \pythia
because (1) in our analysis the popcorn model was turned off and (2) further work on understanding correlations among selected target observables is warranted. Both of these are subjects of our future work.

As the test-statistic we use either \avgchisq, defined in \cref{eq:avgchisq}, or \corrtchisq, defined in \cref{eq:corrtchisq}. In both cases we fit a source sample of \nSevtsData \pythia events and use \nConfidence pseudo-experiments to determine the confidence intervals, but correlations are treated very differently in the two cases. For our ``nominal'' results
with the test-statistic \avgchisq, the multiplicities $\langle n_i \rangle$ in the target data are assumed to be uncorrelated (and the denominators in the multiplicity ratios $\langle n_i \rangle / \langle n_j \rangle$ listed in \cref{tab:monash_data} are treated as exact), whereas for our ``alternative'' results with the test-statistic \corrtchisq, we assume them to carry the correlation matrix estimated for the Monash combination in appendix~\ref{app:monash_correlations} (and the denominators in the ratios are treated as inexact, \ie carrying \uncertainties).
When generating the pseudo-experiments for our nominal \avgchisq results we use, for each mean particle multiplicity $\langle n_i \rangle$, the effective number of \pythia events that would lead to the same \uncertainty reported in \cref{tab:monash_data}, treating statistical and systematic \uncertainties equivalently and ignoring any correlations (see appendix~\ref{app:simsamples}); a closure test of this approach was presented in \cref{sec:combinationdemo}.
When generating pseudo-experiments for our alternative \corrtchisq results, on the other hand, we use the Cholesky-smearing strategy described in appendix~\ref{app:cholesky} to generate the pseudo-experiments with the same correlation structure estimated for the target data in appendix~\ref{app:monash_correlations}; a closure test of this approach was presented in \cref{sec:correlationdemo}, \textit{cf.} the last row in \cref{tab:correlation_coverage}.

In order to ensure reweighting support for the source sample, we do an initial fit, following the method described in \cref{sec:tuning}, using a source sample generated with the Monash-tune hadronization-flavor parameter values (see appendix~\ref{app:sim} for full details).\footnote{
    In our initial fit to real data using Monash-tune hadronization-flavor parameter values, we find parameter values
    $\xi=0.079,\rho=0.192,x=1.000,y=0.0689$ at $\widehat \avgchisq = 0.58$
    and
    $\xi=0.084,\rho=0.199,x=0.818,y=0.0732$ at $\widehat \corrtchisq = 105$.
}
We then generate new source samples and pseudo-experiments with the parameter values determined from the initial fit for each test-statistic and repeat the fits to real data, leading to the final results we report here.

\begin{figure}[tp]
    \centering
    \includegraphics[width=0.49\linewidth]{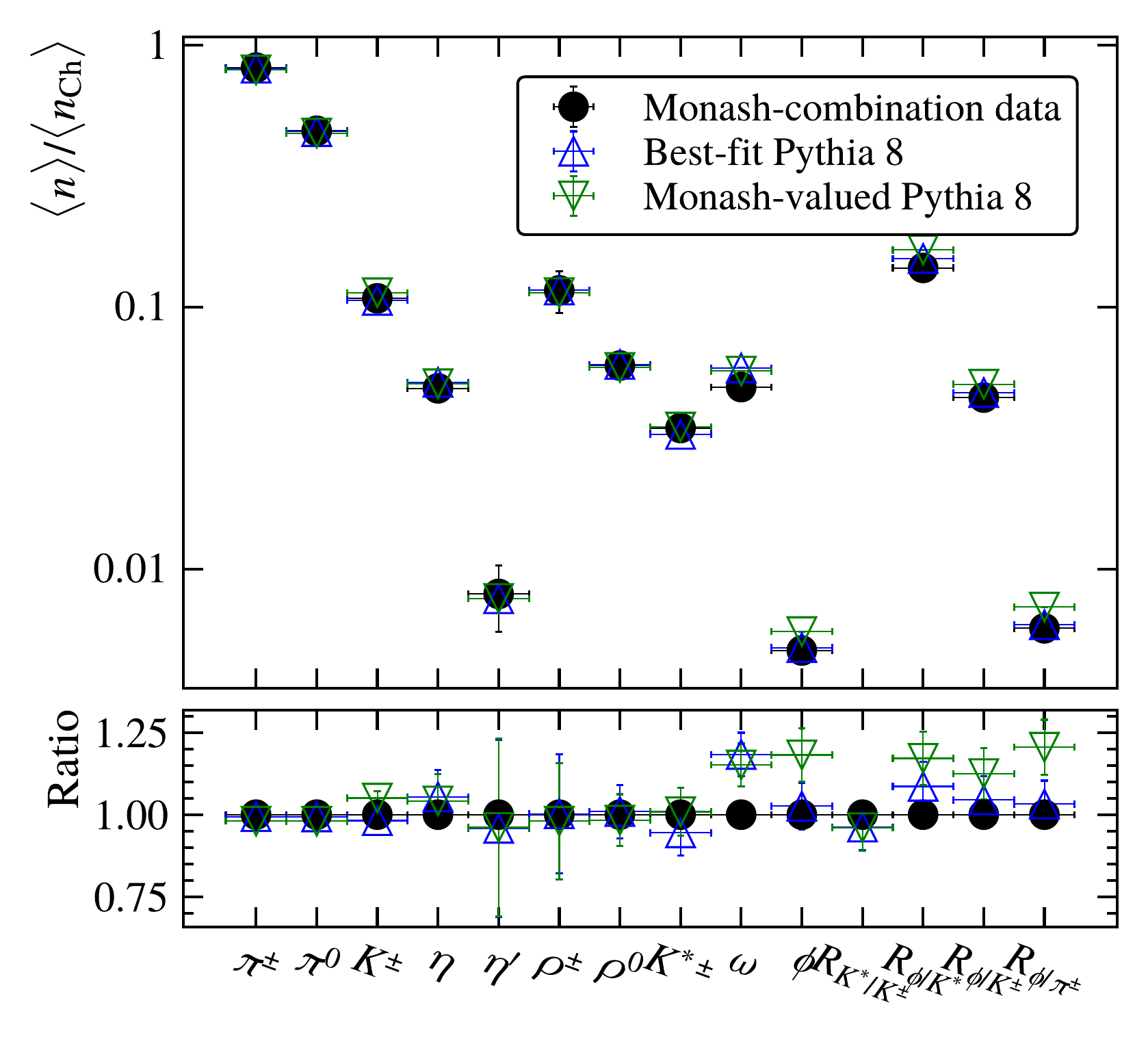}
    \includegraphics[width=0.49\linewidth]{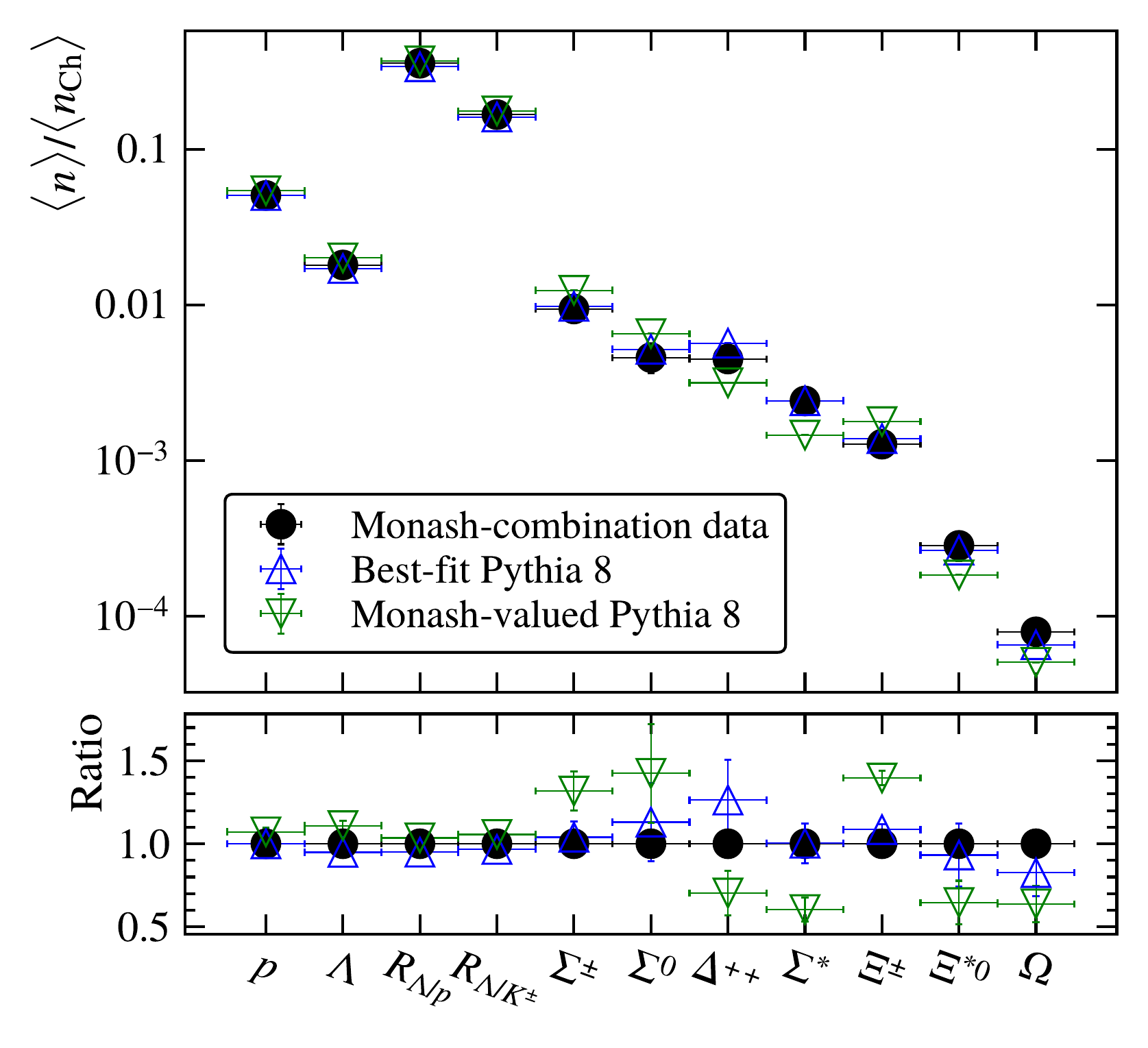} \\
    \includegraphics[width=0.49\linewidth]{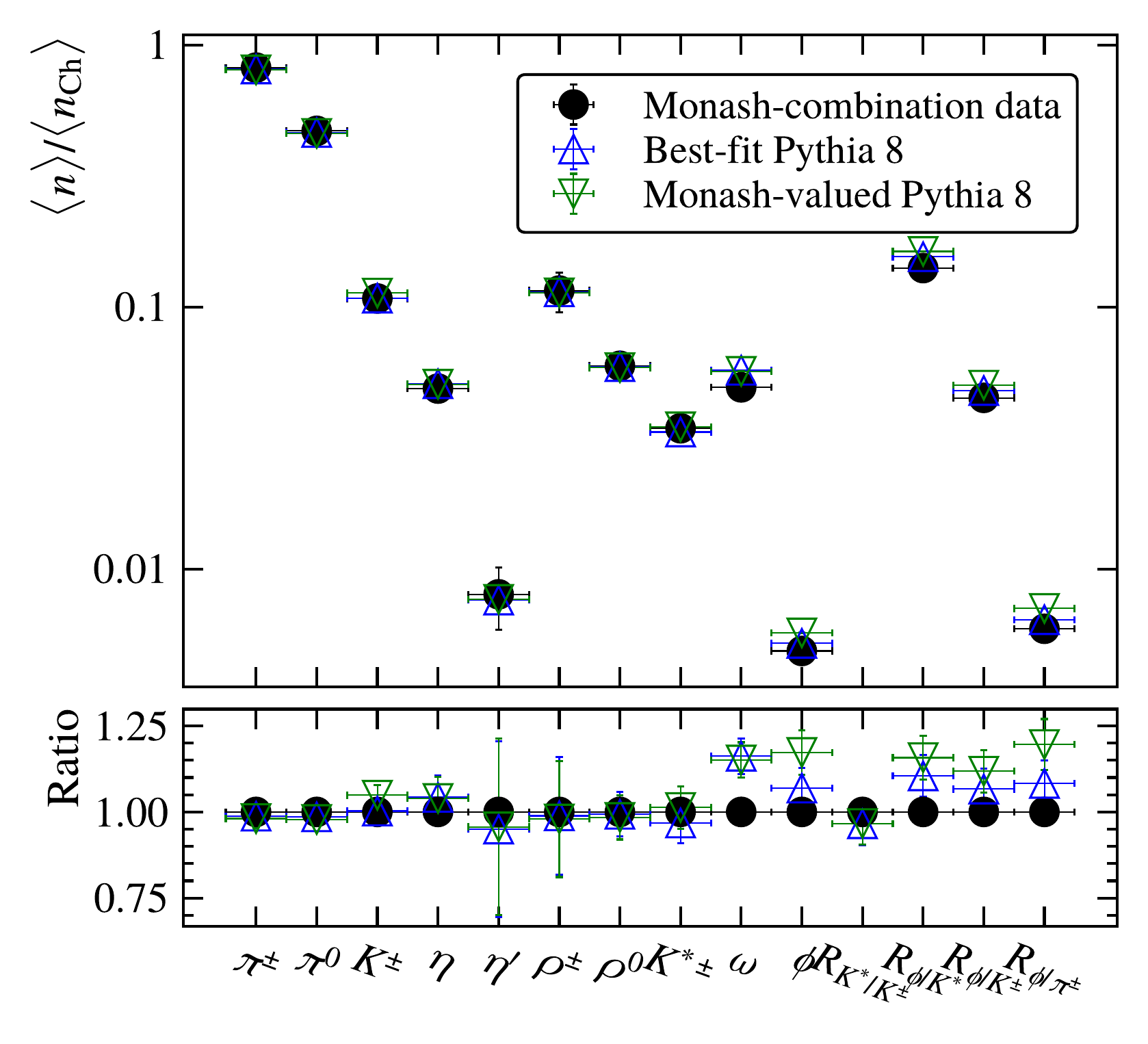}
    \includegraphics[width=0.49\linewidth]{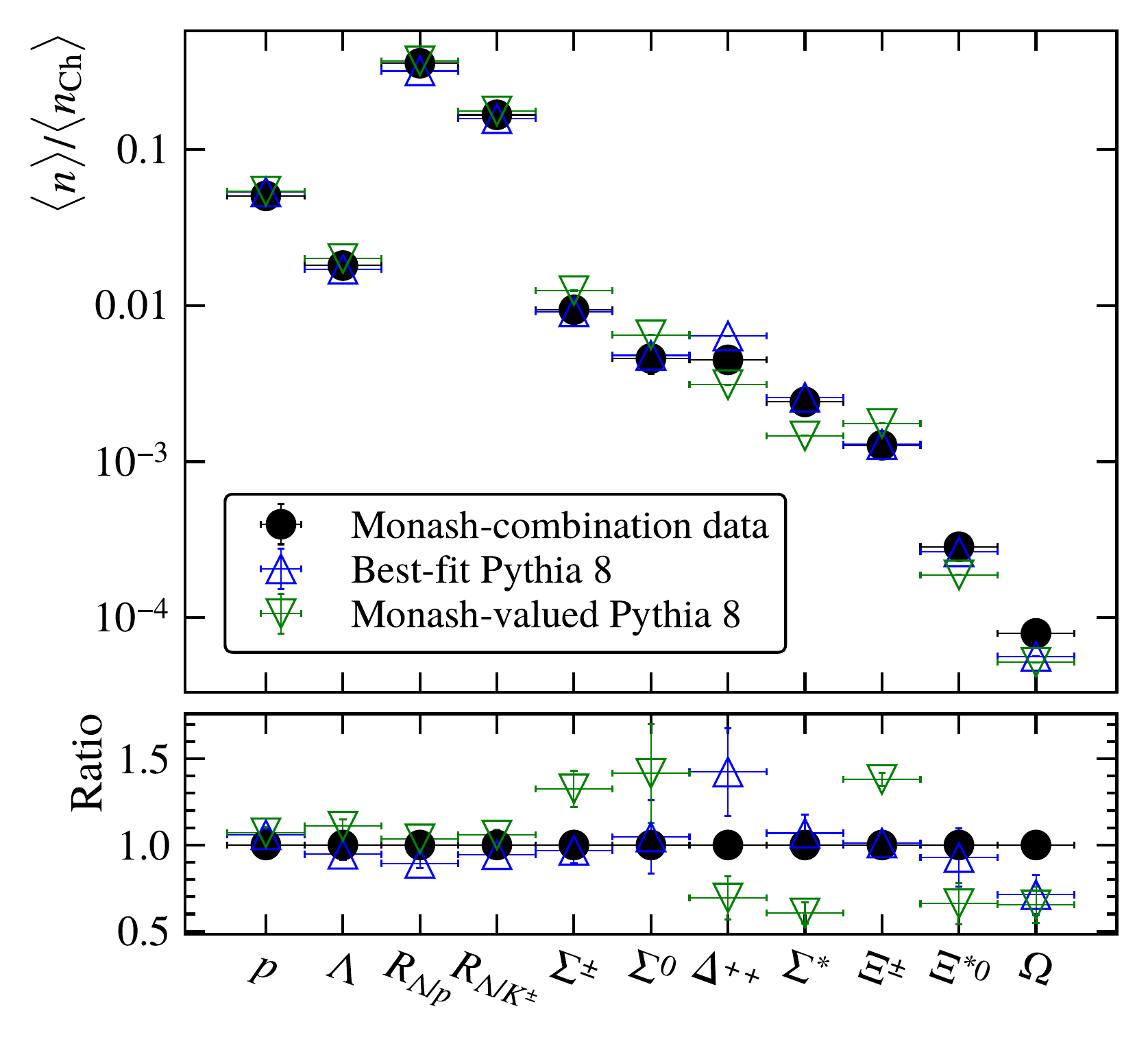}
    \caption{
        The result of a fit to the Monash combination of real data (\cref{tab:monash_data}) using \themethod in the nominal fit with test-statistic \avgchisq (top) or the alternative fit with test-statistic \corrtchisq (bottom) with the meson (left) and baryon (right) multiplicity ratios shown separately, analogous to figure~5 of \ccite{Skands:2014pea}.
        The target values (the Monash combination of real data) are shown as solid black circles; those from the source sample with the parameters set to their best-fit values (\eqres with minimized test-statistic value \eqminL in the top panels, and \eqresalt with \eqminLalt in the bottom panels) are shown as hollow blue triangles; and those from the source sample with the parameters set to the Monash-tune values (\eqmonash, with test-statistic value \eqsetL in the top panels and \eqsetLalt in the bottom panels) are shown as hollow green inverted triangles.
        The ratio of each to the target sample is shown in the bottom panels.
        The \uncertainties shown on each point are calculated as described in appendix~\ref{app:covariance:ratios}, treating the denominators as exact (top) or inexact (bottom), and are propagated to the ratios in the lower panels.
    }
    \label{fig:data_fit}
\end{figure}

The best-fit parameter values and \tbeta confidence intervals are shown in \cref{tab:results}, and the corresponding observable predictions are shown in \cref{fig:data_fit}.
The Monash-tune values are outside the \tbeta confidence intervals in nearly every case.
Qualitatively, from \cref{fig:data_fit}, tuning either test-statistic leads to better agreement with the real data than using the Monash-tune values for the parameters, as expected, since \themethod explicitly minimizes the test-statistic targeting these observables.
The minimum test-statistic value \eqminL in our nominal results is smaller than that reported in the Monash tune, $\avgchisq=0.82$.\footnote{
    In figure 5 of \ccite{Skands:2014pea}, the test-statistic \avgchisq values are separated by meson and baryon observables and are reported to be 0.6 for mesons and 1.1 for baryons. (See \cref{tab:monash_data}, above.) Since there are 14 meson observables and 11 baryon observables, these can be combined using \cref{eq:avgchisq} as $\avgchisq = (14\times0.6 + 11\times1.1)/25 = 0.82$, which enables a direct comparison with our results.
    Our attempt to replicate this finding results in a larger test-statistic \avgchisq value, detailed in appendix~\ref{app:popcorn}.
} For comparison, using the Monash-tune values for the parameters in our model leads to test-statistic value \eqsetL; it is reasonable to expect that the primary cause of this discrepancy is that the Monash tune used a model with popcorn turned on, whereas our model has it turned off, since it is not (yet) reweightable in \pythia; see appendix~\ref{app:popcorn} for a full discussion.
The alternative results are associated with test-statistic \eqminLalt, contrasted with \eqsetLalt when using the Monash-tune values for the parameters.

\begin{table}[tp]
    \centering
    \begin{tabular}{rcccc}
        \hline\hline
                            & $\xi$     & $\rho$     & $x$      & $y$      \\
        \hline
        Monash value        & \ximonash & \rhomonash & \xmonash & \ymonash \\
        \hline
        best-fit value      & \xires    & \rhores    & \xres    & \yres    \\
        \tbeta-CI           & \xici     & \rhoci     & \xci     & \yci     \\
        \hline
        alt. best-fit value & \xiresalt & \rhoresalt & \xresalt & \yresalt \\
        alt. \tbeta-CI      & \xicialt  & \rhocialt  & \xcialt  & \ycialt  \\
        \hline\hline
    \end{tabular}
    \caption{
        The values of hadronization-flavor parameters in \pythia as determined in the Monash tune~\cite{Skands:2014pea} (``Monash value'') or by \themethod (``best-fit value'' and ``alt. best-fit value'') targeting a reproduction of the Monash combination of real data, as listed in \cref{tab:monash_data}, together with the corresponding \tbeta confidence intervals (``\tbeta-CI'' and ``alt. \tbeta-CI'').
        The ``best-fit'' (``alt. best-fit'') values and confidence intervals are determined using the test-statistic \avgchisq (\corrtchisq) assuming uncorrelated (correlated) multiplicities $\langle n_i \rangle$ in the target data and constructing the multiplicity ratios $\langle n_i \rangle / \langle n_j \rangle$ listed in \cref{tab:monash_data} with the denominators treated as exact (inexact).
    }
    \label{tab:results}
\end{table}

As described in \cref{sec:correlationdemo}, using independent pseudo-experiments when the true correlation structure of the target data is that of appendix~\ref{app:monash_correlations} leads to confidence intervals with improper coverage.
In this case, the results assuming such correlations are qualitatively similar to but distinct from those treating the multiplicities as independent; the confidence intervals are disjoint for parameters $\xi$ and $x$, nearly so for $\rho$, and overlap for $y$; the nominal confidence intervals are wider than the alternative ones in each case except for parameter $x$, whose confidence interval abuts the boundary in the nominal results.
Choices of test-statistic, correlation structure, and denominator treatment thus appear to have a noticeable impact on the results.

\begin{figure}[tp]
    \centering
    \includegraphics[width=0.9\linewidth]{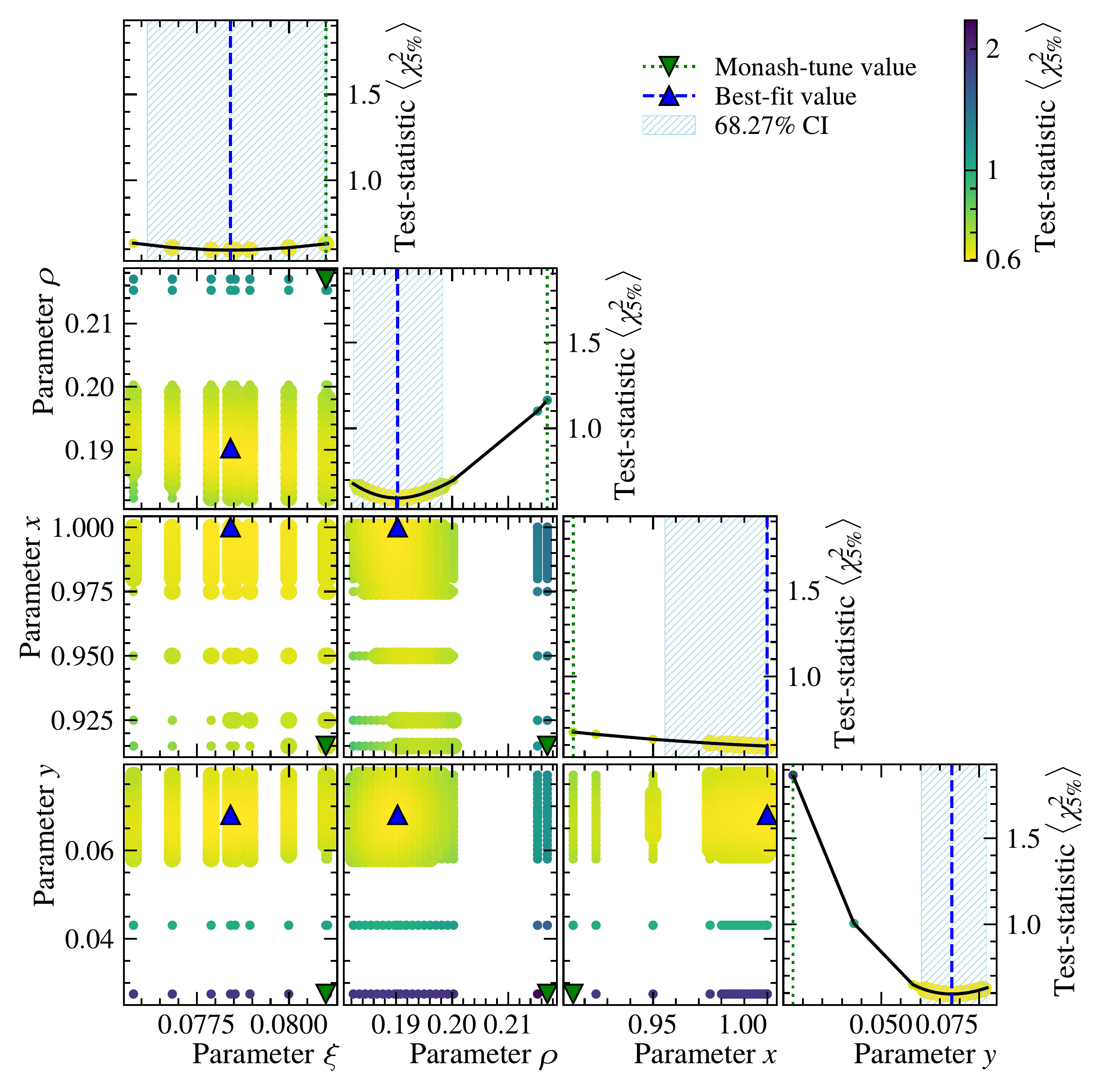}
    \caption{
        The profiled value of the test-statistic \avgchisq for the Monash combination of real data (\cref{tab:monash_data}), corresponding to the fit shown in \cref{fig:data_fit} (top), as a function of each parameter and each pair of parameters.
        Points marked with a large (small) circle are inside (outside) the \tbeta confidence belt for the given parameter(s).
        The dotted green vertical lines and green inverted triangles show the Monash-tune values \eqmonash.
        The dashed blue vertical lines and blue triangles show the best-fit parameter values \eqres.
        The hatched regions correspond to the one-dimensional profiled \tbeta confidence intervals \ci for each parameter, respectively.
    }
    \label{fig:data_map_ind}
\end{figure}

\begin{figure}[tp]
    \centering
    \includegraphics[width=0.9\linewidth]{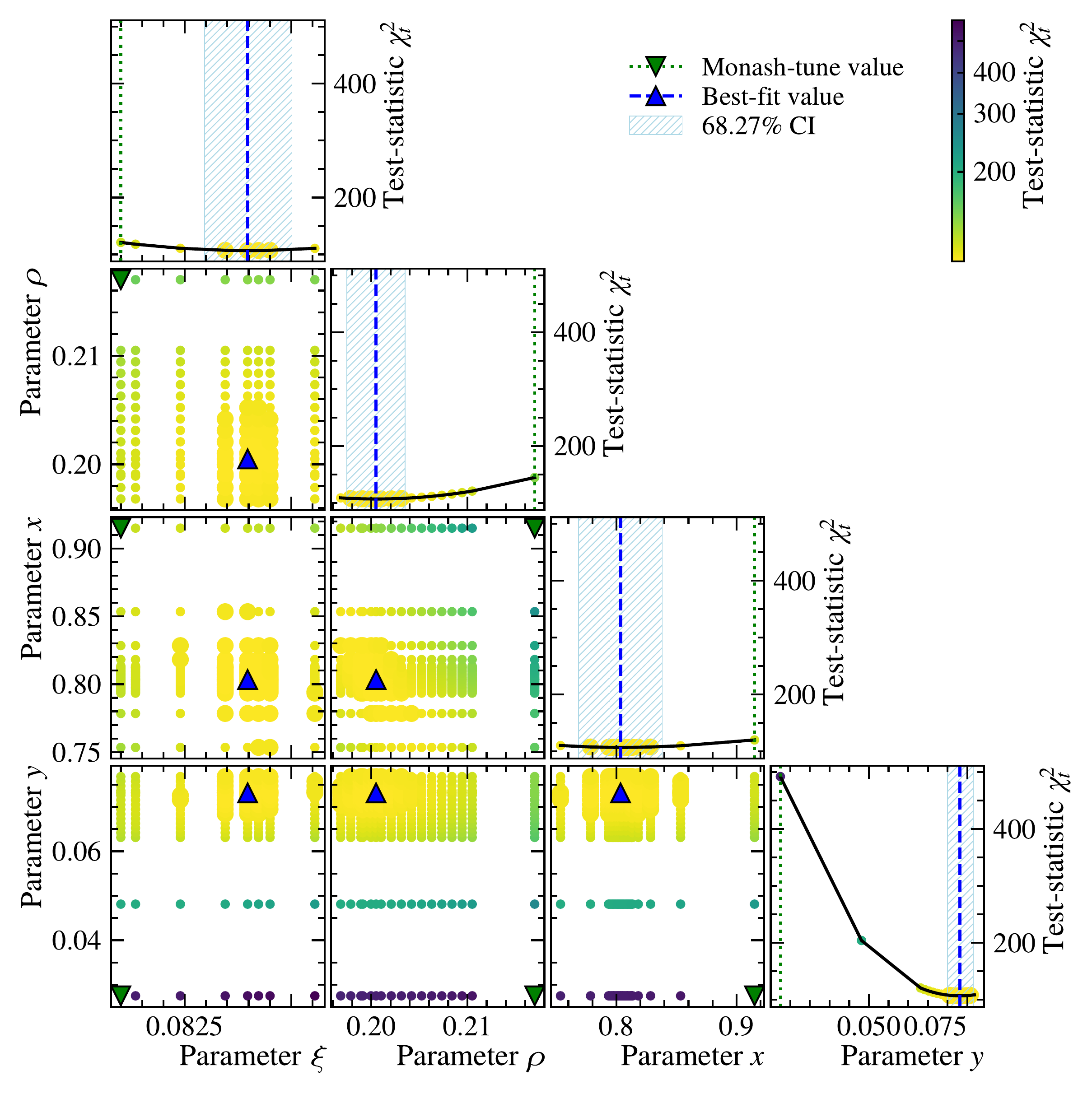}
    \caption{
        As \cref{fig:data_map_ind}, but showing the profiled value of the test-statistic \corrtchisq for the alternative fit shown in \cref{fig:data_fit} (bottom).
        The best-fit parameter values are \eqresalt, and the one-dimensional profiled \tbeta confidence intervals are \cialt.
    }
    \label{fig:data_map_cov}
\end{figure}

Maps of the test-statistic values can be found in \cref{fig:data_map_ind,fig:data_map_cov}.
Additional plots illustrating the performance of \themethod in this case are shown in appendix~\ref{app:results}.

\clearpage

\section{Conclusions}
\label{sec:conclusion}

We have presented \themethod for parameter tuning. \Themethod relies on reweighting to match a representative MC sample of a model to a target dataset, and can be used to extract central values of the parameters, test-statistic maps, and confidence intervals for parameters of interest. \Themethod
enables rapid Neyman constructions in the Feldman-Cousins Unified Approach to \uncertainty estimation without the need for a surrogate model. We have verified its coverage directly through a number of closure tests. The use of \themethod for hadronization-flavor parameters is enabled by our previous work, in which we implemented a reweighting algorithm that is approximately 1,500$\times$ faster than event regeneration~\cite{Assi:2025gog}. As one of the applications of \themethod in this manuscript, we have used it to algorithmically tune the hadronization-flavor parameters $\xi,\rho,x,y$ in \pythia to the same target data and using the same test-statistic as in the premier Monash tune~\cite{Skands:2014pea}. The result is, to our knowledge, the first public map of the profiled Monash test-statistic \avgchisq as a function of these parameters and the first public estimation of their associated \uncertainties. We find (reiterating from \cref{tab:results}):
\begin{equation}
    \label{eq:results:params}
    \eqres
\end{equation}
with profiled one-dimensional \tbeta confidence intervals
\begin{equation}
    \ci,
\end{equation}
respectively, where the input real data has been assumed to be uncorrelated, the popcorn model has been turned off, and the systematic \uncertainties reported on the input real data have been assumed to correspond to the standard errors of the mean particle multiplicities. We find these results to be distinct from those of an alternative approach assuming a conservative correlation structure in the real data (the results for these are shown in \cref{tab:results} in \cref{sec:results}). While we have applied \themethod specifically to these four hadronization-flavor parameters in the \stringmodel, the method can in general be applied to any model that can be used to generate MC events and which can be reweighted to represent alternative parameter values.

We have presented closure tests for three methods of generating the pseudo-experiments used in the confidence interval extraction: (\cref{sec:fourexample}) using a single set of generated events to calculate all observables, (\cref{sec:combinationdemo}) using an independent set of generated events to calculate each observable, and (\cref{sec:correlationdemo}) applying Cholesky smearing to observable means calculated from a single set of generated events; additional closure tests supporting our final results are shown in appendix~\ref{app:results}. Which approach to confidence interval extraction is most appropriate depends on the specific data being targeted, and we have discussed especially how to account for correlations between target observables.

While the reweighting-based minimization used in \themethod and presented in \cref{sec:tuning} obviates the need for a surrogate model, it cannot compete on evaluation time once a surrogate model has been trained.
It may be possible to integrate the two approaches, using reweighting to minimize the needed number of generated samples for training and to validate/improve the surrogate's accuracy during fitting by cross-checking its results.
We plan to explore this possibility in future work.

In this manuscript, we
used \themethod to extract only one-dimensional profiled confidence intervals, neglecting the boundary-finding required to locate multidimensional hyper-intervals. Similarly, partly in the interest of providing a full profiled test-statistic map, we have neglected any optimization of the number of parameter values considered during the confidence interval extraction. In the future, we plan to implement such optimization and hyper-interval mapping in a public software tool for applying \themethod.

Once all relevant \stringmodel parameters, especially those for the popcorn model, have been made reweightable in \pythia, we plan to conduct a full hadronization tune, including test-statistic maps and confidence intervals for kinematic hadronization parameters, using \themethod. The selection of optimal observables and an appropriate test-statistic would be included as part of this work, which would be implemented using the public tool mentioned above.

As with most tuning methods, \themethod treats the underlying model, if not its parameter values, as a true description of reality, neglecting \uncertainties arising from, \eg differences between the \stringname and \clustername models. An examination of the integration of \uncertainties arising from disparities in these two models will be the subject of future work, but \themethod as presented may already be used for a robust evaluation of experimental \uncertainties arising from hadronization-flavor parameter \uncertainties.

\Themethod developed here is applicable across a range of disciplines, and we hope it may be used for a variety of applications in particle physics and beyond. In particular, the method is applicable to any model that can be used to generate MC events and that can be reweighted to represent alternative parameter values. It is especially useful when the model is computationally expensive to evaluate, and it does not require training a surrogate model. While we applied \themethod to the tuning of hadronization-flavor parameters in \pythia, it could also be applied to tune kinematic hadronization parameters, parton-shower parameters, or even parameters of models for physics beyond the Standard Model. It could also be applied outside of particle physics, in any context where a computationally expensive model can be used to generate reweightable MC events.

\section*{Code and data}

The code used to generate the results and figures in this manuscript is available at \url{https://gitlab.com/uchep/fram-method}. Machine-readable versions of many of the values shown in the appendix tables can be found in \texttt{figs/*.dat} of the \LaTeX{} source available on arXiv. The real data used in the analysis are experimental results taken from the publications cited throughout the text.

\section*{Acknowledgments}

We would like to thank Torbjörn Sjöstrand and the \pythia collaboration for creating and continuing to support \pythia.
RG, SR, JZ acknowledge support in part by DOE grants DE-SC0011784 and DE-SC0026301, and by NSF grants OAC-2411215, and OAC-2417682.
PI acknowledges support from DOE grant DE-SC0026301 and NSF grants OAC-2411215 and OAC-2417682.
During part of this work MW and PI were supported by NSF grant PHY-2209769.
CB acknowledges support from Vetenskapsrådet contract 2023-04316.
BA was supported in part by the Canadian AI Safety Institute Research Program at CIFAR.
Research at the Perimeter Institute is supported by the Government of
Canada through the Department of Innovation, Science and Industry Canada, and by the
Province of Ontario through the Ministry of Colleges and Universities.
This manuscript has been authored by Fermi Forward Discovery Group, LLC under Contract No. 89243024CSC000002 with the U.S. Department of Energy, Office of Science, Office of High Energy Physics.
This material is based upon work that is supported by the Visiting Scholars Award Program of the Universities Research Association.
Some of the computing for this project was performed at the OU Supercomputing Center for Education \& Research (OSCER) at the University of Oklahoma (OU).
TM acknowledges support in part by the Shelby Endowment for Distinguished Faculty at the University of Alabama and by Fermilab via Subcontract 725339.
This manuscript was lightly edited by and the associated analysis code was prepared with assistance from Anthropic's Claude Code (Sonnet 5, Opus 5, and Opus 5.5), as well as GitHub Copilot; we have reviewed and verified the resulting text and code and take full responsibility for the scientific content, interpretation, and conclusions presented in this work.

\begingroup
\raggedright
\bibliography{main}

\begin{thebibliography}{10}
\providecommand{\url}[1]{\texttt{#1}}
\providecommand{\urlprefix}{URL }
\expandafter\ifx\csname urlstyle\endcsname\relax
  \providecommand{\doi}[1]{doi:\discretionary{}{}{}#1}\else
  \providecommand{\doi}{doi:\discretionary{}{}{}\begingroup \urlstyle{rm}\Url}\fi
\providecommand{\eprint}[2][]{\url{#2}}

\bibitem{Skands:2014pea}
P.~Skands, S.~Carrazza and J.~Rojo,
\newblock \emph{{Tuning PYTHIA 8.1: the Monash 2013 Tune}},
\newblock Eur. Phys. J. C \textbf{74}(8), 3024 (2014),
\newblock \doi{10.1140/epjc/s10052-014-3024-y},
\newblock \eprint{1404.5630}.

\bibitem{Buckley:2009bj}
A.~Buckley, H.~Hoeth, H.~Lacker, H.~Schulz and J.~E. von Seggern,
\newblock \emph{{Systematic event generator tuning for the LHC}},
\newblock Eur. Phys. J. C \textbf{65}, 331 (2010),
\newblock \doi{10.1140/epjc/s10052-009-1196-7},
\newblock \eprint{0907.2973}.

\bibitem{Krishnamoorthy:2021nwv}
M.~Krishnamoorthy, H.~Schulz, X.~Ju, W.~Wang, S.~Leyffer, Z.~Marshall, S.~Mrenna, J.~M\"uller and J.~B. Kowalkowski,
\newblock \emph{{Apprentice for Event Generator Tuning}},
\newblock EPJ Web Conf. \textbf{251}, 03060 (2021),
\newblock \doi{10.1051/epjconf/202125103060},
\newblock \eprint{2103.05748}.

\bibitem{Wang:2021gdl}
W.~Wang, M.~Krishnamoorthy, J.~Muller, S.~Mrenna, H.~Schulz, X.~Ju, S.~Leyffer and Z.~Marshall,
\newblock \emph{{BROOD: Bilevel and Robust Optimization and Outlier Detection for Efficient Tuning of High-Energy Physics Event Generators}},
\newblock SciPost Phys. Core \textbf{5}, 001 (2022),
\newblock \doi{10.21468/SciPostPhysCore.5.1.001},
\newblock \eprint{2103.05751}.

\bibitem{Lazzarin:2020uvv}
M.~Lazzarin, S.~Alioli and S.~Carrazza,
\newblock \emph{{MCNNTUNES: Tuning Shower Monte Carlo generators with machine learning}},
\newblock Comput. Phys. Commun. \textbf{263}, 107908 (2021),
\newblock \doi{10.1016/j.cpc.2021.107908},
\newblock \eprint{2010.02213}.

\bibitem{Ilten:2016csi}
P.~Ilten, M.~Williams and Y.~Yang,
\newblock \emph{{Event generator tuning using Bayesian optimization}},
\newblock JINST \textbf{12}(04), P04028 (2017),
\newblock \doi{10.1088/1748-0221/12/04/P04028},
\newblock \eprint{1610.08328}.

\bibitem{Andreassen:2019nnm}
A.~Andreassen and B.~Nachman,
\newblock \emph{{Neural Networks for Full Phase-space Reweighting and Parameter Tuning}},
\newblock Phys. Rev. D \textbf{101}(9), 091901 (2020),
\newblock \doi{10.1103/PhysRevD.101.091901},
\newblock \eprint{1907.08209}.

\bibitem{Bellm:2019owc}
J.~Bellm and L.~Gellersen,
\newblock \emph{{High dimensional parameter tuning for event generators}},
\newblock Eur. Phys. J. C \textbf{80}(1), 54 (2020),
\newblock \doi{10.1140/epjc/s10052-019-7579-5},
\newblock \eprint{1908.10811}.

\bibitem{LaCagnina:2023yvi}
S.~La~Cagnina, K.~Kr{\"o}ninger, S.~Kluth and A.~Verbytskyi,
\newblock \emph{{A Bayesian tune of the Herwig Monte Carlo event generator}},
\newblock JINST \textbf{18}(10), P10033 (2023),
\newblock \doi{10.1088/1748-0221/18/10/P10033},
\newblock \eprint{2302.01139}.

\bibitem{AlKadhim:2025npf}
A.~Al~Kadhim, H.~B. Prosper and S.~Mrenna,
\newblock \emph{{Bayesian optimization of pythia8 tunes}},
\newblock Phys. Rev. D \textbf{112}(5), 056012 (2025),
\newblock \doi{10.1103/1hn2-hz4q},
\newblock \eprint{2505.11675}.

\bibitem{Iskauskas:2026rxi}
A.~Iskauskas, M.~Knobbe, F.~Krauss and S.~Schumann,
\newblock \emph{{Robust Calibration of Non-Perturbative Models with History Matching}} (2026), \eprint{2602.22324}.

\bibitem{Bierlich:2023fmh}
C.~Bierlich, P.~Ilten, T.~Menzo, S.~Mrenna, M.~Szewc, M.~K. Wilkinson, A.~Youssef and J.~Zupan,
\newblock \emph{{Reweighting Monte Carlo predictions and automated fragmentation variations in Pythia 8}},
\newblock SciPost Phys. \textbf{16}(5), 134 (2024),
\newblock \doi{10.21468/SciPostPhys.16.5.134},
\newblock \eprint{2308.13459}.

\bibitem{Mrenna:2016sih}
S.~Mrenna and P.~Skands,
\newblock \emph{{Automated Parton-Shower Variations in Pythia 8}},
\newblock Phys. Rev. D \textbf{94}(7), 074005 (2016),
\newblock \doi{10.1103/PhysRevD.94.074005},
\newblock \eprint{1605.08352}.

\bibitem{Bellm:2016voq}
J.~Bellm, S.~Pl{\"a}tzer, P.~Richardson, A.~Si{\'o}dmok and S.~Webster,
\newblock \emph{{Reweighting Parton Showers}},
\newblock Phys. Rev. D \textbf{94}(3), 034028 (2016),
\newblock \doi{10.1103/PhysRevD.94.034028},
\newblock \eprint{1605.08256}.

\bibitem{Bothmann:2016nao}
E.~Bothmann, M.~Sch{\"o}nherr and S.~Schumann,
\newblock \emph{{Reweighting QCD matrix-element and parton-shower calculations}},
\newblock Eur. Phys. J. C \textbf{76}(11), 590 (2016),
\newblock \doi{10.1140/epjc/s10052-016-4430-0},
\newblock \eprint{1606.08753}.

\bibitem{Mattelaer:2016gcx}
O.~Mattelaer,
\newblock \emph{{On the maximal use of Monte Carlo samples: re-weighting events at NLO accuracy}},
\newblock Eur. Phys. J. C \textbf{76}(12), 674 (2016),
\newblock \doi{10.1140/epjc/s10052-016-4533-7},
\newblock \eprint{1607.00763}.

\bibitem{Bern:2013zja}
Z.~Bern, L.~J. Dixon, F.~Febres~Cordero, S.~H{\"o}che, H.~Ita, D.~A. Kosower and D.~Maitre,
\newblock \emph{{Ntuples for NLO Events at Hadron Colliders}},
\newblock Comput. Phys. Commun. \textbf{185}, 1443 (2014),
\newblock \doi{10.1016/j.cpc.2014.01.011},
\newblock \eprint{1310.7439}.

\bibitem{Giele:2011cb}
W.~T. Giele, D.~A. Kosower and P.~Z. Skands,
\newblock \emph{{Higher-Order Corrections to Timelike Jets}},
\newblock Phys. Rev. D \textbf{84}, 054003 (2011),
\newblock \doi{10.1103/PhysRevD.84.054003},
\newblock \eprint{1102.2126}.

\bibitem{Assi:2025gog}
B.~Assi, C.~Bierlich, P.~Ilten, T.~Menzo, S.~Mrenna, M.~Szewc, M.~K. Wilkinson, A.~Youssef and J.~Zupan,
\newblock \emph{{Post-hoc reweighting of hadron production in the Lund string model}},
\newblock SciPost Phys. \textbf{19}(4), 104 (2025),
\newblock \doi{10.21468/SciPostPhys.19.4.104},
\newblock \eprint{2505.00142}.

\bibitem{Heller:2024onk}
N.~Heller, P.~Ilten, T.~Menzo, S.~Mrenna, B.~Nachman, A.~Siódmok, M.~Szewc and A.~Youssef,
\newblock \emph{{Rejection Sampling with Autodifferentiation - Case study: Fitting a Hadronization Model}}  (2024),
\newblock \eprint{2411.02194}.

\bibitem{Pabst:2026pwv}
M.~Pabst, M.~Knobbe, F.~Krauss and S.~Schumann,
\newblock \emph{{Reweighting underlying event and colour reconnection parameter variations in Sherpa}},
\newblock JHEP \textbf{09}, 087 (2026),
\newblock \doi{10.1007/JHEP09(2026)087},
\newblock \eprint{2606.24702}.

\bibitem{Berns:2023dmi}
L.~Berns,
\newblock \emph{{Importance sampling method for Feldman-Cousins confidence intervals}},
\newblock Phys. Rev. D \textbf{109}(9), 092002 (2024),
\newblock \doi{10.1103/PhysRevD.109.092002},
\newblock \eprint{2303.11290}.

\bibitem{Newton:1994}
M.~A. Newton and C.~J. Geyer,
\newblock \emph{{Bootstrap recycling: a Monte Carlo alternative to the nested bootstrap}},
\newblock J. Am. Stat. Assoc. \textbf{89}(427), 905 (1994),
\newblock \doi{10.1080/01621459.1994.10476823}.

\bibitem{Buckley:2011ms}
A.~Buckley \emph{et~al.},
\newblock \emph{{General-purpose event generators for LHC physics}},
\newblock Phys. Rept. \textbf{504}, 145 (2011),
\newblock \doi{10.1016/j.physrep.2011.03.005},
\newblock \eprint{1101.2599}.

\bibitem{ParticleDataGroup:2012pjm}
J.~Beringer \emph{et~al.},
\newblock \emph{{Review of Particle Physics (RPP)}},
\newblock Phys. Rev. D \textbf{86}, 010001 (2012),
\newblock \doi{10.1103/PhysRevD.86.010001}.

\bibitem{Andersson:1983ia}
B.~Andersson, G.~Gustafson, G.~Ingelman and T.~Sjöstrand,
\newblock \emph{{Parton Fragmentation and String Dynamics}},
\newblock Phys. Rept. \textbf{97}, 31 (1983),
\newblock \doi{10.1016/0370-1573(83)90080-7}.

\bibitem{Andersson:1997xwk}
B.~Andersson,
\newblock \emph{{The Lund Model}}, vol.~7,
\newblock Cambridge University Press,
\newblock ISBN 978-1-009-40129-6, 978-1-009-40125-8, 978-1-009-40128-9, 978-0-521-01734-3, 978-0-521-42094-5, 978-0-511-88149-7,
\newblock \doi{10.1017/9781009401296} (1998).

\bibitem{Field:1982dg}
R.~D. Field and S.~Wolfram,
\newblock \emph{{A QCD Model for e+ e- Annihilation}},
\newblock Nucl. Phys. B \textbf{213}, 65 (1983),
\newblock \doi{10.1016/0550-3213(83)90175-X}.

\bibitem{Gottschalk:1983fm}
T.~D. Gottschalk,
\newblock \emph{{An Improved Description of Hadronization in the {QCD} Cluster Model for $e^+ e^-$ Annihilation}},
\newblock Nucl. Phys. B \textbf{239}, 349 (1984),
\newblock \doi{10.1016/0550-3213(84)90253-0}.

\bibitem{Webber:1983if}
B.~R. Webber,
\newblock \emph{{A QCD Model for Jet Fragmentation Including Soft Gluon Interference}},
\newblock Nucl. Phys. B \textbf{238}, 492 (1984),
\newblock \doi{10.1016/0550-3213(84)90333-X}.

\bibitem{Bierlich:2022pfr}
C.~Bierlich \emph{et~al.},
\newblock \emph{{A comprehensive guide to the physics and usage of PYTHIA 8.3}},
\newblock SciPost Phys. Codebases \textbf{8} (2022),
\newblock \doi{10.21468/SciPostPhysCodeb.8},
\newblock \eprint{2203.11601}.

\bibitem{Murphy:2000}
S.~A. Murphy and A.~W. Van~der Vaart,
\newblock \emph{On profile likelihood},
\newblock Journal of the American Statistical Association \textbf{95}(450), 449 (2000),
\newblock \doi{10.1080/01621459.2000.10474219}.

\bibitem{Cowan:2010js}
G.~Cowan, K.~Cranmer, E.~Gross and O.~Vitells,
\newblock \emph{{Asymptotic formulae for likelihood-based tests of new physics}},
\newblock Eur. Phys. J. C \textbf{71}, 1554 (2011),
\newblock \doi{10.1140/epjc/s10052-011-1554-0},
\newblock [Erratum: Eur.Phys.J.C 73, 2501 (2013)],
\newblock \eprint{1007.1727}.

\bibitem{Chuang:2000tba}
C.-S. Chuang and T.~L. Lai,
\newblock \emph{{Hybrid Resampling Methods for Confidence Intervals}},
\newblock Statist. Sinica \textbf{10}, 1 (2000).

\bibitem{Bodhisattva:2009uba}
S.~Bodhisattva, M.~Walker and M.~Woodroofe,
\newblock \emph{{On the Unified Method with Nuisance Parameters}},
\newblock Statist. Sinica \textbf{19}, 301 (2009).

\bibitem{Pumplin:2000vx}
J.~Pumplin, D.~R. Stump and W.~K. Tung,
\newblock \emph{{Multivariate fitting and the error matrix in global analysis of data}},
\newblock Phys. Rev. D \textbf{65}, 014011 (2001),
\newblock \doi{10.1103/PhysRevD.65.014011},
\newblock \eprint{hep-ph/0008191}.

\bibitem{Pumplin:2001ct}
J.~Pumplin, D.~Stump, R.~Brock, D.~Casey, J.~Huston, J.~Kalk, H.~L. Lai and W.~K. Tung,
\newblock \emph{{Uncertainties of predictions from parton distribution functions. 2. The Hessian method}},
\newblock Phys. Rev. D \textbf{65}, 014013 (2001),
\newblock \doi{10.1103/PhysRevD.65.014013},
\newblock \eprint{hep-ph/0101032}.

\bibitem{Martin:2002aw}
A.~D. Martin, R.~G. Roberts, W.~J. Stirling and R.~S. Thorne,
\newblock \emph{{Uncertainties of predictions from parton distributions. 1: Experimental errors}},
\newblock Eur. Phys. J. C \textbf{28}, 455 (2003),
\newblock \doi{10.1140/epjc/s2003-01196-2},
\newblock \eprint{hep-ph/0211080}.

\bibitem{Wilks:1938dza}
S.~S. Wilks,
\newblock \emph{{The Large-Sample Distribution of the Likelihood Ratio for Testing Composite Hypotheses}},
\newblock Annals Math. Statist. \textbf{9}(1), 60 (1938),
\newblock \doi{10.1214/aoms/1177732360}.

\bibitem{James:1019859}
F.~E. James,
\newblock \emph{Statistical Methods in Experimental Physics},
\newblock World Scientific, Singapore, 2nd edn.,
\newblock \doi{10.1142/6096} (2006).

\bibitem{James:1975dr}
F.~James and M.~Roos,
\newblock \emph{{Minuit: A System for Function Minimization and Analysis of the Parameter Errors and Correlations}},
\newblock Comput. Phys. Commun. \textbf{10}, 343 (1975),
\newblock \doi{10.1016/0010-4655(75)90039-9}.

\bibitem{Neyman:1937uhy}
J.~Neyman,
\newblock \emph{{Outline of a Theory of Statistical Estimation Based on the Classical Theory of Probability}},
\newblock Phil. Trans. Roy. Soc. Lond. A \textbf{236}(767), 333 (1937),
\newblock \doi{10.1098/rsta.1937.0005}.

\bibitem{Feldman:1997qc}
G.~J. Feldman and R.~D. Cousins,
\newblock \emph{{A Unified approach to the classical statistical analysis of small signals}},
\newblock Phys. Rev. D \textbf{57}, 3873 (1998),
\newblock \doi{10.1103/PhysRevD.57.3873},
\newblock \eprint{physics/9711021}.

\bibitem{NOvA:2022wnj}
M.~A. Acero \emph{et~al.},
\newblock \emph{{Monte Carlo method for constructing confidence intervals with unconstrained and constrained nuisance parameters in the NOvA experiment}},
\newblock JINST \textbf{20}(02), T02001 (2025),
\newblock \doi{10.1088/1748-0221/20/02/T02001},
\newblock \eprint{2207.14353}.

\bibitem{Costantini:2024wby}
M.~N. Costantini, M.~Madigan, L.~Mantani and J.~M. Moore,
\newblock \emph{{A critical study of the Monte Carlo replica method}},
\newblock JHEP \textbf{12}, 064 (2024),
\newblock \doi{10.1007/JHEP12(2024)064},
\newblock \eprint{2404.10056}.

\bibitem{Bierlich:2019rhm}
C.~Bierlich \emph{et~al.},
\newblock \emph{{Robust Independent Validation of Experiment and Theory: Rivet version 3}},
\newblock SciPost Phys. \textbf{8}, 026 (2020),
\newblock \doi{10.21468/SciPostPhys.8.2.026},
\newblock \eprint{1912.05451}.

\bibitem{Brun:1997pa}
R.~Brun and F.~Rademakers,
\newblock \emph{{ROOT {\textemdash} An object oriented data analysis framework}},
\newblock Nucl. Instrum. Meth. A \textbf{389}(1-2), 81 (1997),
\newblock \doi{10.1016/s0168-9002(97)00048-x}.

\bibitem{philippe_canal_2025_17290128}
P.~Canal, F.~Rademakers, A.~Naumann, S.~Linev, O.~Couet, L.~Moneta, V.~Vassilev, D.~Piparo, J.~Rembser, E.~Guiraud, J.~Blomer, B.~Bellenot \emph{et~al.},
\newblock \emph{root-project/root: Release v6-32-18},
\newblock \doi{10.5281/zenodo.17290128},
\newblock We used the similar release v6-32-04, for which a DOI is not available (2025).

\bibitem{pivarski_2025_15000202}
J.~Pivarski, H.~Schreiner, A.~Hollands, P.~Das, K.~Kothari, A.~Roy, J.~Ling, N.~Smith, C.~Burr and G.~Stark,
\newblock \emph{Uproot},
\newblock \doi{10.5281/zenodo.15000202} (2025).

\bibitem{63f3862b-5d0e-3280-a9ef-1cae849f593a}
R.~J. Hyndman and Y.~Fan,
\newblock \emph{Sample quantiles in statistical packages},
\newblock The American Statistician \textbf{50}(4), 361 (1996).

\bibitem{harris2020array}
C.~R. Harris, K.~J. Millman, S.~J. van~der Walt, R.~Gommers, P.~Virtanen, D.~Cournapeau, E.~Wieser, J.~Taylor, S.~Berg, N.~J. Smith, R.~Kern, M.~Picus \emph{et~al.},
\newblock \emph{Array programming with {NumPy}},
\newblock Nature \textbf{585}(7825), 357 (2020),
\newblock \doi{10.1038/s41586-020-2649-2}.

\bibitem{2020SciPy-NMeth}
P.~Virtanen, R.~Gommers, T.~E. Oliphant, M.~Haberland, T.~Reddy, D.~Cournapeau, E.~Burovski, P.~Peterson, W.~Weckesser, J.~Bright, S.~J. {van der Walt}, M.~Brett \emph{et~al.},
\newblock \emph{{{SciPy} 1.0: Fundamental Algorithms for Scientific Computing in Python}},
\newblock Nature Methods \textbf{17}, 261 (2020),
\newblock \doi{10.1038/s41592-019-0686-2}.

\bibitem{mckinney-proc-scipy-2010}
{W}es {M}c{K}inney,
\newblock \emph{{D}ata {S}tructures for {S}tatistical {C}omputing in {P}ython},
\newblock In {S}t\'efan van~der {W}alt and {J}arrod {M}illman, eds., \emph{{P}roceedings of the 9th {P}ython in {S}cience {C}onference}, pp. 56 -- 61,
\newblock \doi{10.25080/Majora-92bf1922-00a} (2010).

\bibitem{the_pandas_development_team_2024_13819579}
{The pandas development team},
\newblock \emph{pandas-dev/pandas: Pandas},
\newblock \doi{10.5281/zenodo.13819579} (2024).

\bibitem{pyuncertainties}
E.~O. Lebigot,
\newblock \emph{Uncertainties: a python package for calculations with uncertainties}.

\bibitem{Lyons:1986em}
L.~Lyons,
\newblock \emph{{Statistics for Nuclear and Particle Physicists}},
\newblock Cambridge University Press,
\newblock ISBN 978-0-521-37934-2 (1986).

\bibitem{Penrose_1955}
R.~Penrose,
\newblock \emph{A generalized inverse for matrices},
\newblock Mathematical Proceedings of the Cambridge Philosophical Society \textbf{51}(3), 406 (1955),
\newblock \doi{10.1017/S0305004100030401}.

\bibitem{1924Note-Sur-Une-Me}
Benoit,
\newblock \emph{Note sur une m{\'e}thode de r{\'e}solution des {\'e}quations normales provenant de l'application de la m{\'e}thode des moindres carr{\'e}s a un syst{\`e}me d'{\'e}quations lin{\'e}aires en nombre inf{\'e}rieur a celui des inconnues. ---{A}pplication de la m{\'e}thode a la r{\'e}solution d'un syst{\`e}me defini d'{\'e}quations lin{\'e}aires},
\newblock Bulletin g{\'e}od{\'e}sique \textbf{2}(1), 67 (1924),
\newblock \doi{10.1007/BF03031308}.

\bibitem{pythia8138:FlavourSelection}
\url{https://gitlab.com/Pythia8/releases/-/blob/pythia8183/xmldoc/FlavourSelection.xml}, last checked 26 June 2026.

\end{thebibliography}
\endgroup

\clearpage
\appendix

\section{Numerical analysis details}
\label{app:numerical}

In the numerical examples in the main part of the paper, where \themethod was applied to the determination of
the hadronization-flavor parameters, the reweighting in step~\ref{step:reweight} of \cref{alg:retune} was performed using the \pythia class \texttt{FlavorVariations}~\cite{Assi:2025gog}, which calculates event weights for alternative parameter values based on the string breaks that occurred in each event.
We modified the algorithm to pre-cache some calculations to improve speed. We also ensured the numerical equivalence of our modified class with that shipped in \pythia{.317} by comparing the output of each over the first thousand events of any sample before reweighting the entire dataset.

The \uncertainties in the source dataset do not factor into the calculation of the test-statistic \avgchisq or \corrtchisq (\cref{eq:avgchisq,eq:corrtchisq}) and are therefore not required during parameter optimization (\cref{alg:retune}).
In this case, the (co)variance calculations can be dropped, reducing the number of necessary computations for test-statistic evaluation.

We found it convenient to factorize \themethod into components, calculating and storing all needed information using compiled \texttt{C++}, afterward extracting the $\beta$ quantiles and generating plots using \texttt{Python}. This split is suppressed in the presentation of \cref{alg:confidenceinterval} for clarity.

The relevant information about the string breaks was calculated and recorded by a custom analysis script implemented in the \rivet package~\cite{Bierlich:2019rhm} during step~\ref{step:generate} of \cref{alg:retune}. Various data-files generated in our implementation of \themethod for hadronization-flavor tuning were written and read in a \texttt{TTree} data structure provided by the \cernroot package~\cite{Brun:1997pa,philippe_canal_2025_17290128}, sometimes via \texttt{uproot} in \texttt{Python}~\cite{pivarski_2025_15000202}.
The selection of new parameter values in step~\ref{step:newvals} and determination of stopping condition in step~\ref{step:stop} of \cref{alg:retune} are handled by the \migrad algorithm in \minuit~\cite{James:1975dr}.
The quantile extraction in step~\ref{step:quantile} of \cref{alg:confidenceinterval} is performed using the Weibull method~\cite{63f3862b-5d0e-3280-a9ef-1cae849f593a} provided by the \texttt{nanquantile} function in \numpy~\cite{harris2020array}.
Much of the numerical analysis was performed using the \texttt{Python} packages \numpy~\cite{harris2020array}, \texttt{scipy}~\cite{2020SciPy-NMeth}, \texttt{pandas}~\cite{mckinney-proc-scipy-2010,the_pandas_development_team_2024_13819579}, and \texttt{uncertainties}~\cite{pyuncertainties}.

\section{Simulation details}
\label{app:sim}

Unless otherwise noted, all pseudo-experiments and artificial data have been generated using
the \pythia{.317} MC event generator
producing electron--positron collisions at the $Z$-boson mass using the following parameter values:
\begin{verbatim}
    Beams:idA = 11
    Beams:idB = -11
    Beams:eCM = 91.189

    PDF:lepton = off
    WeakSingleBoson:ffbar2gmZ = on
    23:onMode = off
    23:onIfAny = 1 2 3 4 5
    SpaceShower:QEDshowerByL = off
    ParticleDecays:limitTau0 = on
    ParticleDecays:tau0Max = 100.0
    HadronLevel:Decay = on
    StringFlav:popcornRate = 0

    StringFlav:probQQtoQ = 0.081
    StringFlav:probStoUD = 0.217
    StringFlav:probSQtoQQ = 0.915
    StringFlav:probQQ1toQQ0 = 0.0275
\end{verbatim}
The last four parameters correspond to the values of $\xi$, $\rho$, $x$, and $y$, respectively, as determined in the Monash tune~\cite{Skands:2014pea}, and taken as the default values in \pythia.
All other physics-determining parameters are held fixed at their default values throughout the numerical work in this paper.
The popcorn model was turned off since the reweighting of the hadronization-flavor parameters implemented in \ccite{Assi:2025gog} does not work if it is turned on.

\section{Additional results}
\label{app:additional}

\subsection{Additional results for multiple parameters}
\label{app:fourexample}

\begin{figure}[tp]
    \centering
    \includegraphics[width=0.45\linewidth]{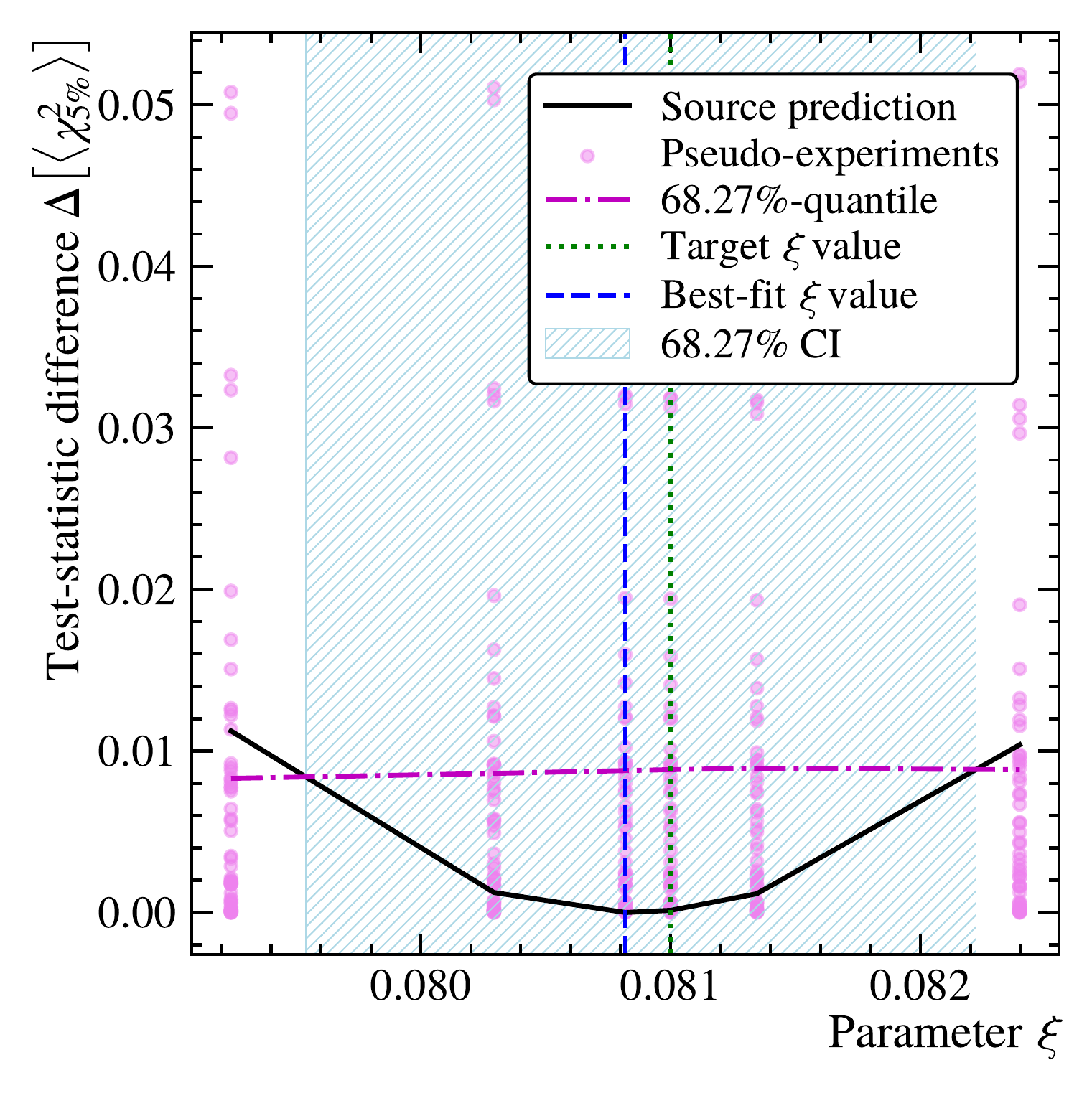}
    \includegraphics[width=0.45\linewidth]{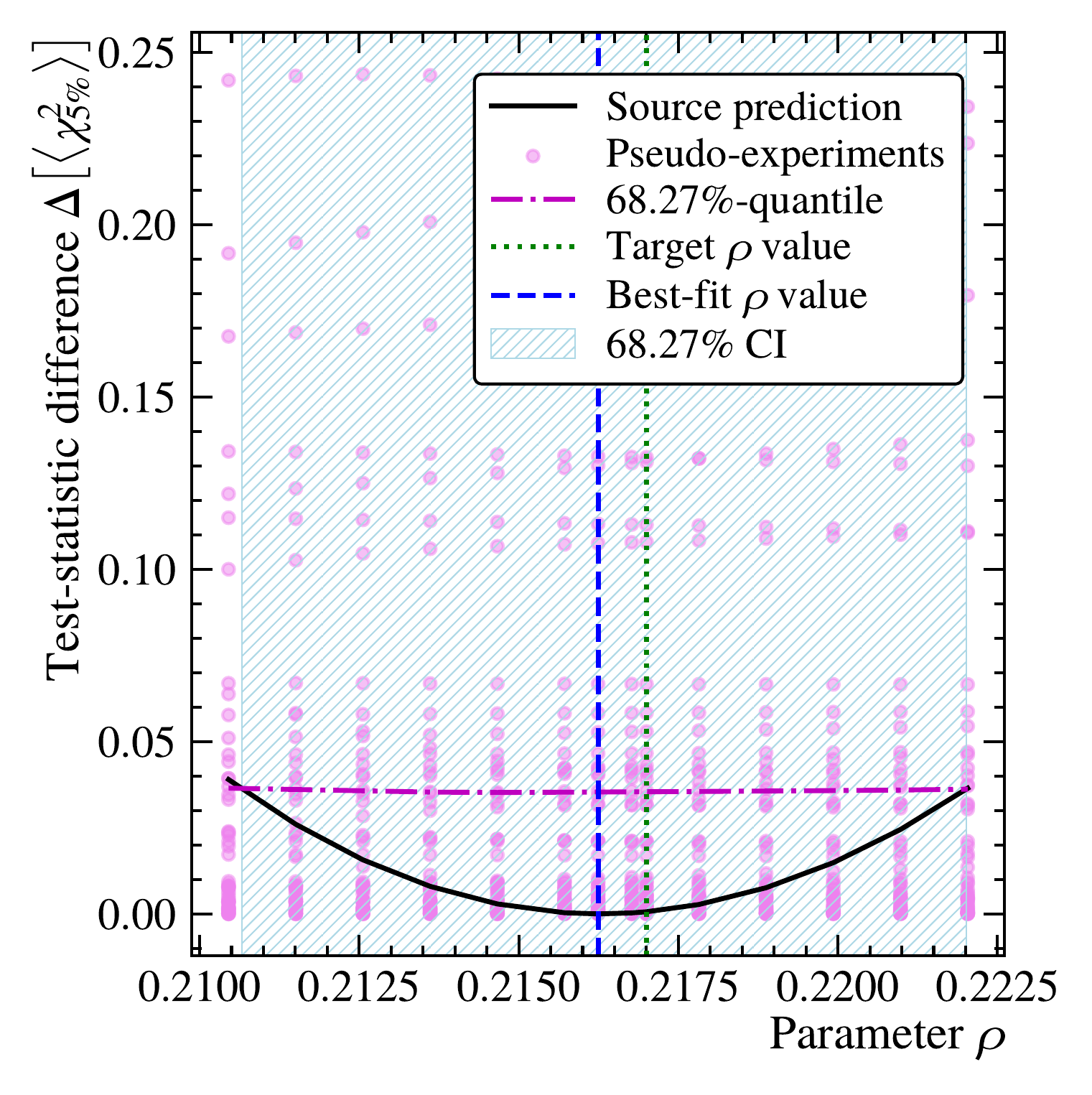}
    \includegraphics[width=0.45\linewidth]{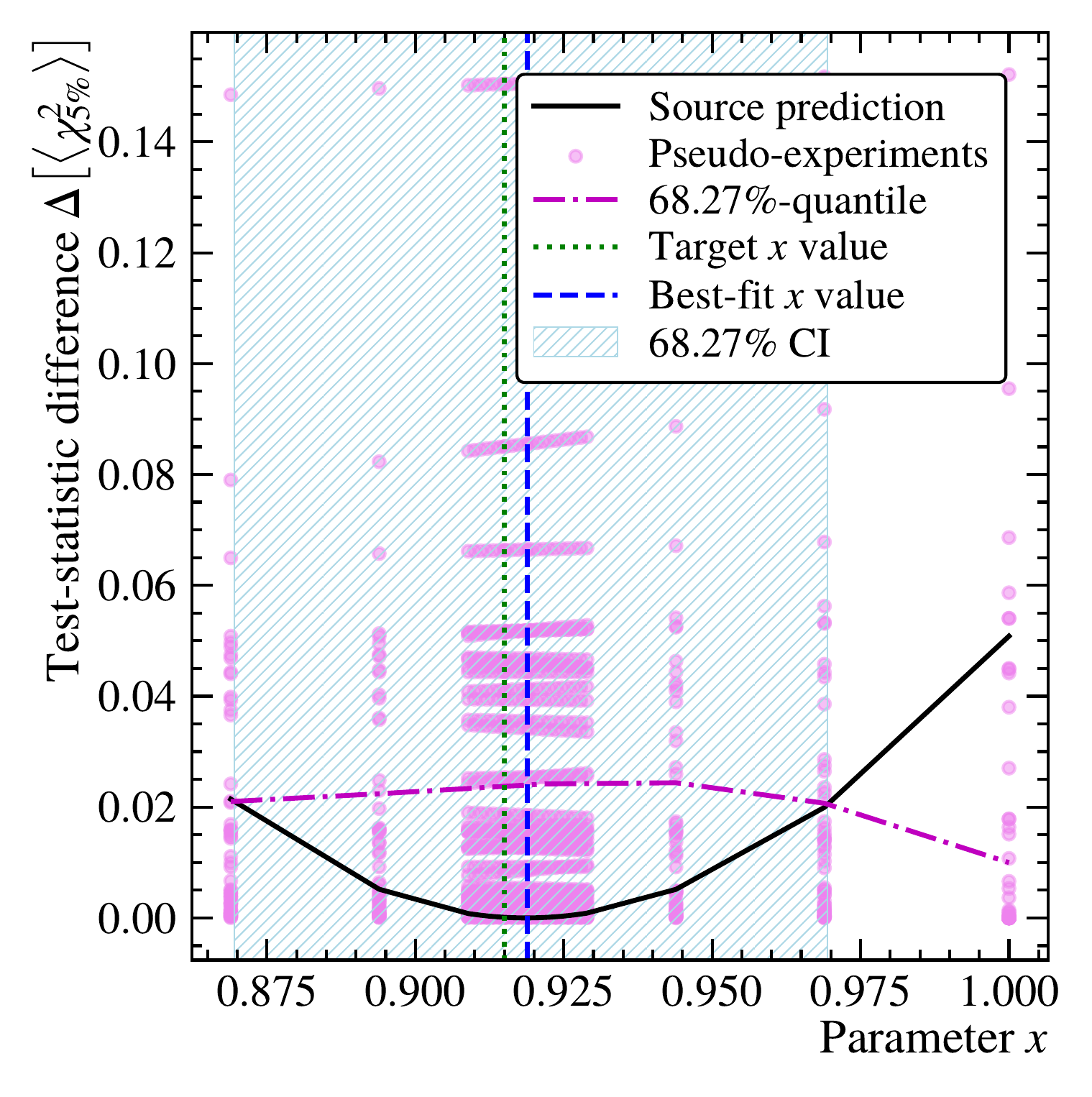}
    \includegraphics[width=0.45\linewidth]{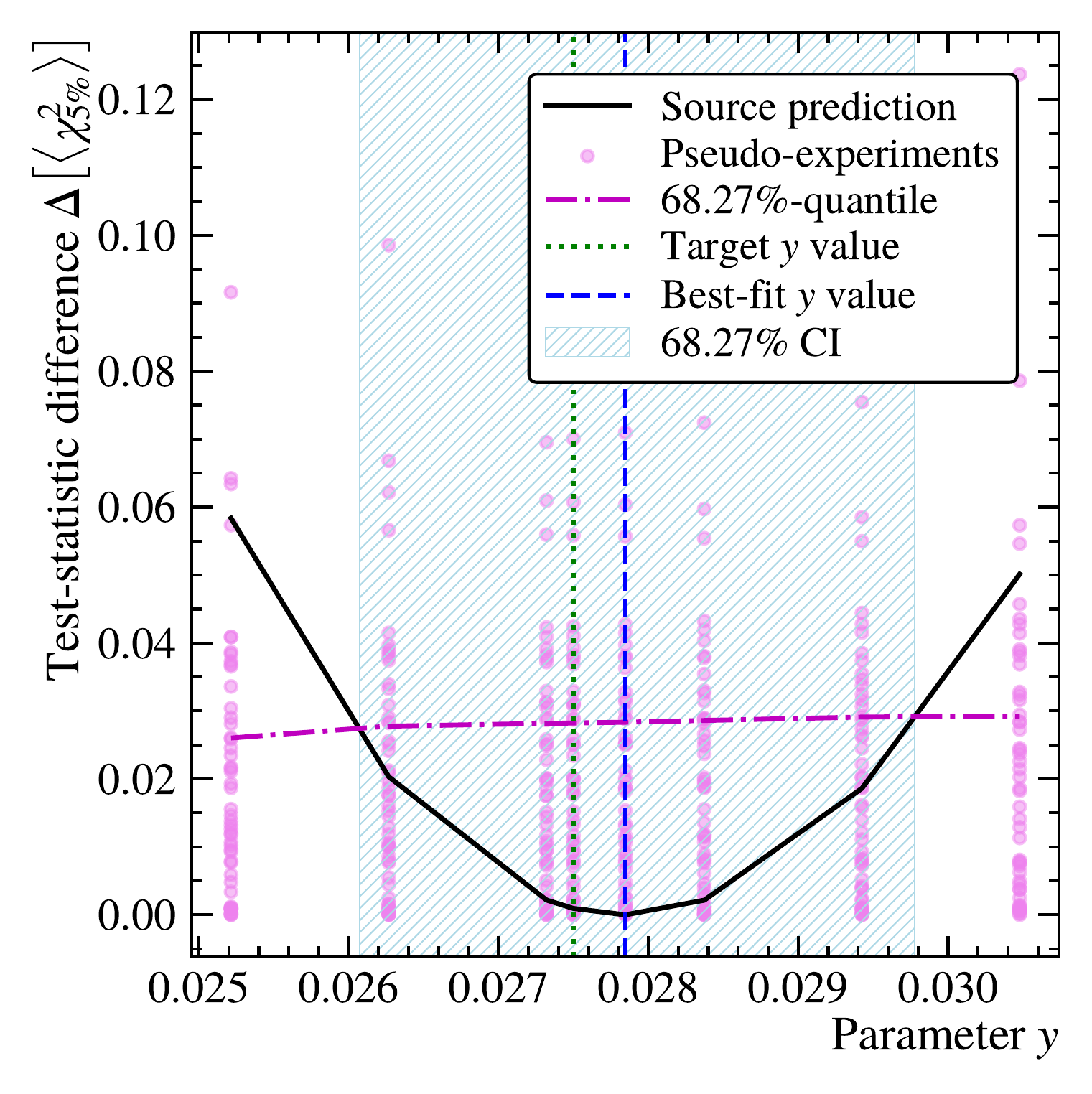}
    \caption{
        The test-statistic difference $\Delta[\avgchisq]$, \cref{eq:Delta:psi,eq:avgchisq}, as a function of each parameter for the fit in \cref{fig:example_map} (black solid line, minimum value is 0 by definition).
        The panels show parameters $\xi$ (top left), $\rho$ (top right), $x$ (bottom left), and $y$ (bottom right).
        At each pre-determined parameter value, there are \nConfidence violet dots, one for each pseudo-experiment;
        the other parameters have been set to their best-fit values during the profiling process illustrated in \cref{fig:example_map}.
        The dash-dotted violet lines show the value of the \tbeta-quantile.
        The other elements are identical to those in \cref{fig:example_map}.
    }
    \label{fig:example_quantiles}
\end{figure}

\begin{figure}[tp]
    \centering
    \includegraphics[width=0.45\linewidth]{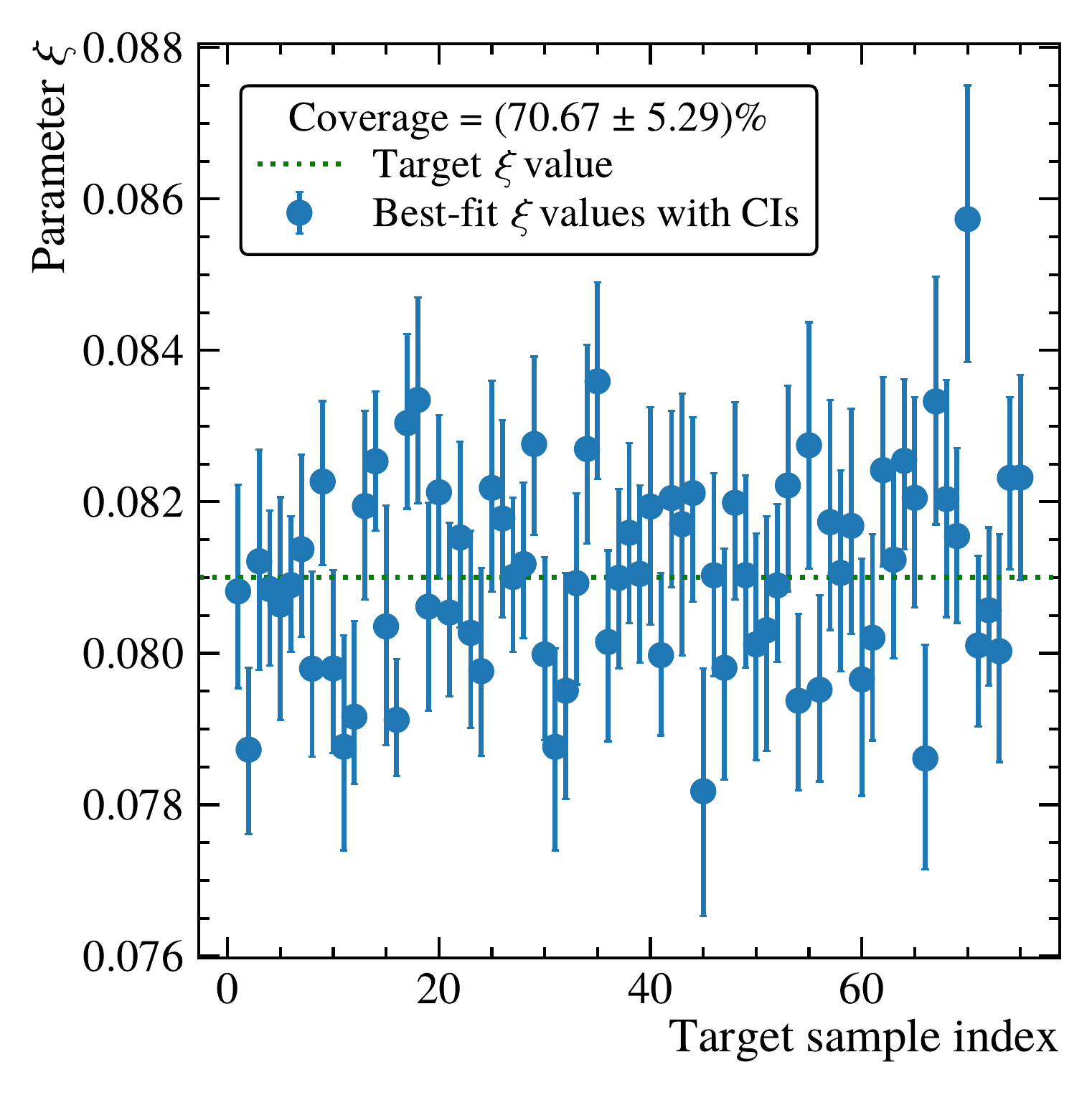}
    \includegraphics[width=0.45\linewidth]{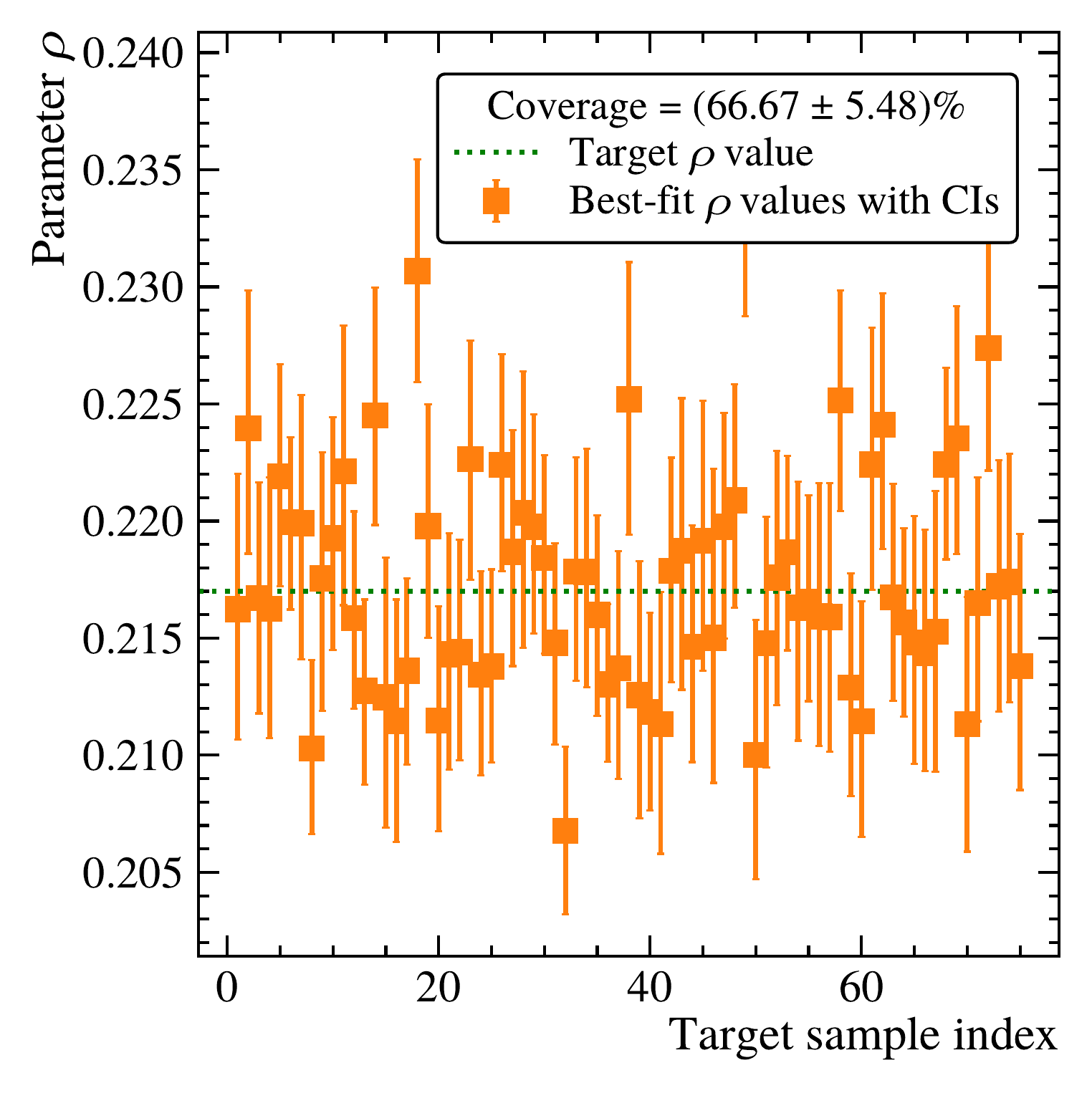}
    \includegraphics[width=0.45\linewidth]{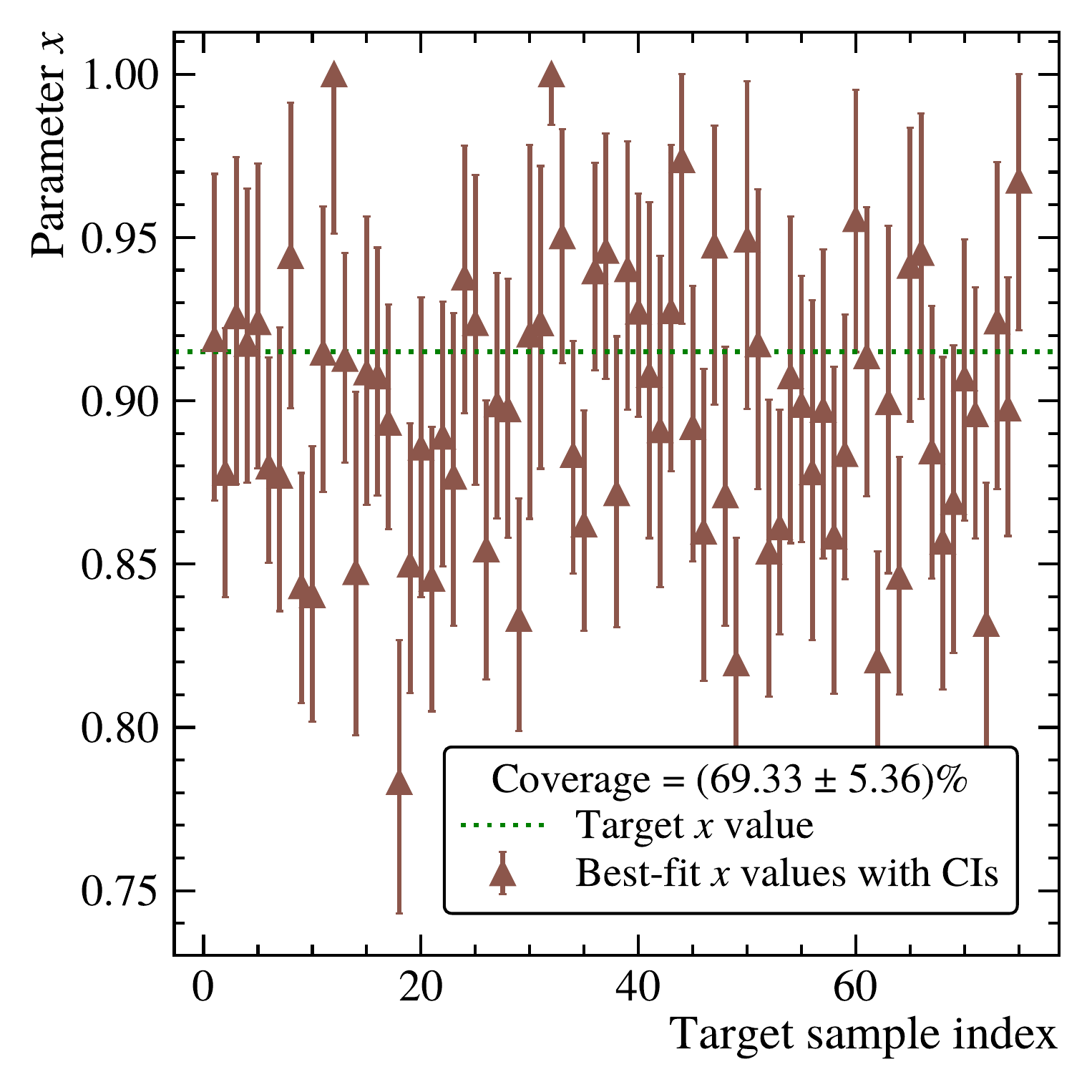}
    \includegraphics[width=0.45\linewidth]{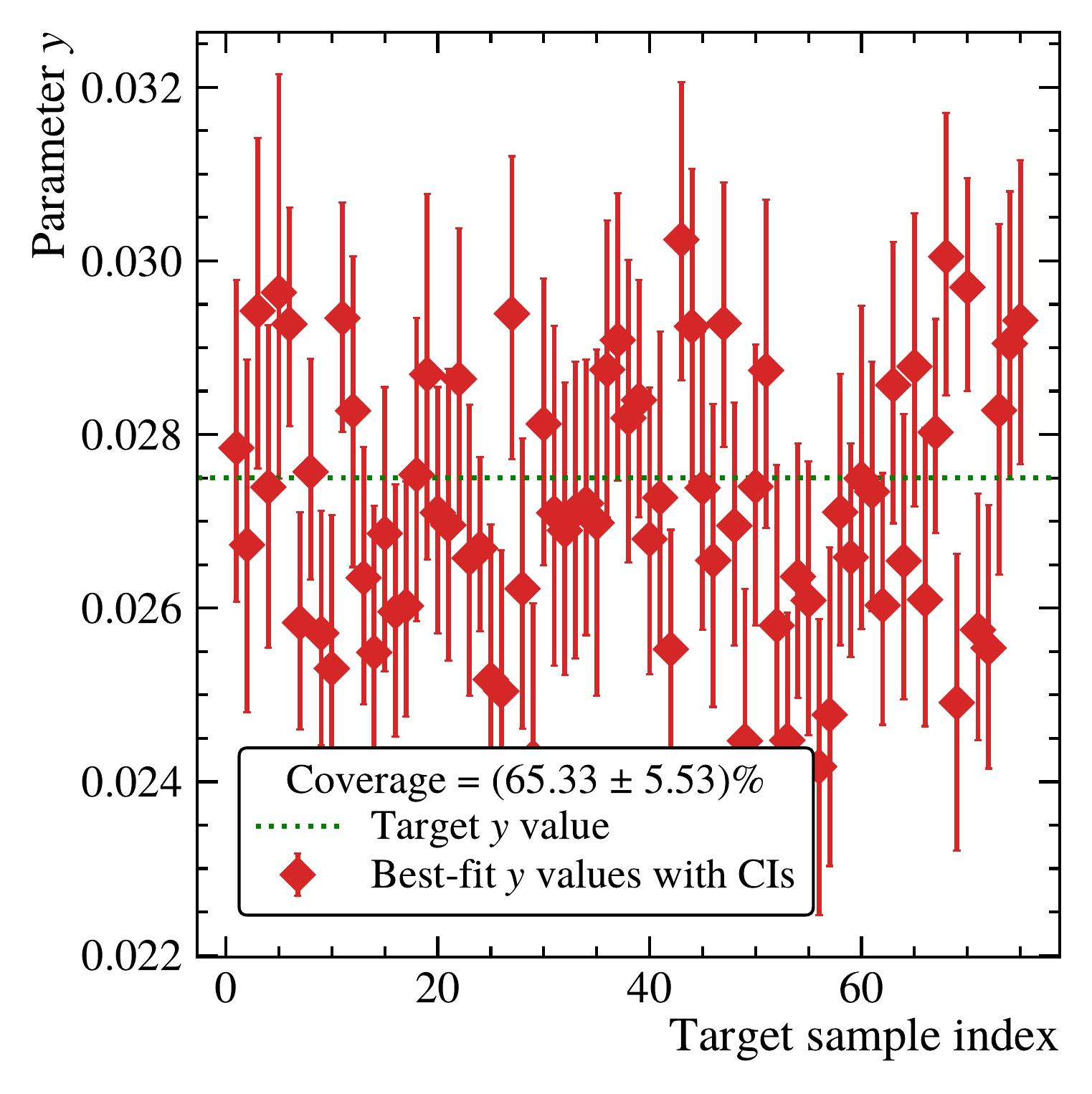}
    \caption{
        The coverage when repeating the confidence-interval extraction shown in \cref{fig:example_quantiles} on \nCoverage independently generated target samples of artificial data, each time using the same source sample but an independent set of \nConfidence pseudo-experiments.
        The panels show parameters $\xi$ (top left), $\rho$ (top right), $x$ (bottom left), and $y$ (bottom right).
        The central value and confidence interval from each fit are shown as a point and \uncertainty bars, respectively.
        The dotted green lines show the values of the parameters used to generate the target samples.
        The profiled coverage values, together with the \uncertainty from only using \nCoverage target artificial data samples, are shown in the legend for each parameter.
    }
    \label{fig:example_coverage}
\end{figure}

\begin{figure}[tp]
    \centering
    \includegraphics[width=0.9\linewidth]{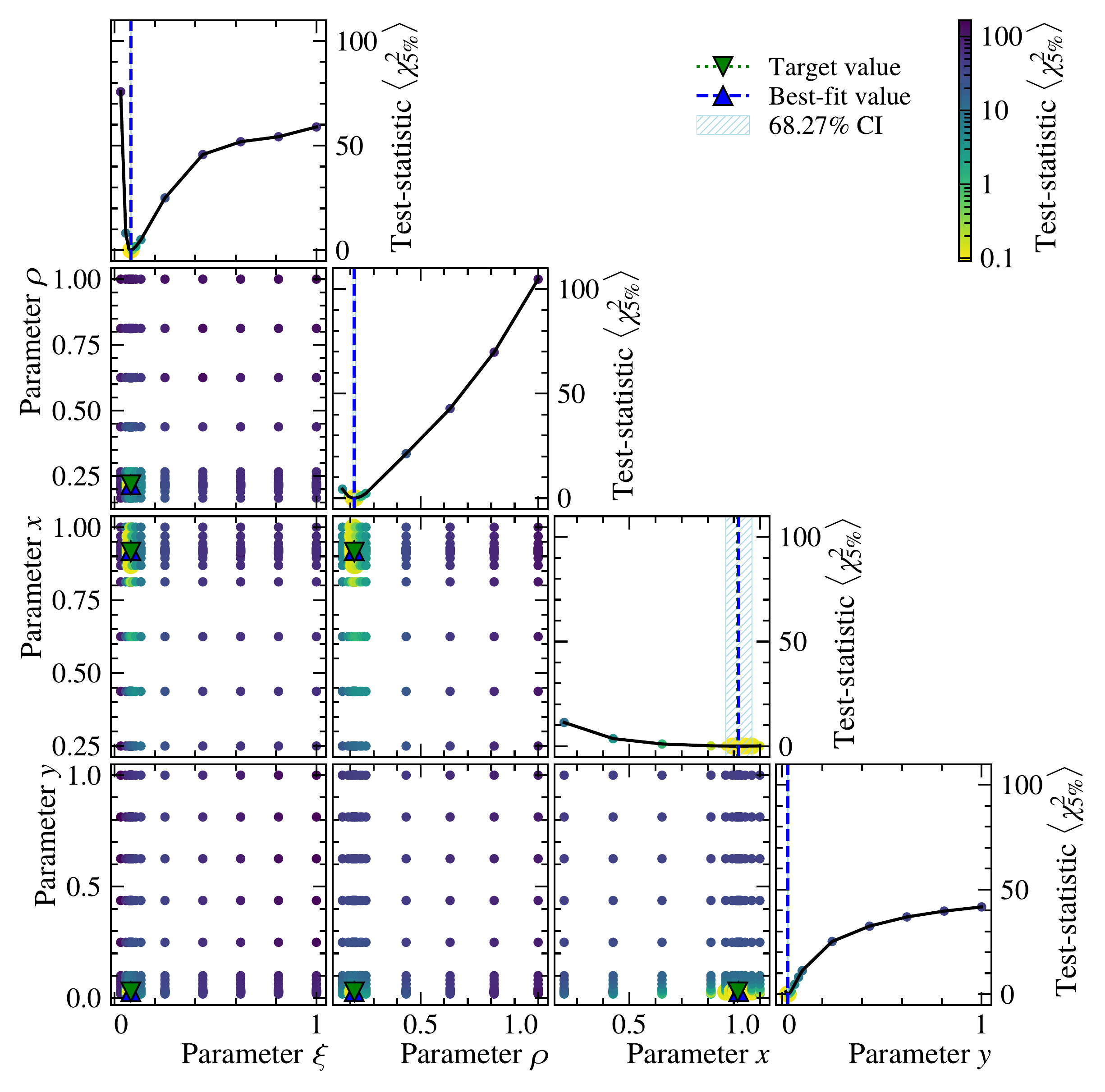}
    \caption{
        Same as \cref{fig:example_map} in the main text,
        but now showing a wider range of parameter values.
    }
    \label{fig:example_map_wide}
\end{figure}

\begin{figure}[tp]
    \centering
    \includegraphics[width=0.45\linewidth]{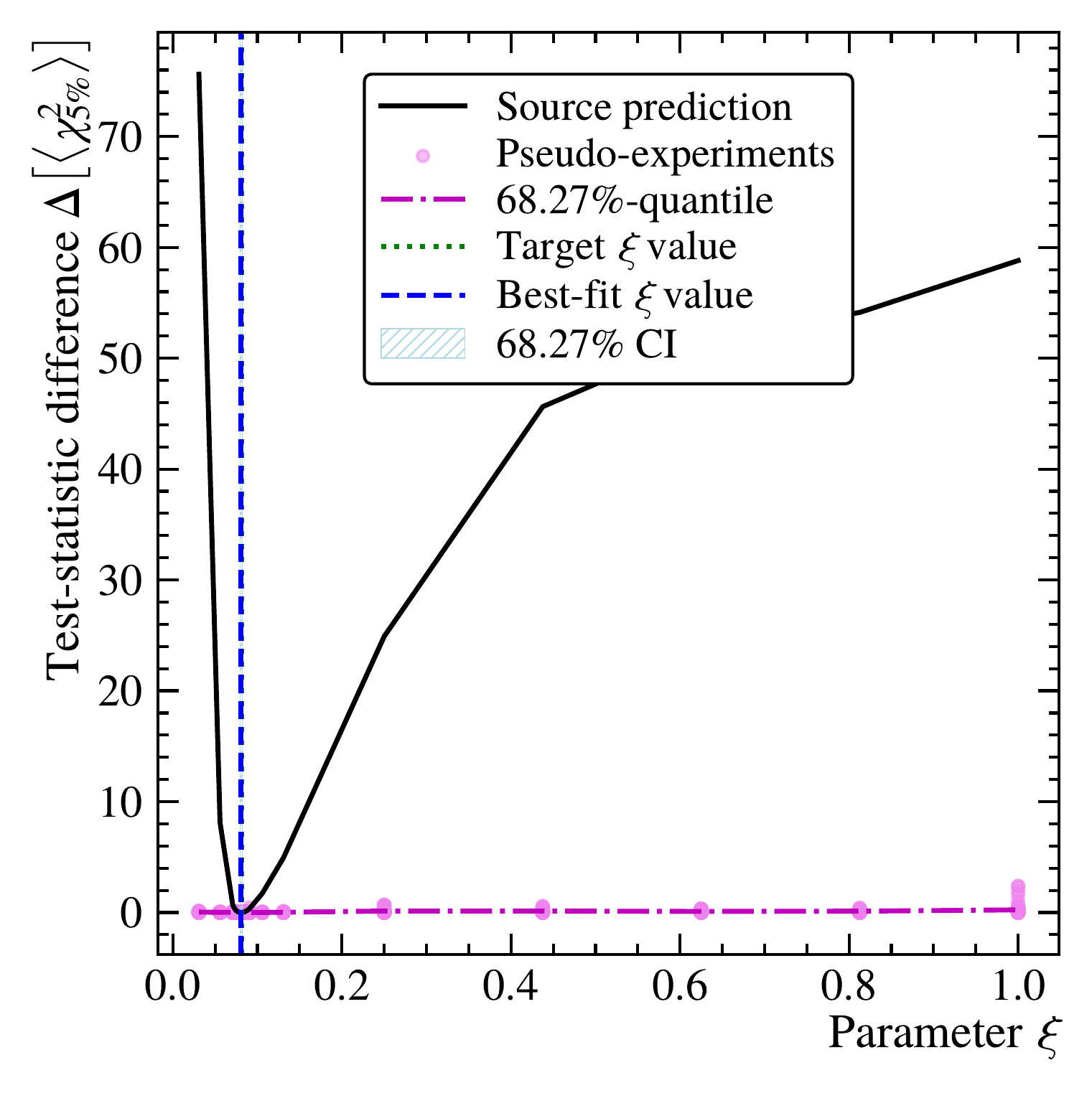}
    \includegraphics[width=0.45\linewidth]{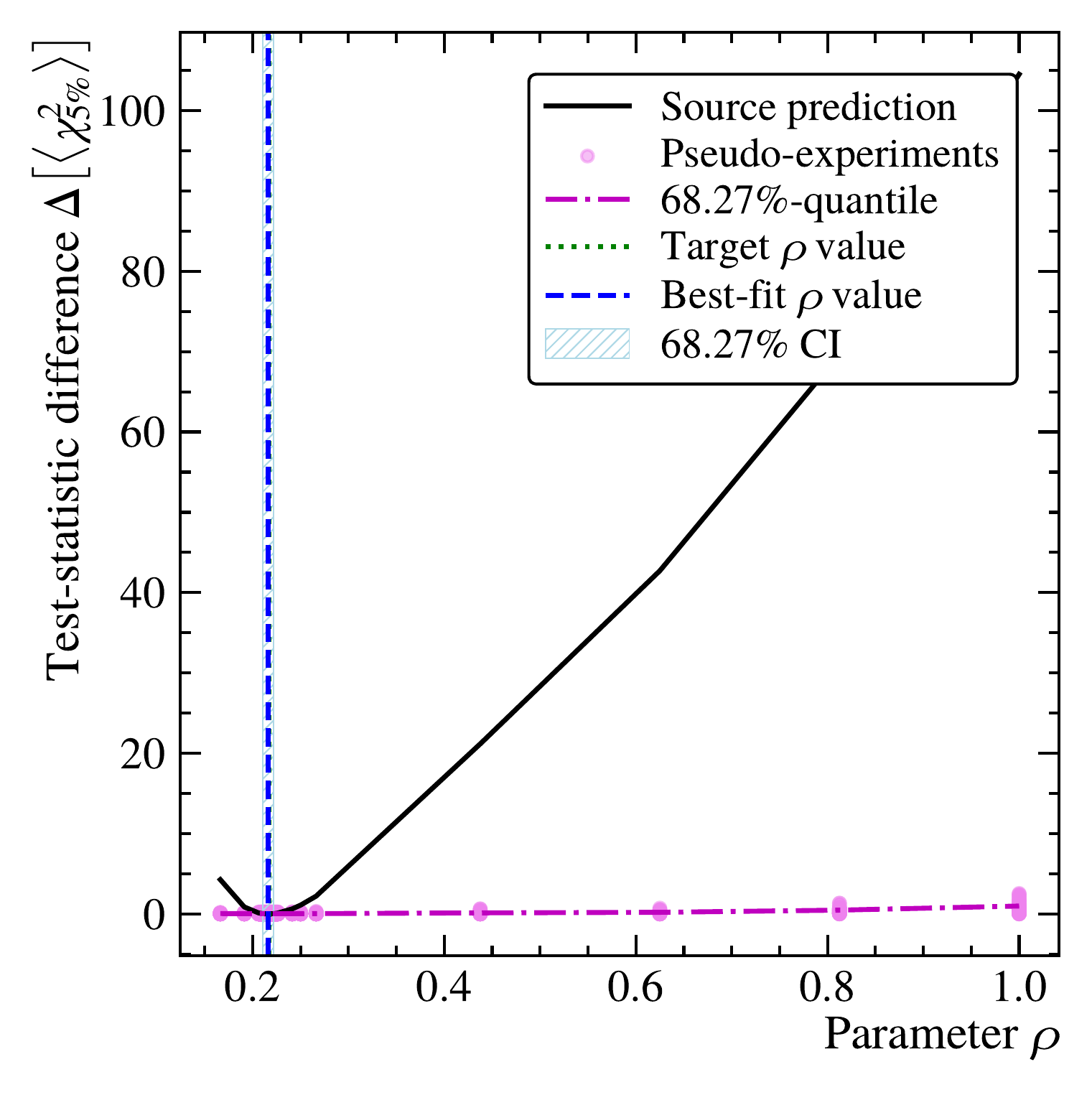}
    \includegraphics[width=0.45\linewidth]{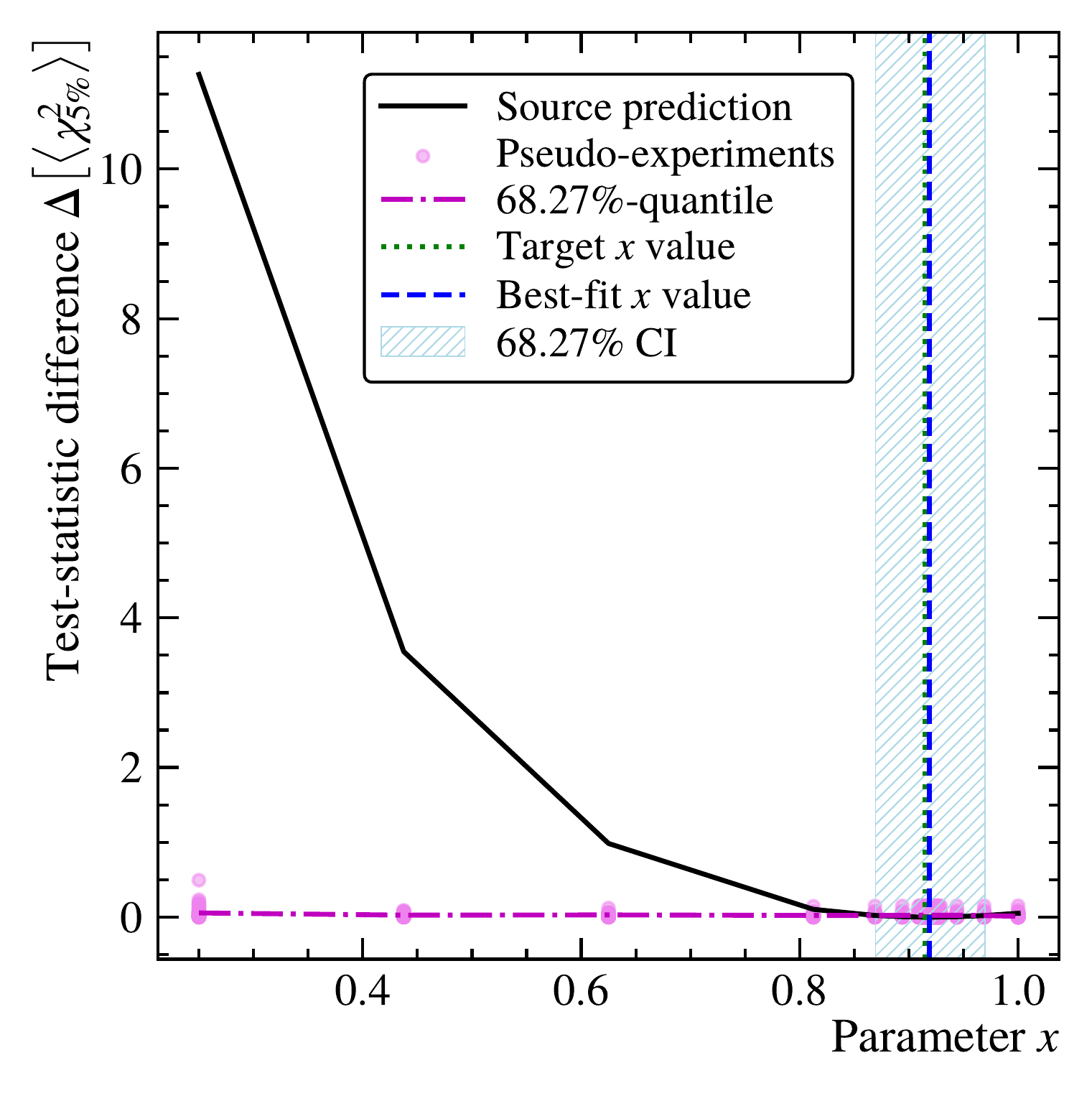}
    \includegraphics[width=0.45\linewidth]{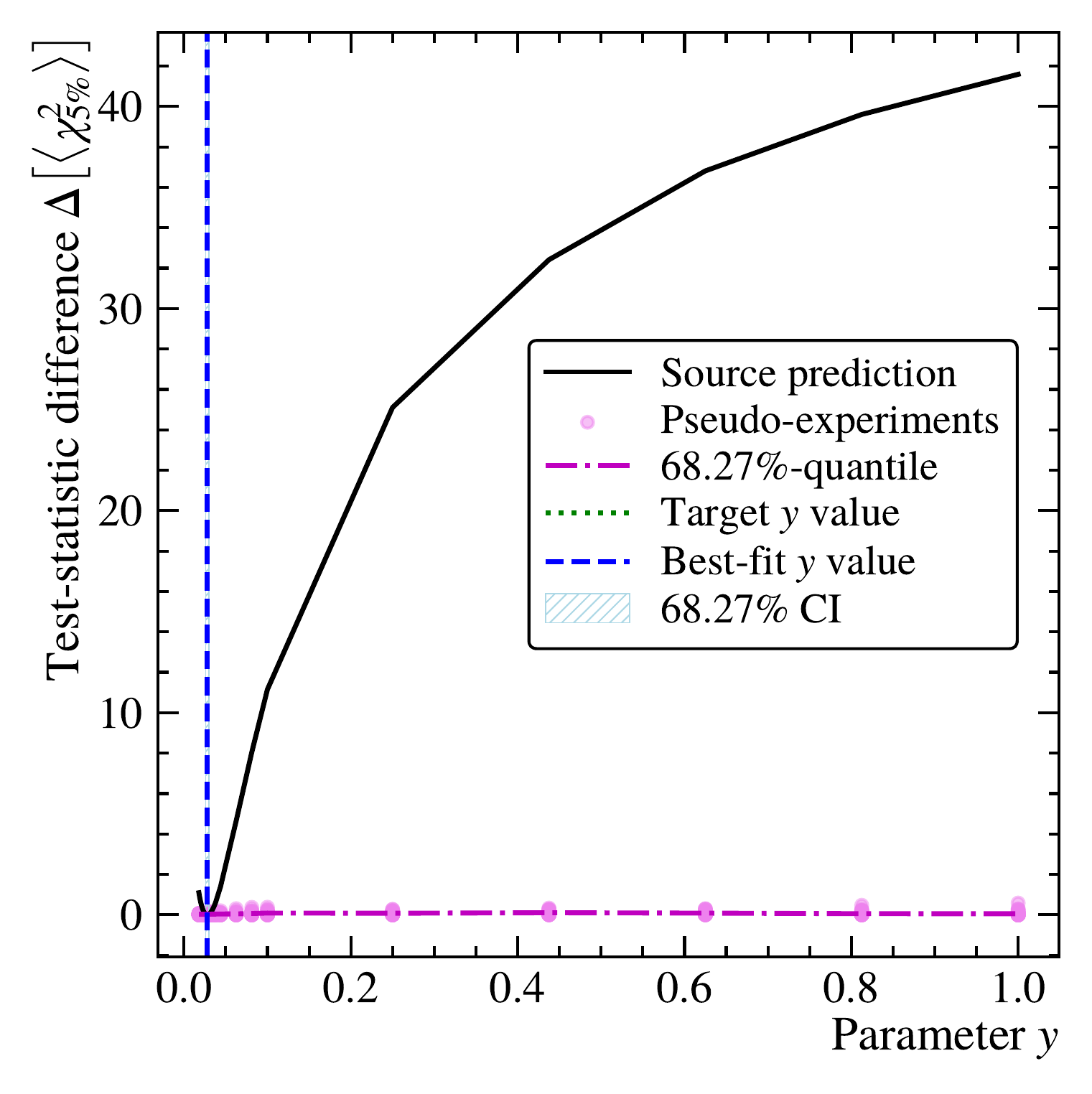}
    \caption{
        As \cref{fig:example_quantiles},
        but now showing a wider range of parameter values.
    }
    \label{fig:example_quantiles_wide}
\end{figure}

\begin{figure}[tp]
    \centering
    \includegraphics[width=0.45\linewidth]{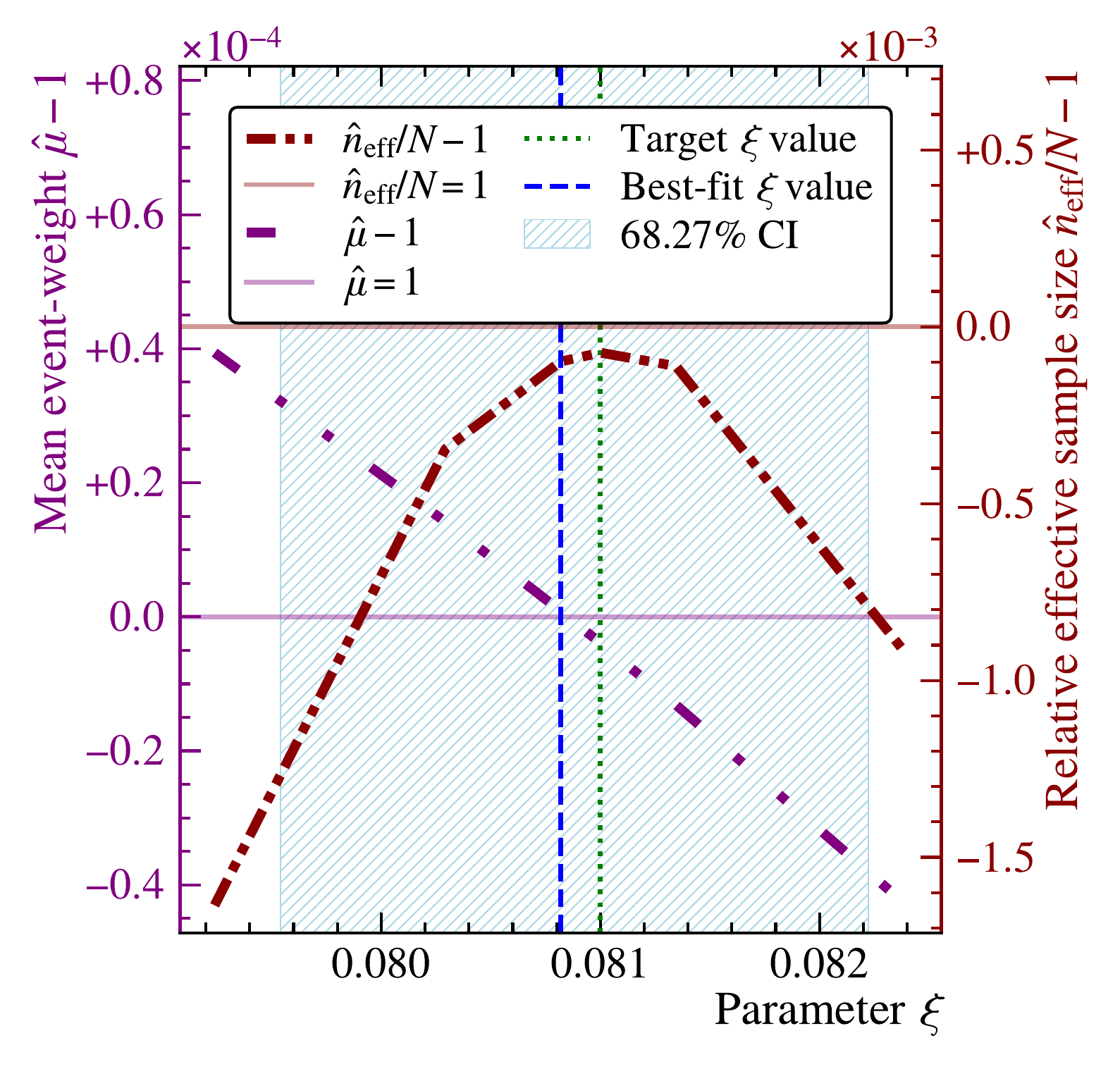}
    \includegraphics[width=0.45\linewidth]{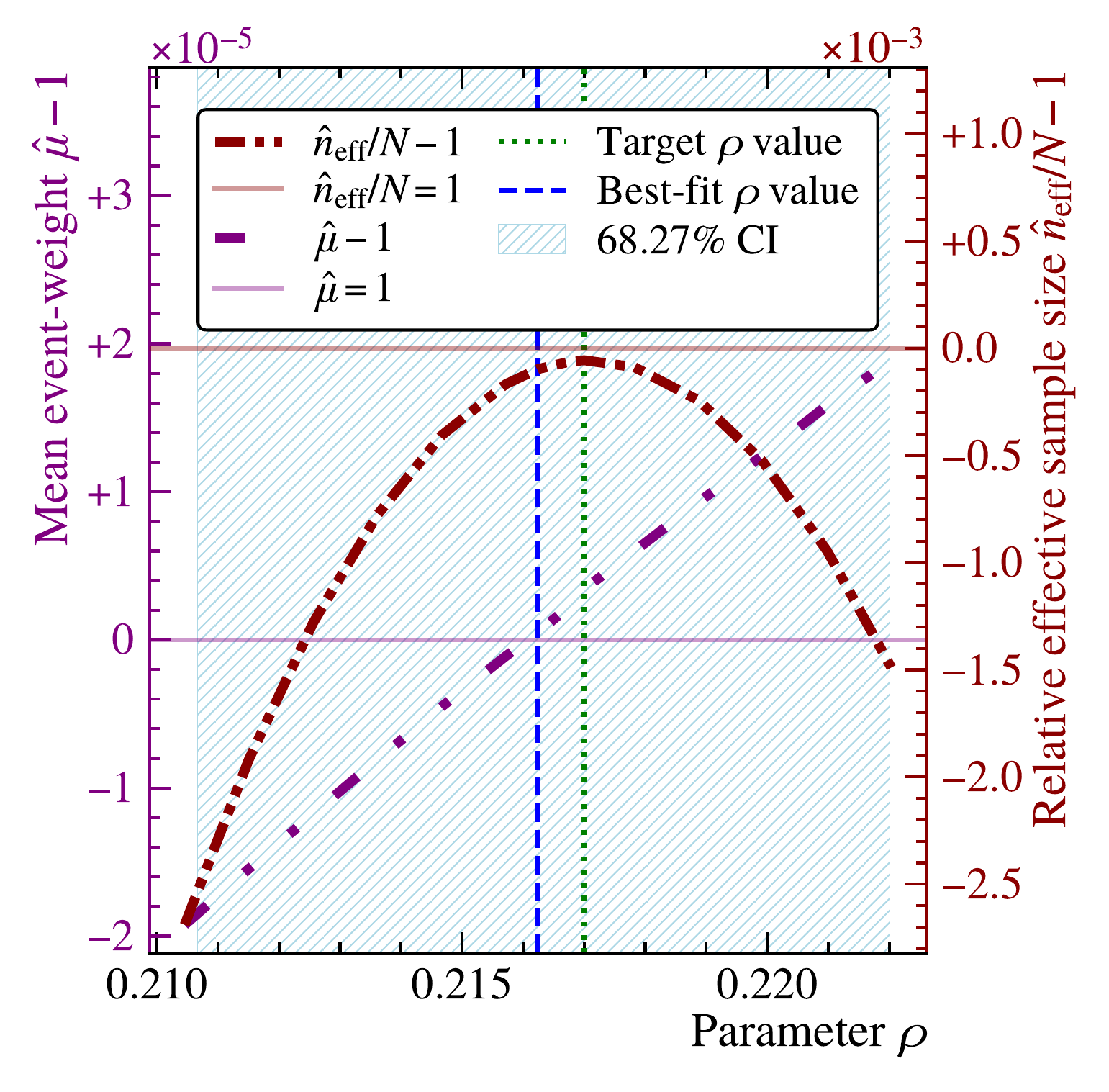}
    \includegraphics[width=0.45\linewidth]{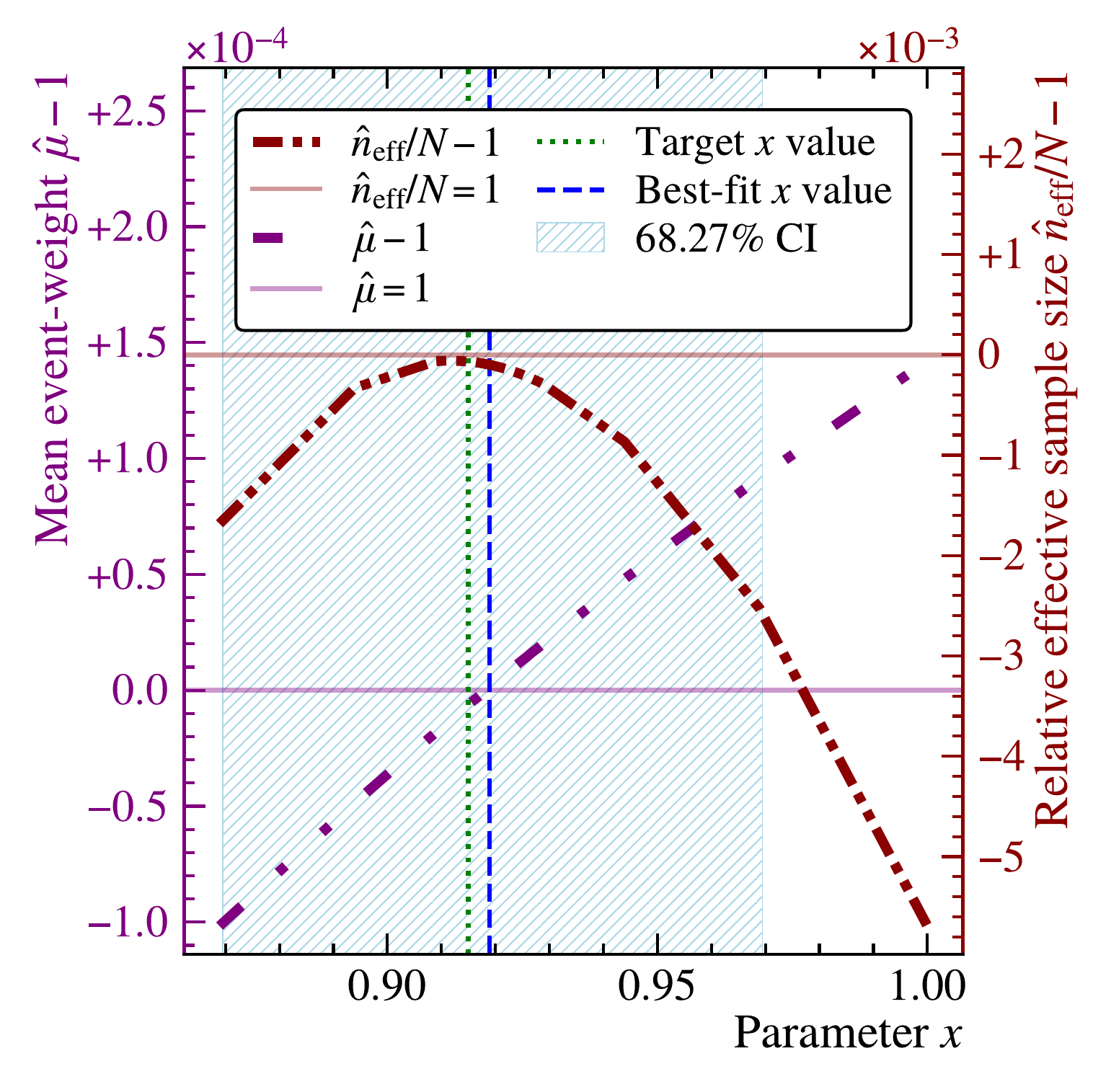}
    \includegraphics[width=0.45\linewidth]{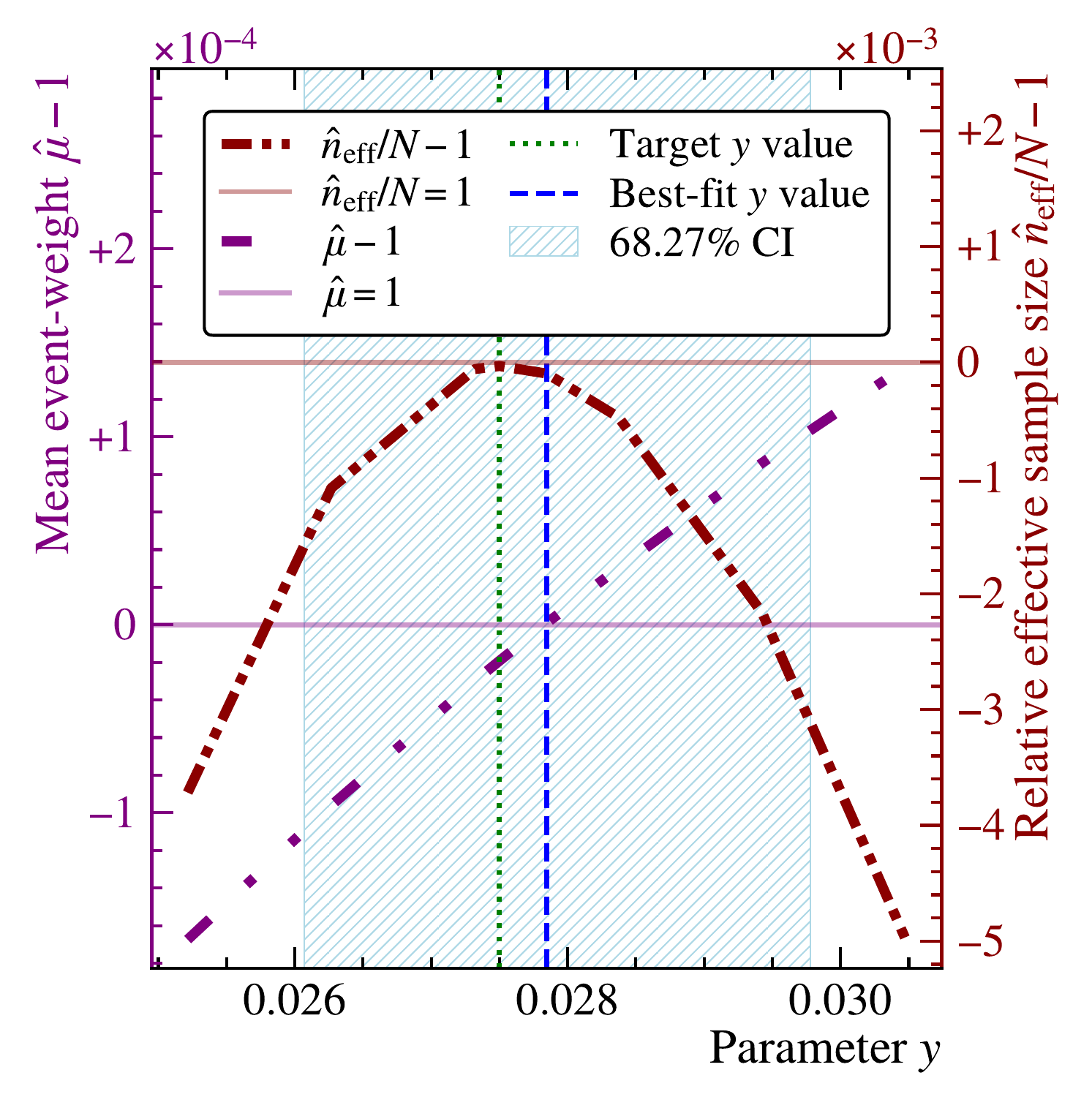}
    \caption{
        Test of reweighting support for the source sample corresponding to the map shown in \cref{fig:example_map}.
        The panels show parameters $\xi$ (top left), $\rho$ (top right), $x$ (bottom left), and $y$ (bottom right).
        The difference of the mean weight $\meanw$ from its ideal value 1 is shown using the sparse dash-dotted purple lines with reference to the left axes, with $\meanw=1$ shown as solid horizontal purple lines. The difference of the ratio $\neff/N$ of the effective number of events to the number of generated events from its ideal value 1 is shown using the dense dash-dotted red lines with reference to the right axes; $\neff/N=1$ is shown as solid horizontal red lines.
        The other elements are identical to those in \cref{fig:example_map}.
    }
    \label{fig:example_reweighting}
\end{figure}

\begin{figure}[tp]
    \centering
    \includegraphics[width=0.45\linewidth]{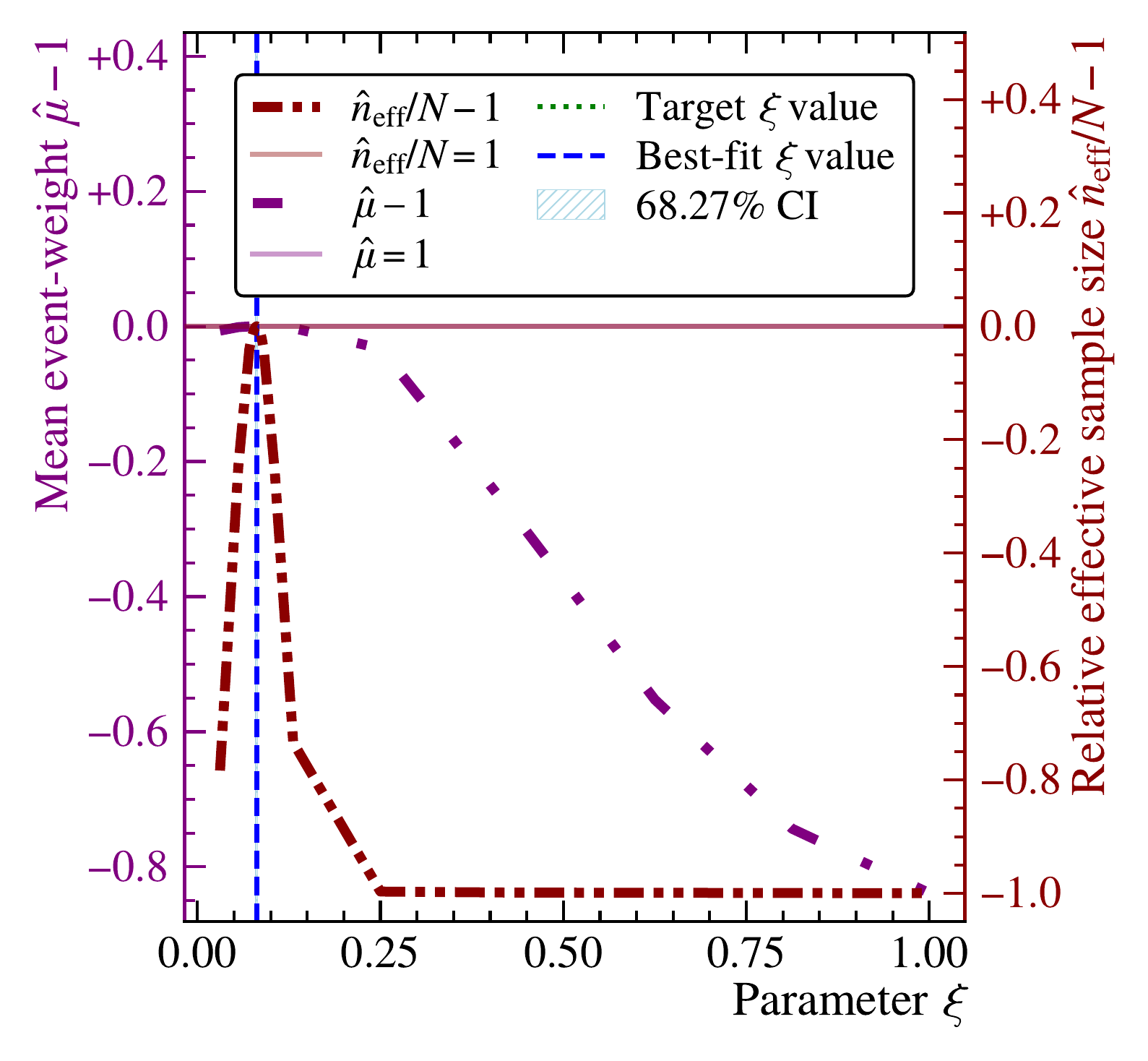}
    \includegraphics[width=0.45\linewidth]{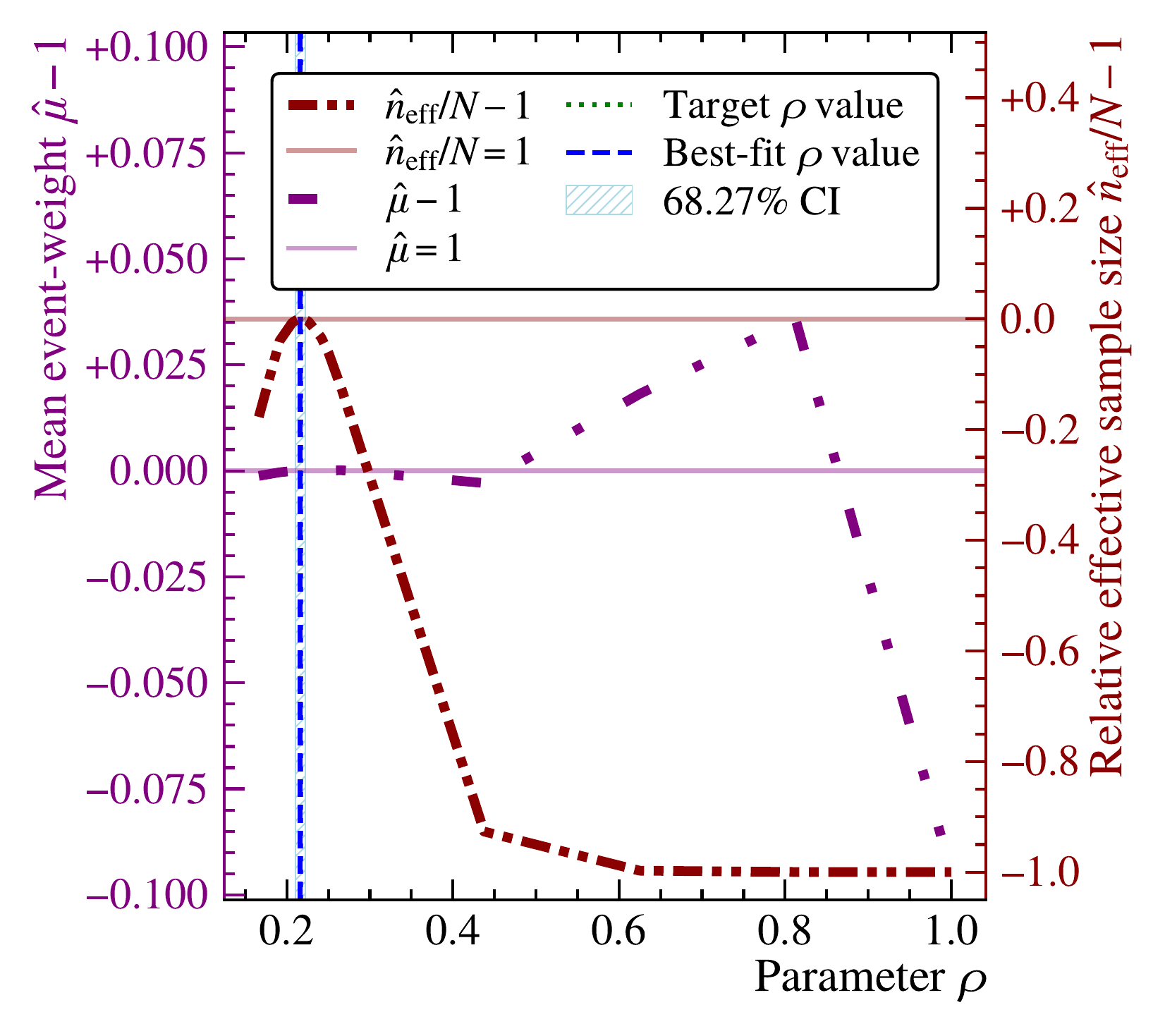}
    \includegraphics[width=0.45\linewidth]{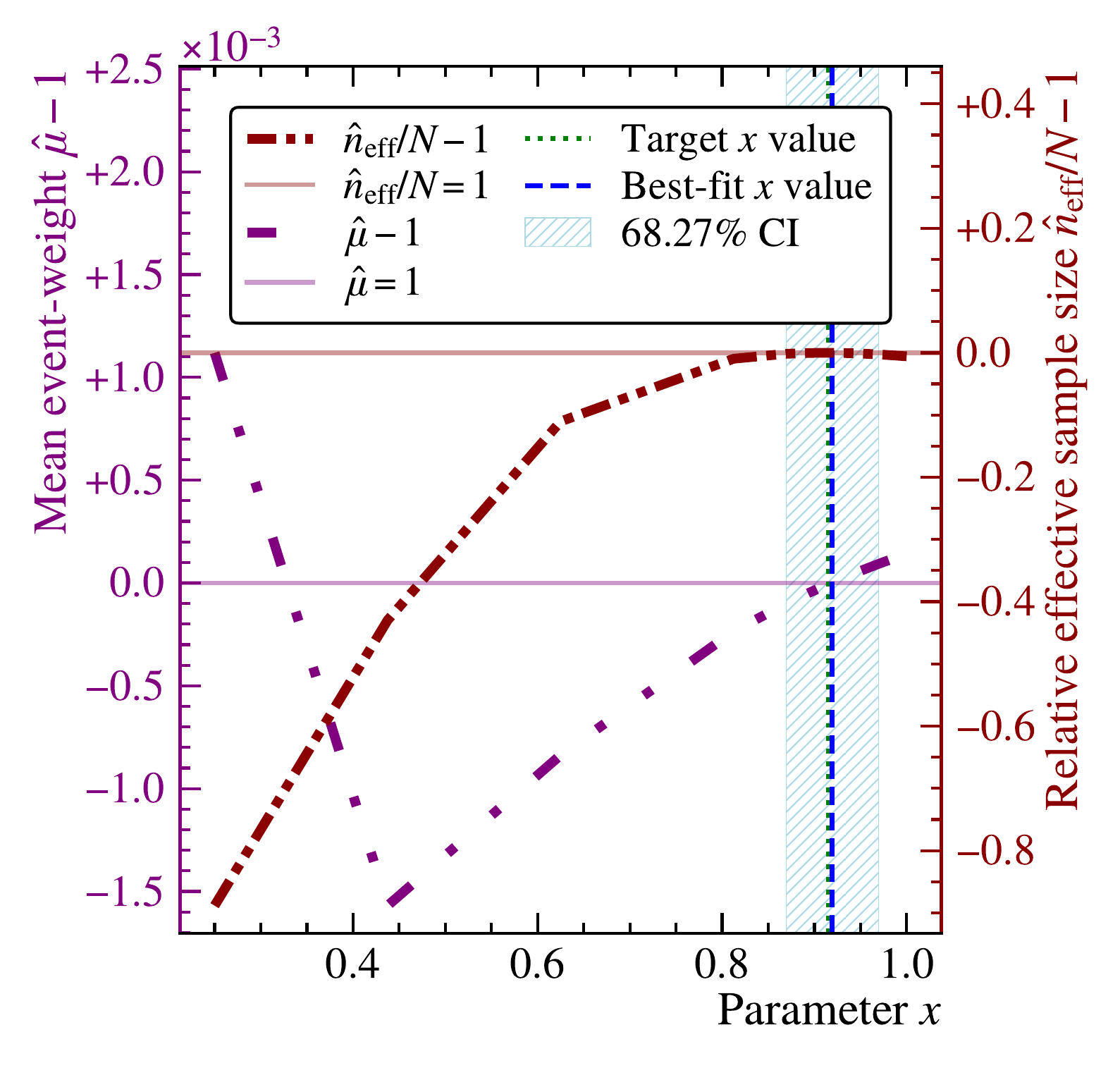}
    \includegraphics[width=0.45\linewidth]{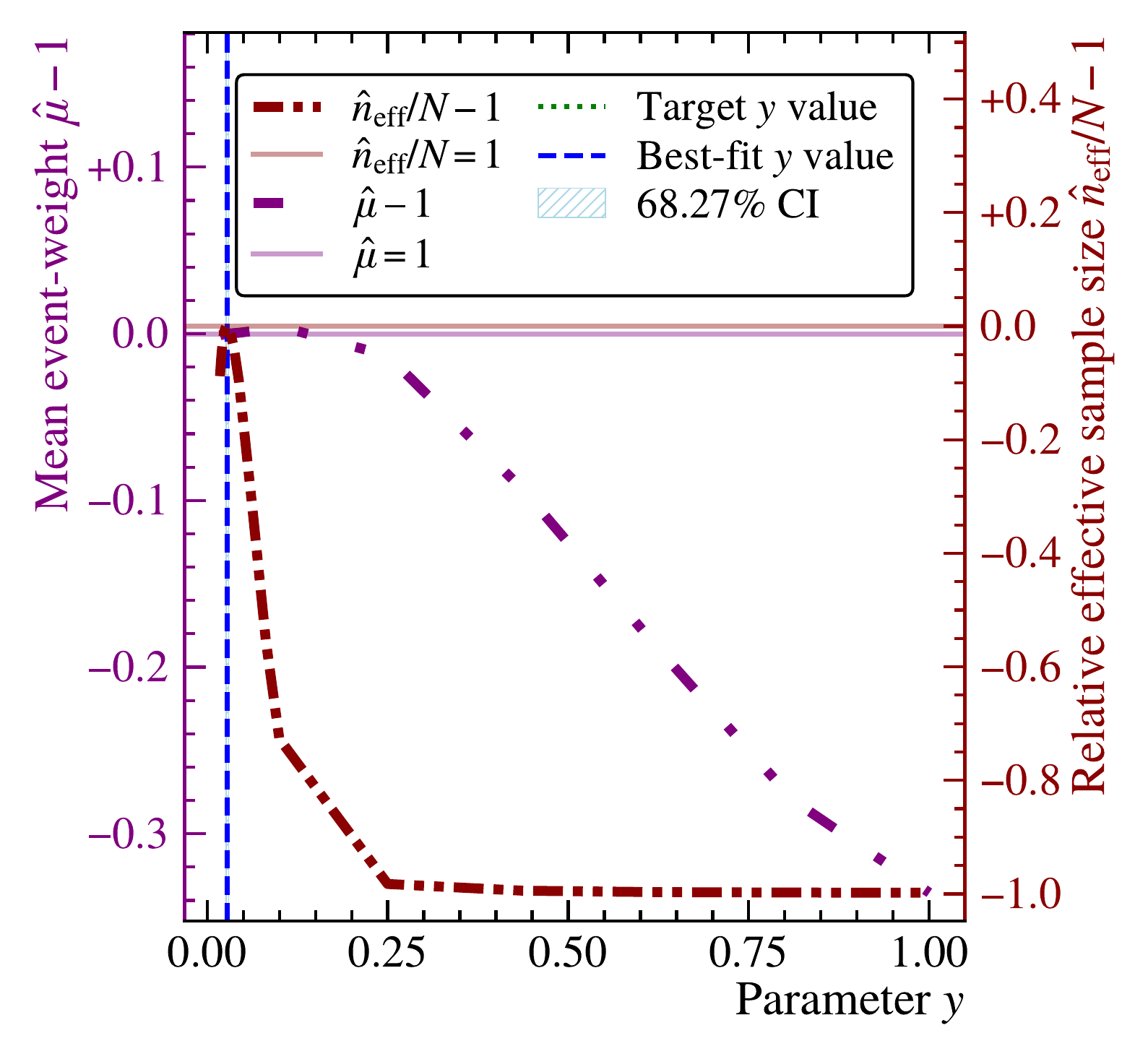}
    \caption{
        As \cref{fig:example_reweighting},
        but now showing a wider range of parameter values.
    }
    \label{fig:example_reweighting_wide}
\end{figure}

\begin{figure}[tp]
    \centering
    \includegraphics[width=0.45\linewidth]{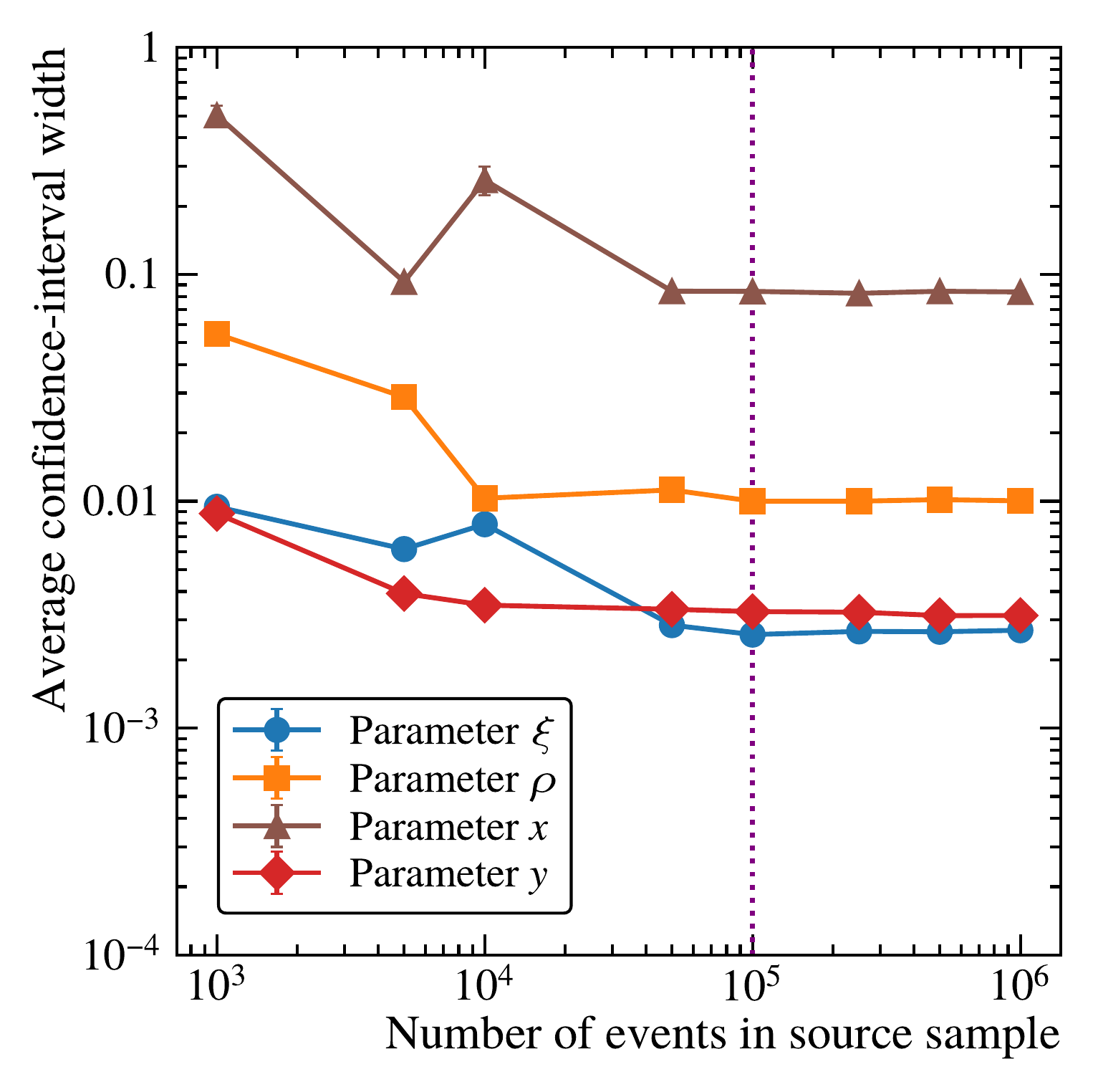}
    \includegraphics[width=0.45\linewidth]{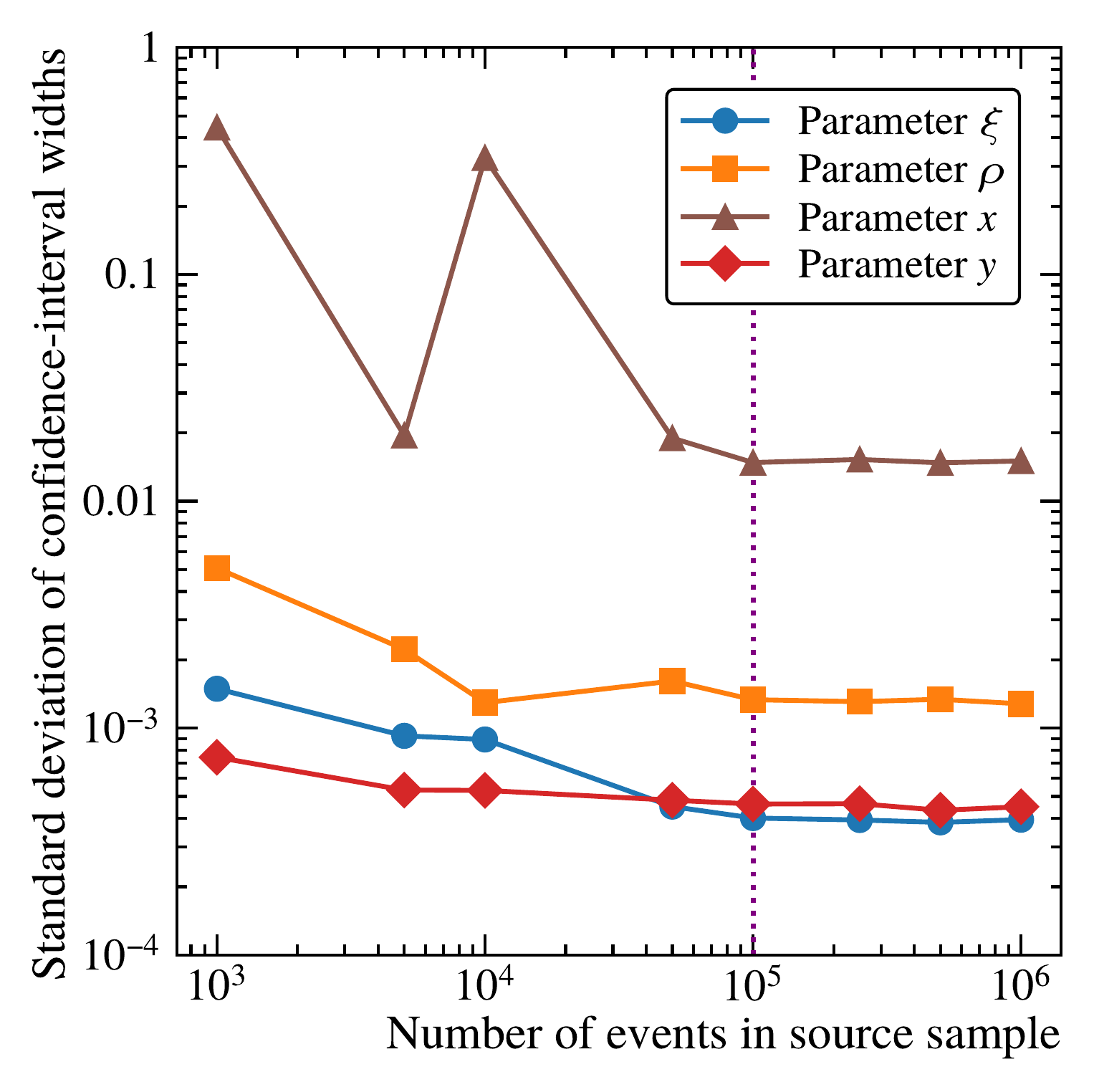}
    \includegraphics[width=0.45\linewidth]{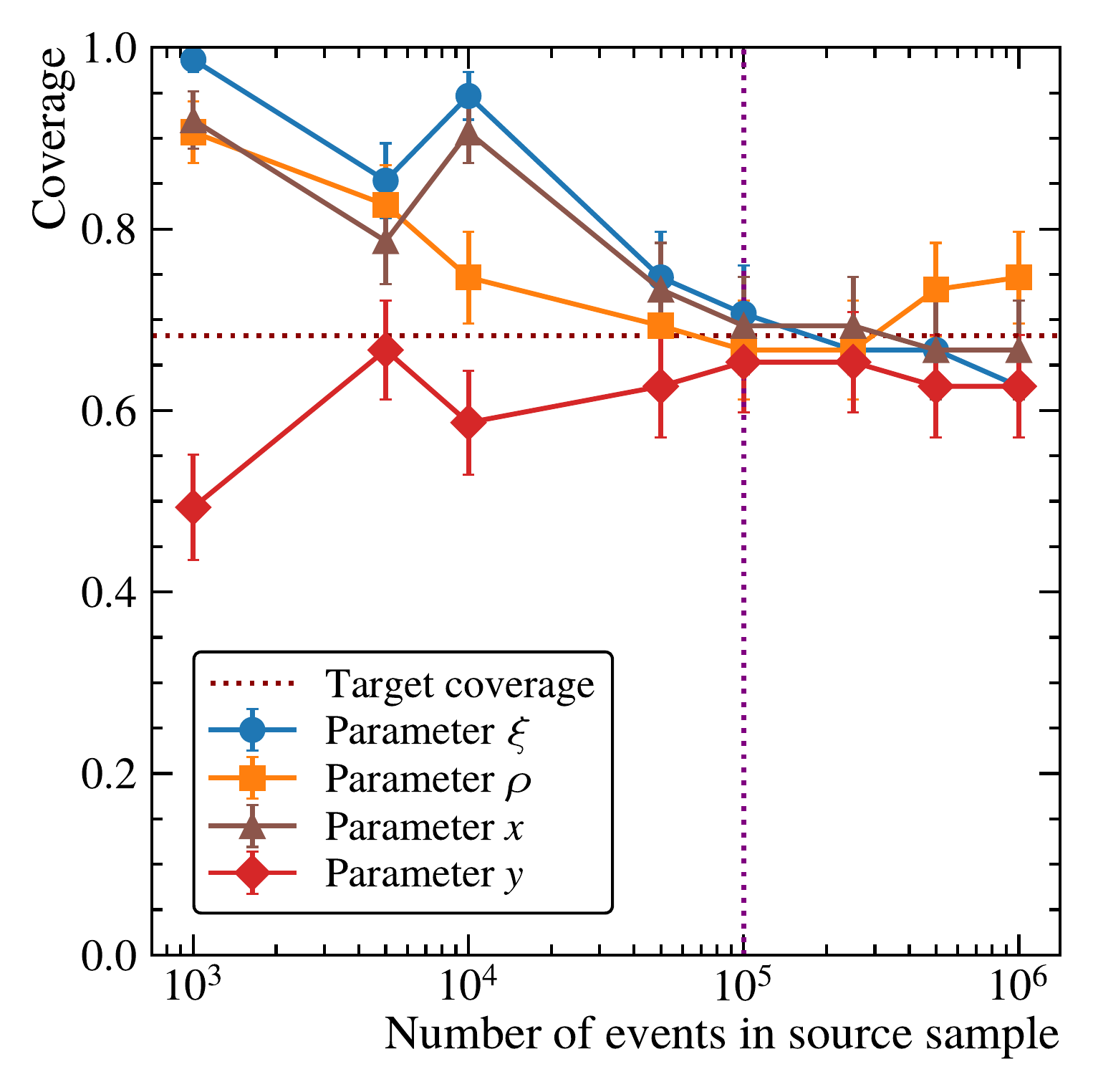}
    \caption{
        The mean (top left) and standard deviation (top right) of the confidence interval width, as well as the coverage (bottom) for each parameter across applications of \themethod to the same \nCoverage independent target samples as in \cref{fig:example_coverage}, shown as a function of source sample size.
        Parameters $\xi$, $\rho$, $x$, and $y$ are shown as blue circles, orange squares, brown triangles, and red diamonds, respectively.
        Between points on a given curve, the same artificial data samples and pseudo-experiments are used, and each larger sample of source events contains the same events from the smaller source sample.
        Points are not, therefore, completely statistically independent from one another.
        The horizontal dotted red line in the bottom panel shows the target coverage of \tbeta, and the vertical dotted purple lines show the number of events in the source sample used in \cref{fig:example_quantiles,fig:example_reweighting,fig:example_coverage}.
    }
    \label{fig:example_source_averages}
\end{figure}

\begin{figure}[tp]
    \centering
    \includegraphics[width=0.45\linewidth]{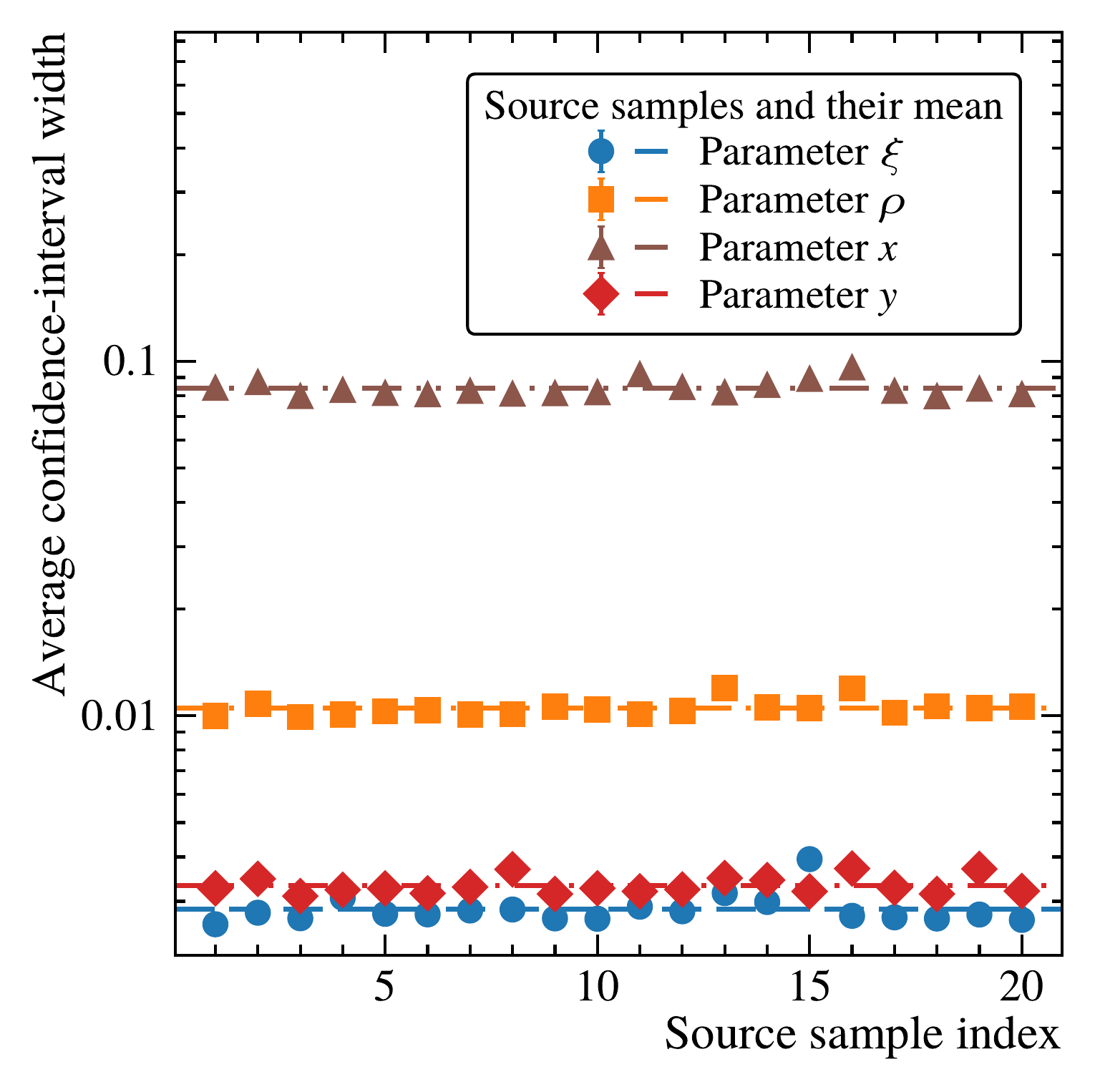}
    \includegraphics[width=0.45\linewidth]{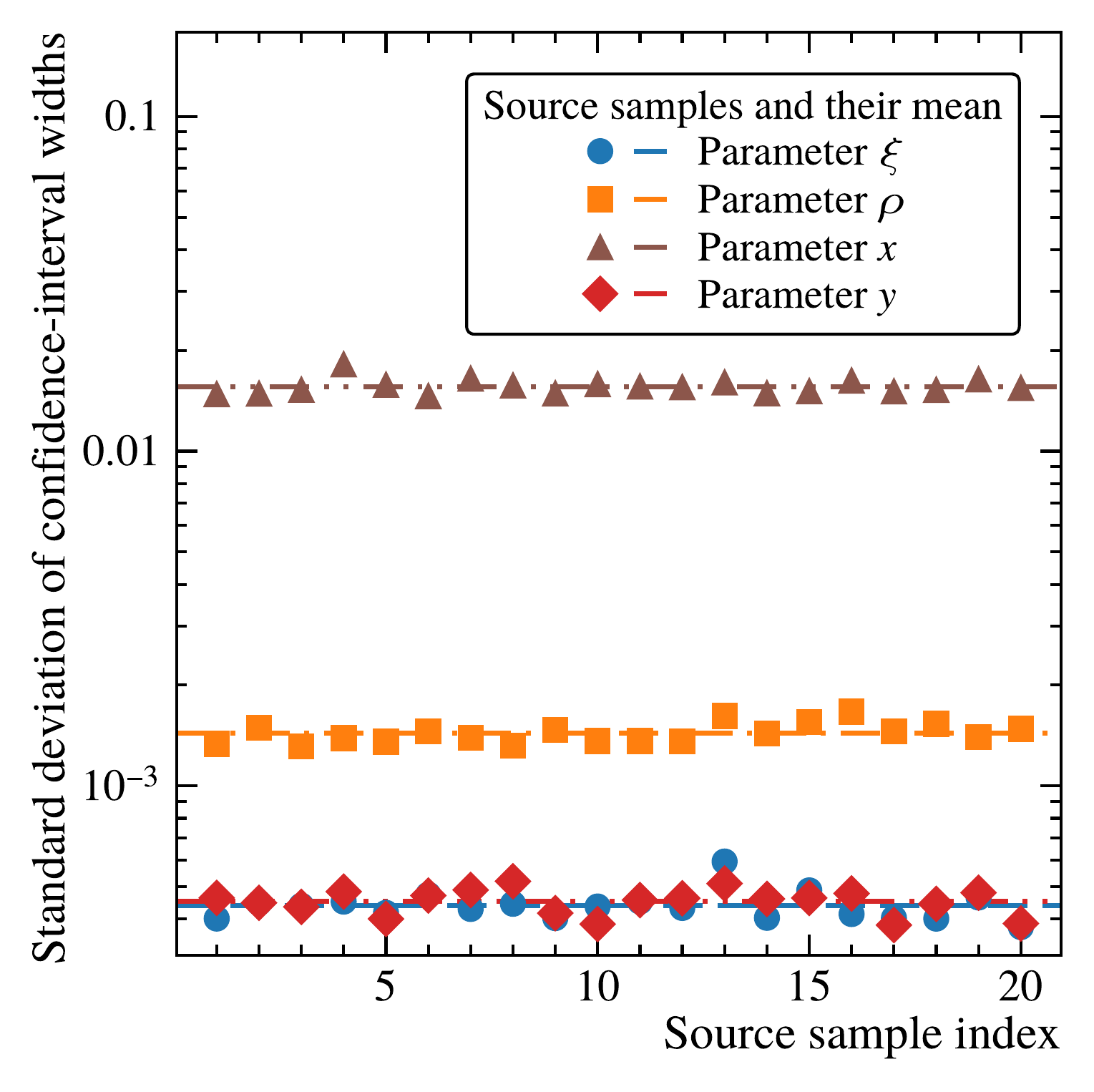}
    \includegraphics[width=0.45\linewidth]{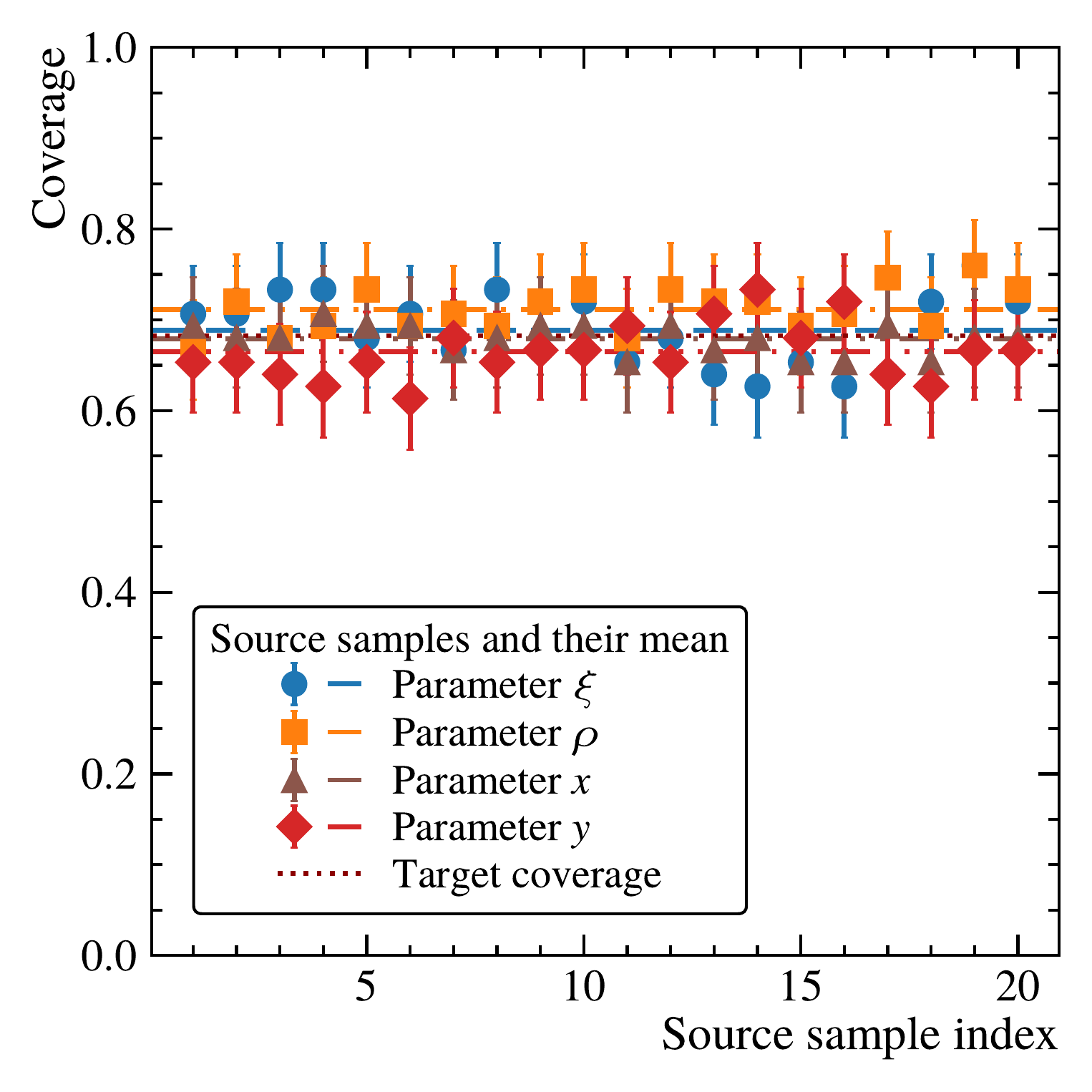}
    \caption{
        The mean (top left) and standard deviation (top right) of the confidence interval width, as well as the coverage (bottom) for each parameter across applications of \themethod to the same \nCoverage independent target samples as in \cref{fig:example_coverage}, shown with their means (horizontal dash-dotted lines), fitting \nReplica independent source samples of \nSevtsExample events each to an identical \nCoverage target samples and using an identical \nConfidence pseudo-experiments, such that the only statistical variation between the points comes from the set of source events.
        Parameters $\xi$, $\rho$, $x$, and $y$ are shown as blue circles, orange squares, brown triangles, and red diamonds, respectively.
        The first (leftmost) source sample is that used in \cref{fig:example_quantiles,fig:example_reweighting,fig:example_coverage}.
        The horizontal dotted red line in the bottom panel shows the target coverage of \tbeta.
    }
    \label{fig:example_replicas}
\end{figure}

\begin{figure}[tp]
    \centering
    \includegraphics[width=0.45\linewidth]{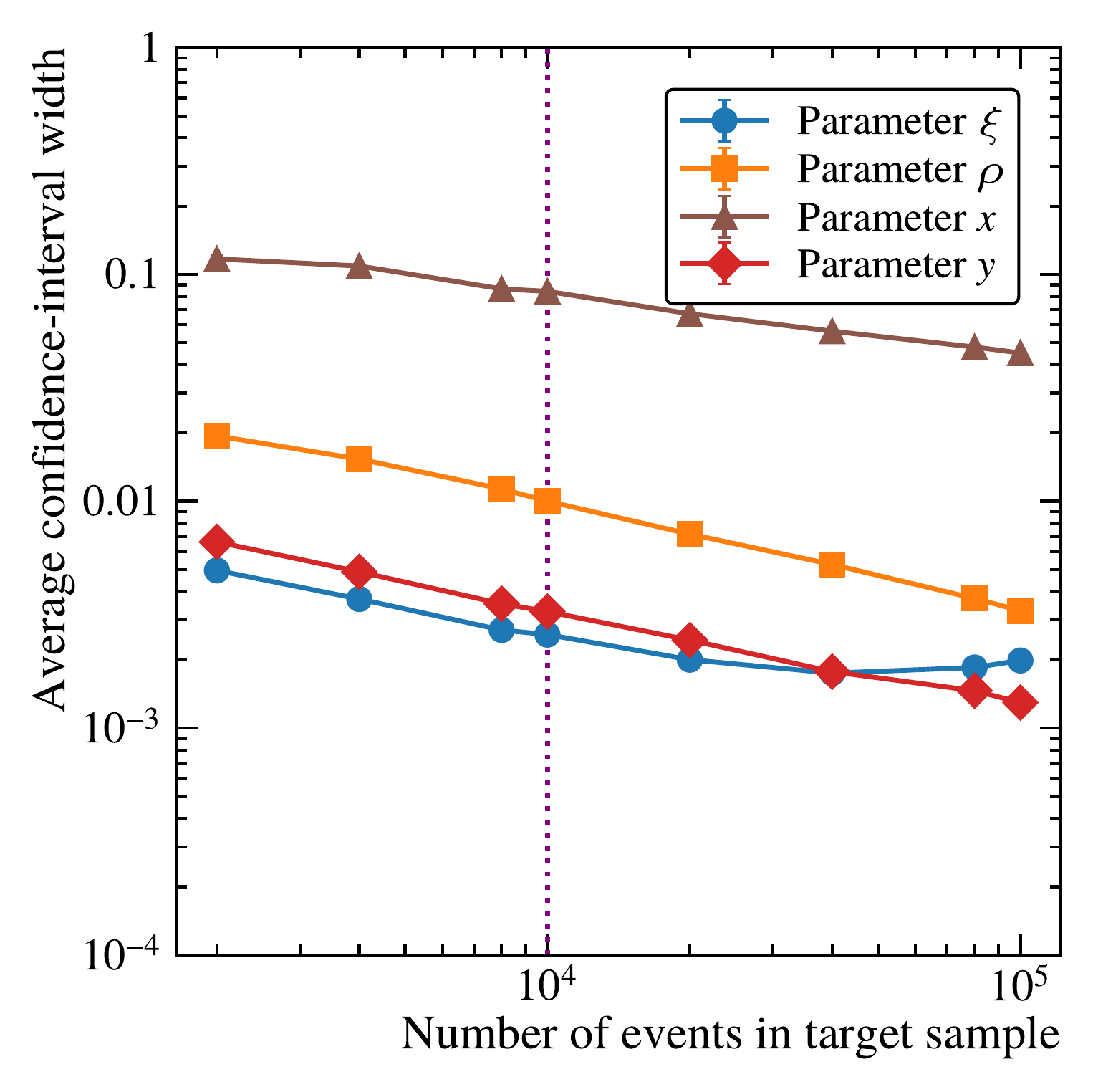}
    \includegraphics[width=0.45\linewidth]{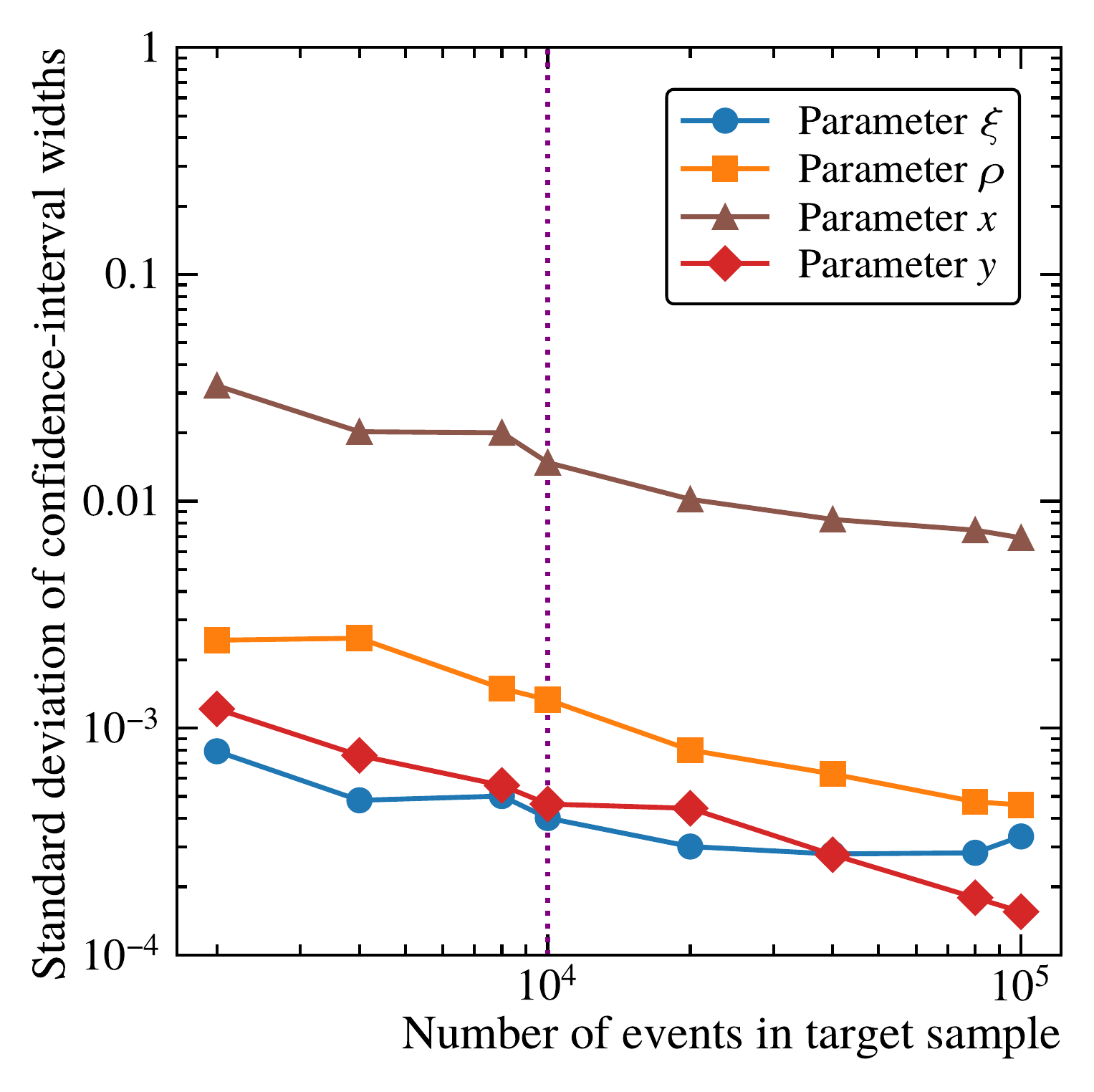}
    \includegraphics[width=0.45\linewidth]{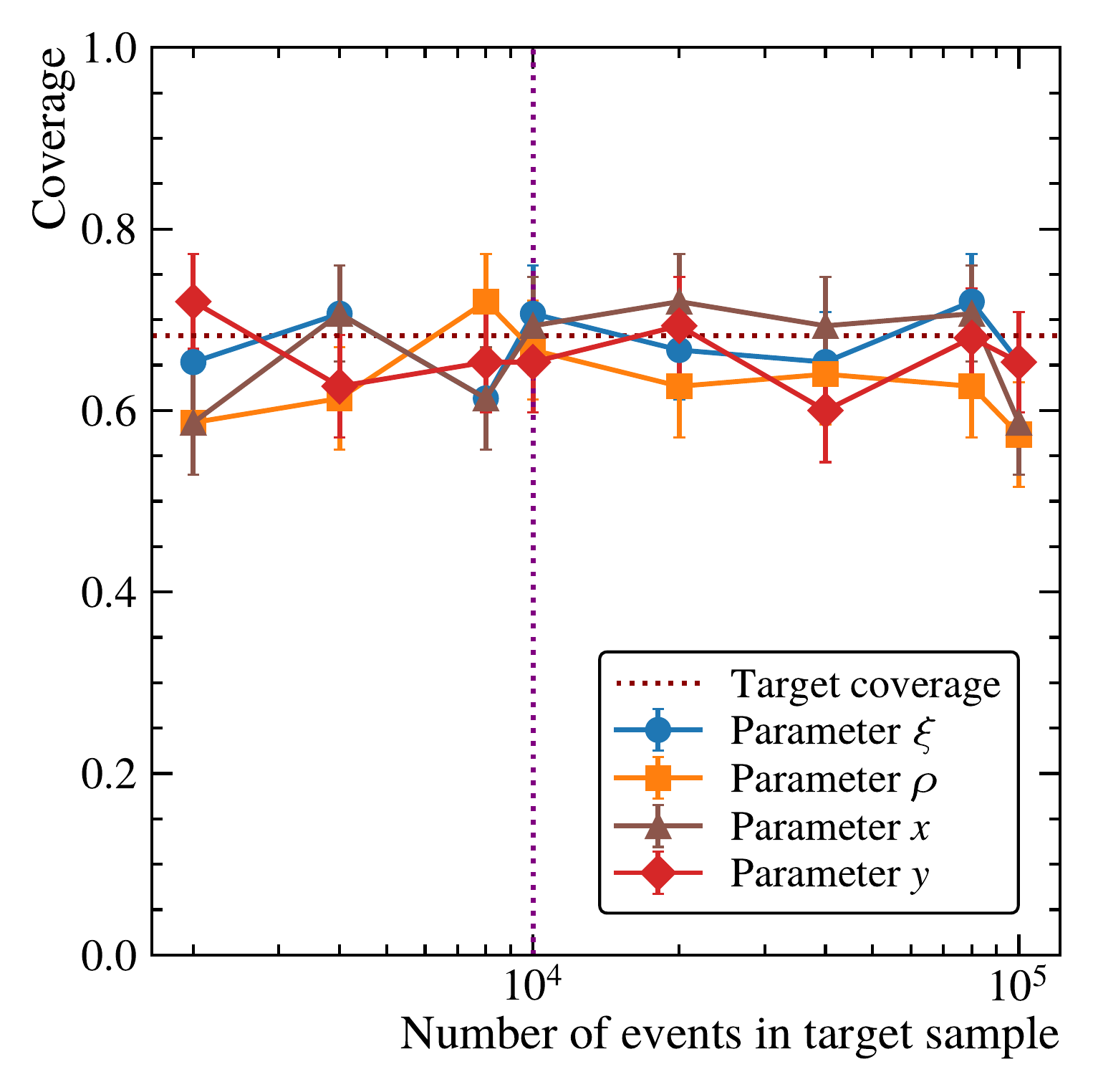}
    \caption{
        The mean (top left) and standard deviation (top right) of the confidence interval width, as well as the coverage (bottom) for each parameter across applications of \themethod to \nCoverage independent target samples, shown as a function of target sample size.
        Parameters $\xi$, $\rho$, $x$, and $y$ are shown as blue circles, orange squares, brown triangles, and red diamonds, respectively.
        Between points on a given curve, the same source sample is used, while each artificial data sample, and each set of \nConfidence pseudo-experiments used to extract its confidence interval, is generated independently, in contrast to the source samples in \cref{fig:example_source_averages}.
        Points are not, therefore, completely statistically independent from one another.
        The horizontal dotted red line in the bottom panel shows the target coverage of \tbeta, and the vertical dotted purple lines show the number of events in the target sample used in \cref{fig:example_quantiles,fig:example_reweighting,fig:example_coverage}.
    }
    \label{fig:example_target_averages}
\end{figure}

In this section we show additional results from \cref{sec:fourexample}, in which all four hadronization-flavor parameters $\xi,\rho,x,y$ were extracted from the complete set of twenty-five observables in \cref{tab:monash_data} using the test-statistic \avgchisq defined in \cref{eq:avgchisq}. The predicted values of the observables for the best-fit parameter values, together with the target values, were shown in \cref{fig:example_fit} in the main text. The corresponding profiled test-statistic maps were collected in \cref{fig:example_map}.
In this section we show, in addition,
the same map over a wider range of parameter values in \cref{fig:example_map_wide},
the confidence interval extraction in \cref{fig:example_quantiles,fig:example_quantiles_wide},
and the closure test in \cref{fig:example_coverage}.
We also show the reweighting support for the source sample in \cref{fig:example_reweighting,fig:example_reweighting_wide}, which is found to be sufficient throughout the region of interest, indicating that the results of \themethod are expected to be numerically reliable.
In addition, we show confidence interval properties as functions of source (\cref{fig:example_source_averages,fig:example_replicas}) and target (\cref{fig:example_target_averages}) samples.


\clearpage

\subsection{Additional results for the real data used in the Monash tune}
\label{app:results}

In this section we show additional results for determination of hadronization-flavor parameters from the Monash combination of real data in \cref{sec:results}.

\begin{figure}[tp]
    \centering
    \includegraphics[width=1.0\linewidth]{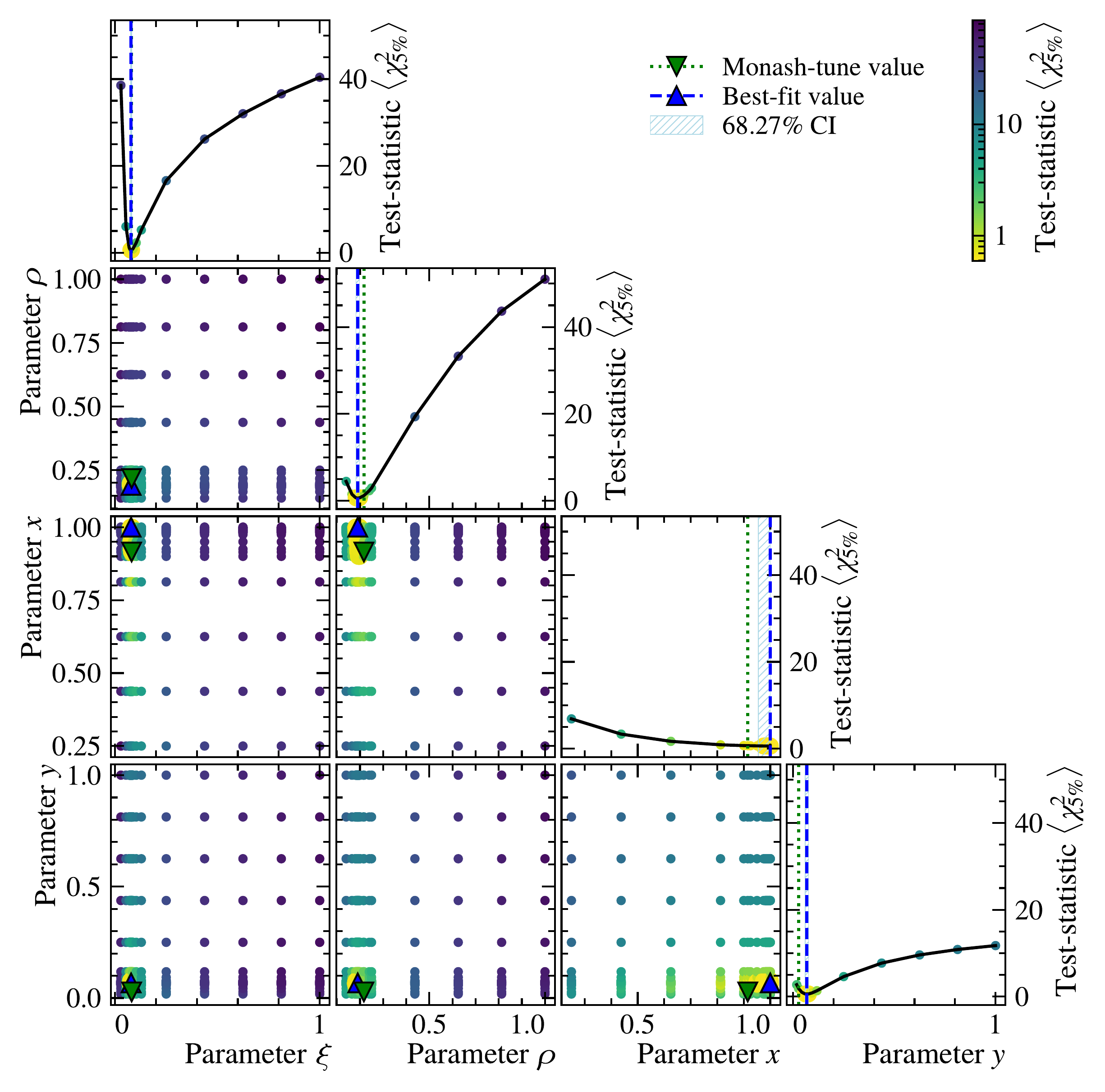}
    \caption{
        As \cref{fig:data_map_ind},
        but now showing a wider range of parameter values.
    }
    \label{fig:data_map_ind_wide}
\end{figure}

\begin{figure}[tp]
    \centering
    \includegraphics[width=1.0\linewidth]{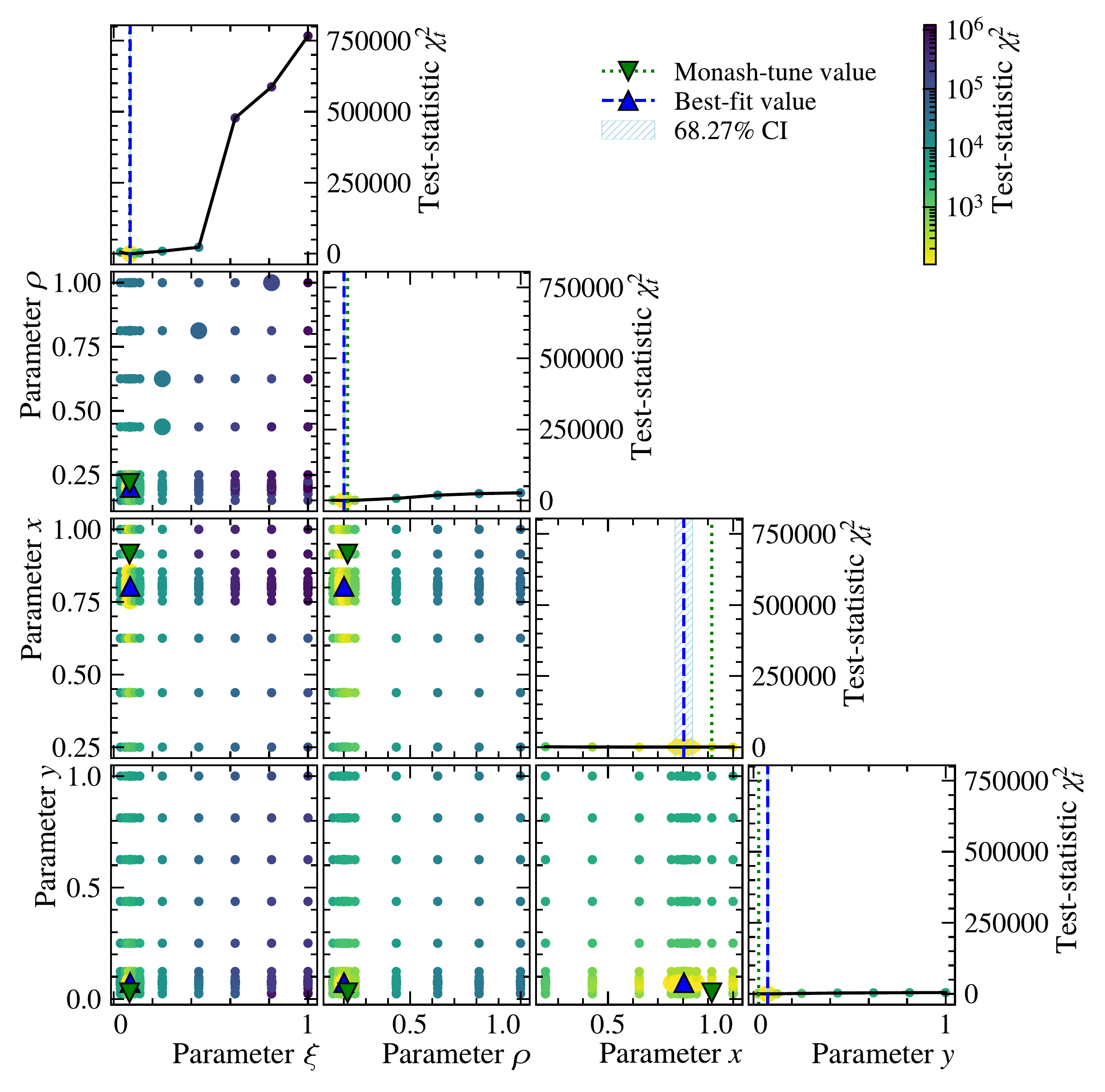}
    \caption{
        As \cref{fig:data_map_cov},
        but now showing a wider range of parameter values.
    }
    \label{fig:data_map_cov_wide}
\end{figure}

The zoomed out versions of \cref{fig:data_map_ind,fig:data_map_cov} in the main text, showing the profiled test-statistic maps of the Monash combination of real data, but over a wider range of parameter values, are given in \cref{fig:data_map_ind_wide,fig:data_map_cov_wide}.
These involved 238,589 (279,412) function evaluations
over about 16 (18) hours, parallelized across 16 cores, with the profile scan to evaluate confidence-belt inclusion over the two-dimensional parameter combinations comprising the vast majority of the time.
It therefore behooves the user interested in using \themethod to optimize the scan points considered during the confidence interval extraction; we have made almost no attempt to do this here in the interest of presenting a more comprehensive map of the parameter space.
By contrast, the reweighting of the \nConfidence pseudo-experiments to reflect (\nConfidence $\times$ 6,175 =) 308,750 ([\nConfidence $\times$ 6,272 =] 313,600) evaluation points took only about 5 (9) minutes.
The generation-based approach presented in~\cref{alg:egtune} would take more than 1,500$\times$ longer~\cite{Assi:2025gog}\footnote{
    We pre-evaluated some of the reweighting calculations in \pythia{.317} to reduce computation time, thus achieving a greater speed-up than the factor of 1,500 reported in~\cite{Assi:2025gog}. See appendix~\ref{app:numerical} for details.
} and is clearly unsuitable for this application.

\begin{figure}[tp]
    \centering
    \includegraphics[width=0.45\linewidth]{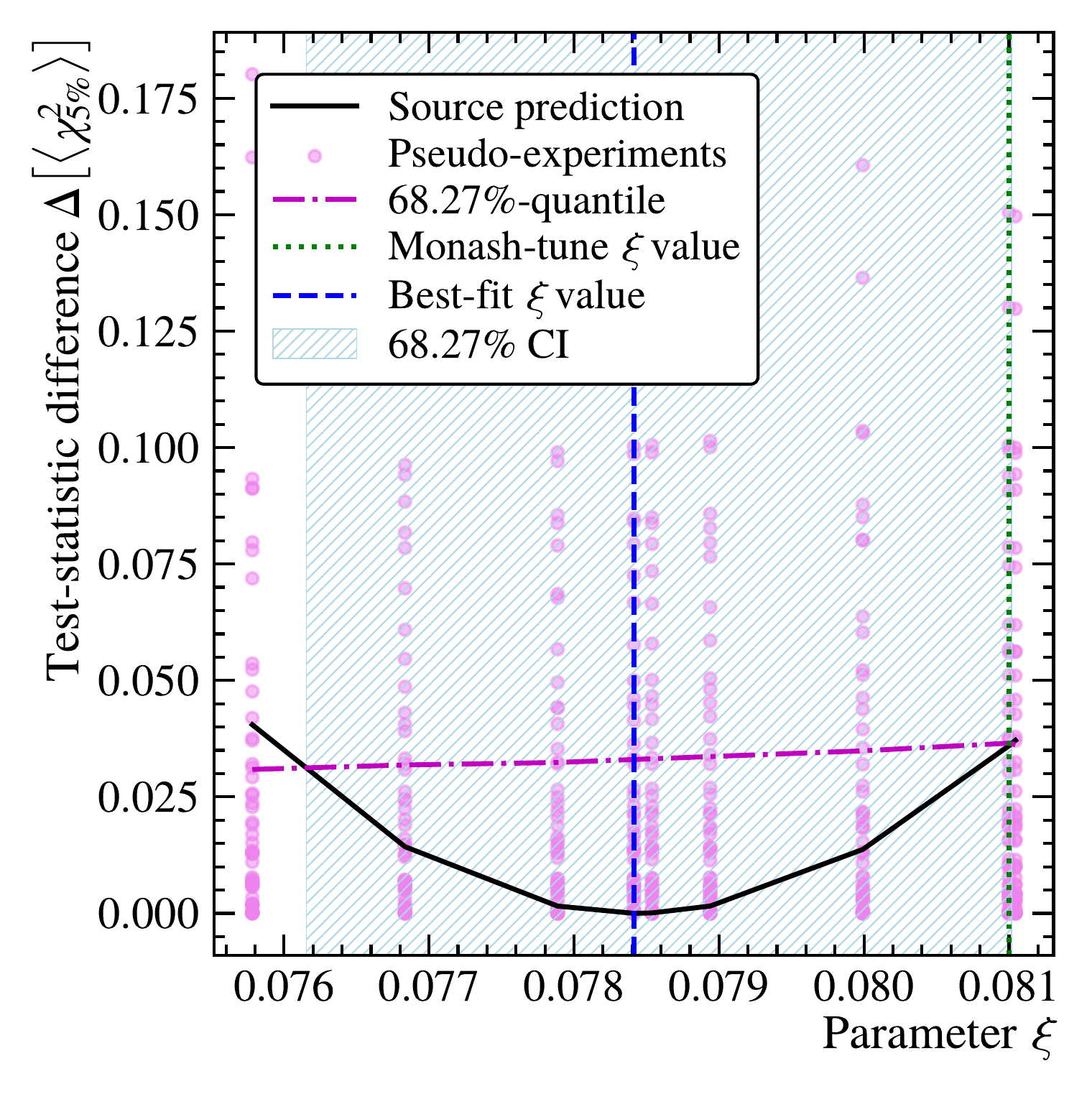}
    \includegraphics[width=0.45\linewidth]{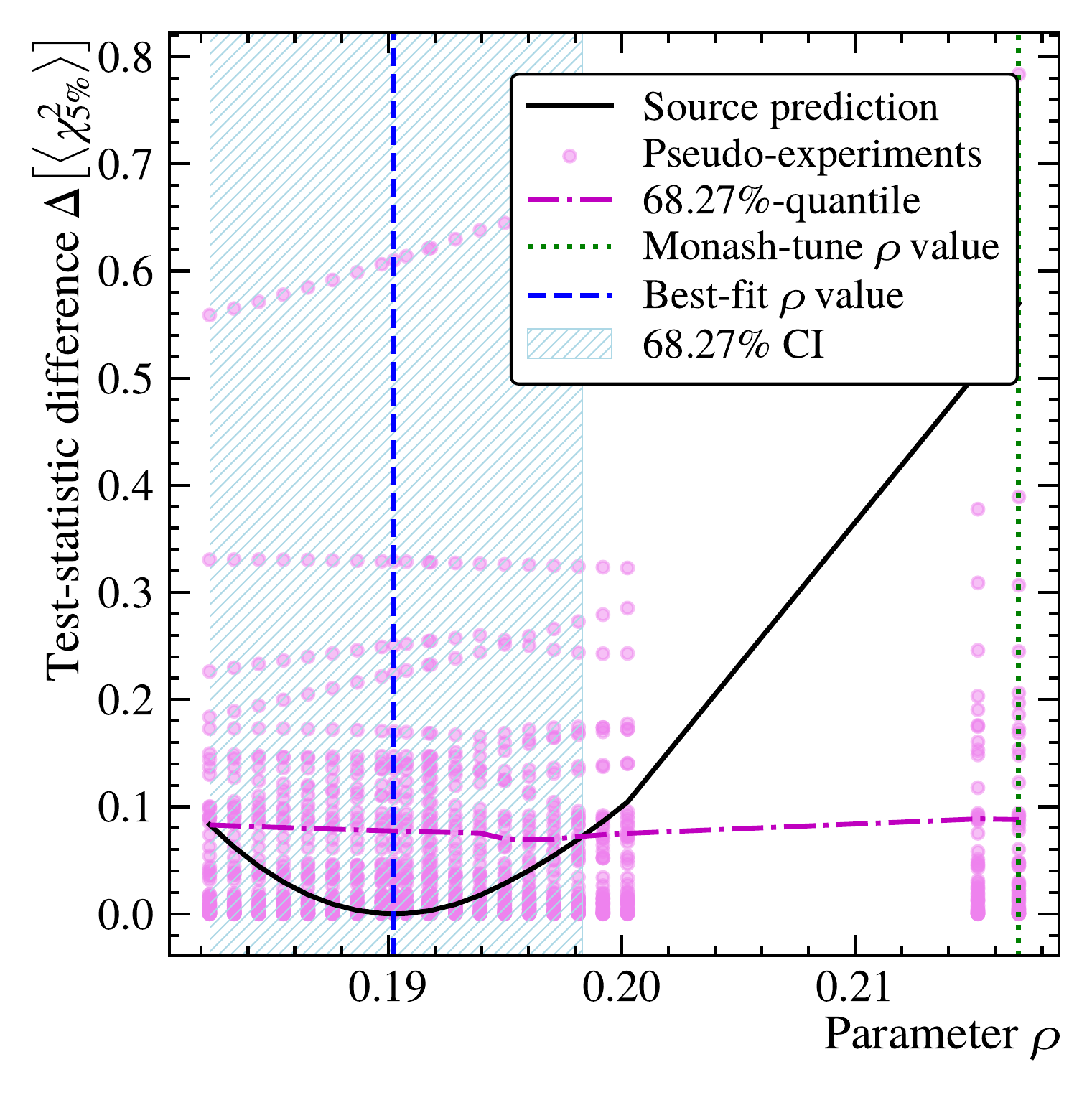}
    \includegraphics[width=0.45\linewidth]{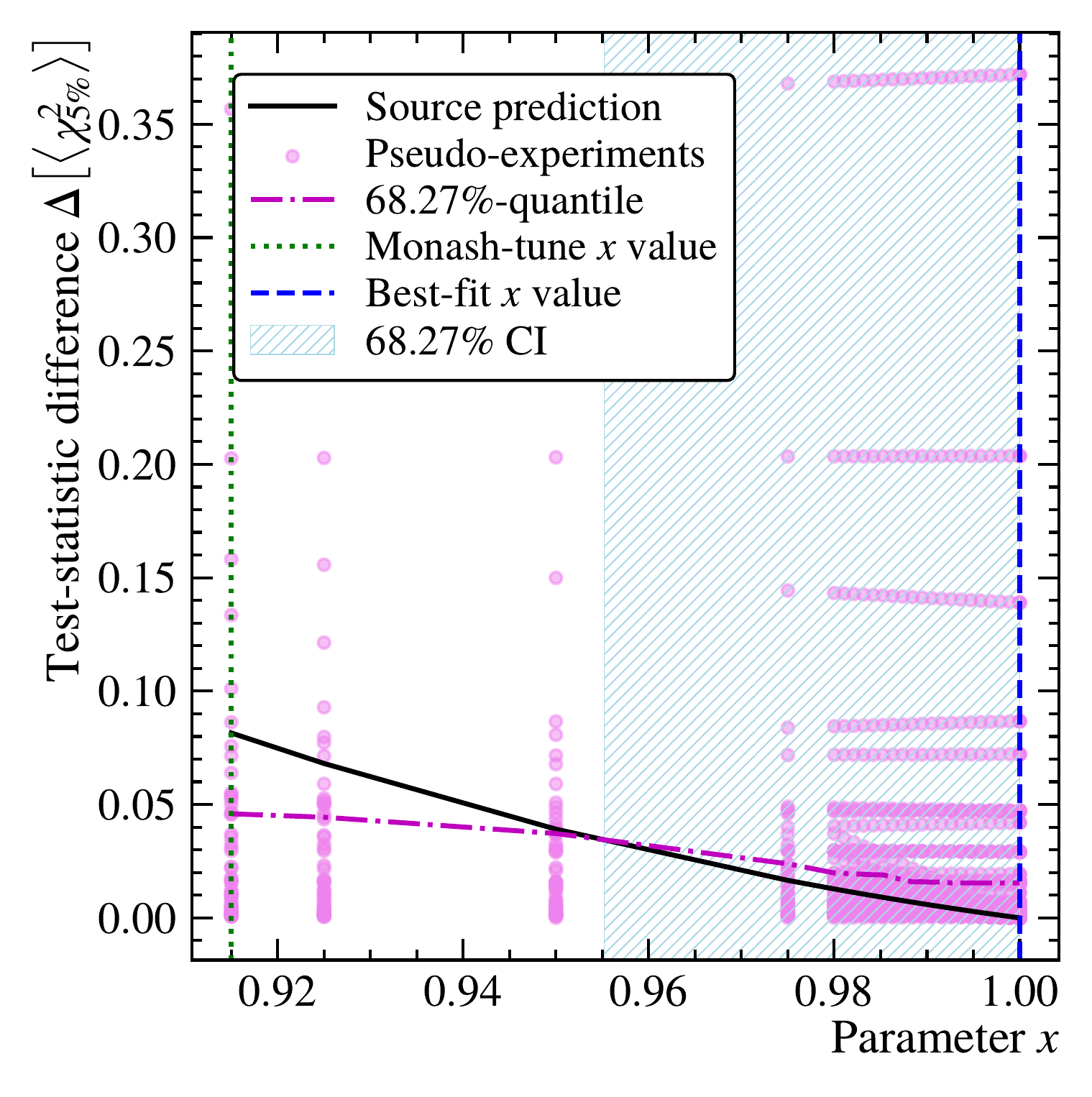}
    \includegraphics[width=0.45\linewidth]{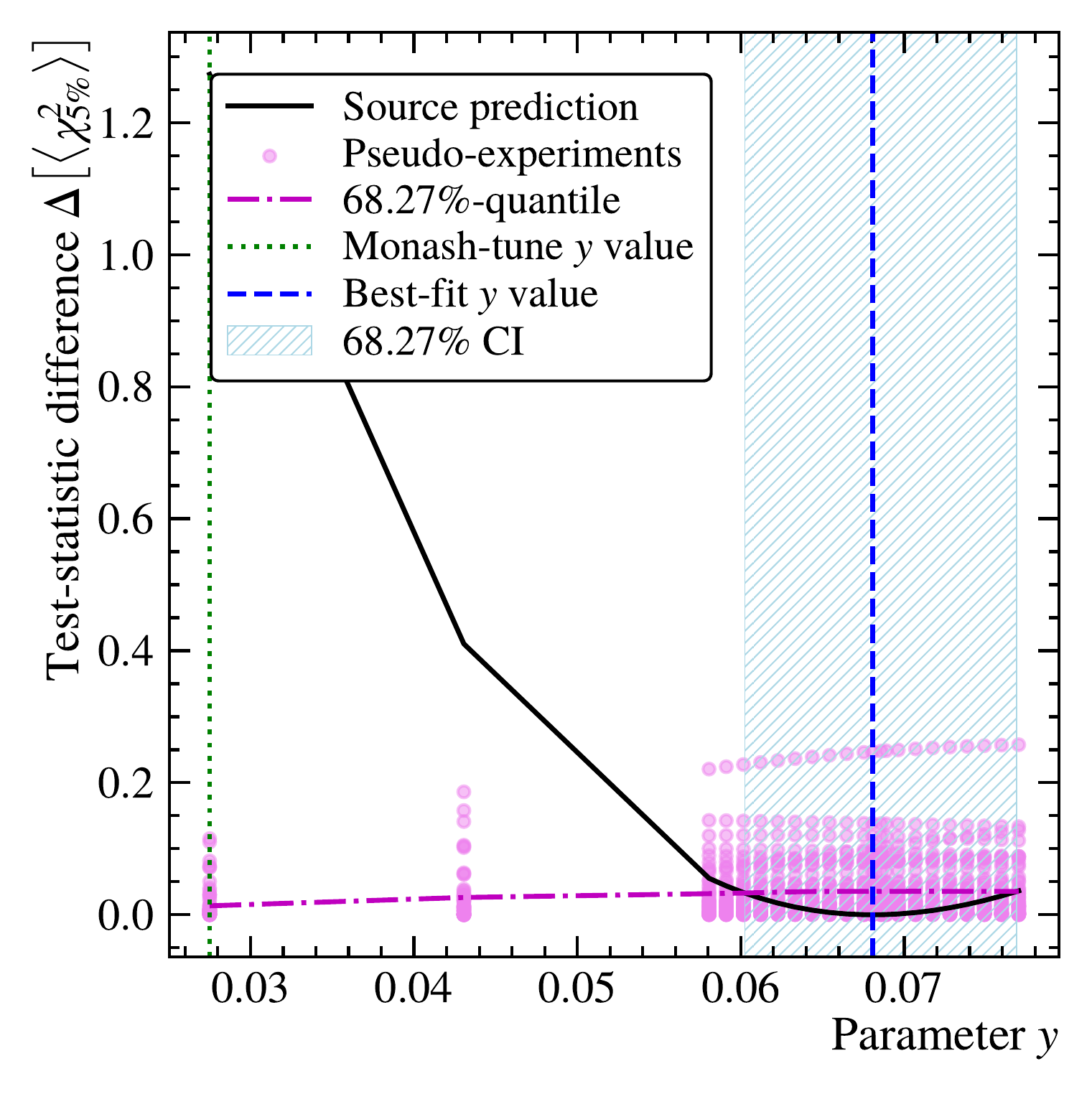}
    \caption{
        The test-statistic difference $\Delta[\avgchisq]$, \cref{eq:Delta:psi,eq:avgchisq}, as a function of each parameter in the nominal fit to the Monash combination of real data (\cref{tab:monash_data}), corresponding to the map shown in \cref{fig:data_map_ind}.
        The panels show parameters $\xi$ (top left), $\rho$ (top right), $x$ (bottom left), and $y$ (bottom right).
        The black line shows this as a function of parameter value, whose minimum value is 0 by definition; at each parameter value, there are \nConfidence violet dots, one for each pseudo-experiment, showing the same difference but evaluated by targeting the pseudo-data reweighted to match a given value of a given parameter; the other parameters have been set to their best-fit values during the profiling process illustrated in \cref{fig:data_map_ind}.
        The dash-dotted violet lines show the value of the \tbeta-quantile.
        The other elements are identical to those in \cref{fig:data_map_ind}.
    }
    \label{fig:data_quantiles_ind}
\end{figure}

\begin{figure}[tp]
    \centering
    \includegraphics[width=0.45\linewidth]{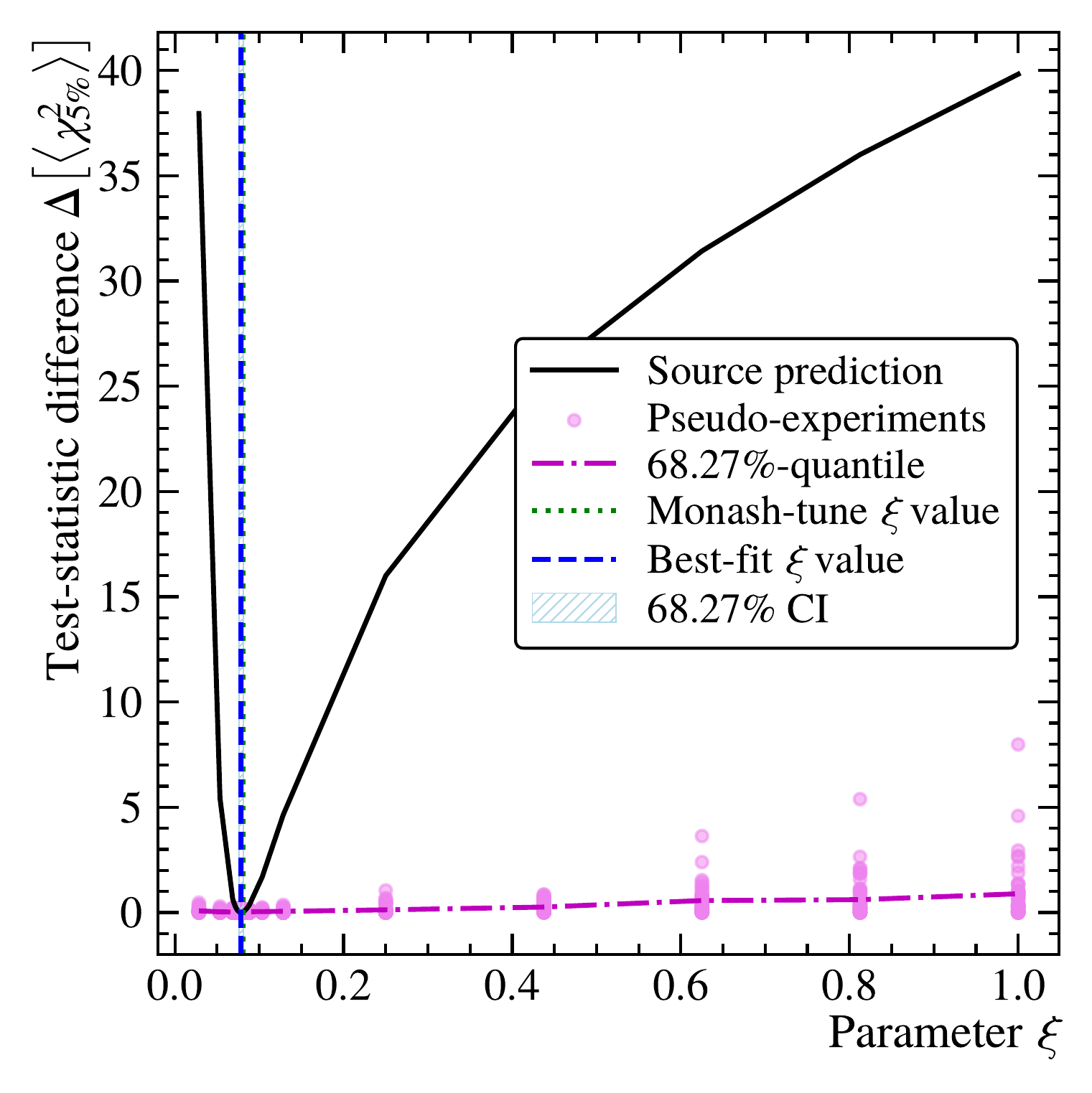}
    \includegraphics[width=0.45\linewidth]{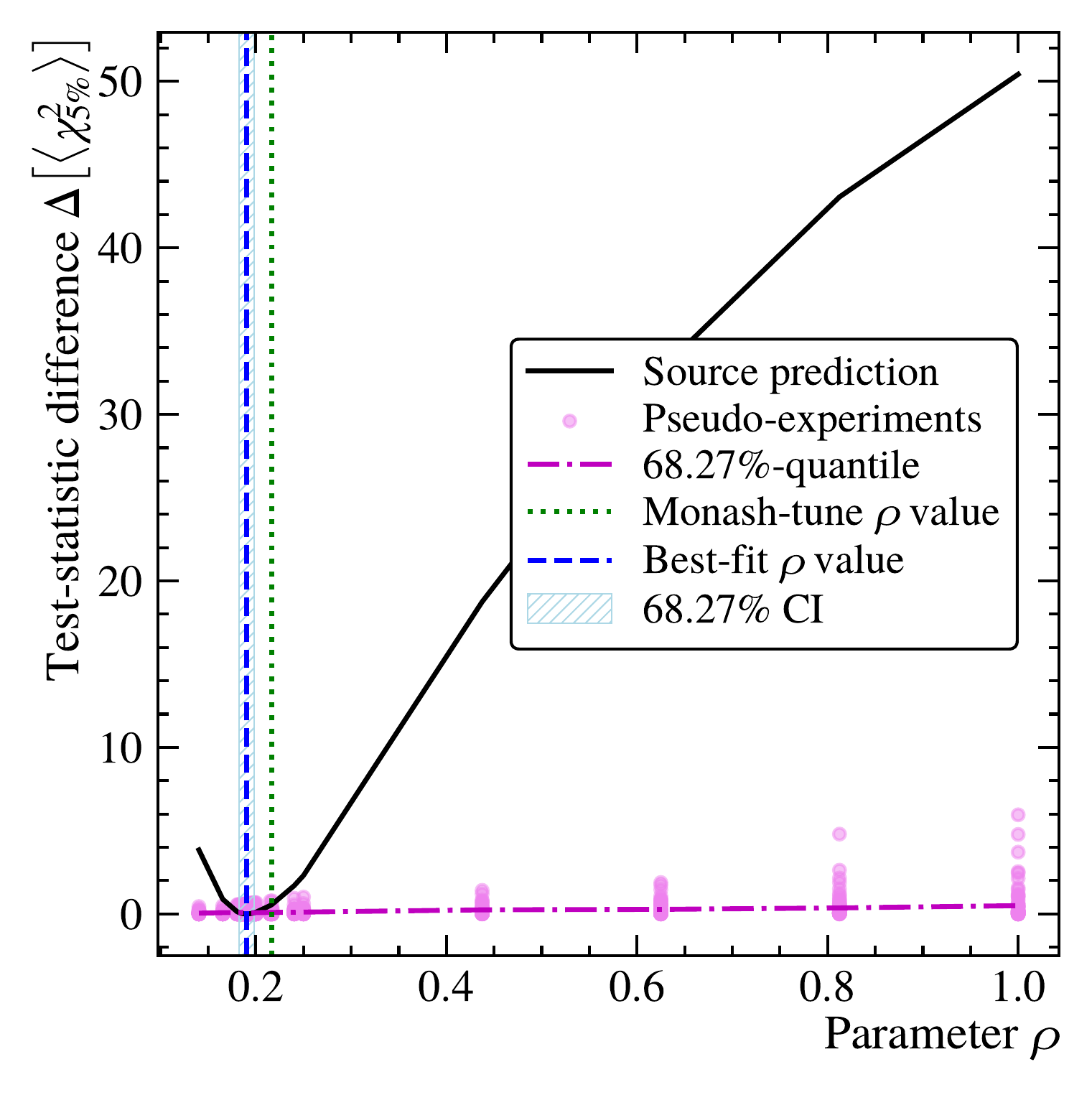}
    \includegraphics[width=0.45\linewidth]{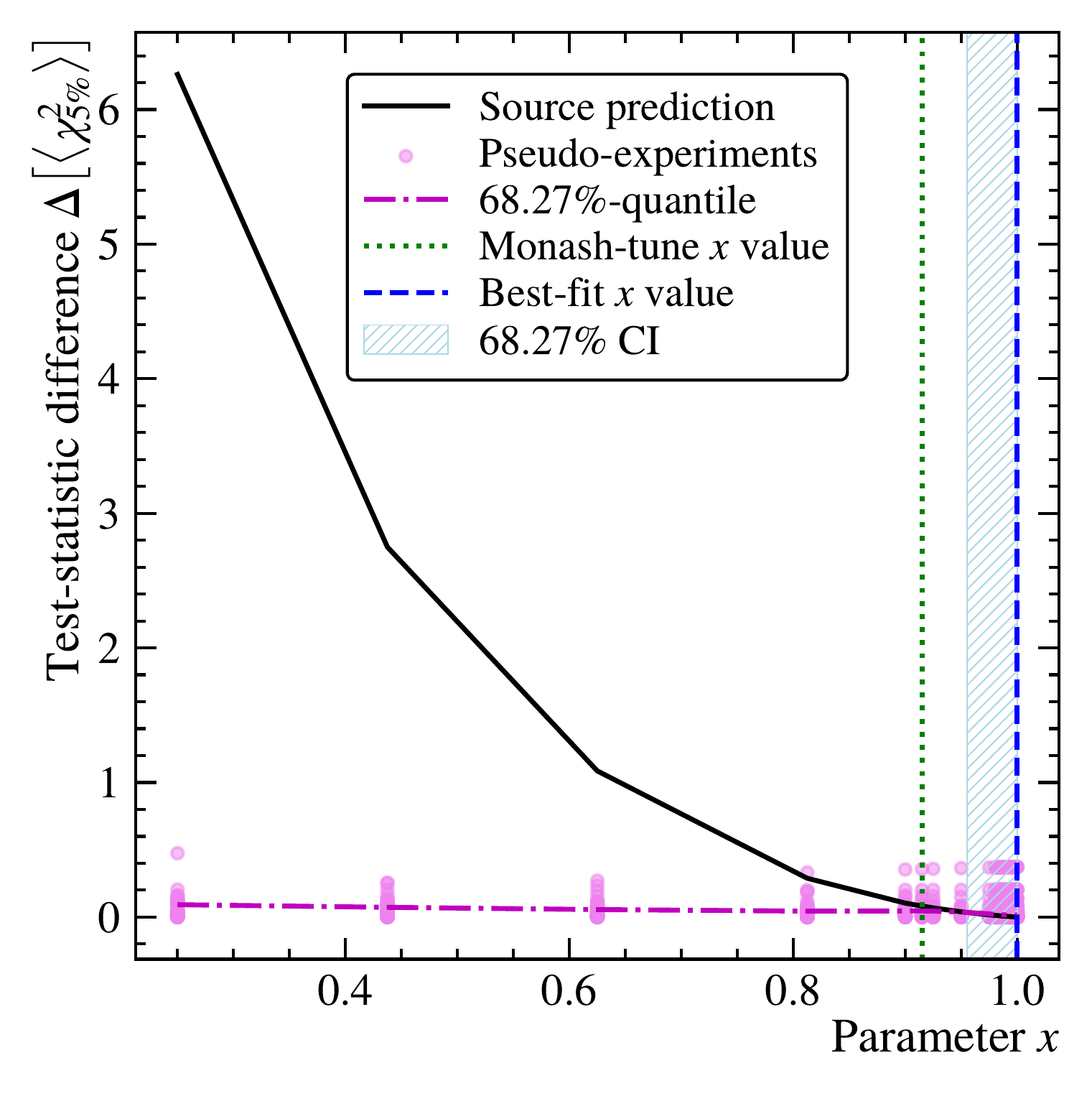}
    \includegraphics[width=0.45\linewidth]{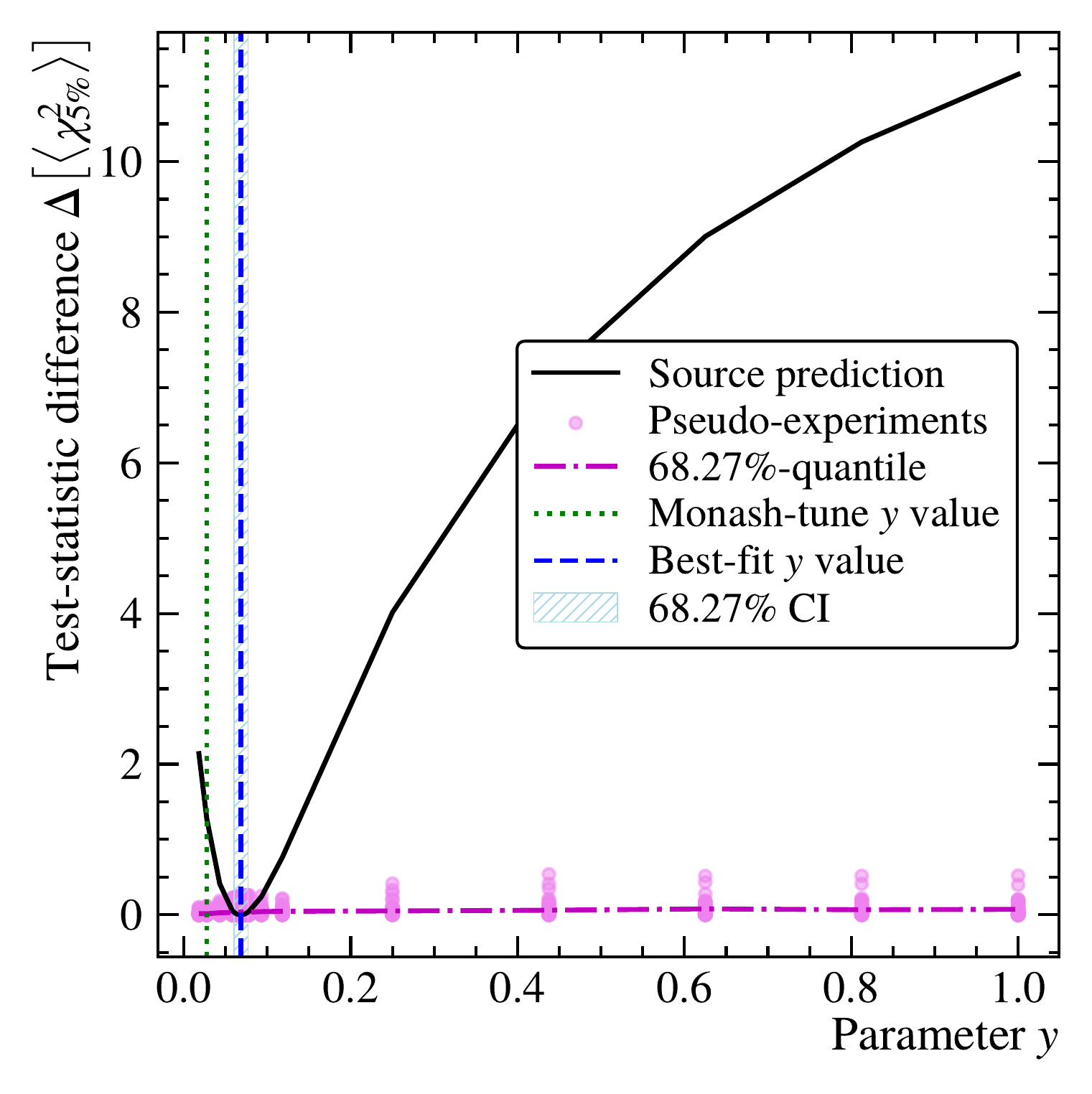}
    \caption{
        As \cref{fig:data_quantiles_ind},
        but now showing a wider range of parameter values.
    }
    \label{fig:data_quantiles_ind_wide}
\end{figure}

\begin{figure}[tp]
    \centering
    \includegraphics[width=0.45\linewidth]{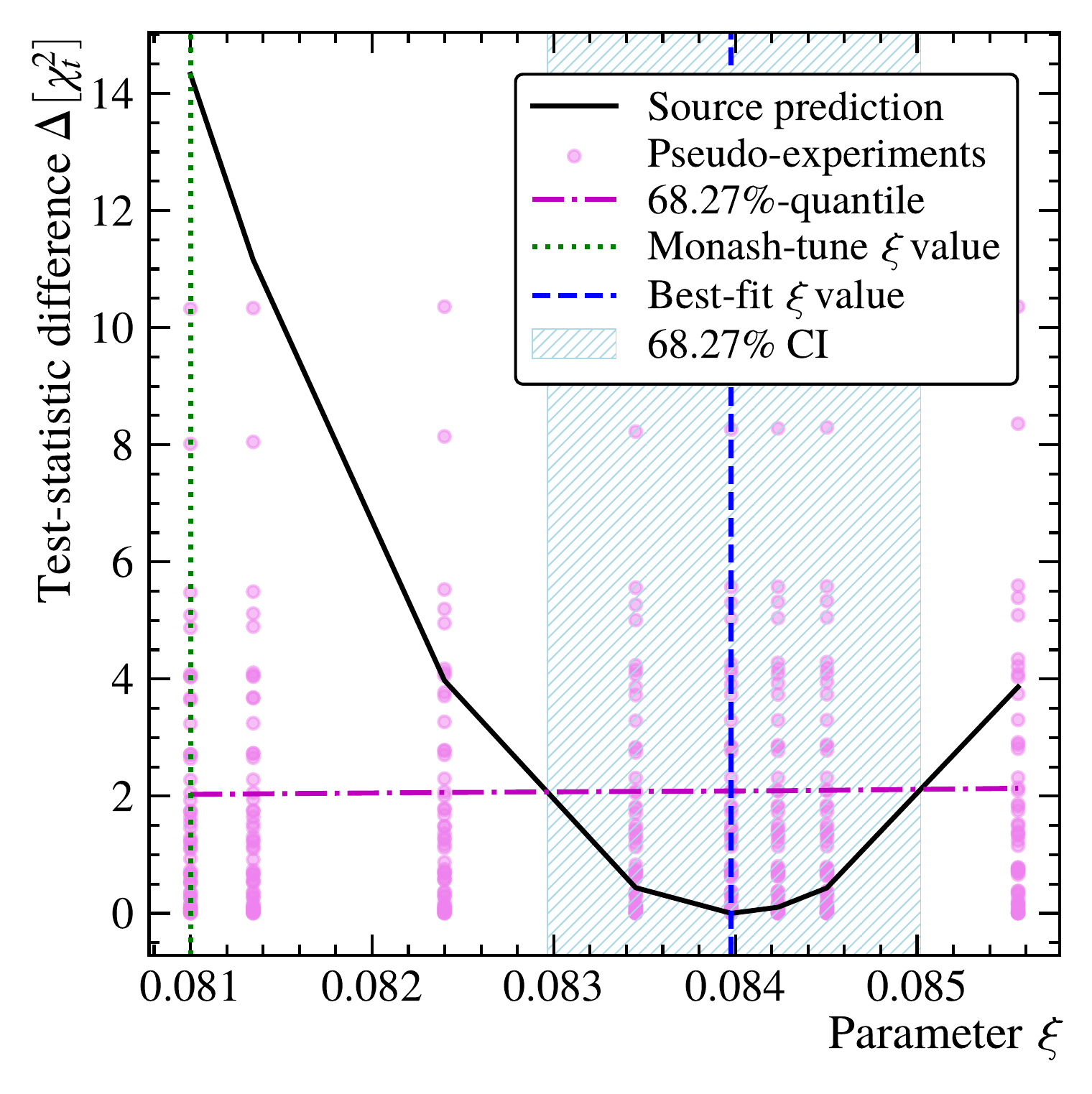}
    \includegraphics[width=0.45\linewidth]{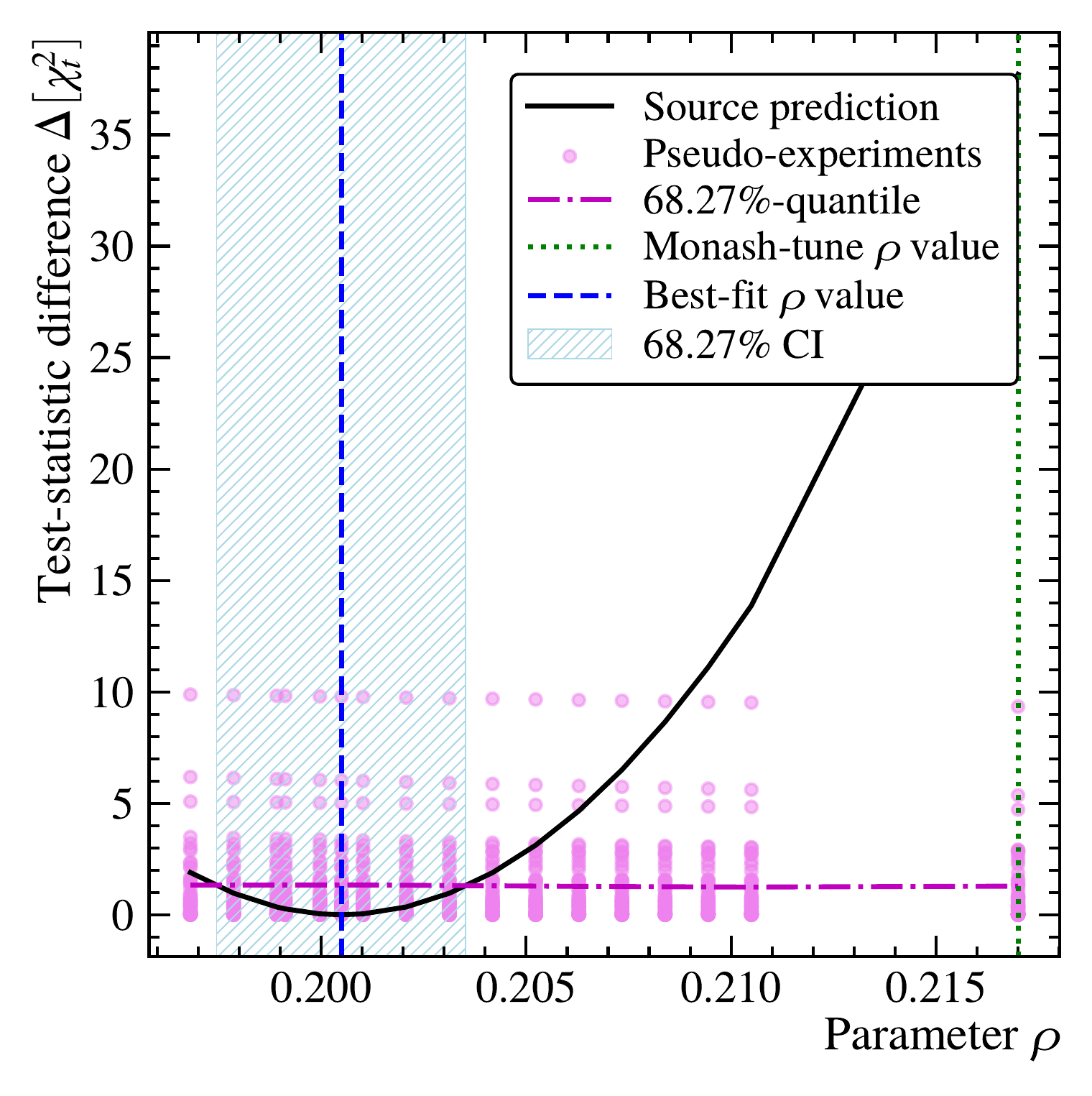}
    \includegraphics[width=0.45\linewidth]{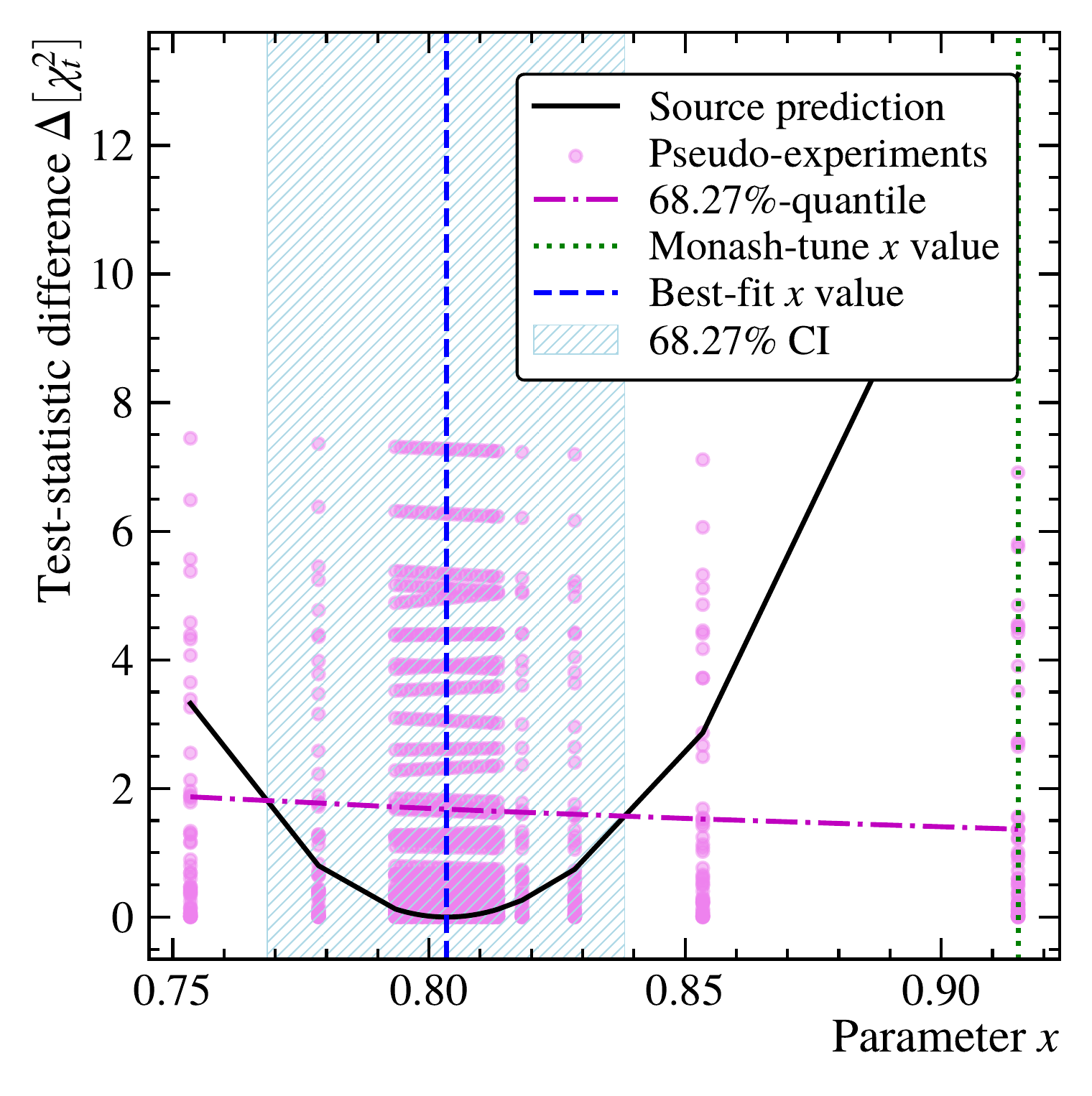}
    \includegraphics[width=0.45\linewidth]{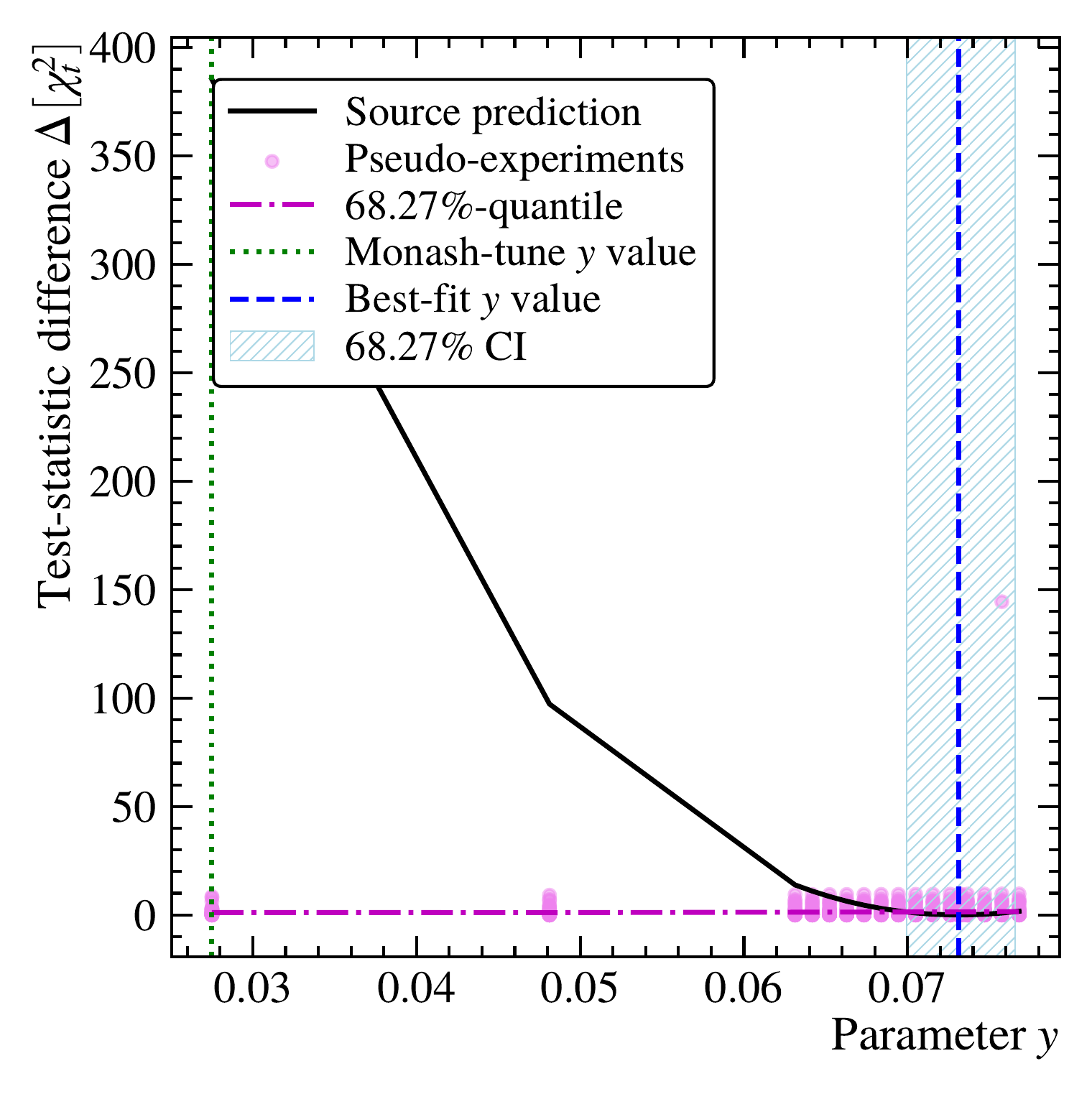}
    \caption{
        As \cref{fig:data_quantiles_ind}, but for the alternative fit, showing the test-statistic difference $\Delta[\corrtchisq]$, \cref{eq:Delta:psi,eq:corrtchisq}, corresponding to the map shown in \cref{fig:data_map_cov}.
    }
    \label{fig:data_quantiles_cov}
\end{figure}

\begin{figure}[tp]
    \centering
    \includegraphics[width=0.45\linewidth]{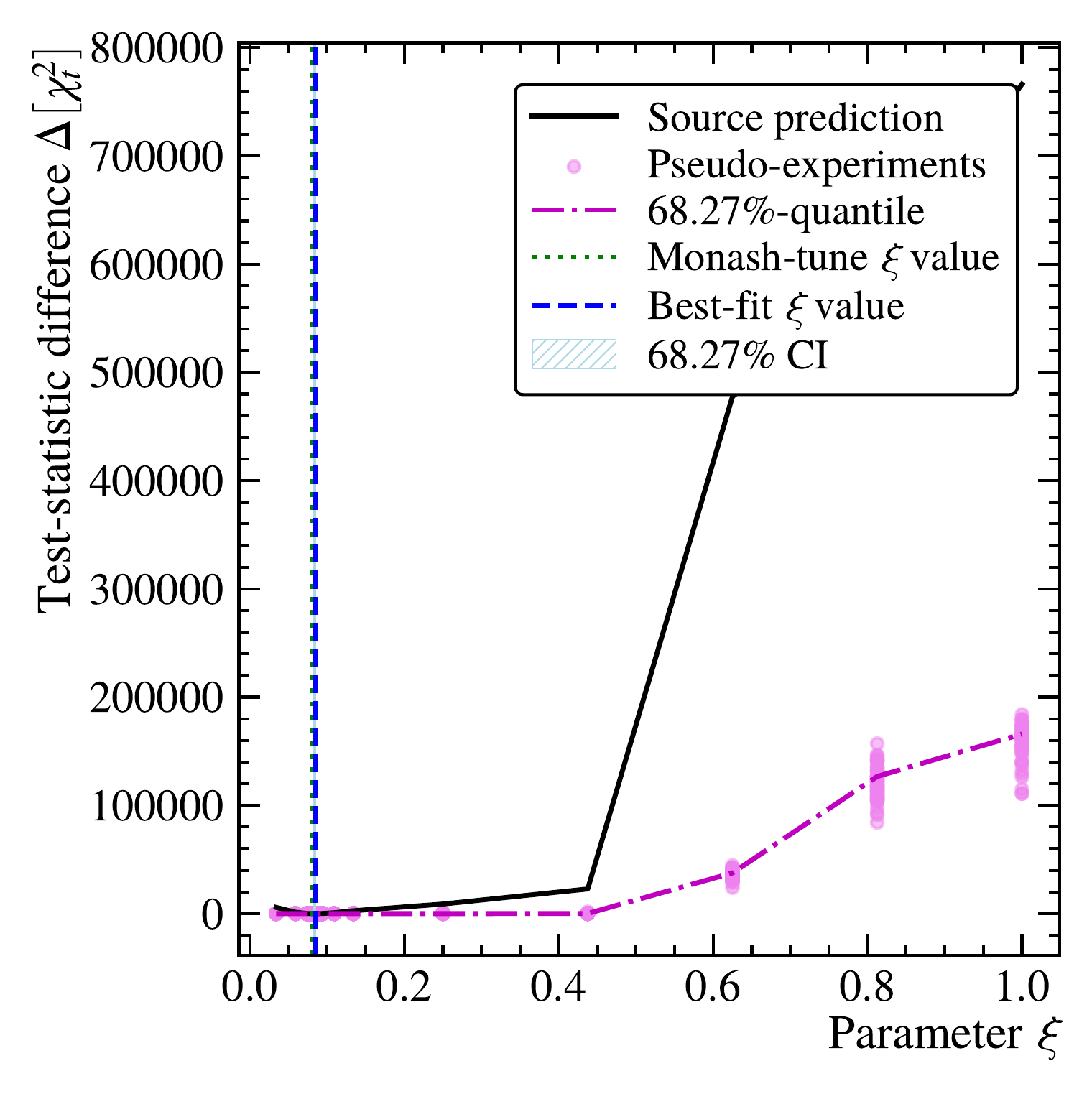}
    \includegraphics[width=0.45\linewidth]{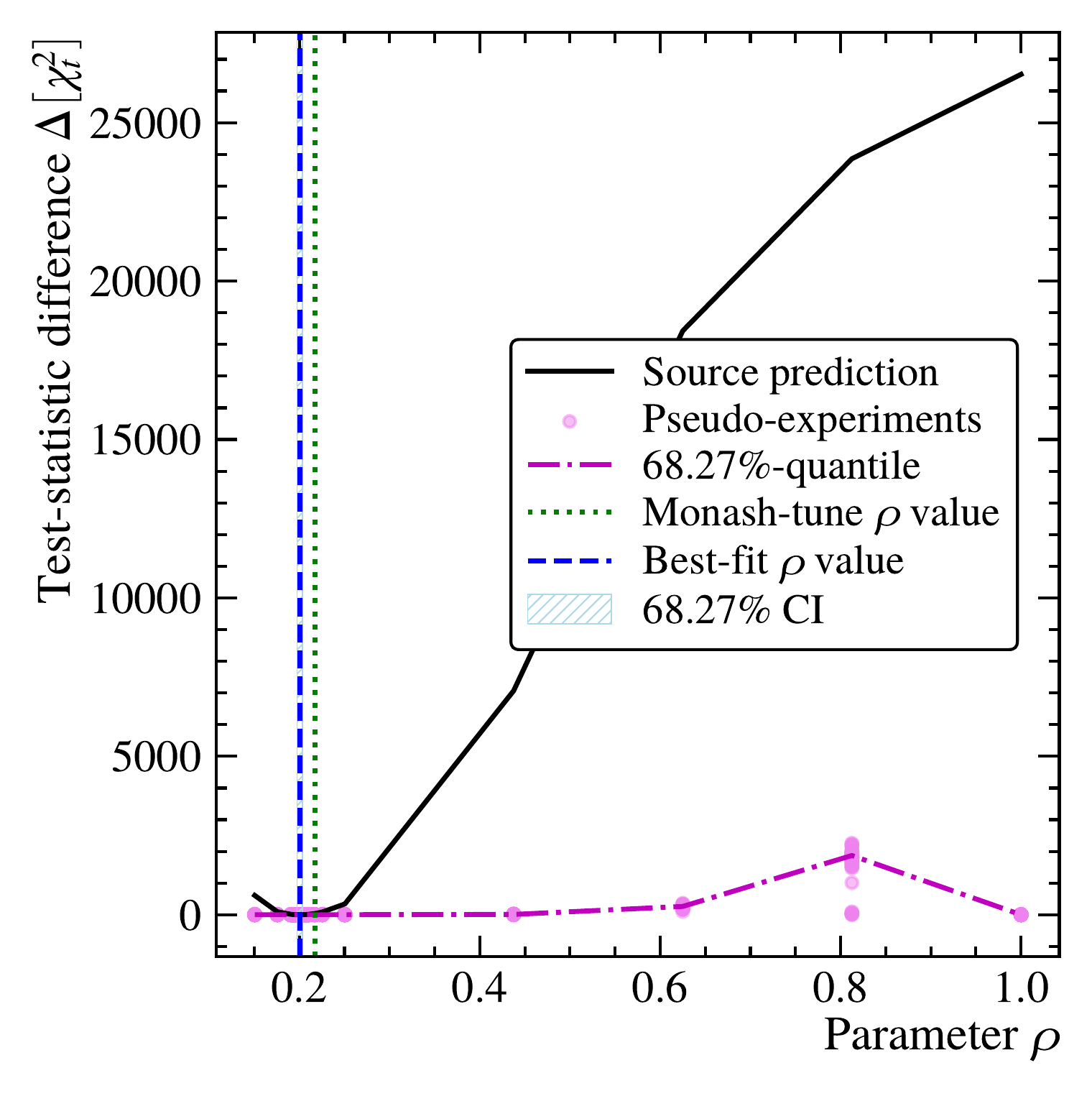}
    \includegraphics[width=0.45\linewidth]{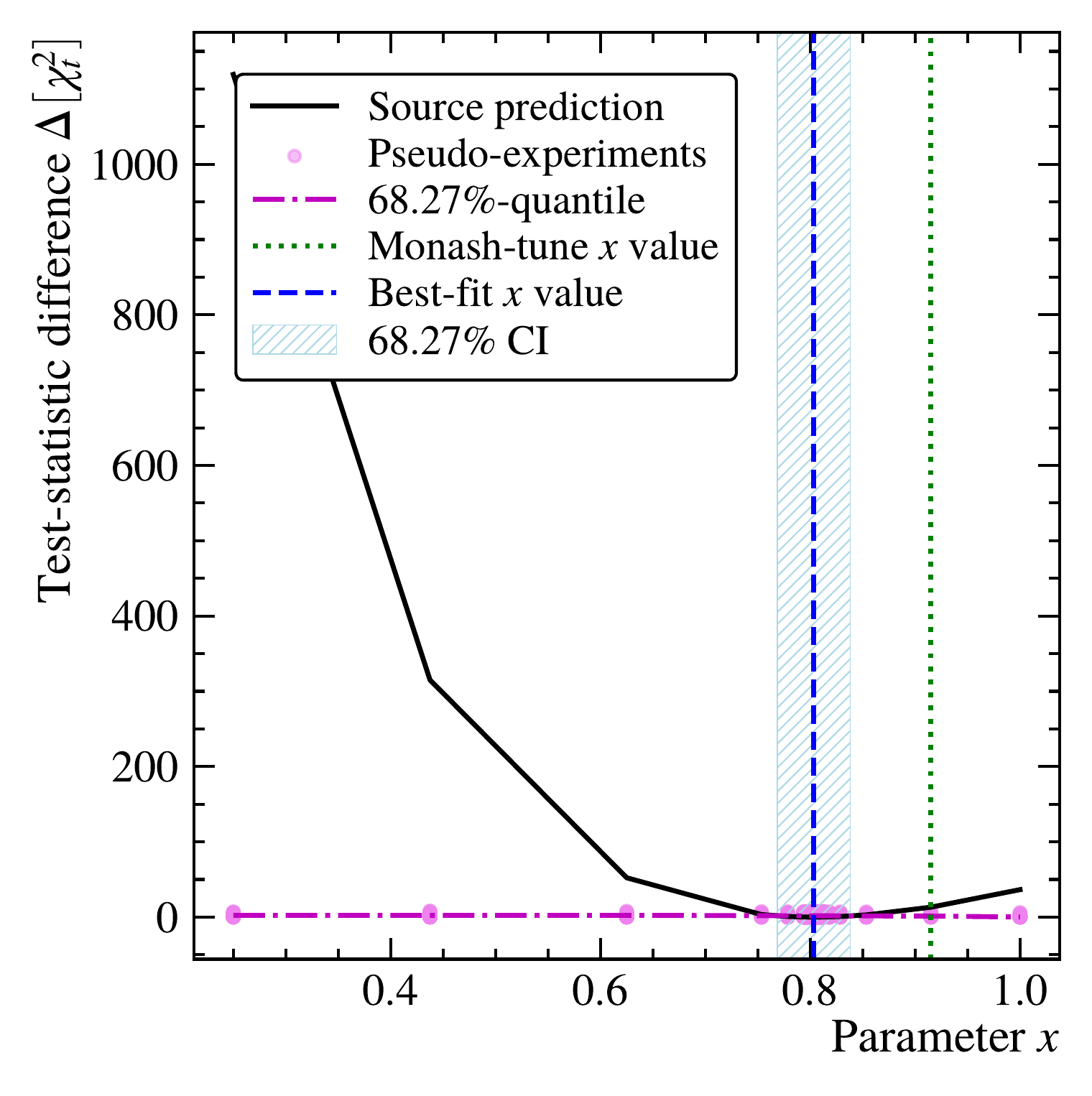}
    \includegraphics[width=0.45\linewidth]{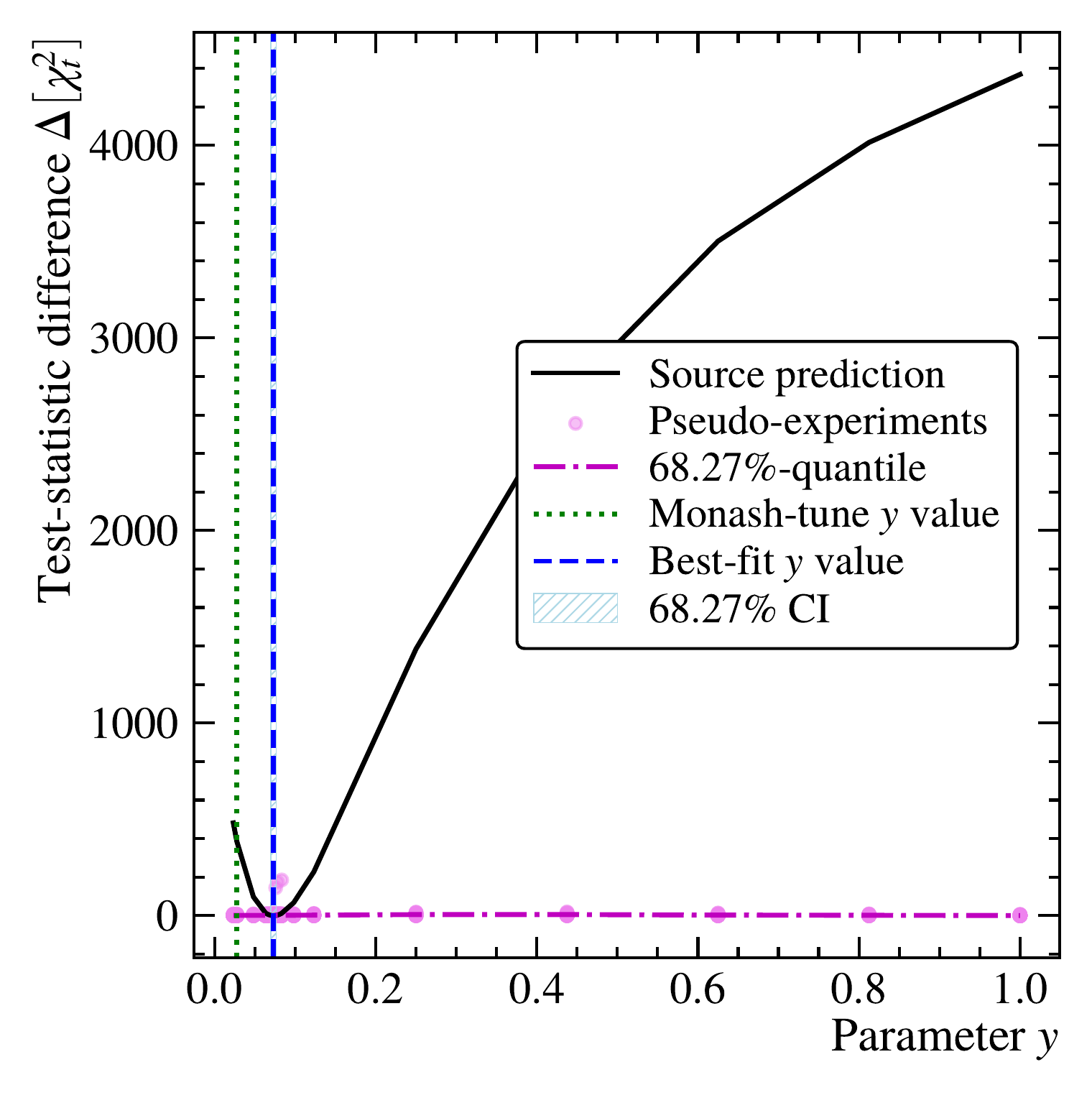}
    \caption{
        As \cref{fig:data_quantiles_cov},
        but now showing a wider range of parameter values.
    }
    \label{fig:data_quantiles_cov_wide}
\end{figure}

\begin{figure}[tp]
    \centering
    \includegraphics[width=0.45\linewidth]{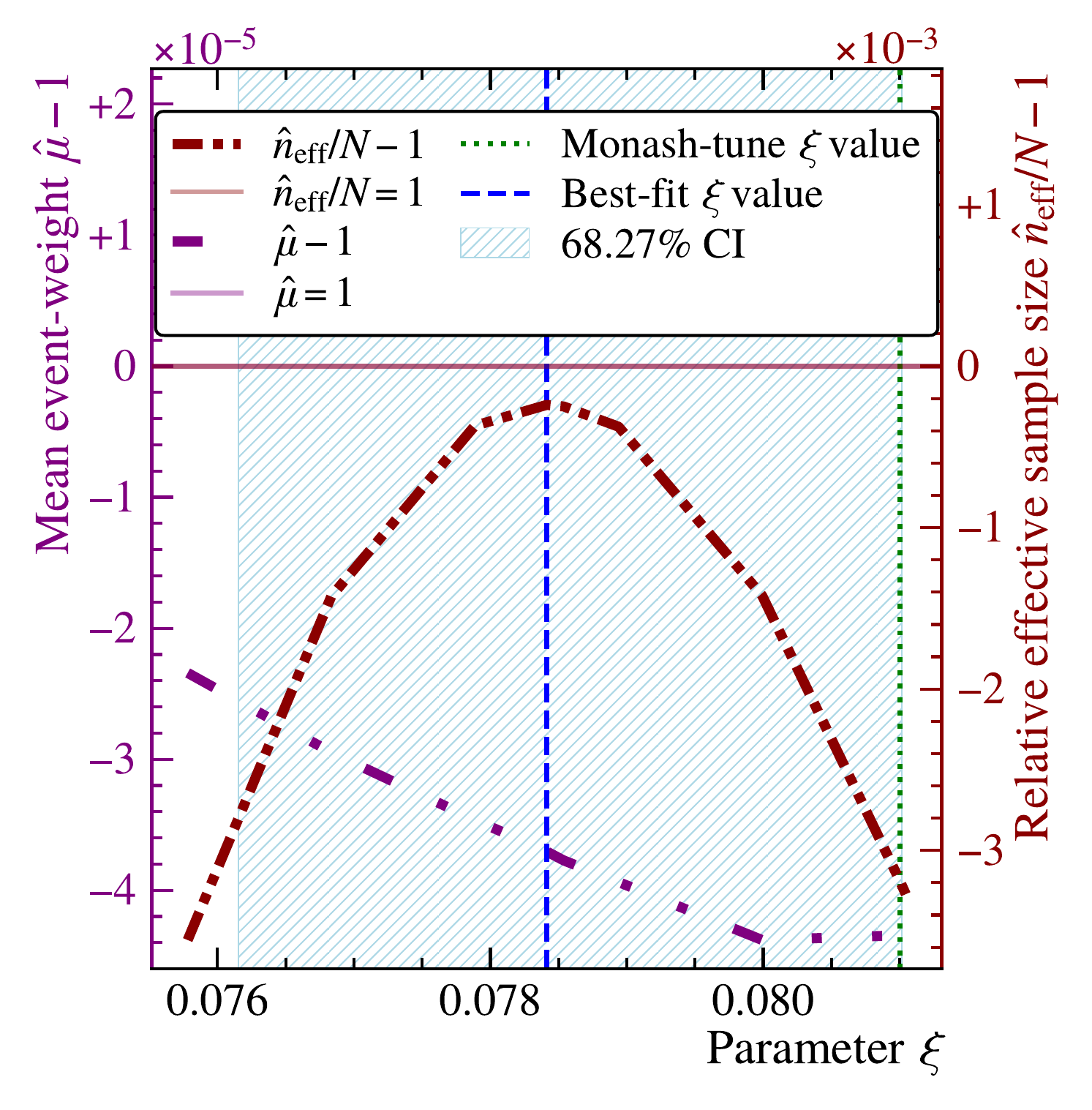}
    \includegraphics[width=0.45\linewidth]{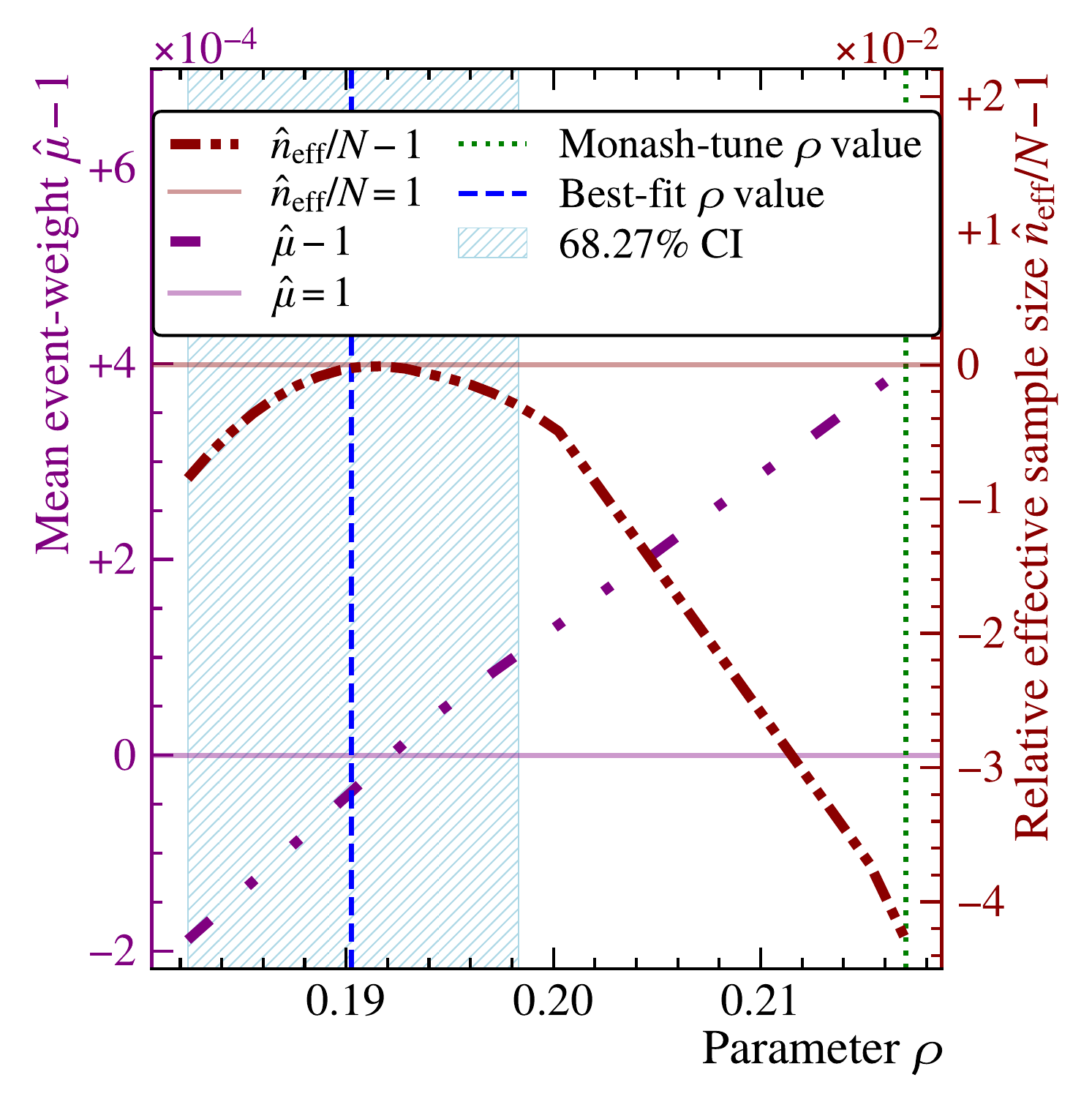}
    \includegraphics[width=0.45\linewidth]{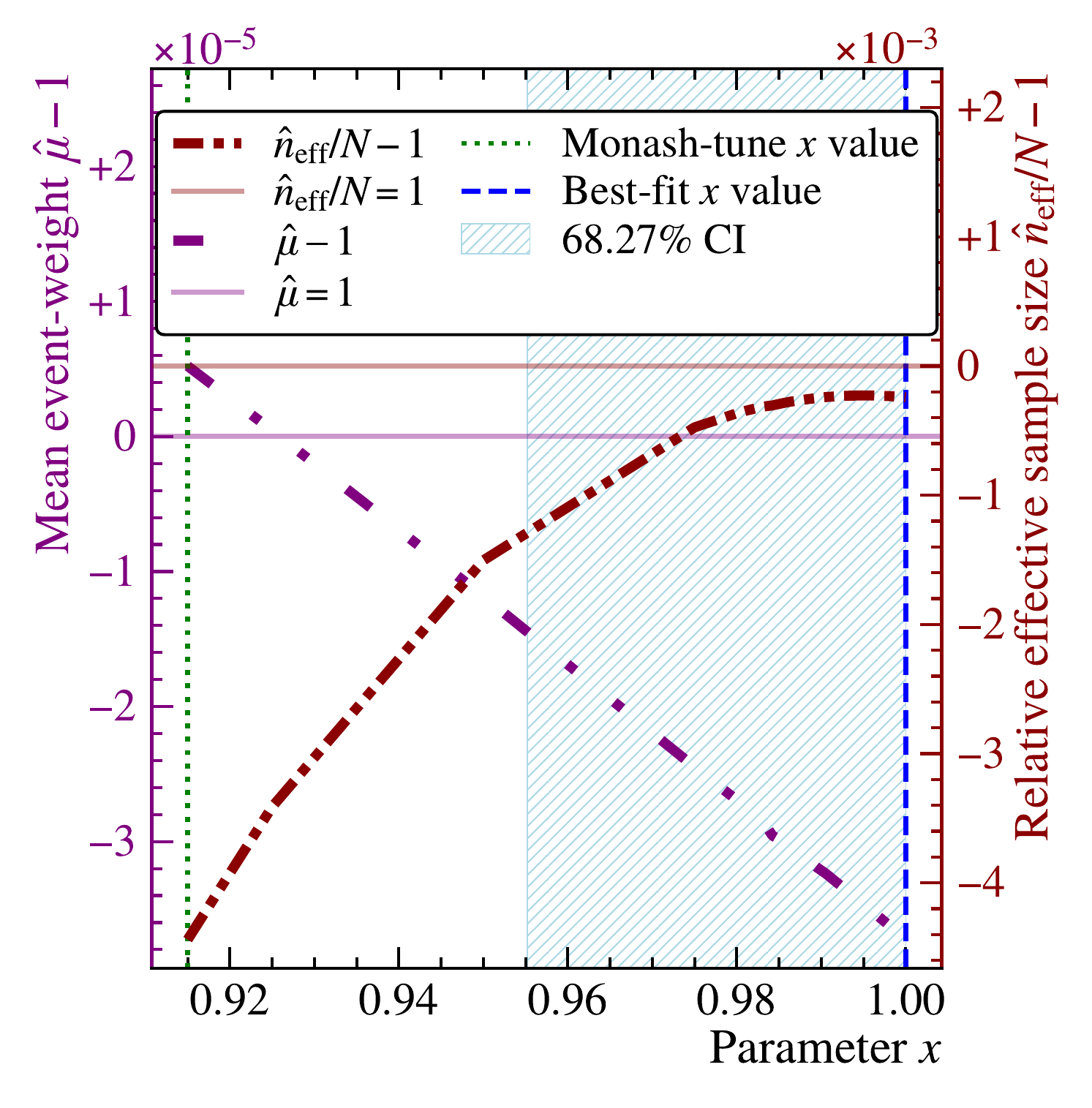}
    \includegraphics[width=0.45\linewidth]{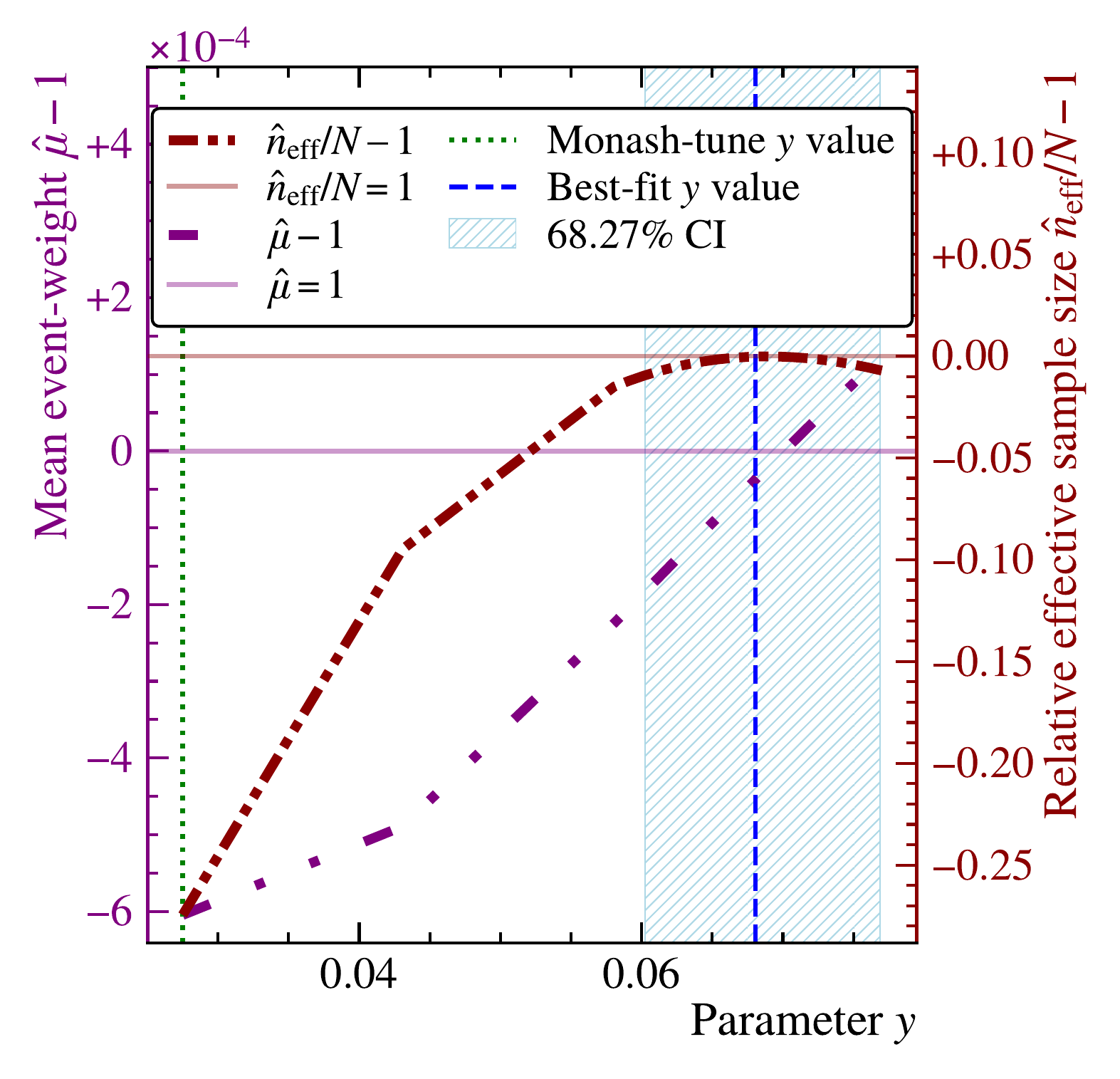}
    \caption{
        Reweighting support for the source sample in the nominal fit to the Monash combination of real data (\cref{tab:monash_data}), corresponding to the map shown in \cref{fig:data_map_ind}.
        The panels show parameters $\xi$ (top left), $\rho$ (top right), $x$ (bottom left), and $y$ (bottom right).
        The difference of the mean weight $\meanw$ from its ideal value 1 is shown using the sparse dash-dotted purple lines with reference to the left axes, with $\meanw=1$ shown as solid horizontal purple lines. The difference of the ratio $\neff/N$ of the effective number of events to the number of generated events from its ideal value 1 is shown using the dense dash-dotted red lines with reference to the right axes; $\neff/N=1$ is shown as solid horizontal red lines.
        The other elements are identical to those in \cref{fig:data_map_ind}.
    }
    \label{fig:data_reweighting_ind}
\end{figure}

\begin{figure}[tp]
    \centering
    \includegraphics[width=0.45\linewidth]{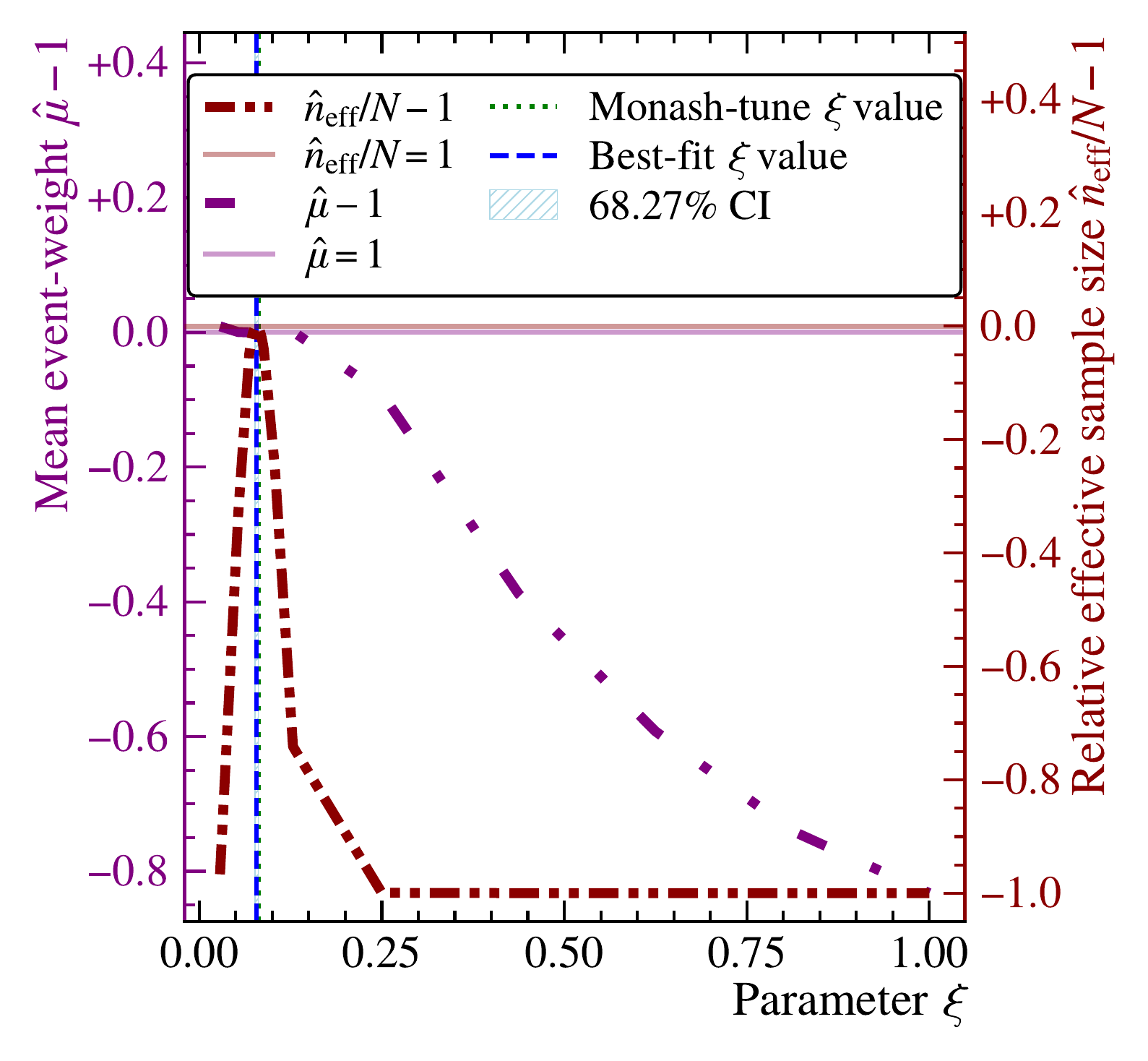}
    \includegraphics[width=0.45\linewidth]{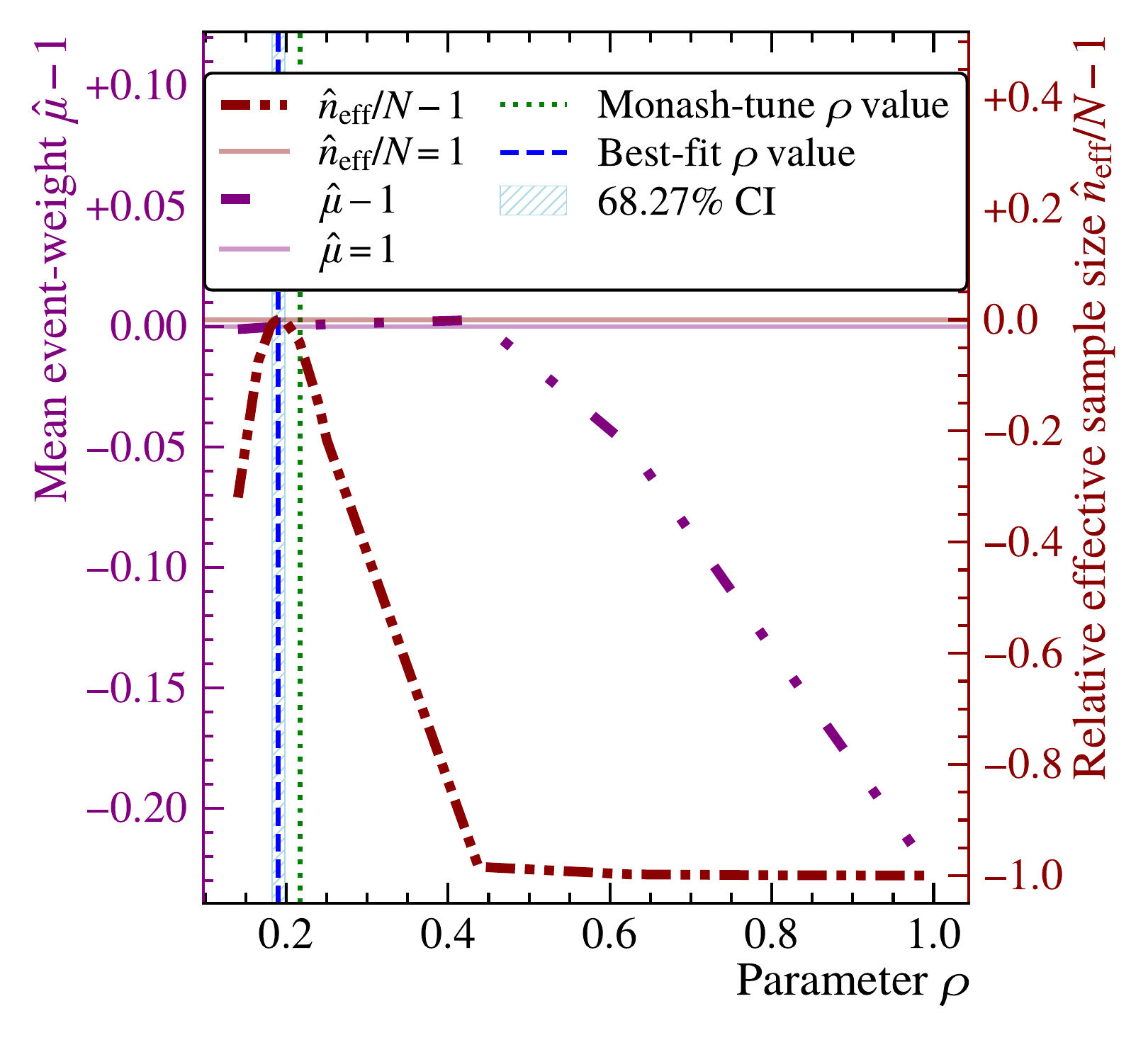}
    \includegraphics[width=0.45\linewidth]{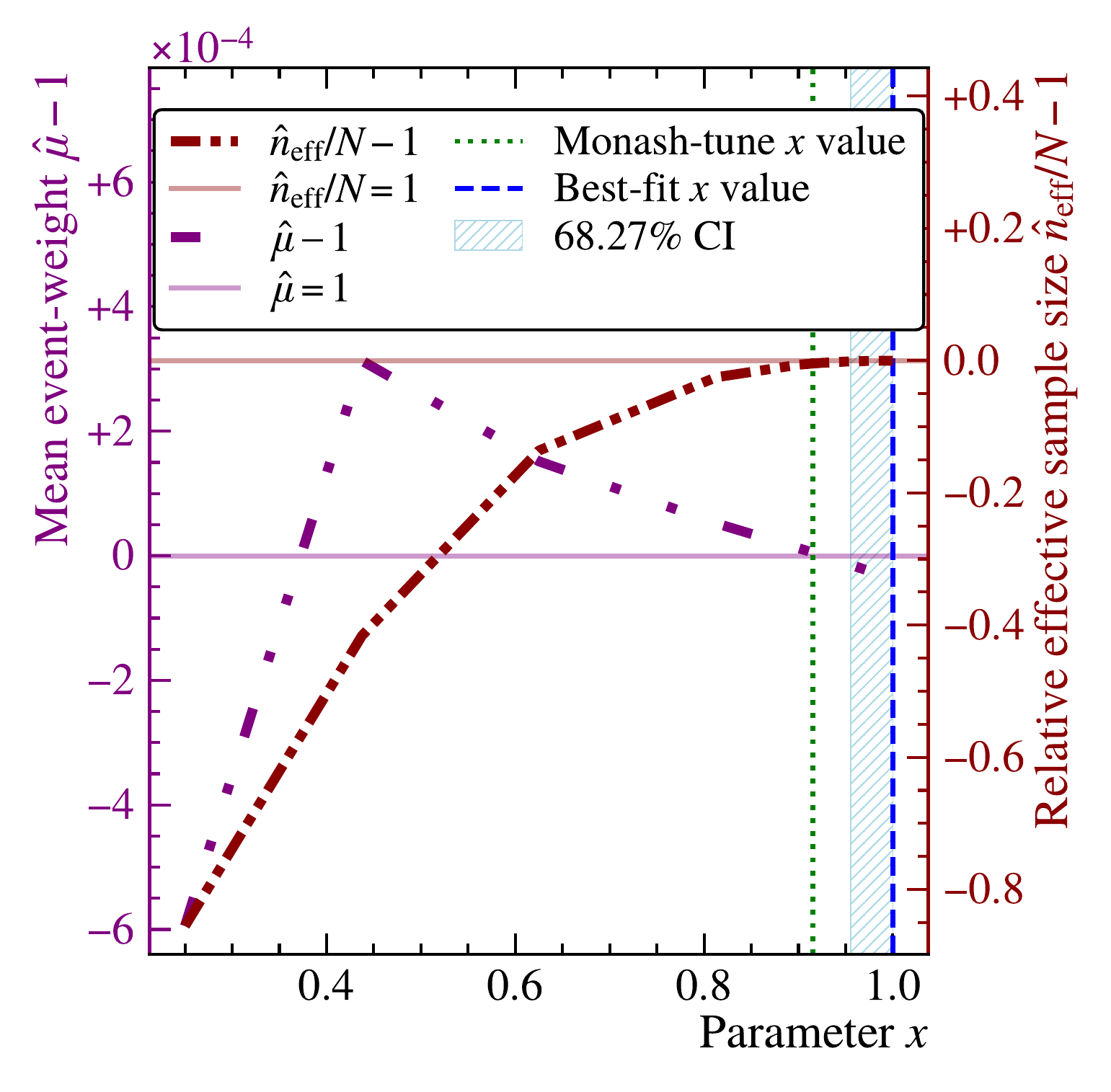}
    \includegraphics[width=0.45\linewidth]{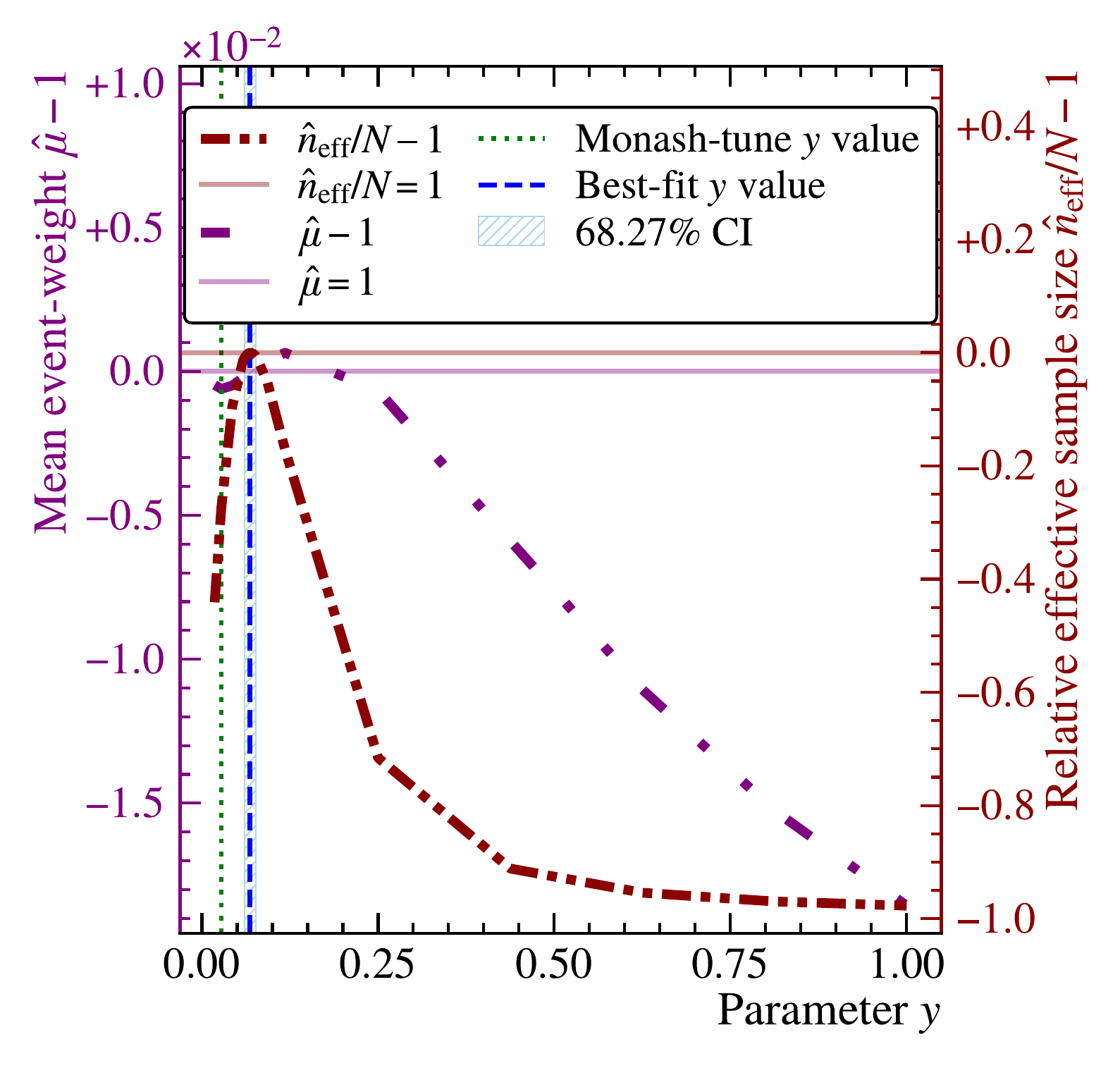}
    \caption{
        As \cref{fig:data_reweighting_ind},
        but now showing a wider range of parameter values.
    }
    \label{fig:data_reweighting_ind_wide}
\end{figure}

\begin{figure}[tp]
    \centering
    \includegraphics[width=0.45\linewidth]{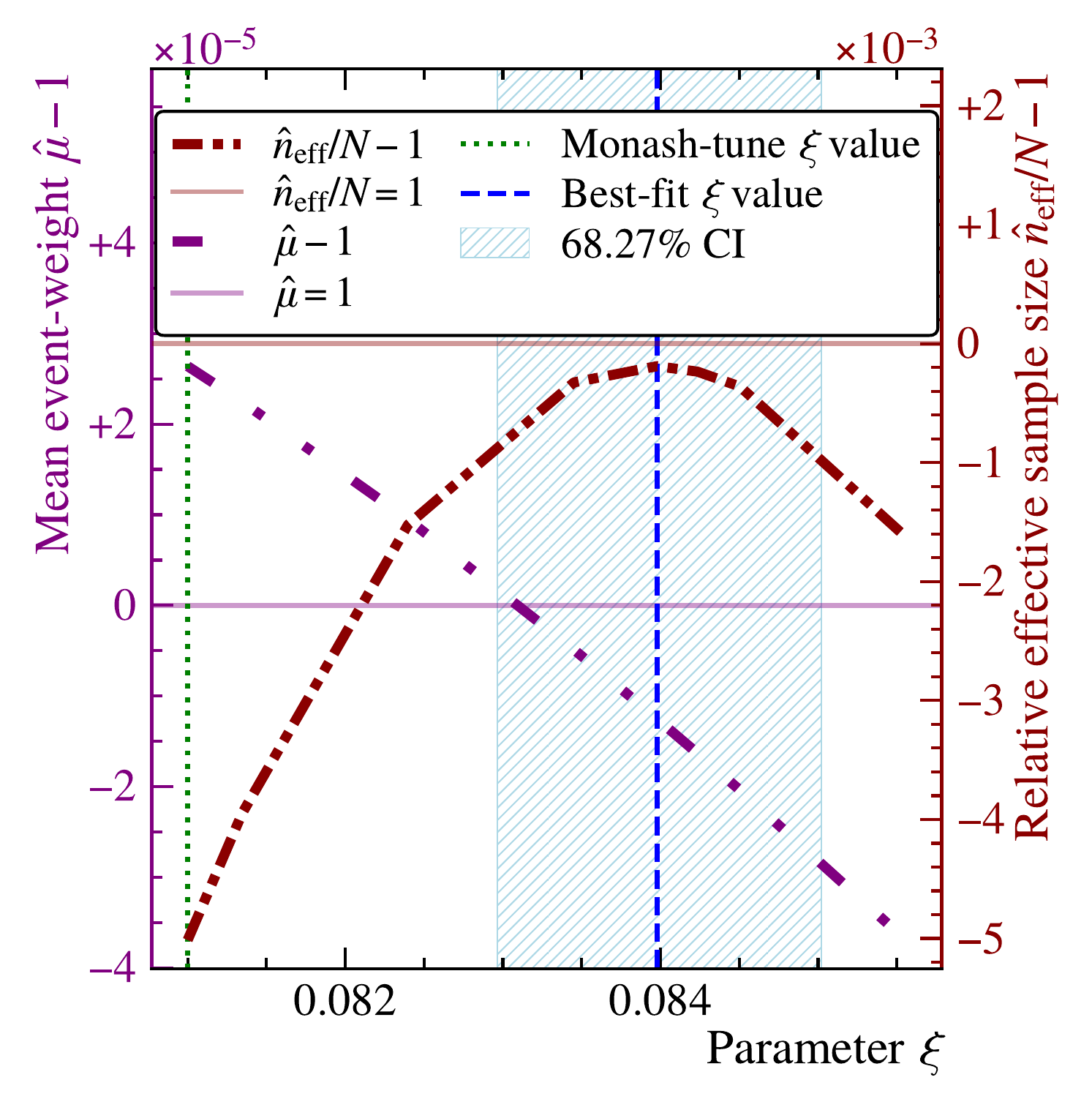}
    \includegraphics[width=0.45\linewidth]{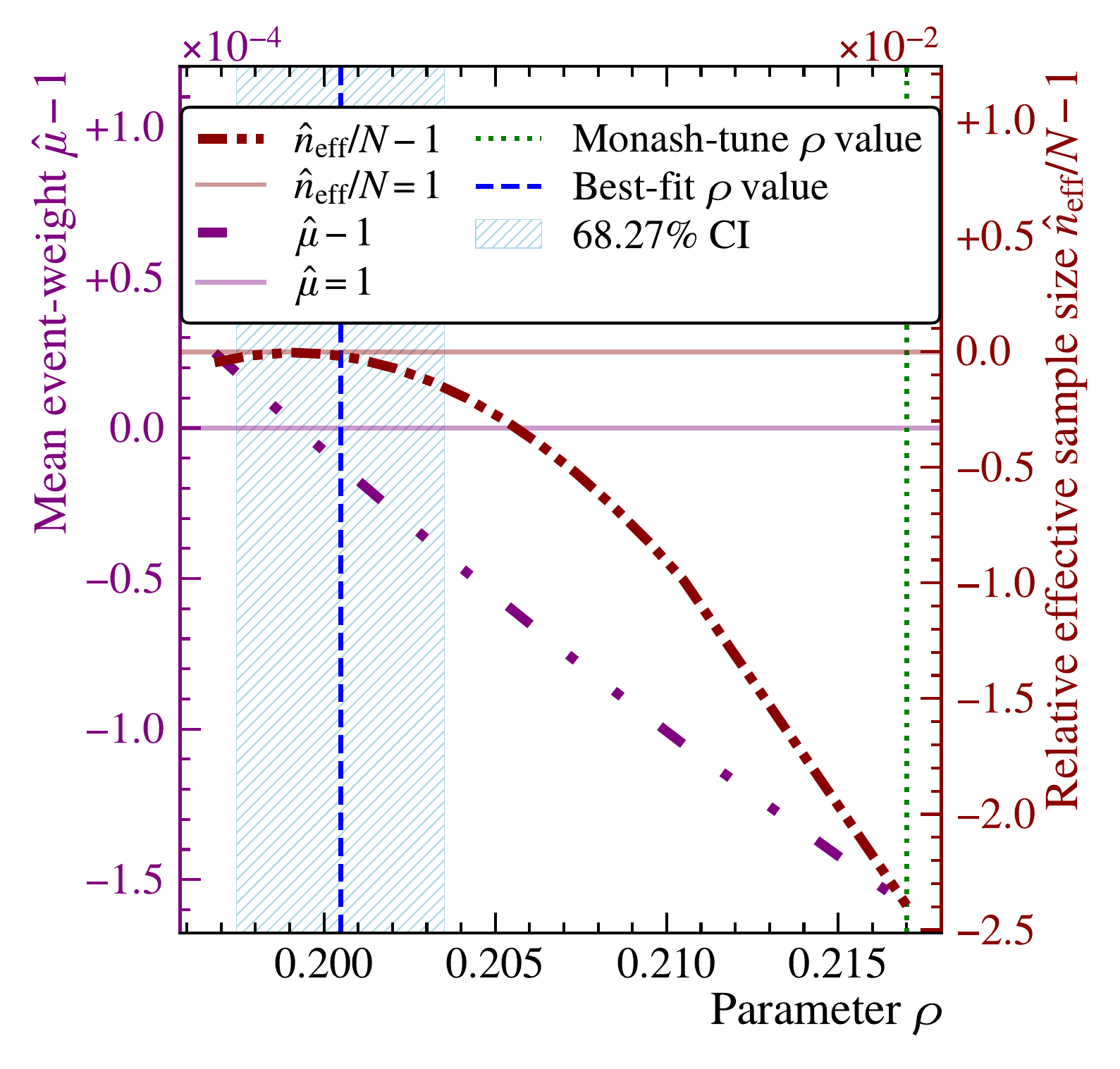}
    \includegraphics[width=0.45\linewidth]{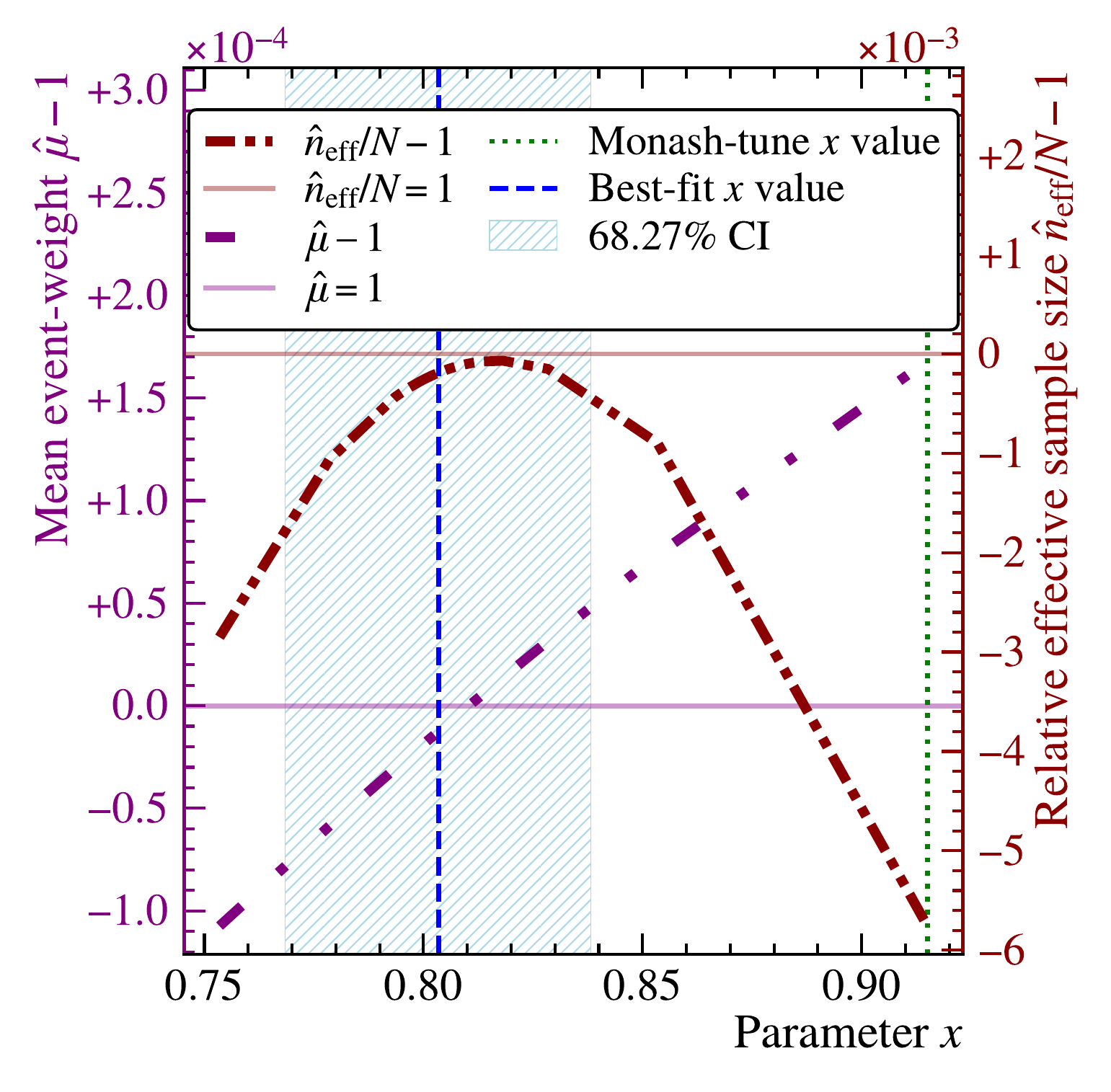}
    \includegraphics[width=0.45\linewidth]{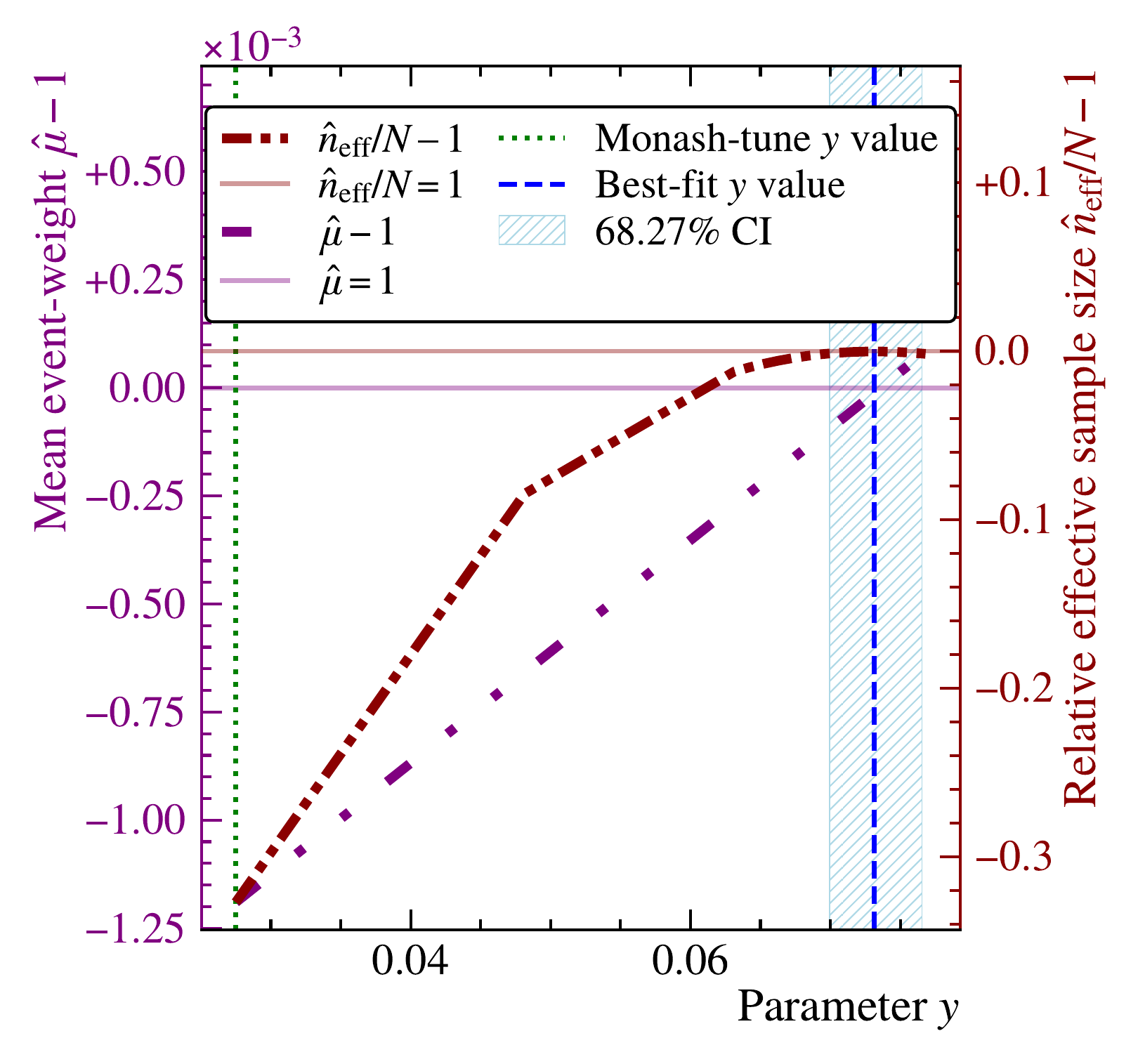}
    \caption{
        As \cref{fig:data_reweighting_ind}, but for the alternative fit, corresponding to the map shown in \cref{fig:data_map_cov}.
    }
    \label{fig:data_reweighting_cov}
\end{figure}

\begin{figure}[tp]
    \centering
    \includegraphics[width=0.45\linewidth]{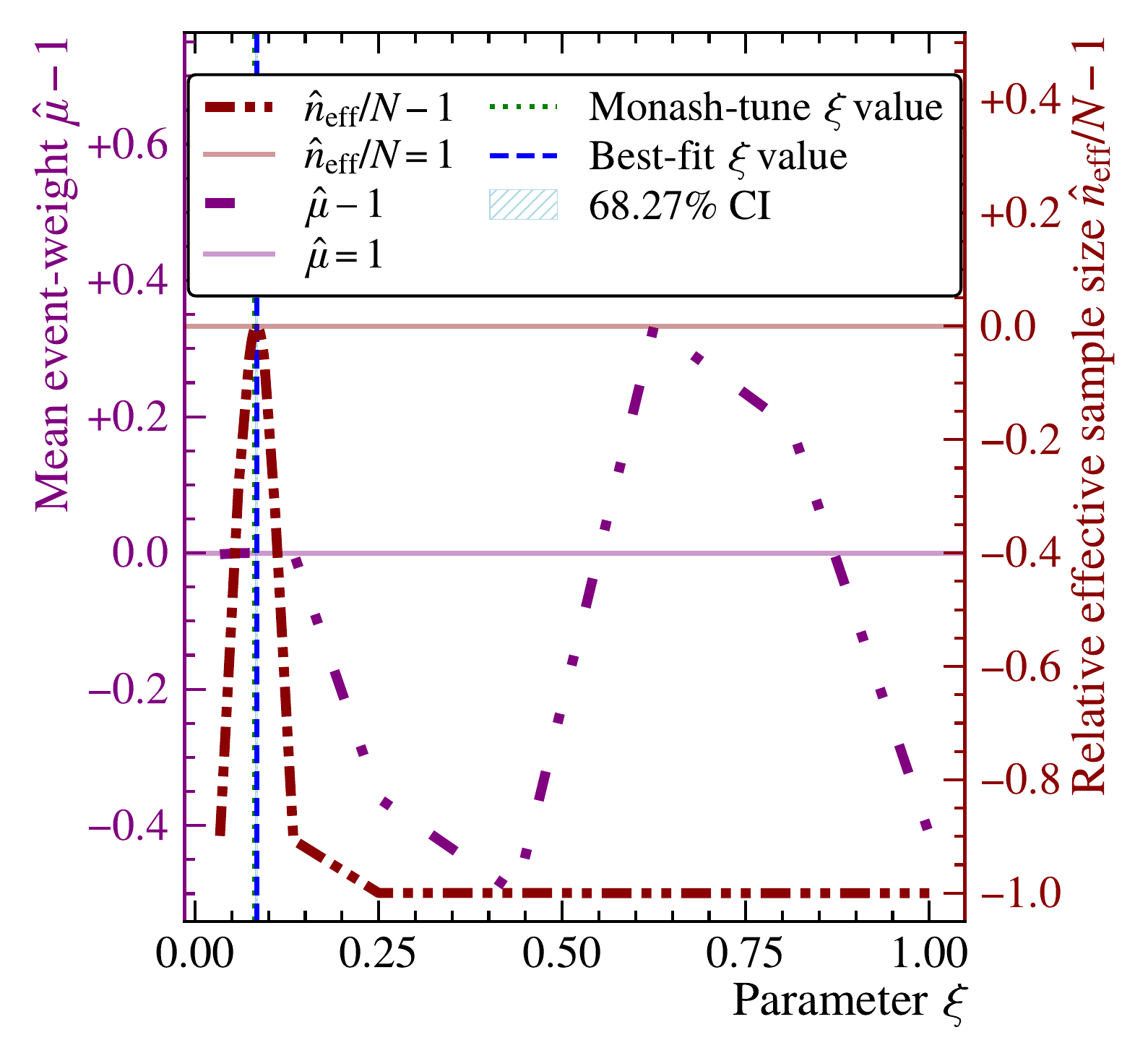}
    \includegraphics[width=0.45\linewidth]{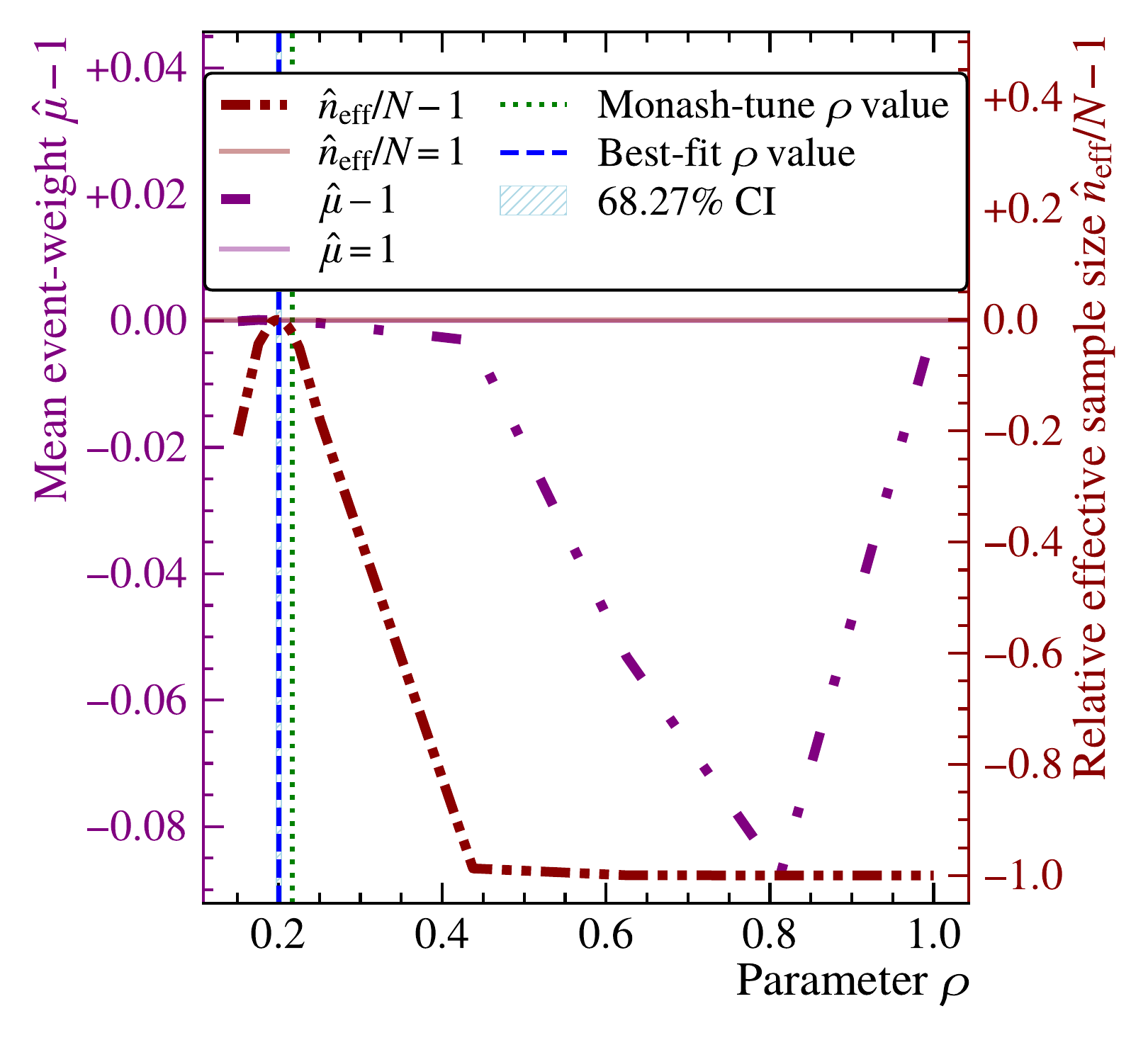}
    \includegraphics[width=0.45\linewidth]{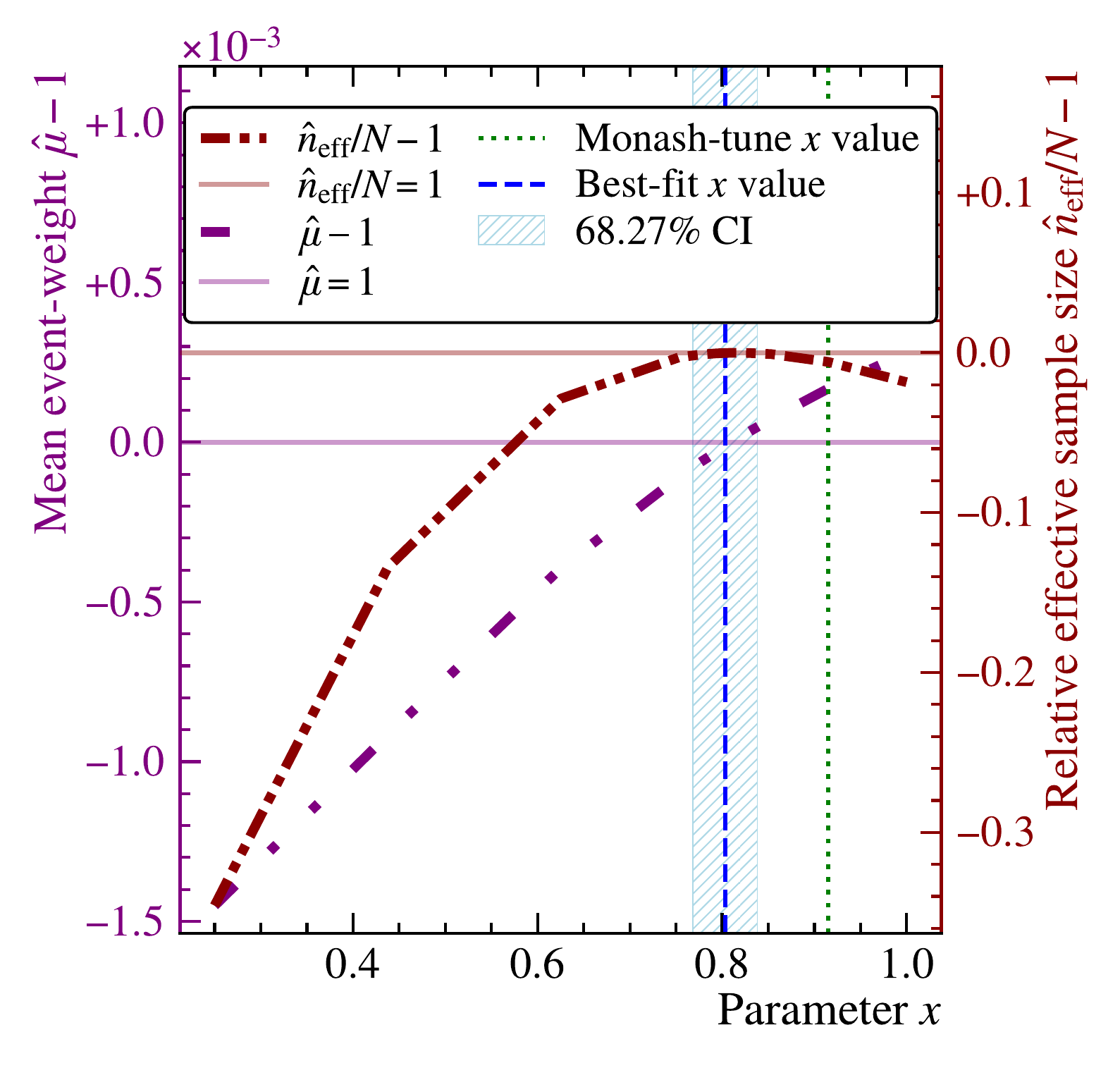}
    \includegraphics[width=0.45\linewidth]{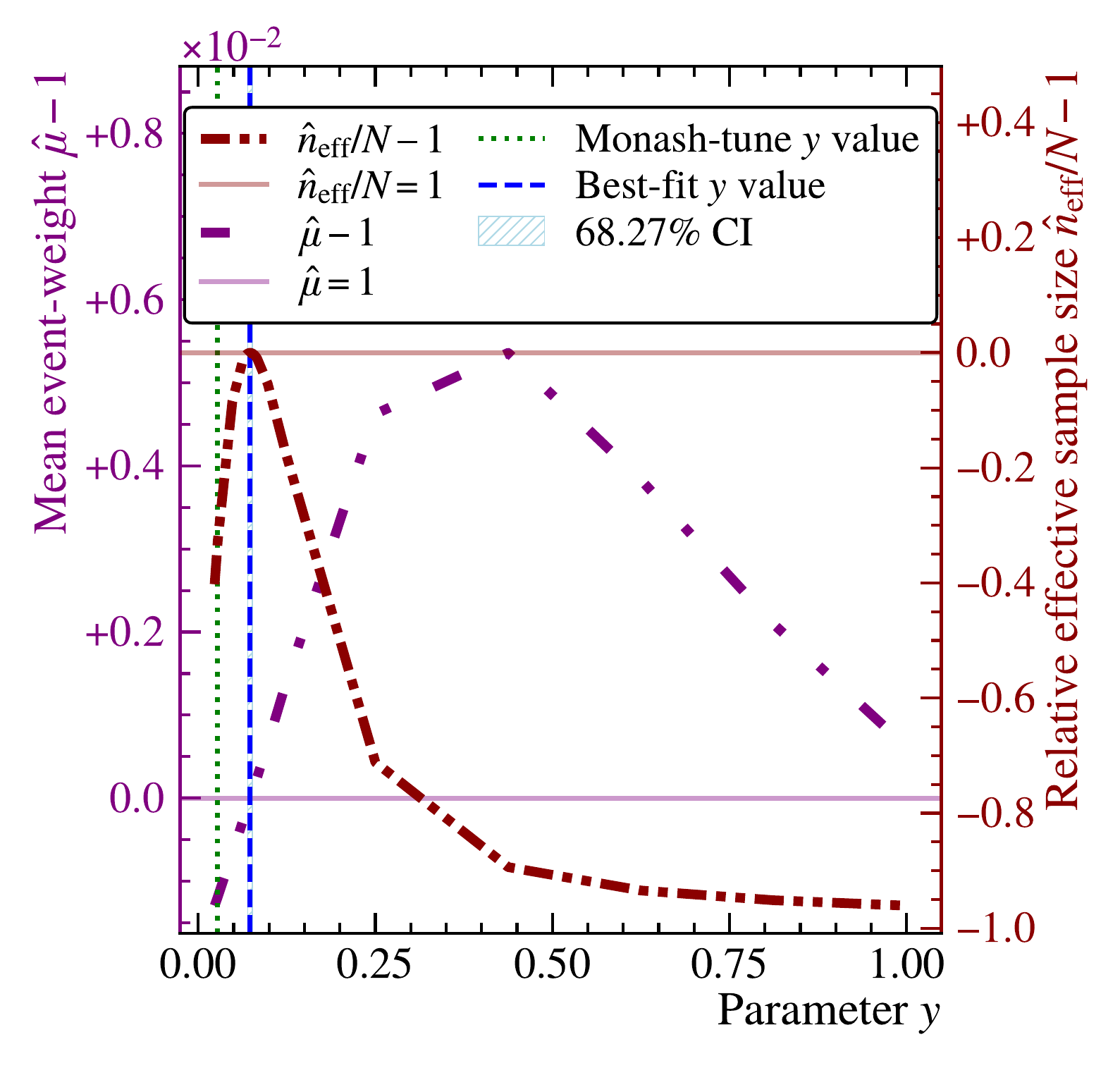}
    \caption{
        As \cref{fig:data_reweighting_cov},
        but now showing a wider range of parameter values.
    }
    \label{fig:data_reweighting_cov_wide}
\end{figure}

\begin{figure}[tp]
    \centering
    \includegraphics[width=0.45\linewidth]{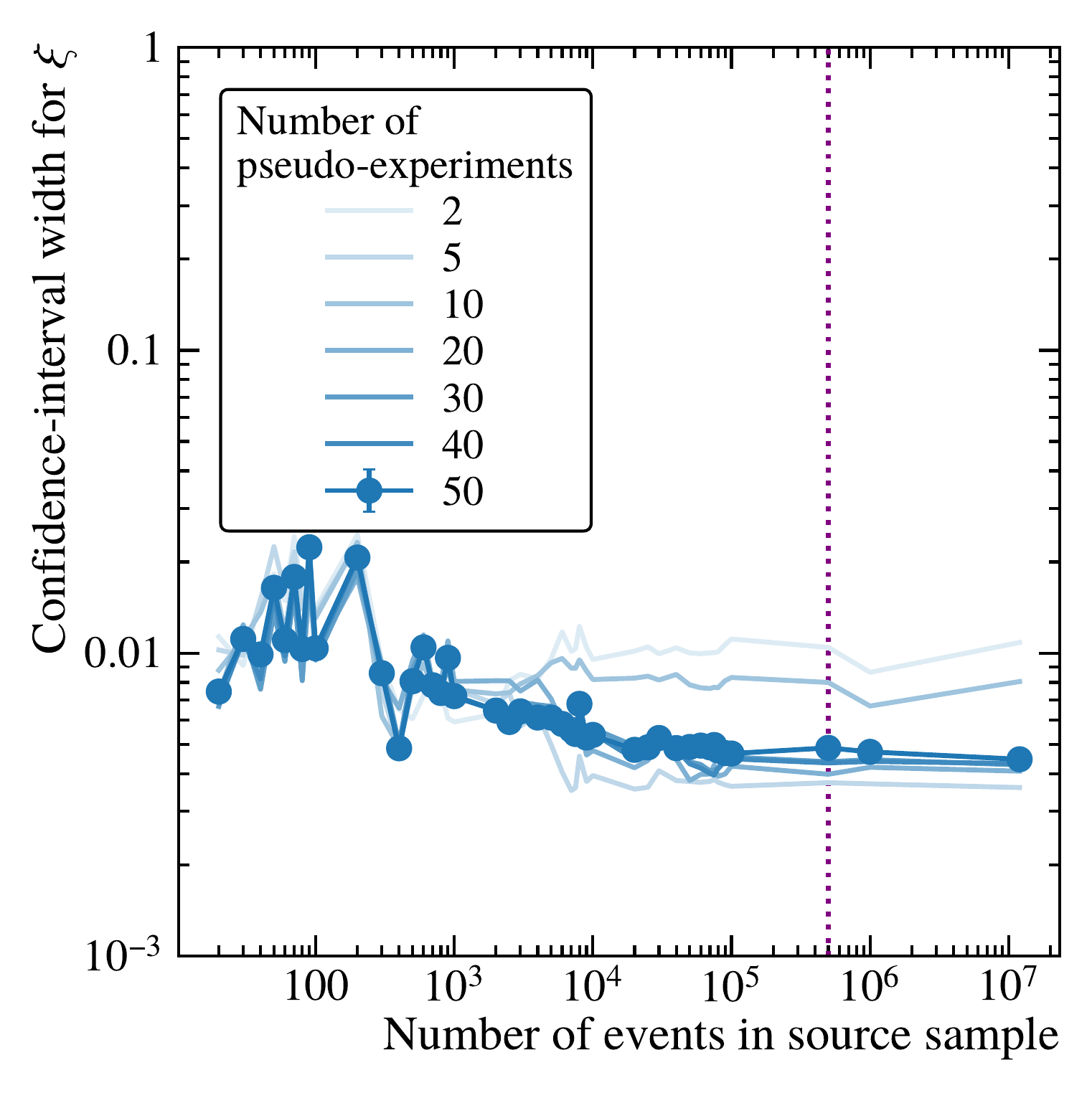}
    \includegraphics[width=0.45\linewidth]{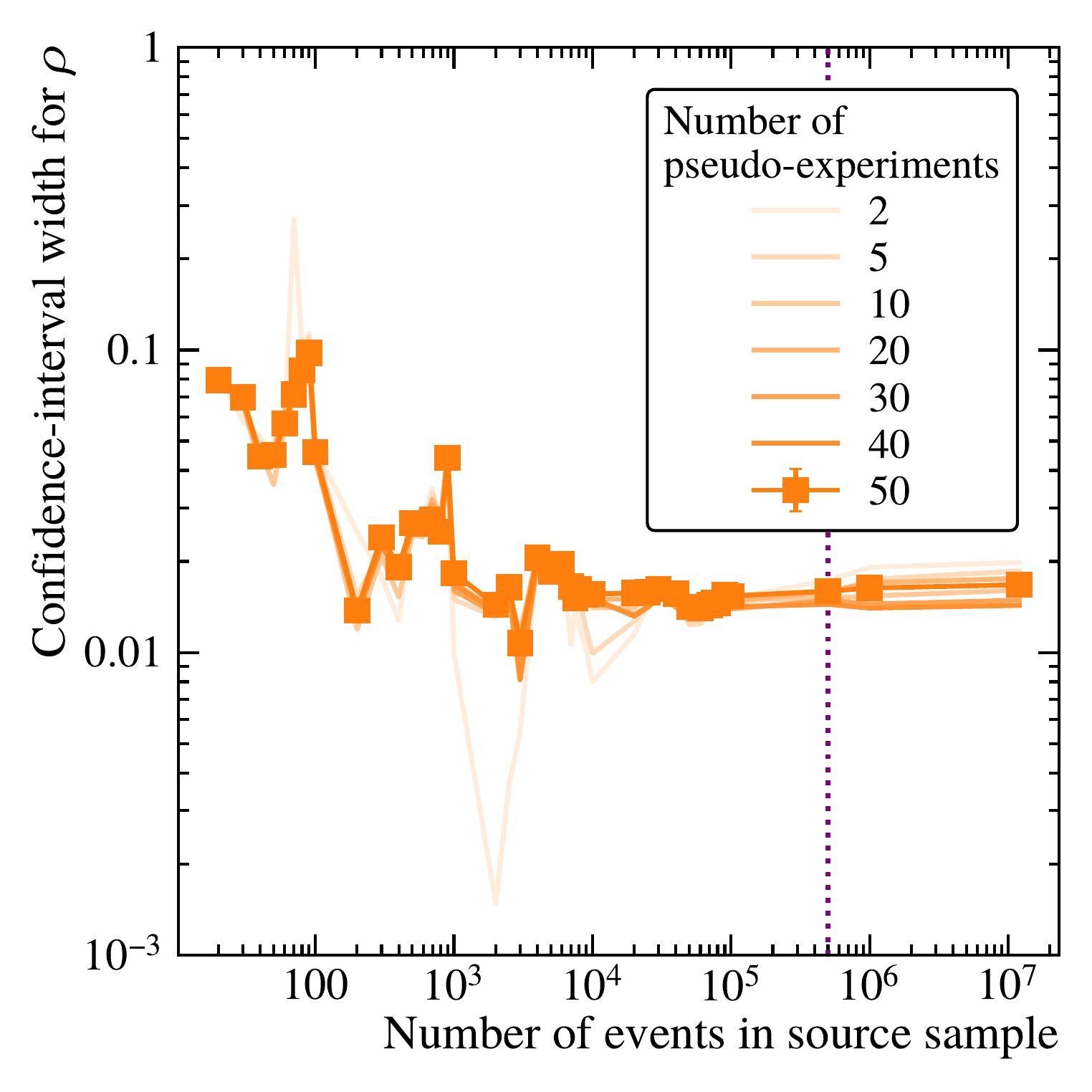}
    \includegraphics[width=0.45\linewidth]{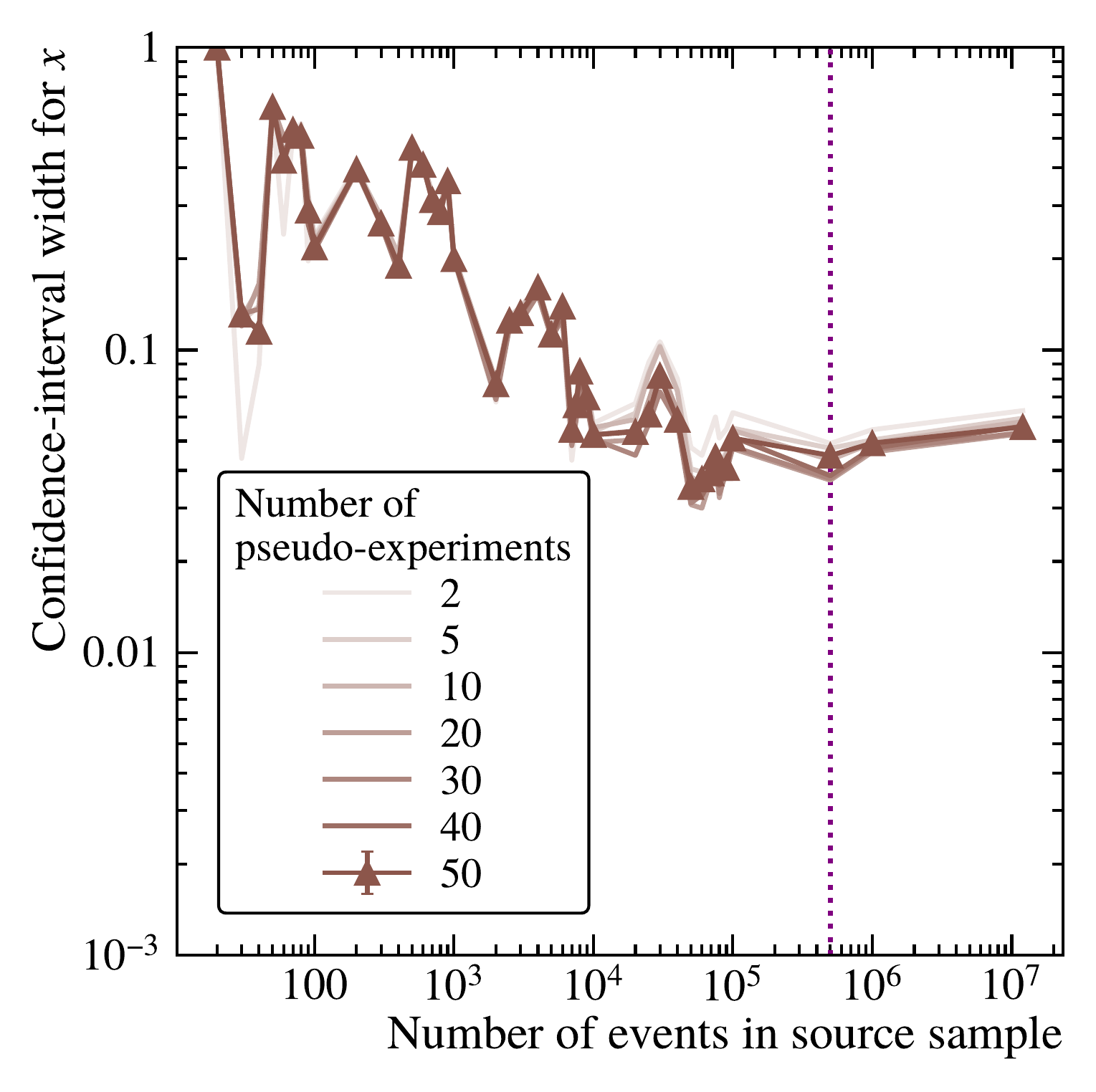}
    \includegraphics[width=0.45\linewidth]{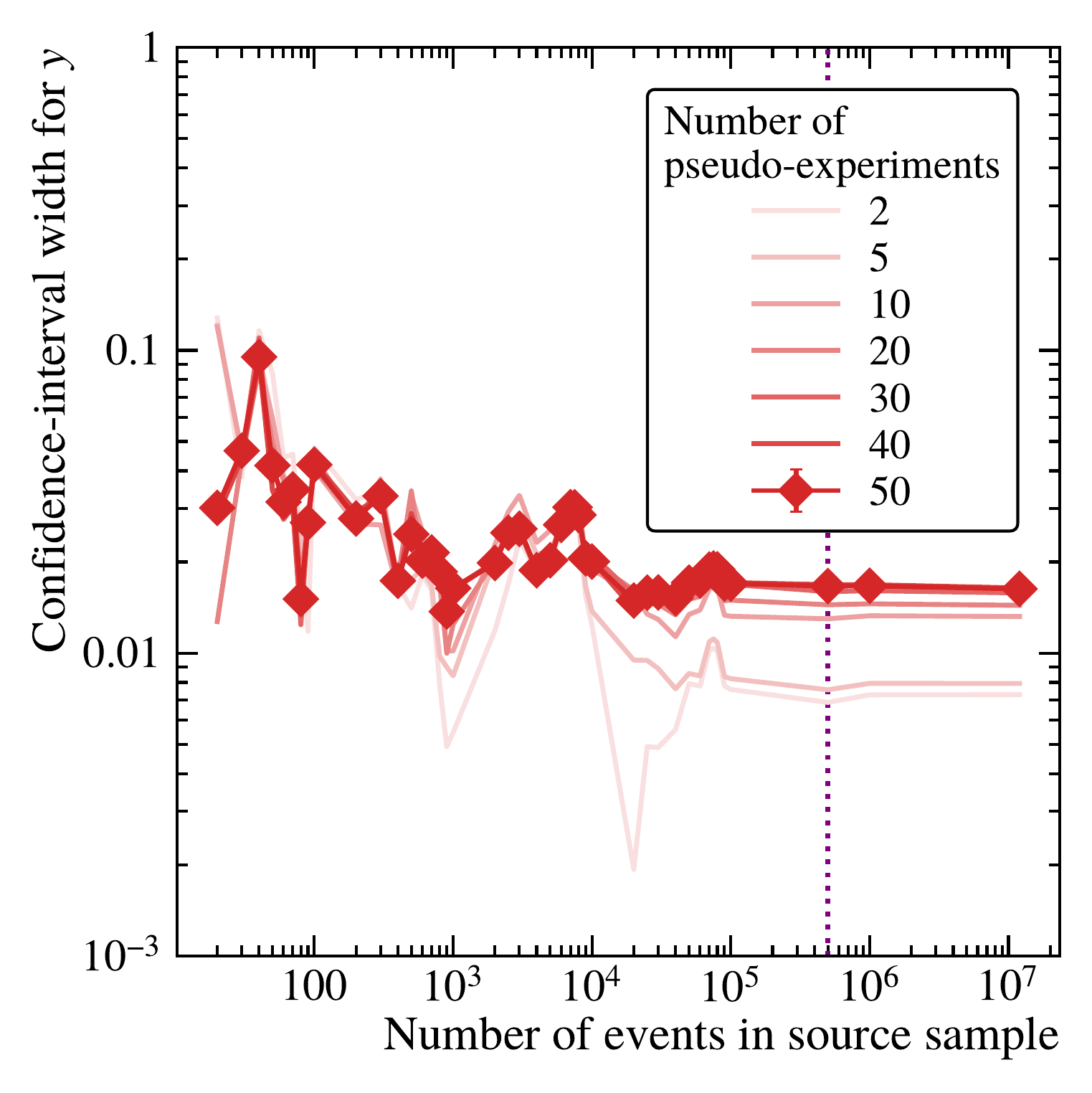}
    \caption{
        The confidence interval widths determined in the nominal fit to the Monash combination of real data (\cref{tab:monash_data}), shown as a function of source sample size using various numbers of pseudo-experiments to extract the confidence intervals.
        The panels show parameters $\xi$ (top left), $\rho$ (top right), $x$ (bottom left), and $y$ (bottom right).
        Between points on a given curve, the same pseudo-experiments are used, and each larger sample of source events contains the same events from the smaller source sample.
        Between curves, the pseudo-experiments are always drawn from the same ordered set, such that the curves with greater numbers of pseudo-experiments contain the same pseudo-experiments as the curves with fewer.
        Points are not, therefore, completely statistically independent from one another.
        The vertical dotted purple lines show the number of events in the source sample used in \cref{fig:data_map_ind,fig:data_quantiles_ind,fig:data_reweighting_ind}.
    }
    \label{fig:data_source_widths_ind}
\end{figure}

\begin{figure}[tp]
    \centering
    \includegraphics[width=0.45\linewidth]{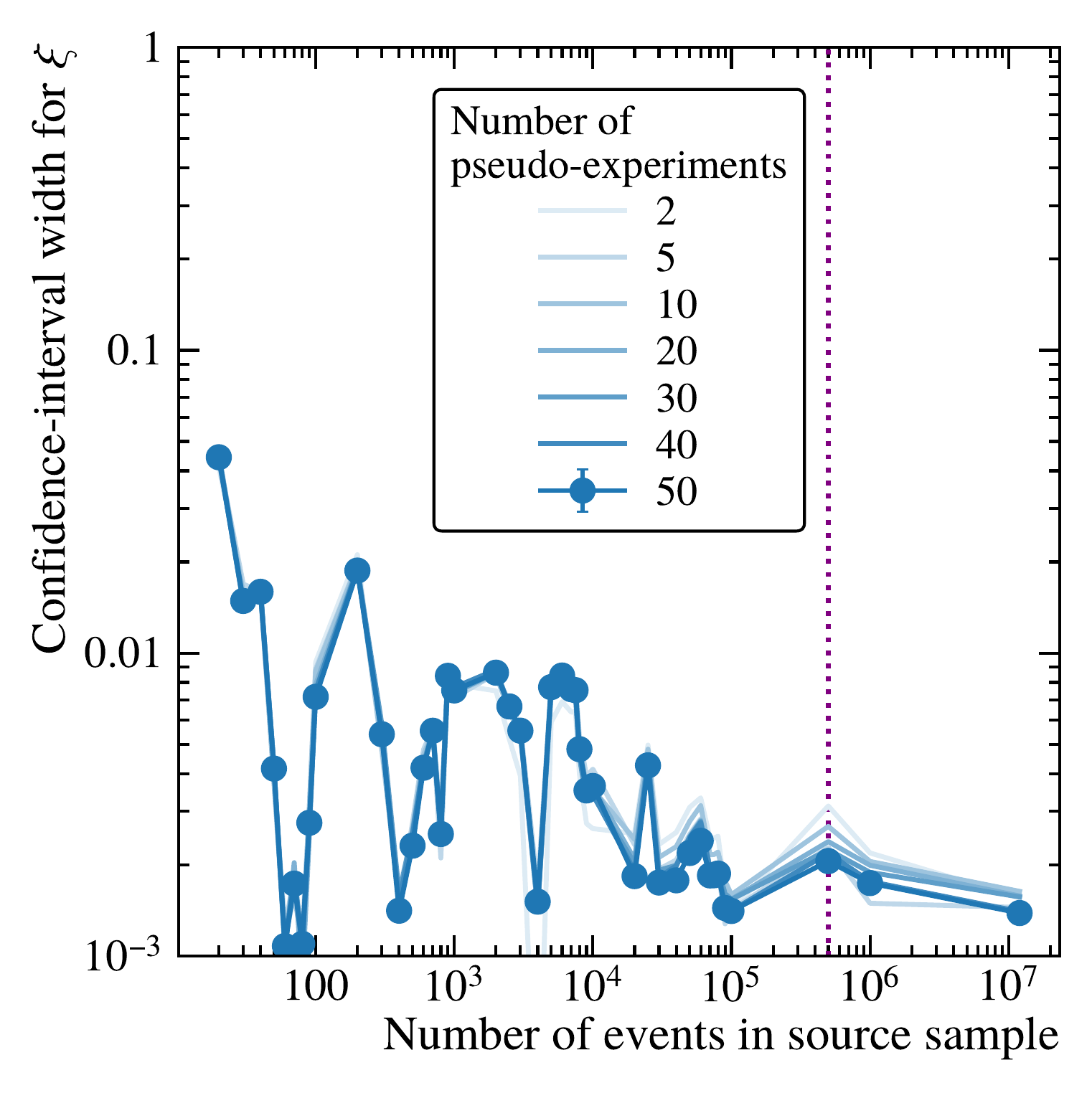}
    \includegraphics[width=0.45\linewidth]{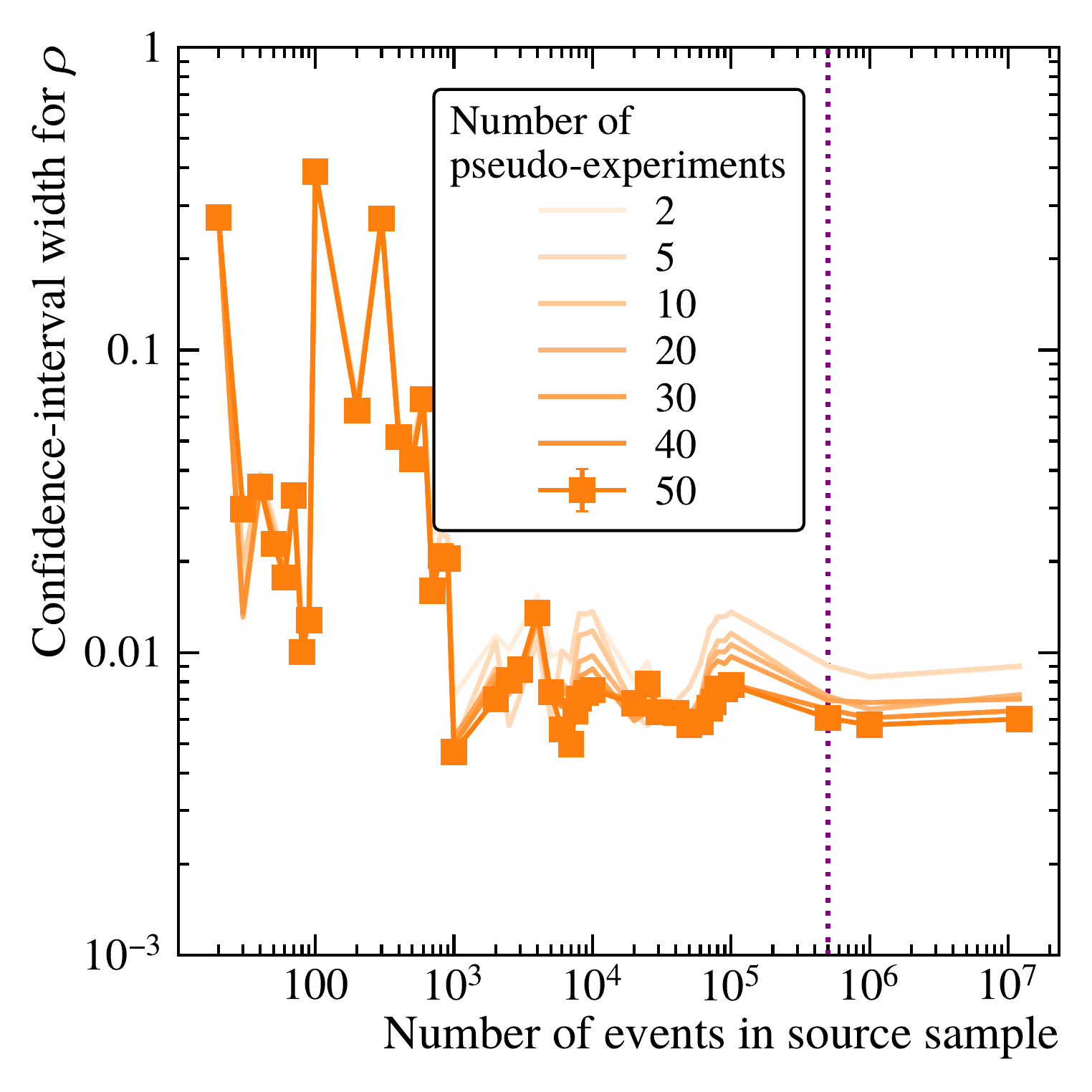}
    \includegraphics[width=0.45\linewidth]{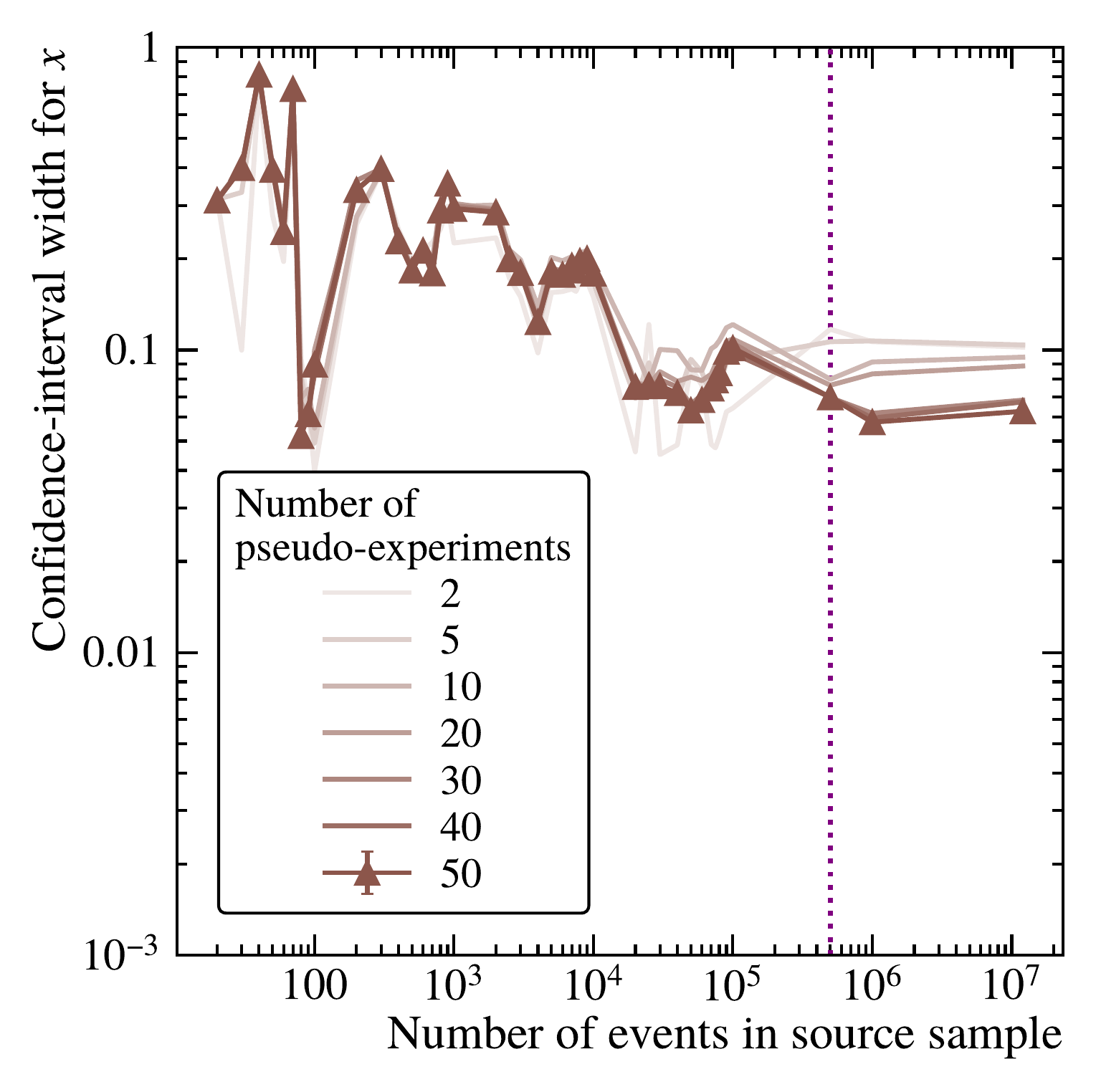}
    \includegraphics[width=0.45\linewidth]{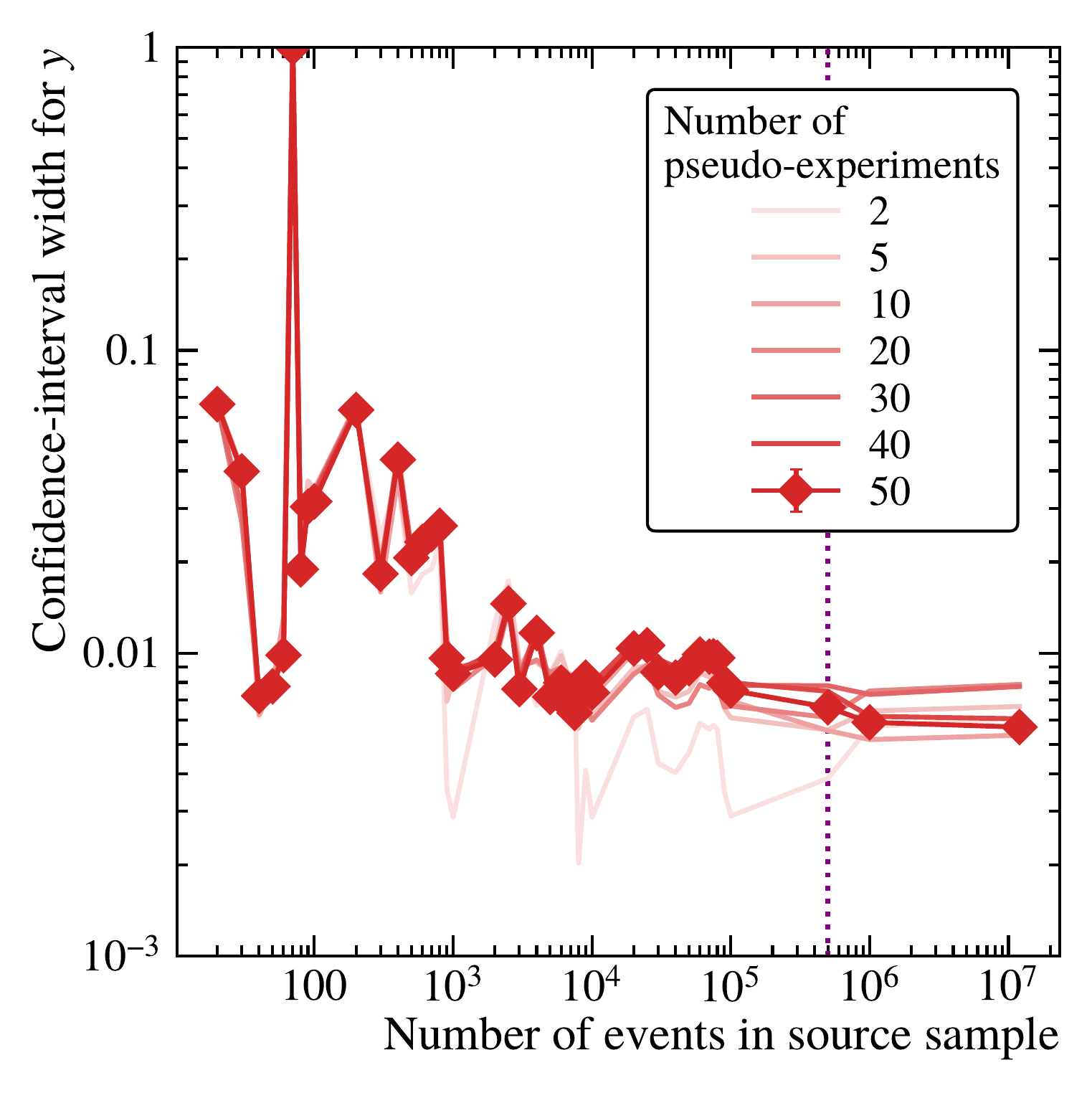}
    \caption{
        As \cref{fig:data_source_widths_ind}, but for the alternative fit. The vertical dotted purple lines show the number of events in the source sample used in \cref{fig:data_map_cov,fig:data_quantiles_cov,fig:data_reweighting_cov}.
    }
    \label{fig:data_source_widths_cov}
\end{figure}

\begin{figure}[tp]
    \centering
    \includegraphics[width=0.45\linewidth]{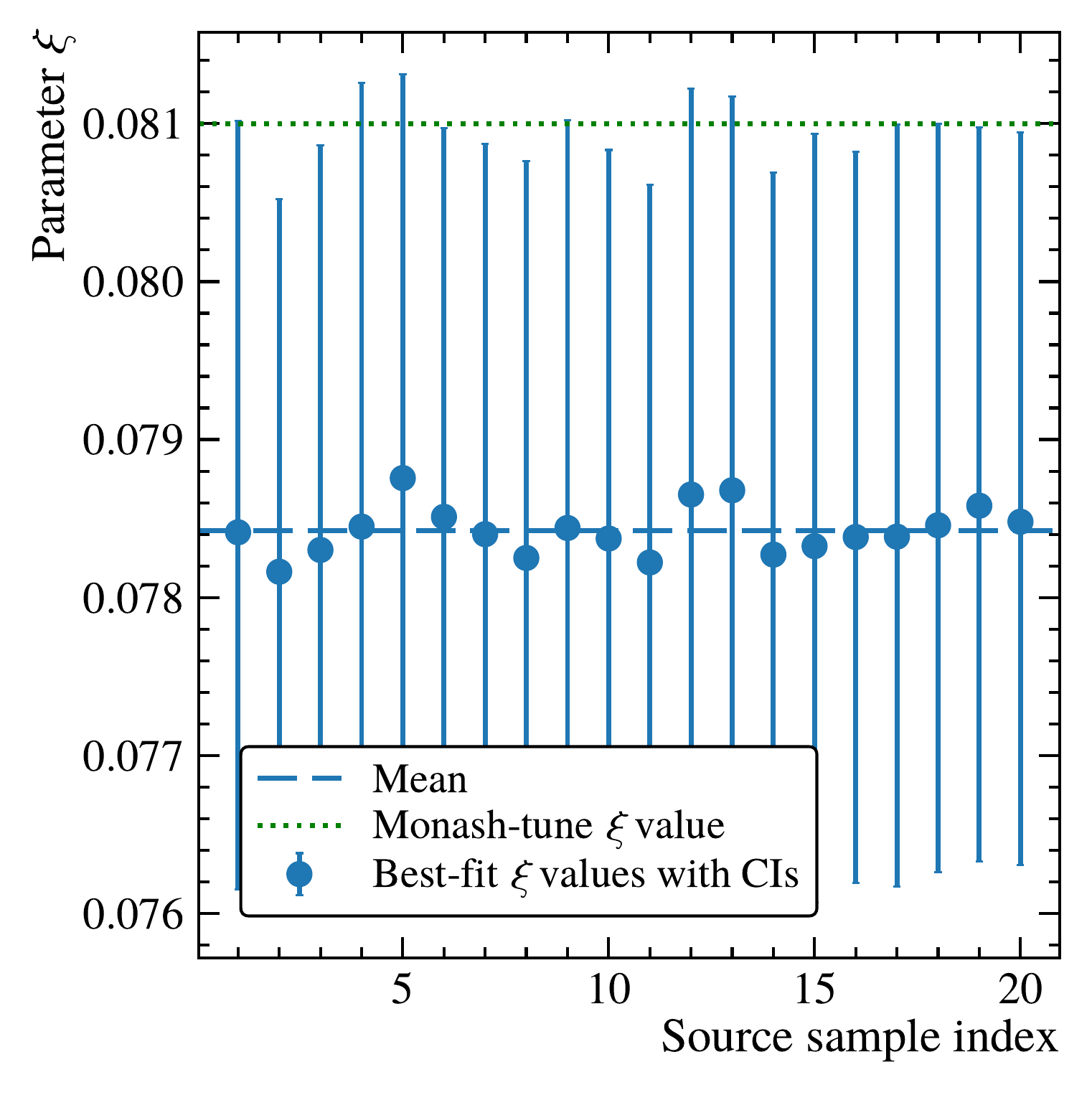}
    \includegraphics[width=0.45\linewidth]{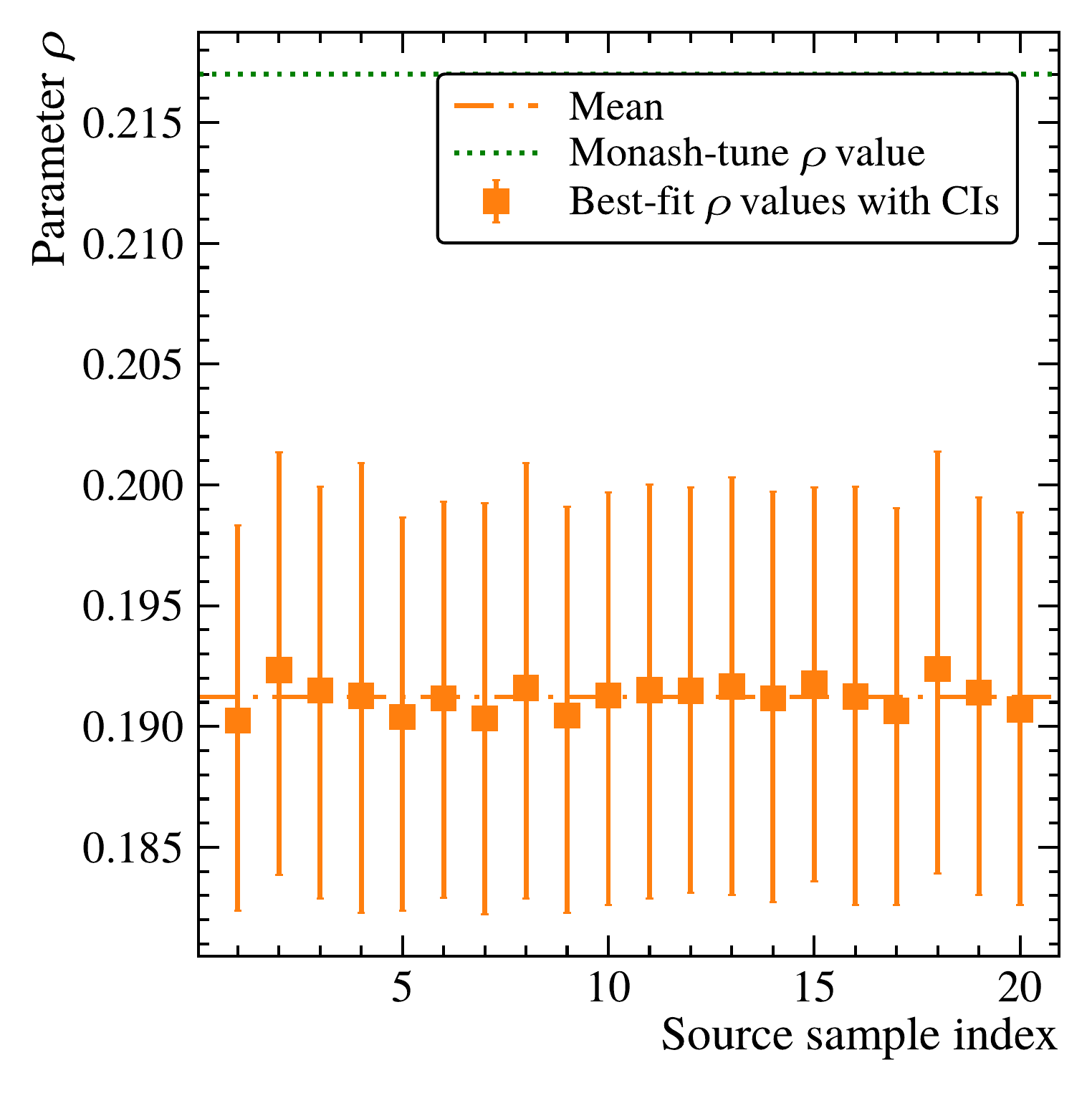}
    \includegraphics[width=0.45\linewidth]{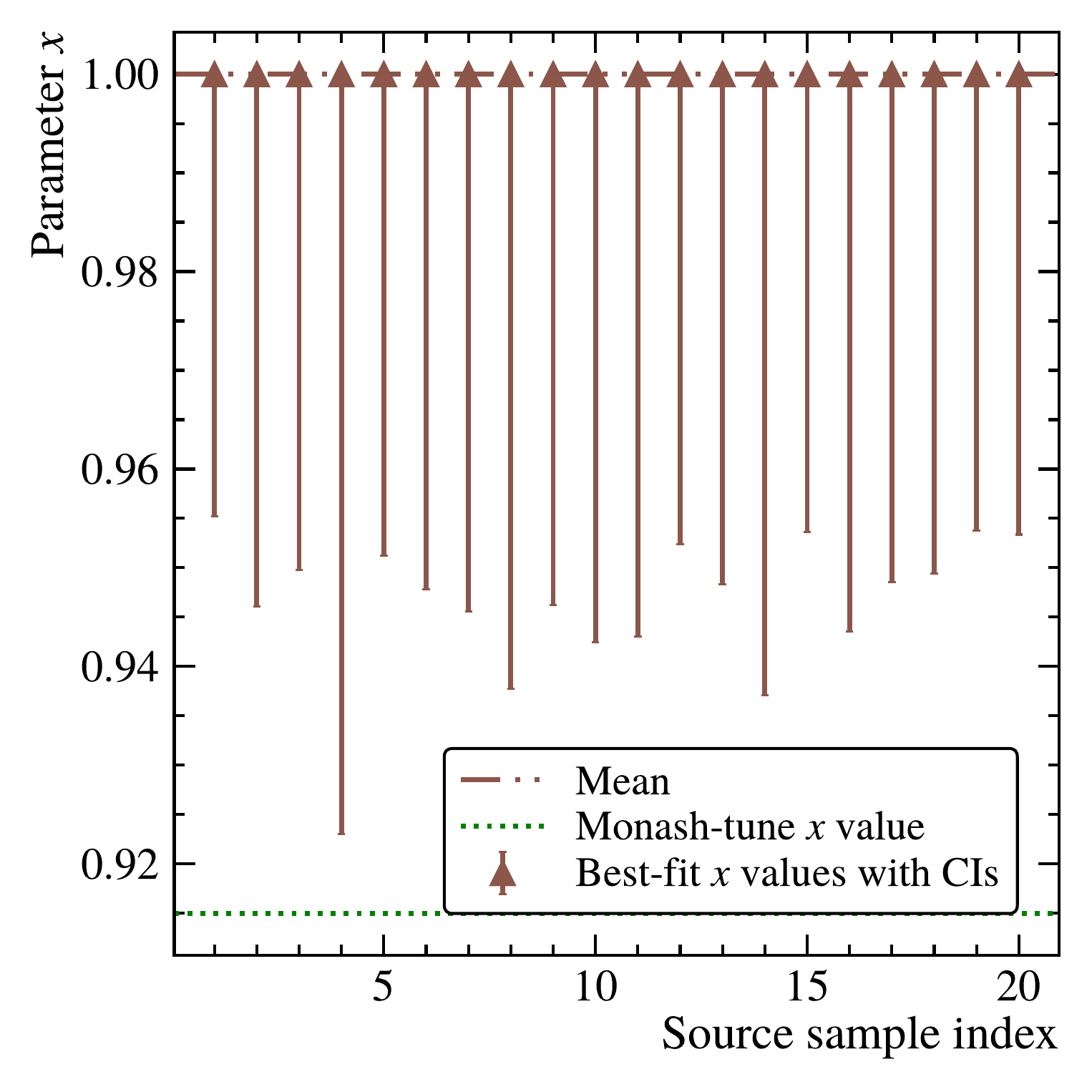}
    \includegraphics[width=0.45\linewidth]{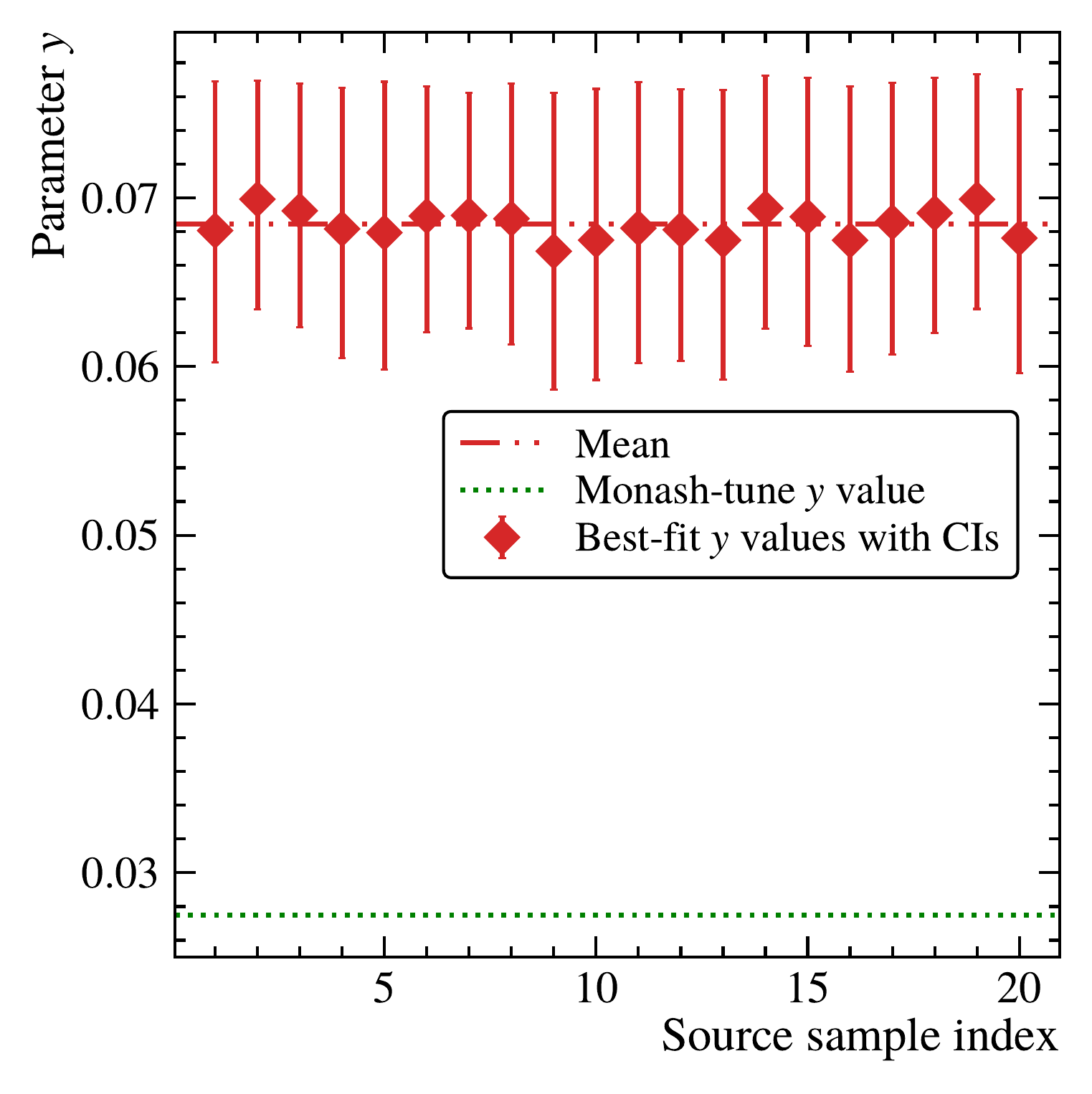}
    \caption{
        The best-fit values and confidence intervals determined in the nominal fit to the Monash combination of real data (\cref{tab:monash_data}), shown with their means (horizontal dashed lines), fitting \nReplica independent source samples of \nSevtsData events each and using an identical \nConfidence pseudo-experiments, such that the only statistical variation between the points comes from the set of source events.
        The panels show parameters $\xi$ (top left), $\rho$ (top right), $x$ (bottom left), and $y$ (bottom right).
        The first (leftmost) source sample is that used in \cref{fig:data_map_ind,fig:data_quantiles_ind,fig:data_reweighting_ind}.
        The horizontal dotted green lines show the Monash-tune values \eqmonash.
    }
    \label{fig:data_replicas_ind}
\end{figure}

\begin{figure}[tp]
    \centering
    \includegraphics[width=0.45\linewidth]{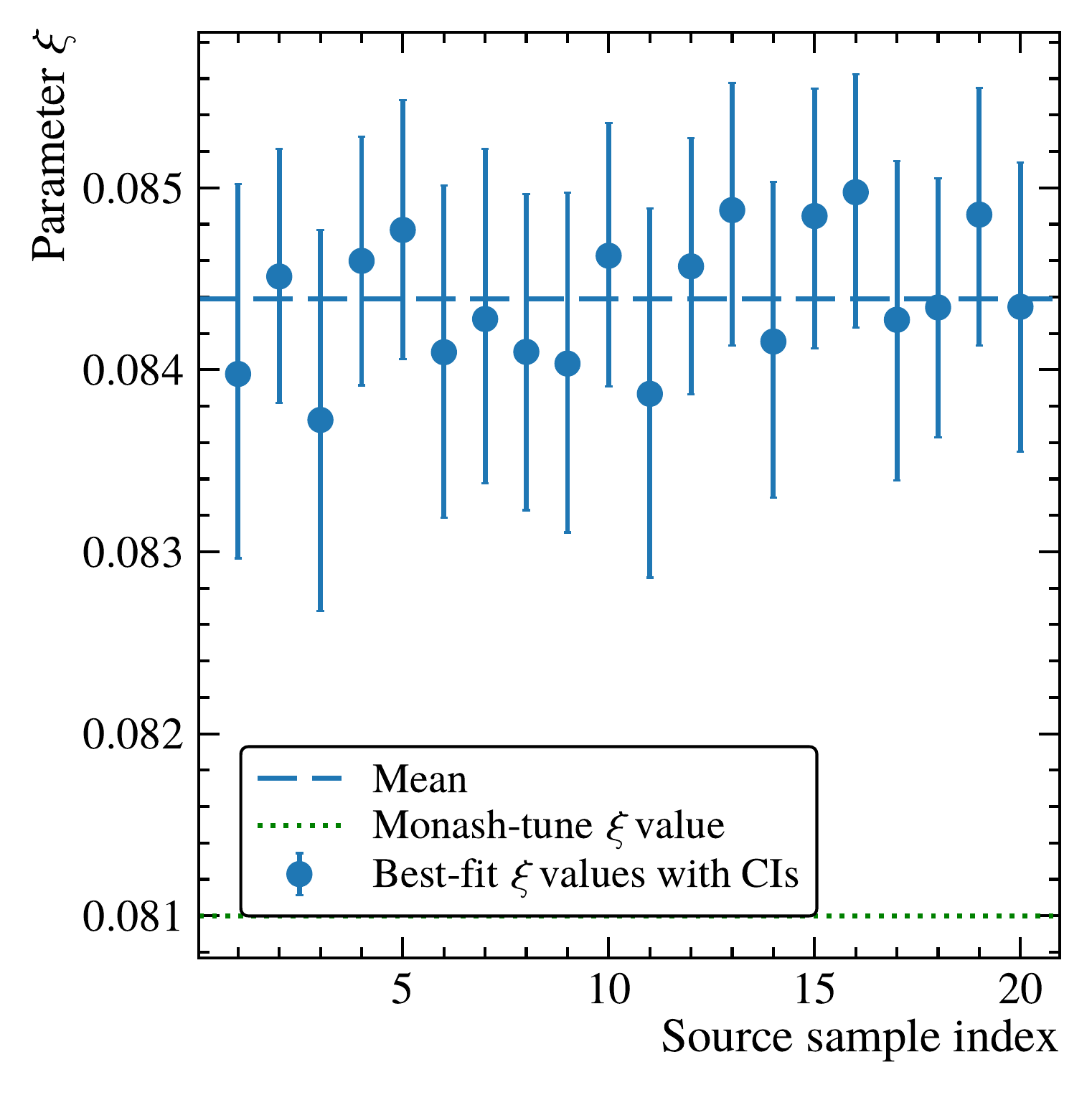}
    \includegraphics[width=0.45\linewidth]{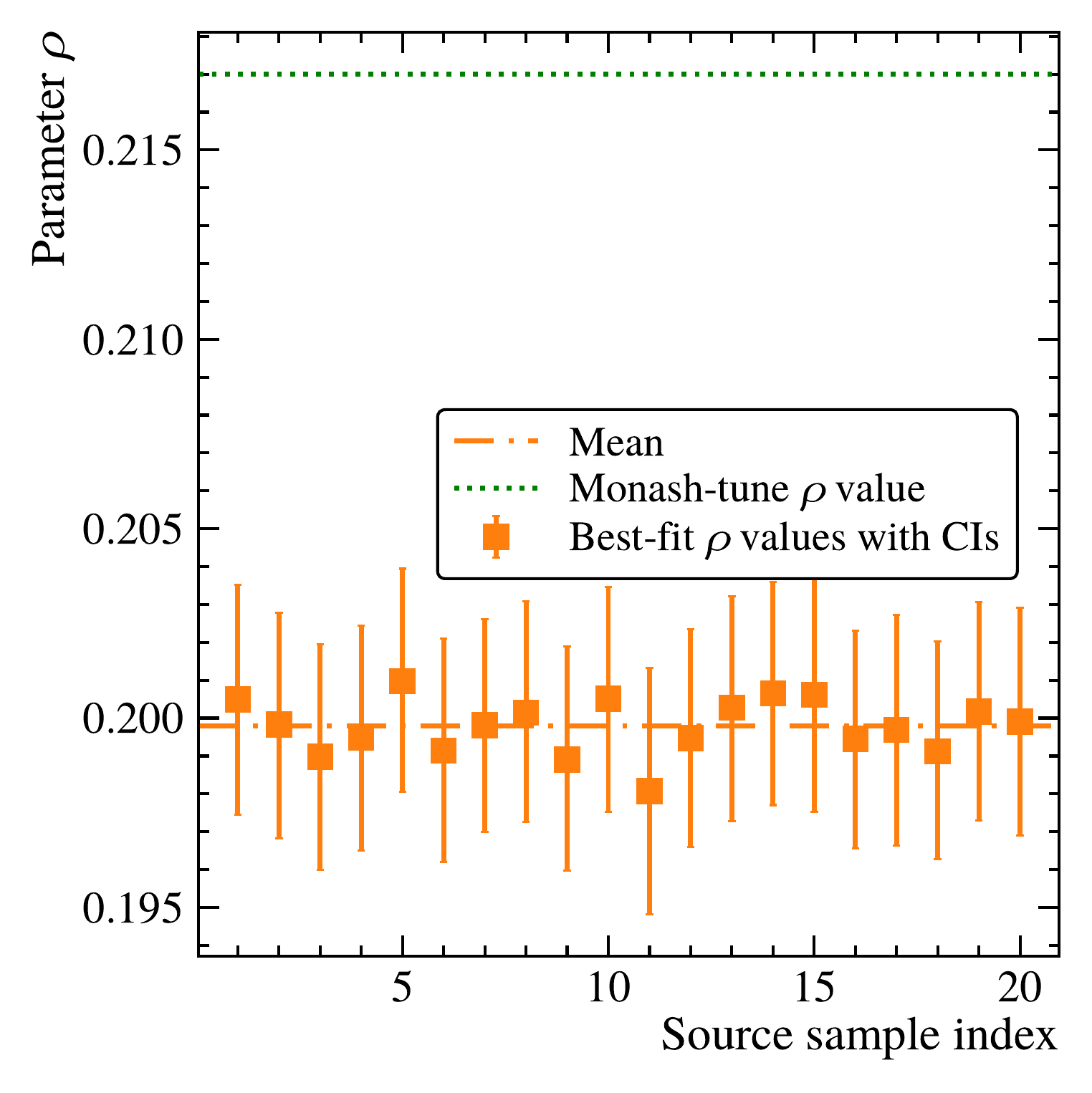}
    \includegraphics[width=0.45\linewidth]{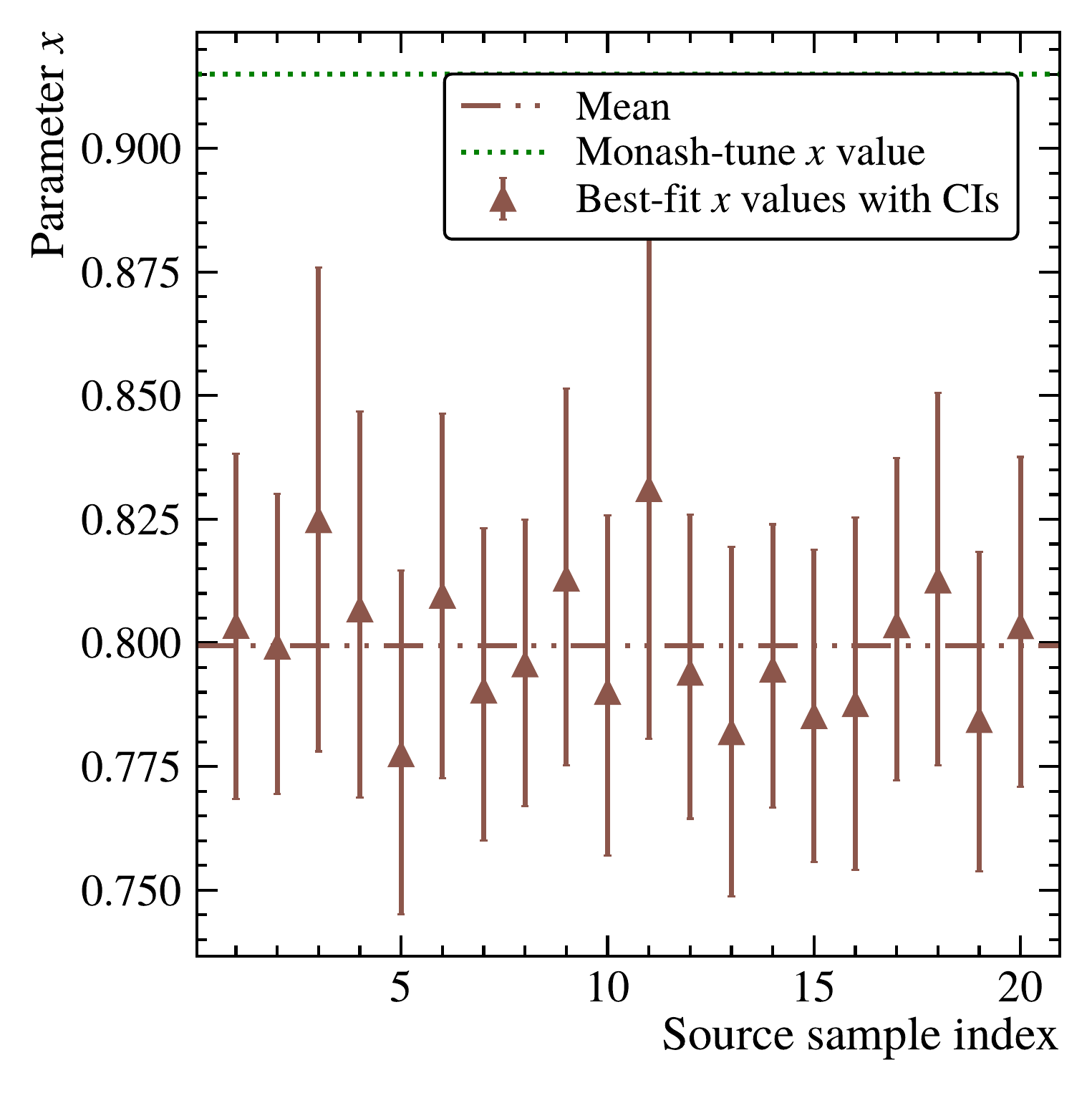}
    \includegraphics[width=0.45\linewidth]{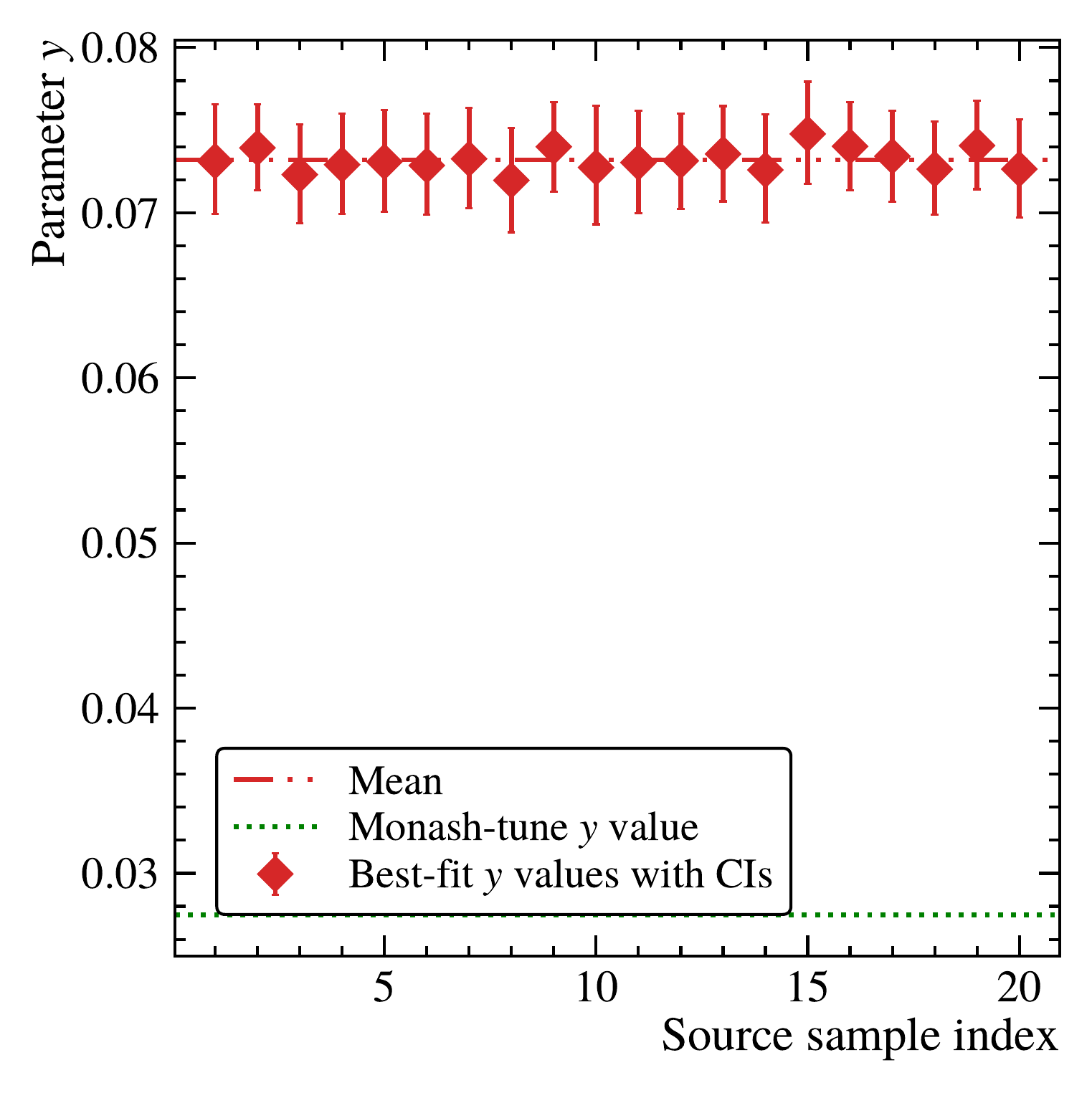}
    \caption{
        As \cref{fig:data_replicas_ind}, but for the alternative fit.
        The first (leftmost) source sample is that used in \cref{fig:data_map_cov,fig:data_quantiles_cov,fig:data_reweighting_cov}.
    }
    \label{fig:data_replicas_cov}
\end{figure}

The confidence interval extractions are shown in \cref{fig:data_quantiles_ind,fig:data_quantiles_ind_wide,fig:data_quantiles_cov,fig:data_quantiles_cov_wide}.
The reweighting support for the test-statistic map and confidence-interval extraction is shown in \cref{fig:data_reweighting_ind,fig:data_reweighting_ind_wide,fig:data_reweighting_cov,fig:data_reweighting_cov_wide}; both $\meanw$ and $\neff/N$ are sufficiently close to 1 in \cref{fig:data_reweighting_ind,fig:data_reweighting_cov} to give confidence in our application of reweighting and in our results near the \tbeta confidence intervals (while numerical results are suspect when applied over the much larger ranges shown in \cref{fig:data_quantiles_ind_wide,fig:data_reweighting_ind_wide,fig:data_quantiles_cov_wide,fig:data_reweighting_cov_wide}).
The confidence interval widths as a function of the size of the source sample are shown in \cref{fig:data_source_widths_ind,fig:data_source_widths_cov}; the results shown in \cref{sec:results} can be seen to come from a region of stability in the curves, and their robustness against fluctuations in the source sample is further illustrated in \cref{fig:data_replicas_ind,fig:data_replicas_cov}.

\begin{figure}[tp]
    \centering
    \includegraphics[width=0.45\linewidth]{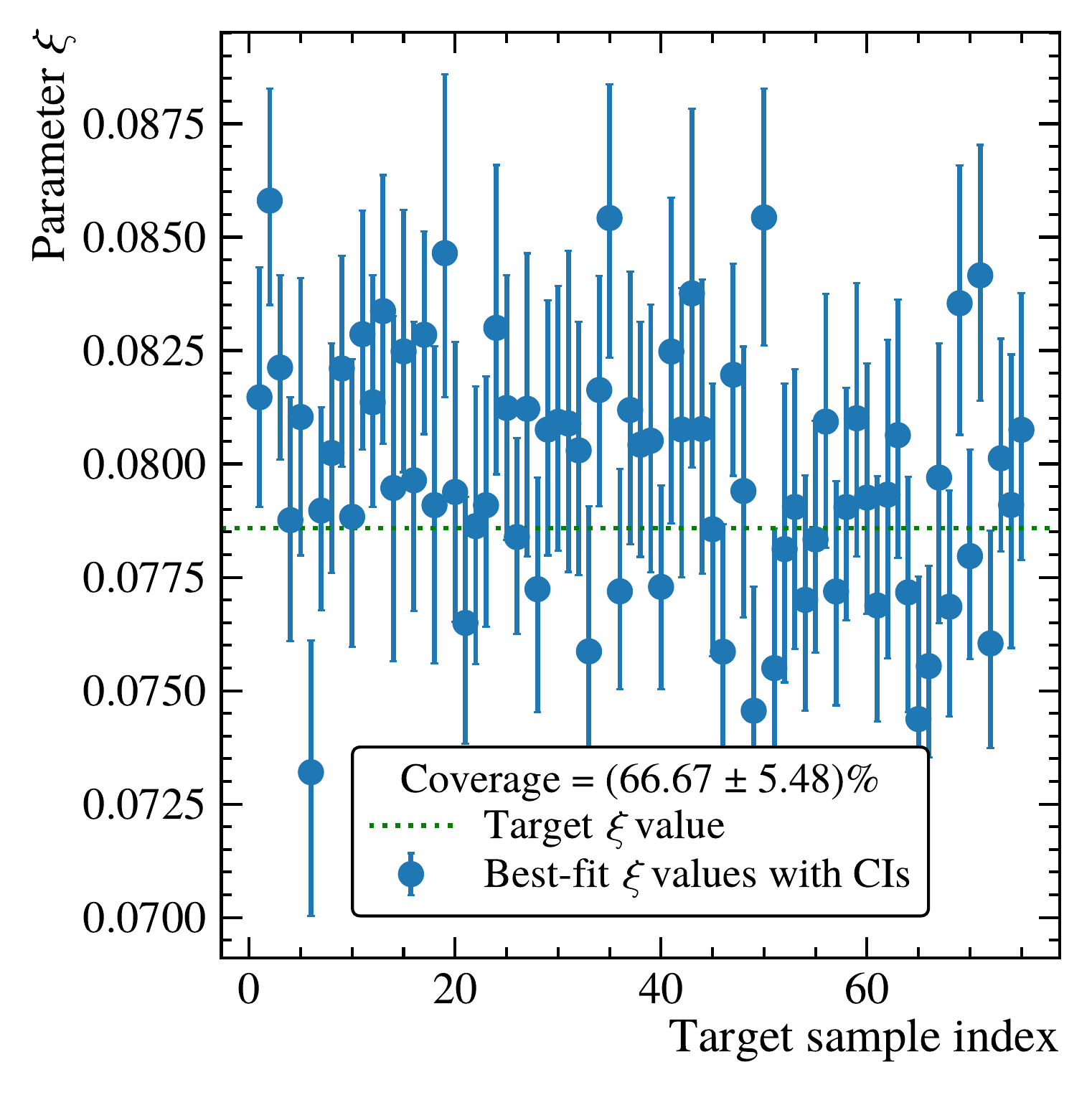}
    \includegraphics[width=0.45\linewidth]{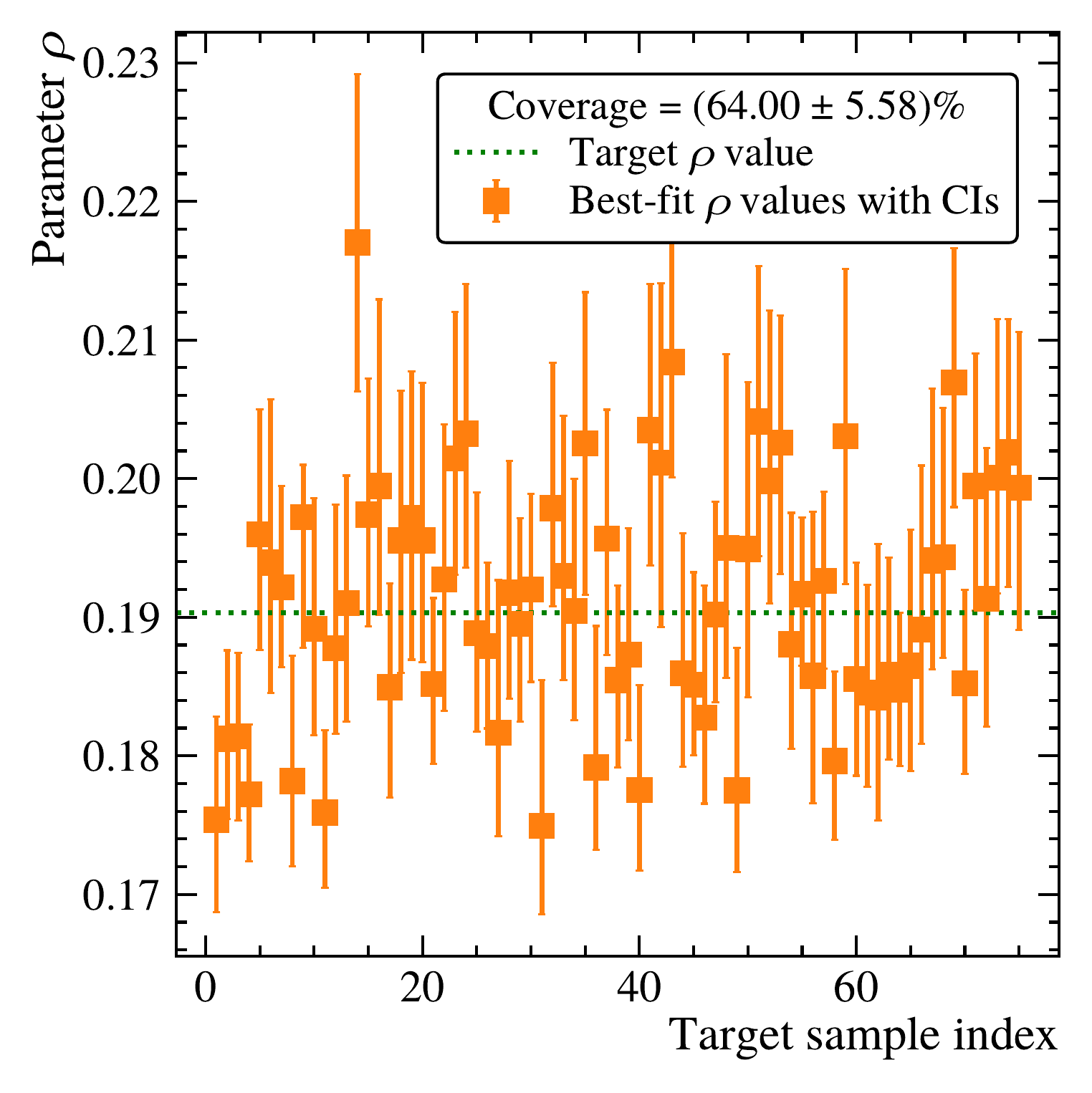}
    \includegraphics[width=0.45\linewidth]{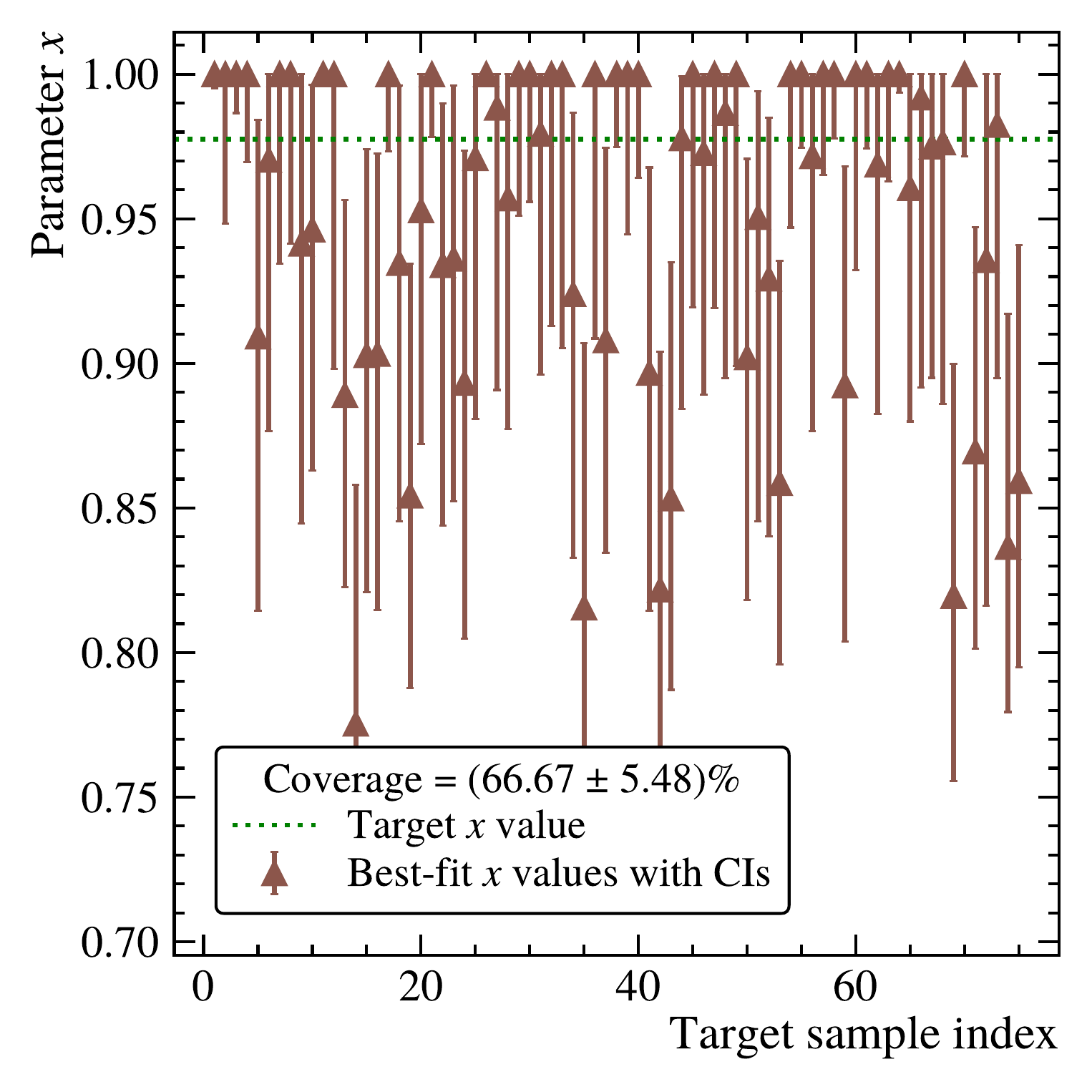}
    \includegraphics[width=0.45\linewidth]{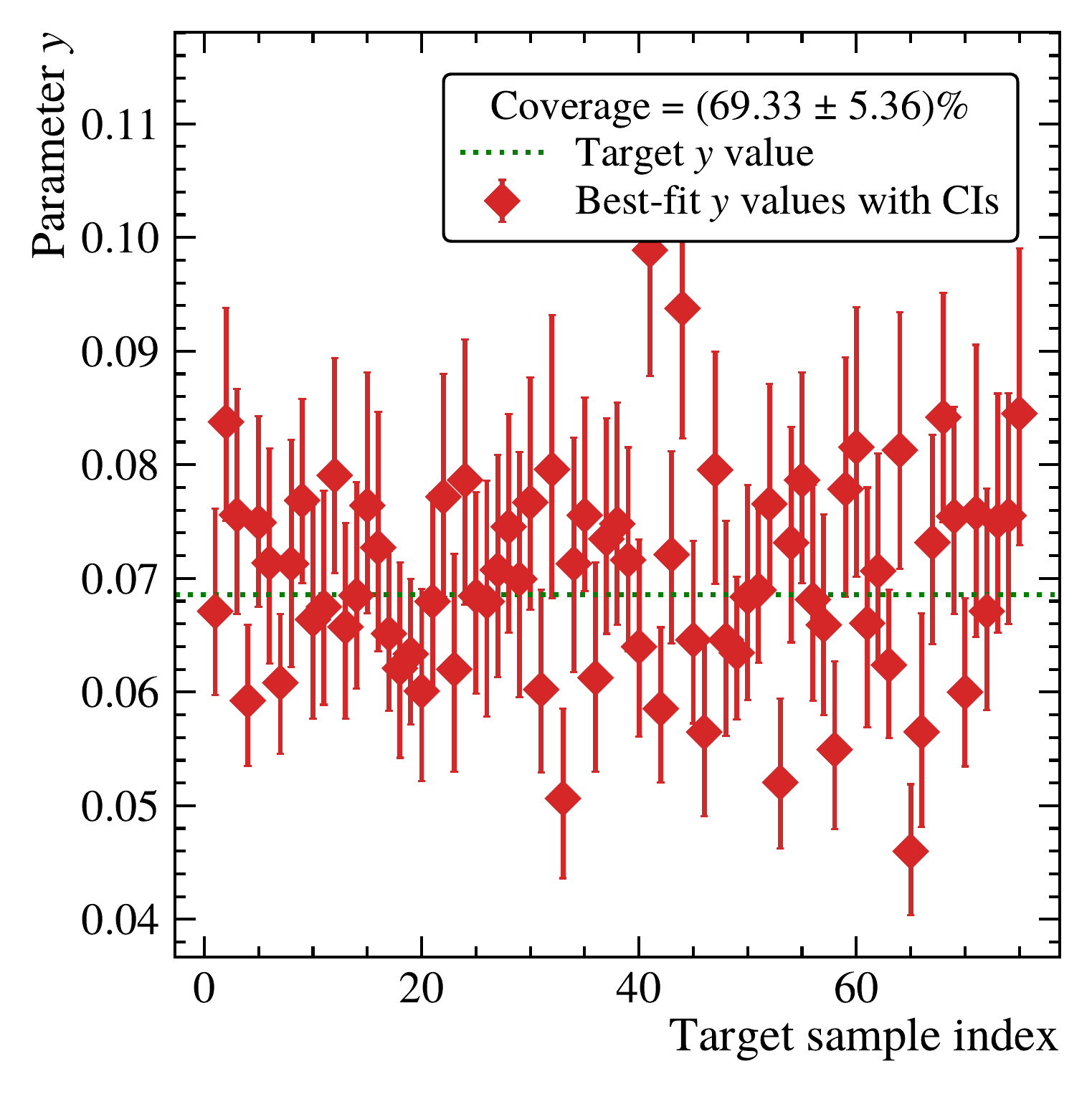}
    \caption{
        The coverage from repeated nominal fits of a sample of \nSevtsData source \pythia events, generated with the best-fit hadronization-flavor parameter values from the initial fit, to \nCoverage artificial data samples generated at the midpoints of the nominal confidence intervals presented in \cref{tab:results}, each time using the same source sample but an independent artificial data sample and an independent set of \nConfidence pseudo-experiments.
        The artificial data is generated by smearing the particle multiplicity means of a single sample of \nTevtsSmeared \pythia events with a \normal distribution; the pseudo-experiments are in each case generated with samples of \pythia events with an appropriate size to expect the same variance in the calculated means across repeated samples.
        The panels show parameters $\xi$ (top left), $\rho$ (top right), $x$ (bottom left), and $y$ (bottom right).
        The central value and confidence interval from each fit are shown as a point and \uncertainty bars, respectively.
        The dotted green lines show the values of the parameters used to estimate the mean values of the target observables.
        The profiled coverage values, together with the \uncertainty from only using \nCoverage target artificial data samples, are shown in the legend for each parameter.
    }
    \label{fig:data_coverage_ind}
\end{figure}

\begin{figure}[tp]
    \centering
    \includegraphics[width=0.45\linewidth]{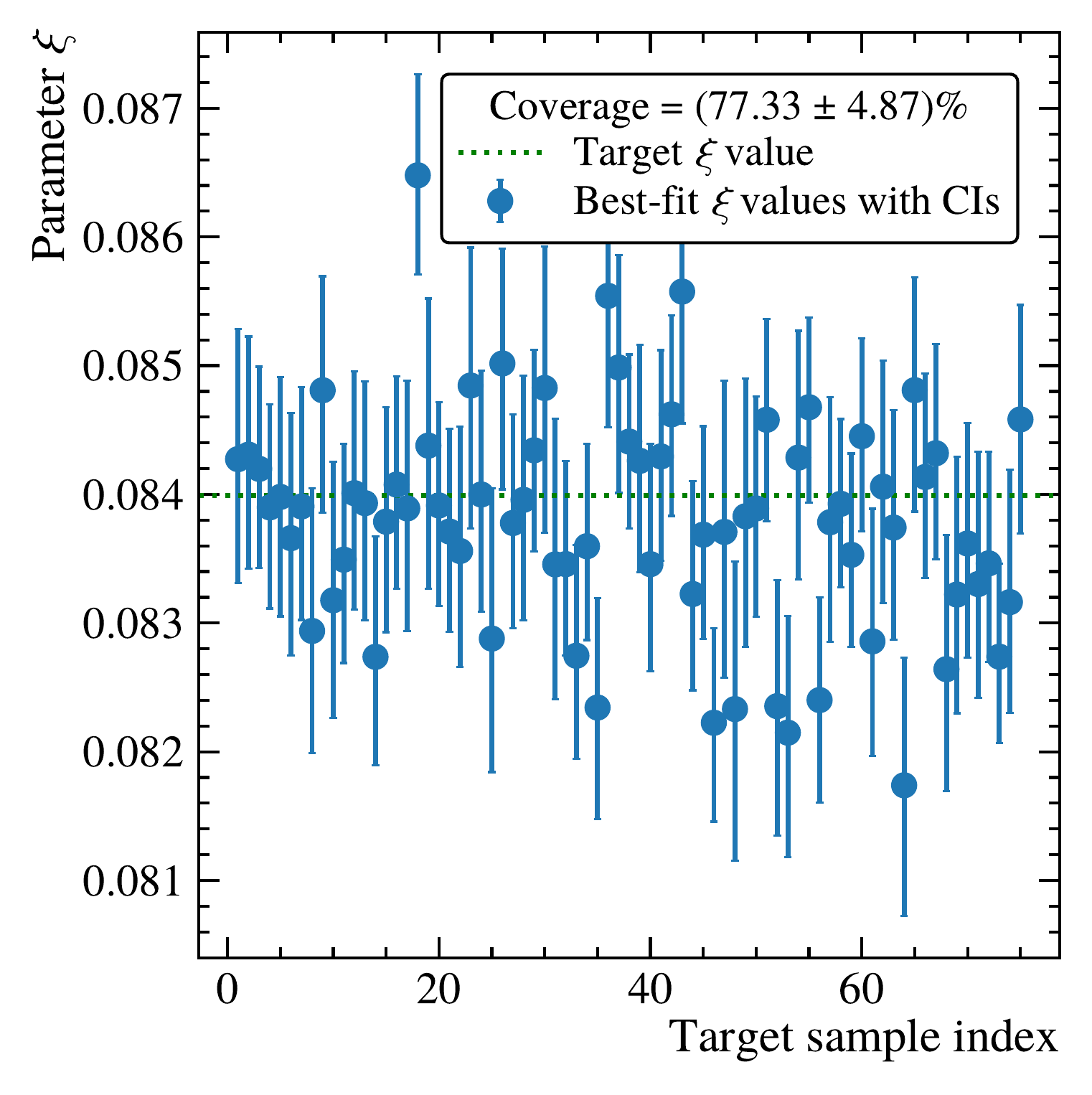}
    \includegraphics[width=0.45\linewidth]{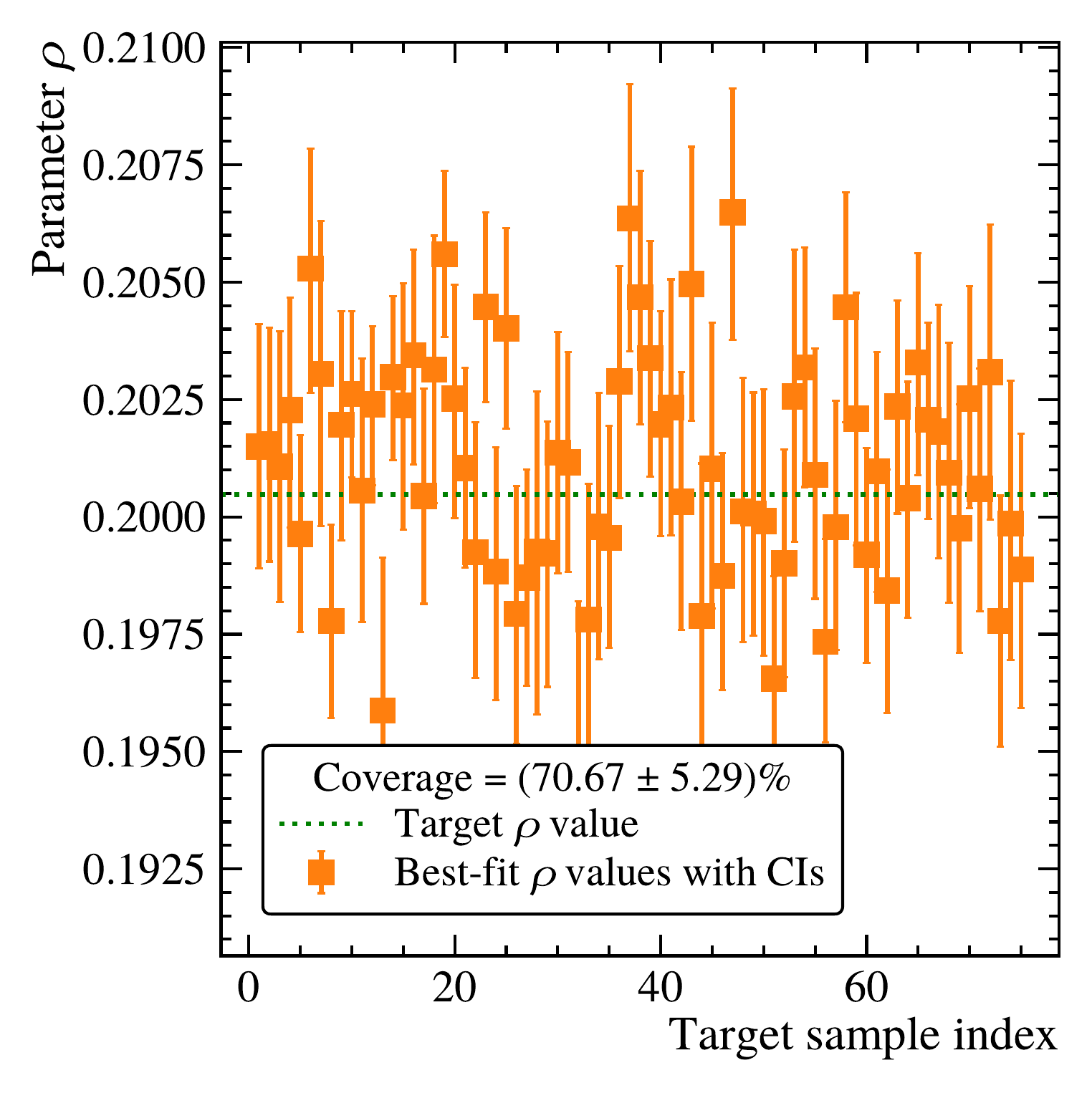}
    \includegraphics[width=0.45\linewidth]{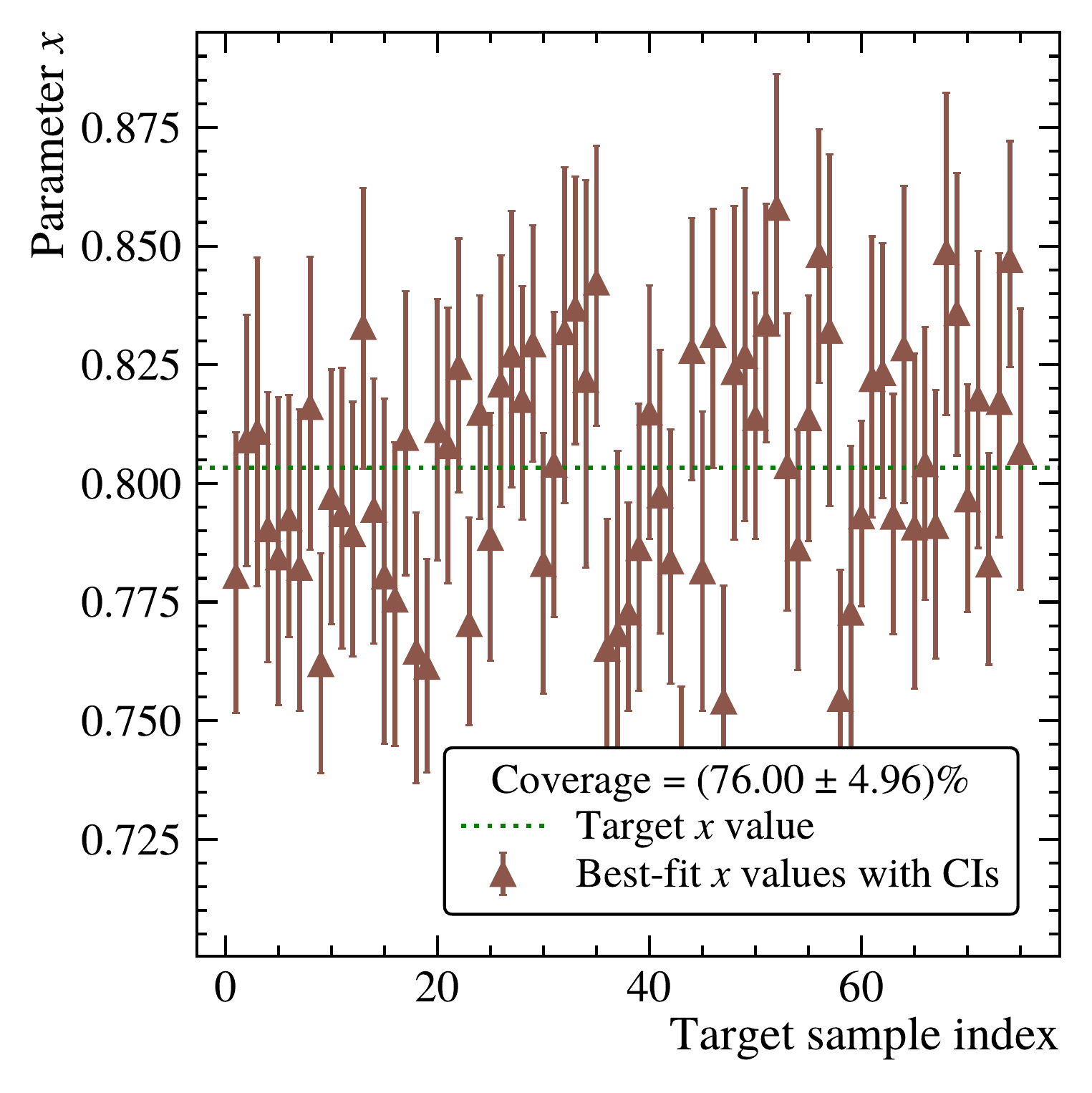}
    \includegraphics[width=0.45\linewidth]{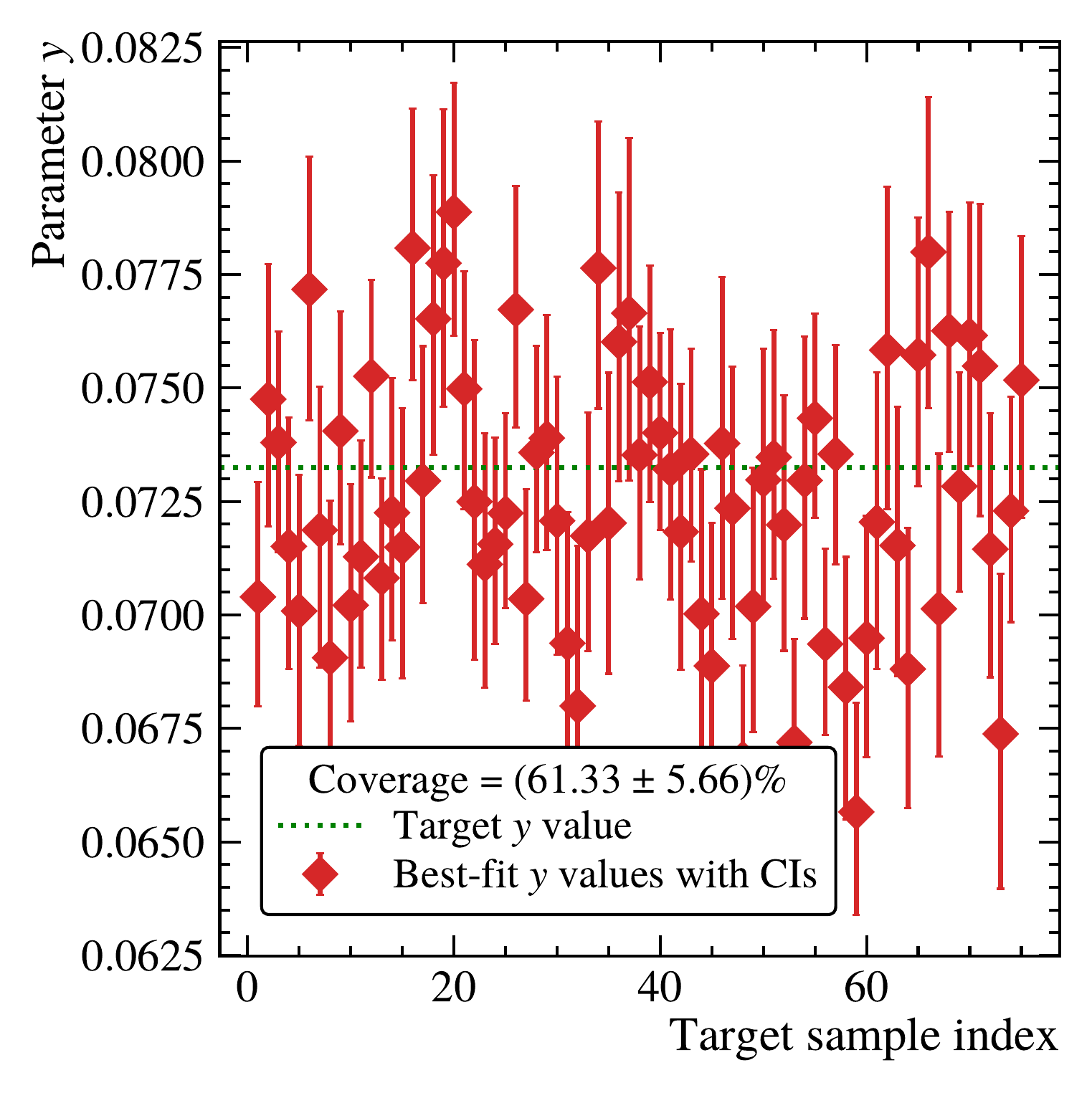}
    \caption{
        As \cref{fig:data_coverage_ind}, but for the alternative fit, targeting artificial data samples generated at the midpoints of the alternative confidence intervals presented in \cref{tab:results}, with both the artificial data and the pseudo-experiments produced with the covariance structure calculated in appendix~\ref{app:monash_correlations} by Cholesky smearing (see appendix~\ref{app:cholesky}) the particle multiplicity means of a single sample of \nTevtsSmeared \pythia events (reweighted to the parameter values of each pseudo-experiment), rather than the pseudo-experiments being generated with appropriately sized samples of \pythia events.
    }
    \label{fig:data_coverage_cov}
\end{figure}

\begin{figure}[tp]
    \centering
    \includegraphics[width=0.45\linewidth]{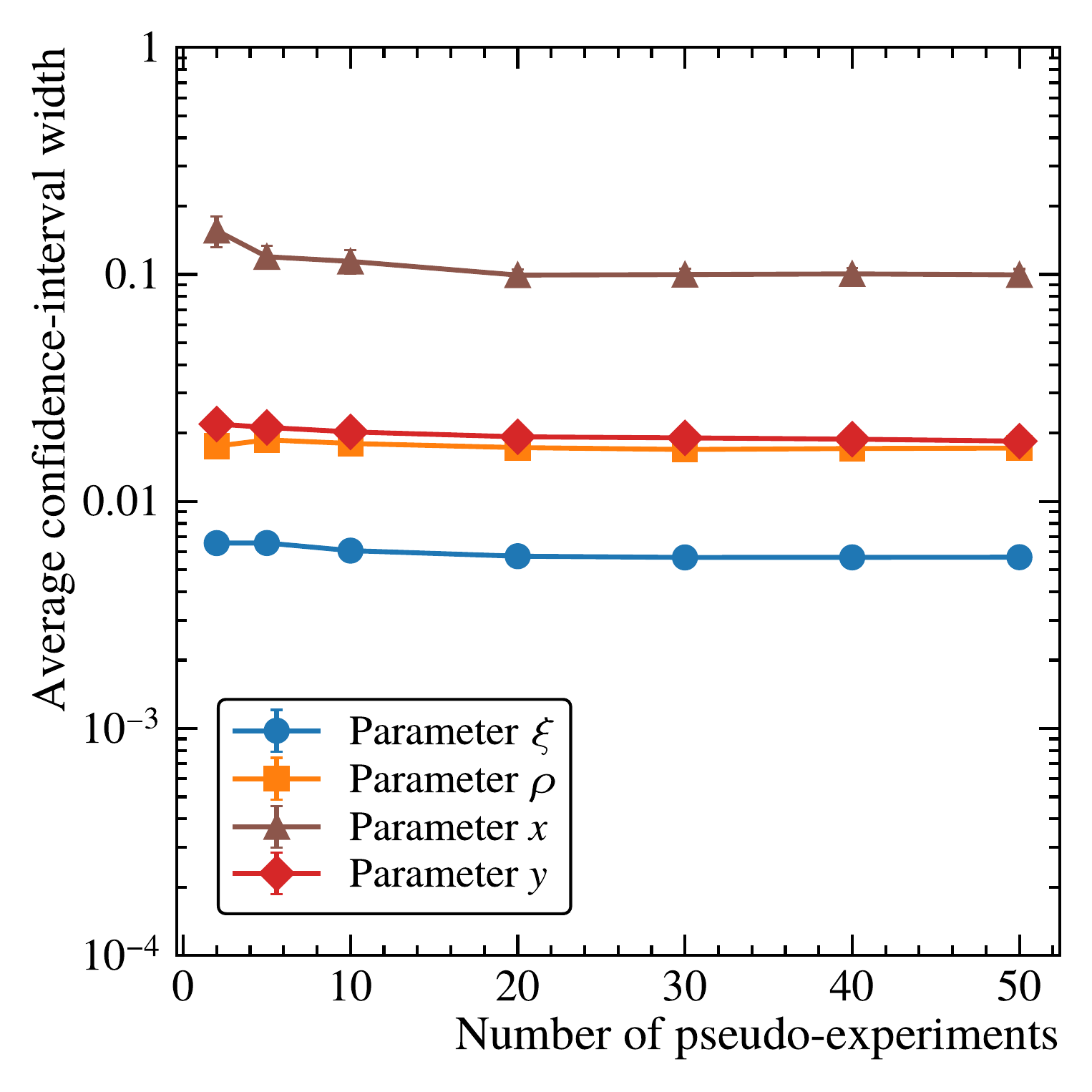}
    \includegraphics[width=0.45\linewidth]{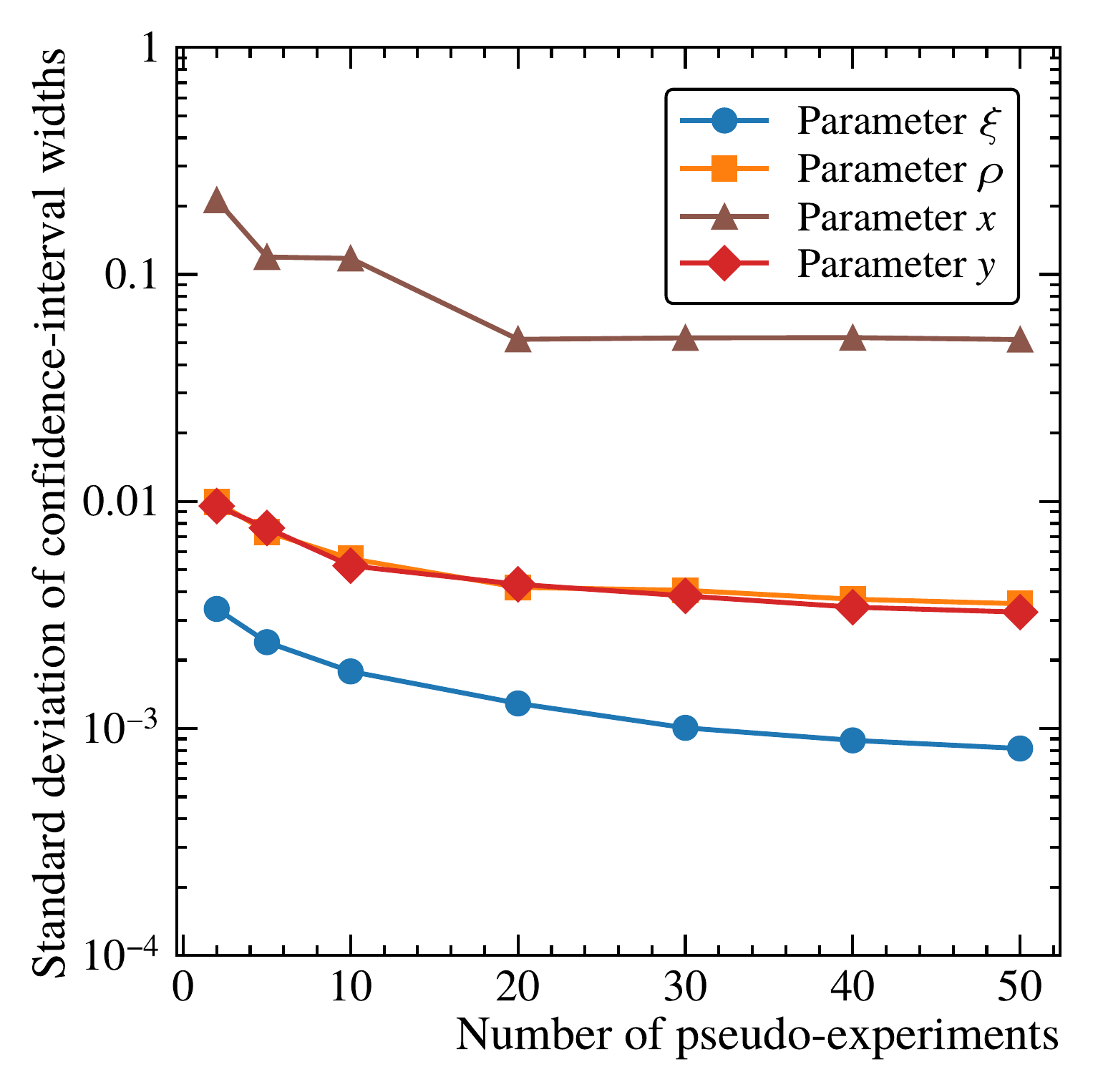}
    \includegraphics[width=0.45\linewidth]{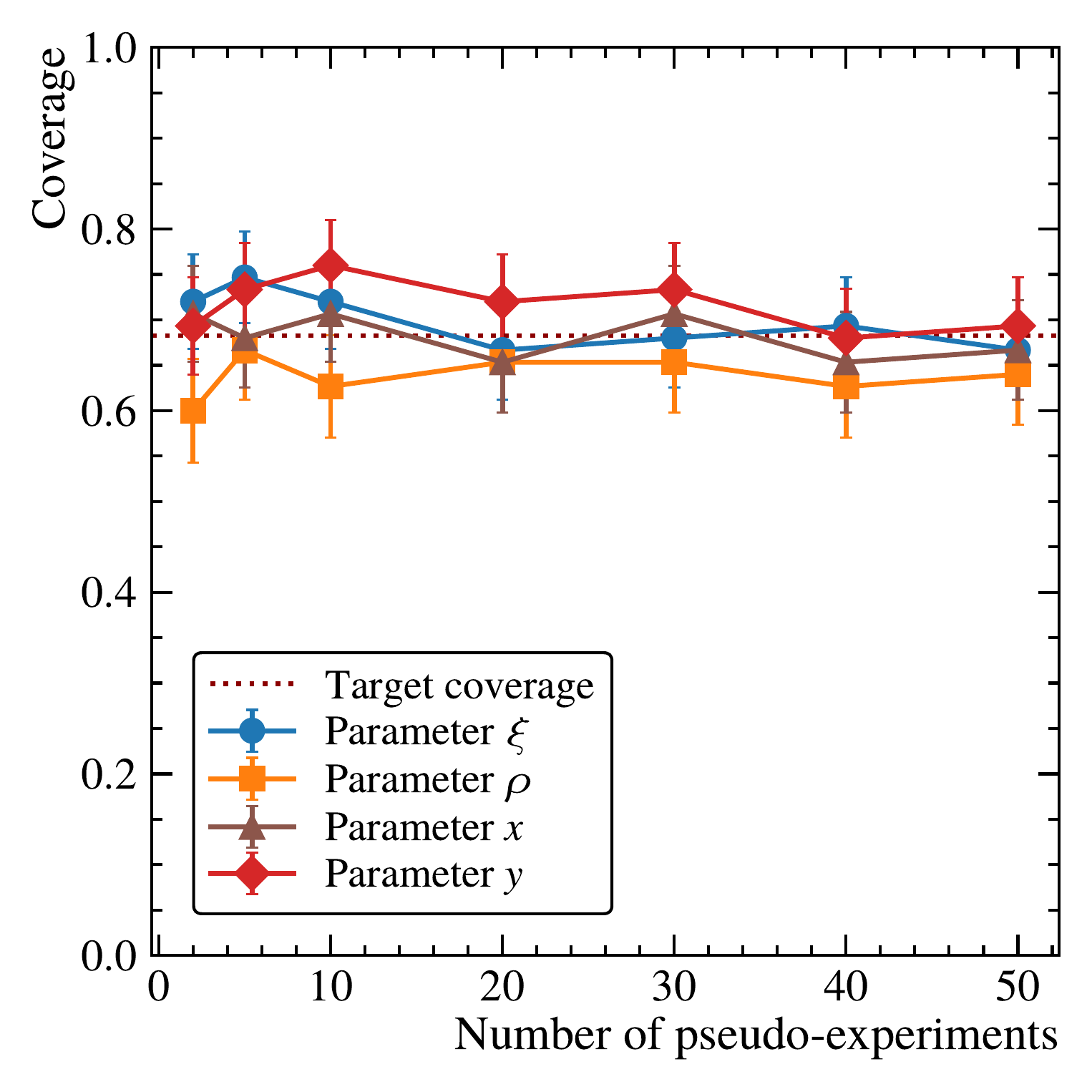}
    \caption{
        The mean (top left) and standard deviation (top right) of the confidence interval width, as well as the coverage (bottom) for each parameter across applications of \themethod to the same \nCoverage independent target samples as in \cref{fig:data_coverage_ind}, shown as a function of the number of pseudo-experiments used to extract the confidence intervals.
        Parameters $\xi$, $\rho$, $x$, and $y$ are shown as blue circles, orange squares, brown triangles, and red diamonds, respectively.
        Between points on a given curve, the same artificial data samples and source sample are used, and confidence intervals extracted with greater numbers of pseudo-experiments use the same pseudo-experiments as those with fewer.
        Points are not, therefore, completely statistically independent from one another.
        The horizontal dotted red line in the bottom panel shows the target coverage of \tbeta.
    }
    \label{fig:data_pseudo_averages_ind}
\end{figure}

\begin{figure}[tp]
    \centering
    \includegraphics[width=0.45\linewidth]{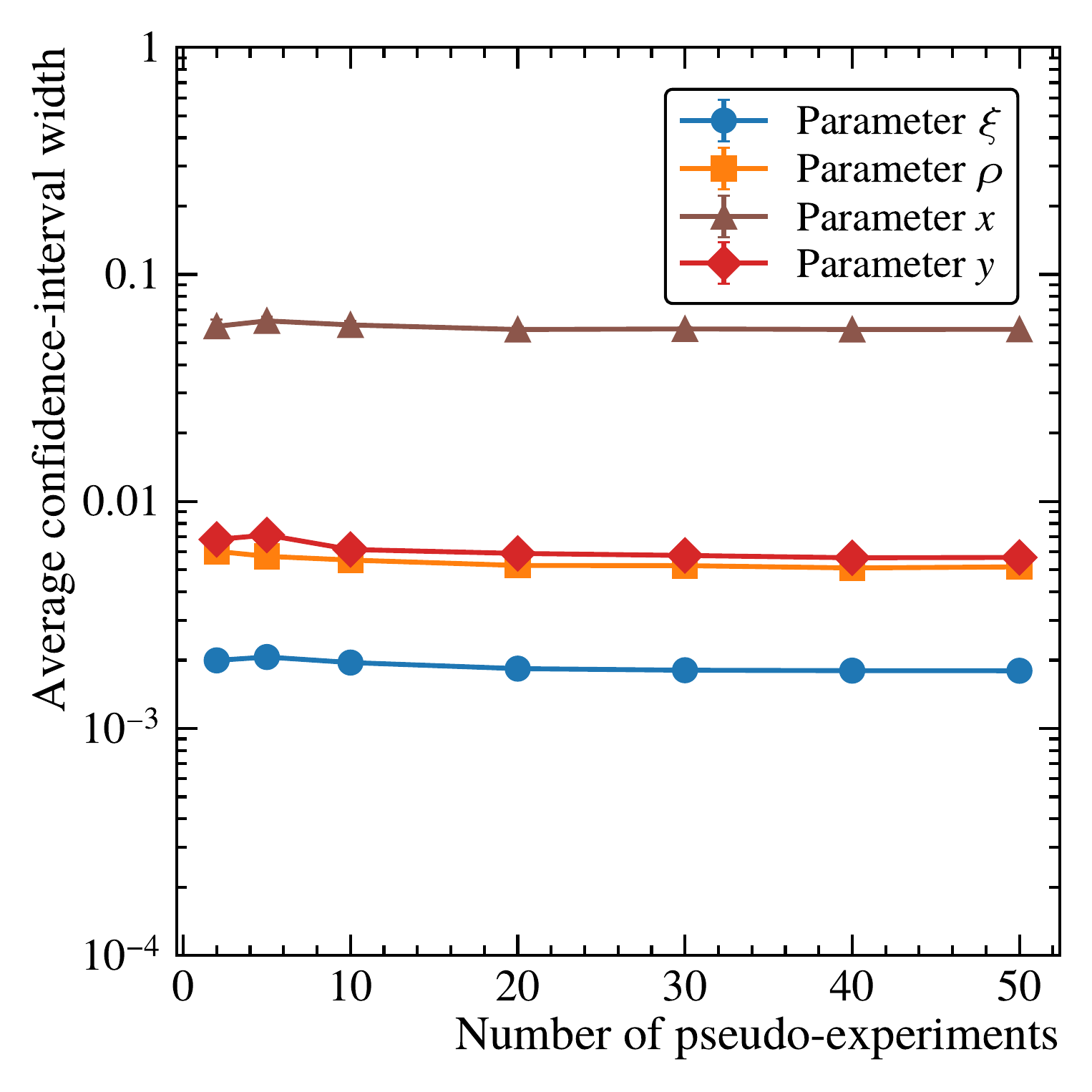}
    \includegraphics[width=0.45\linewidth]{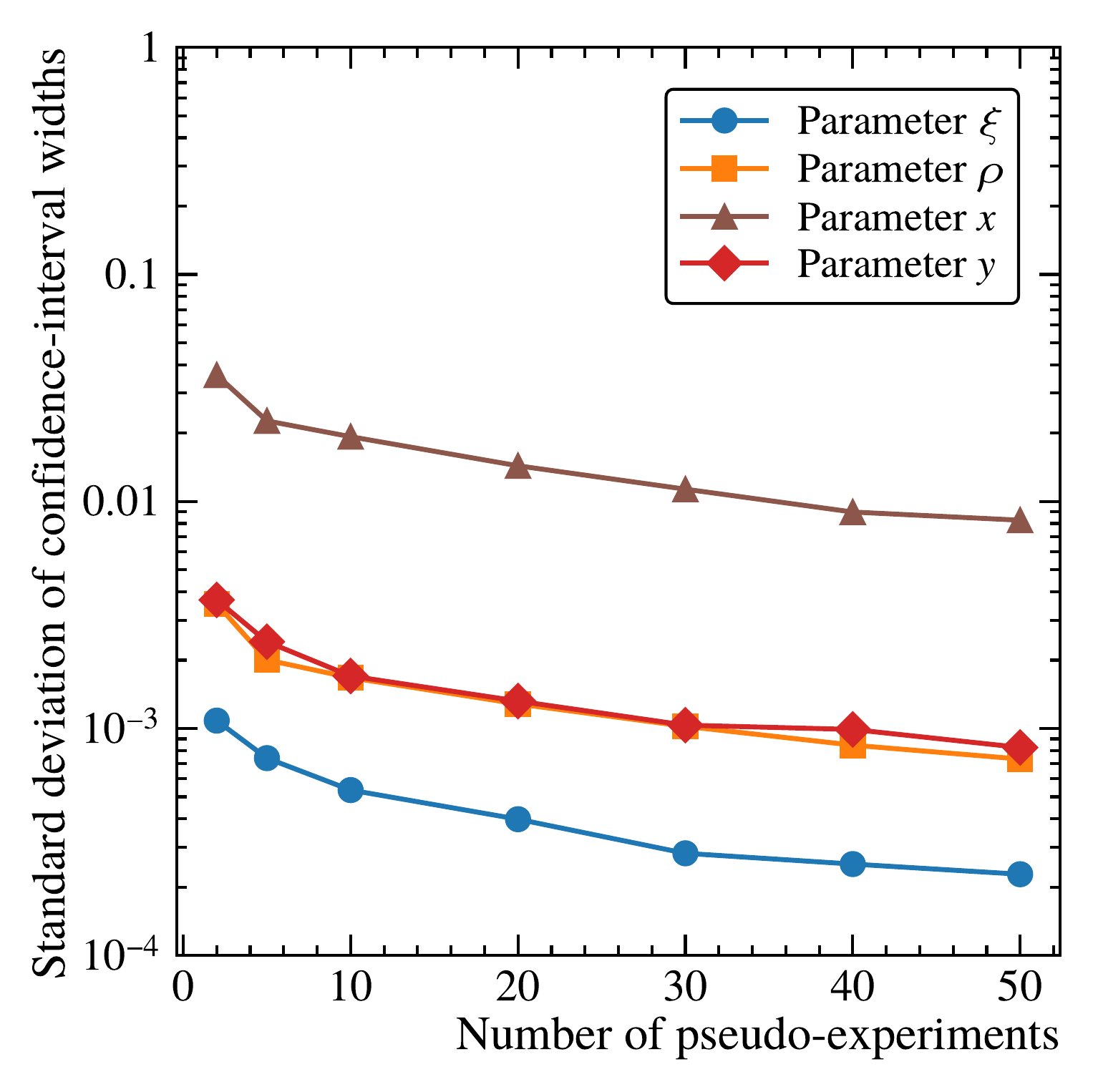}
    \includegraphics[width=0.45\linewidth]{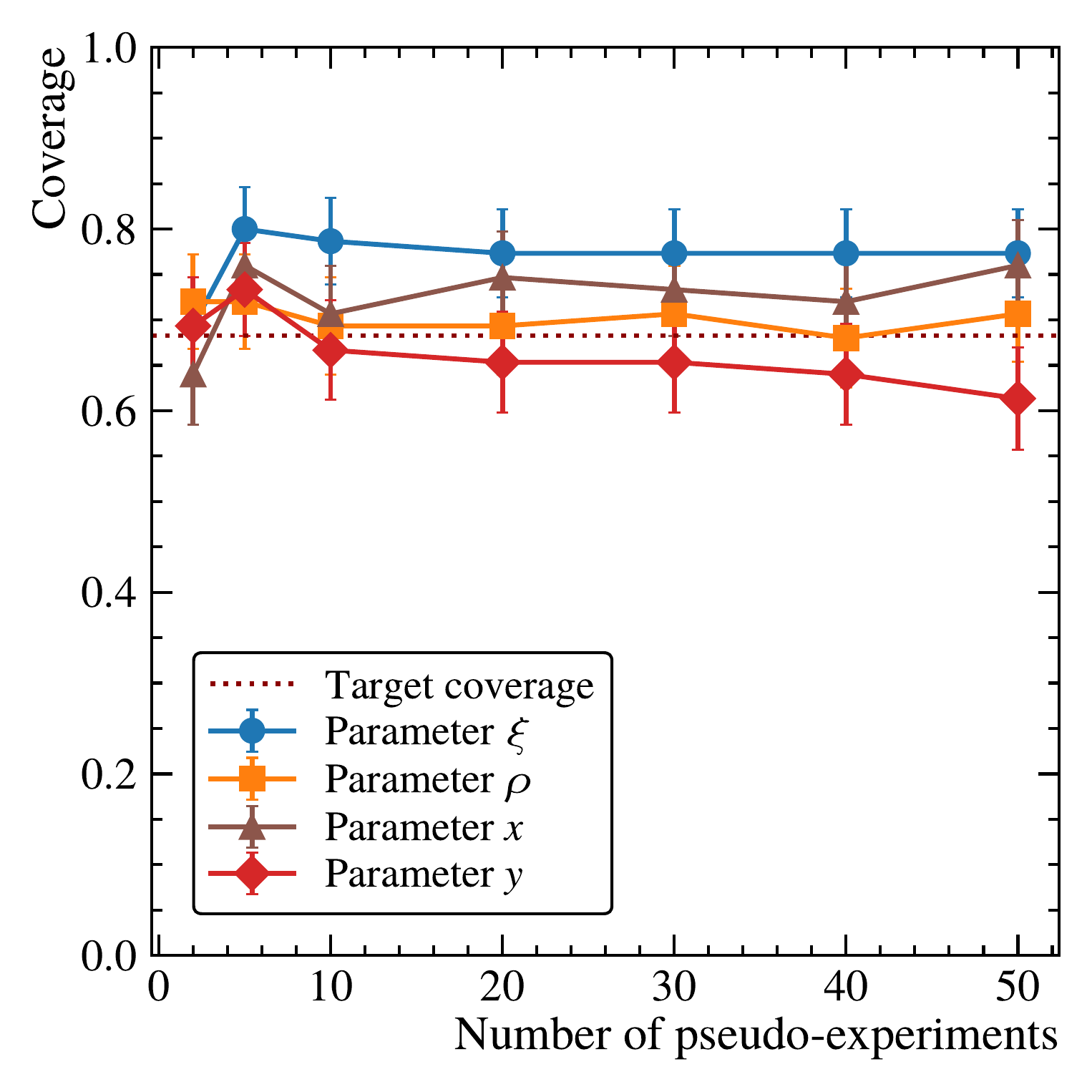}
    \caption{
        As \cref{fig:data_pseudo_averages_ind}, but for the alternative fit, corresponding to the coverage check shown in \cref{fig:data_coverage_cov}.
    }
    \label{fig:data_pseudo_averages_cov}
\end{figure}

\begin{figure}[tp]
    \centering
    \includegraphics[width=0.45\linewidth]{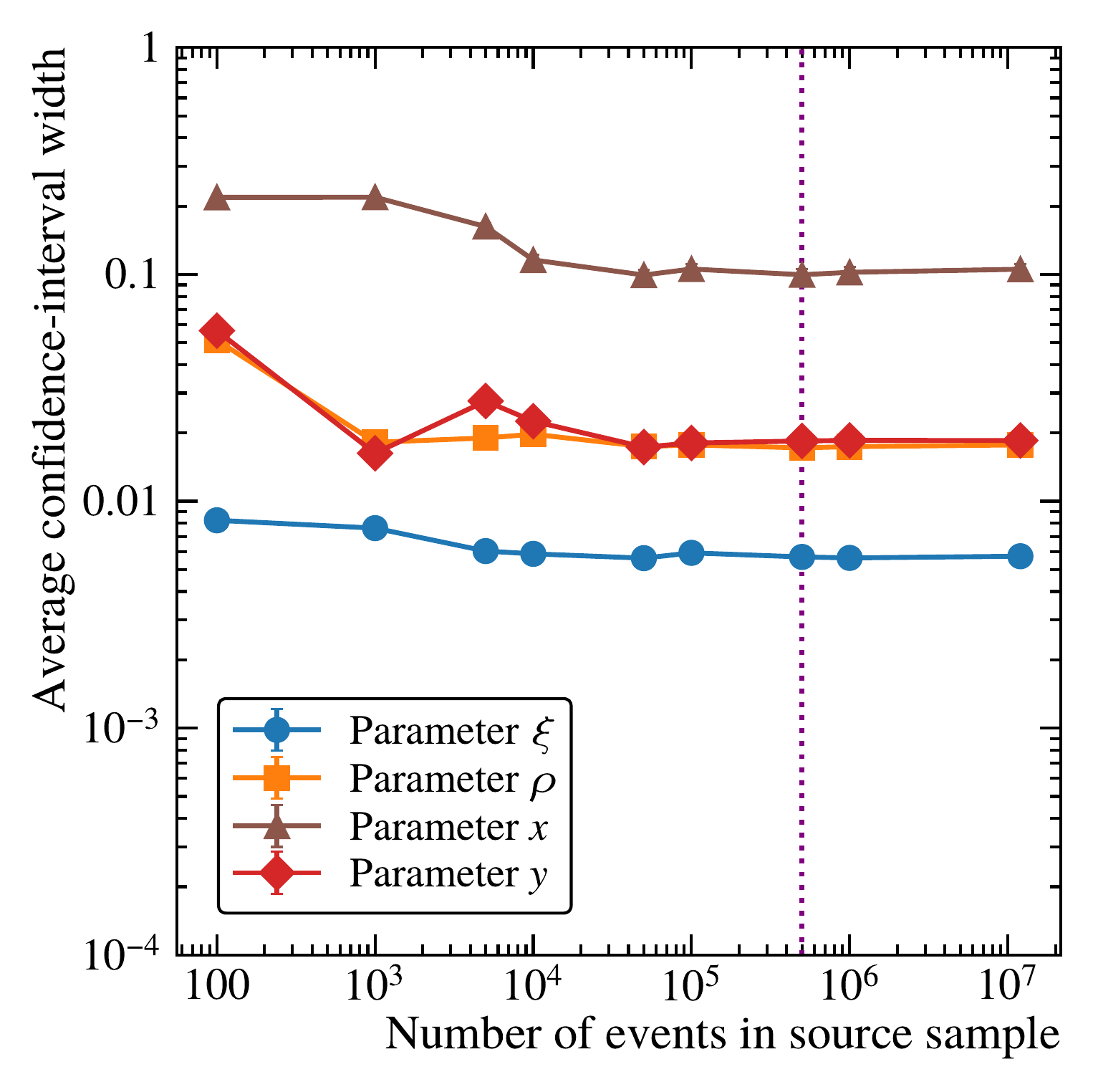}
    \includegraphics[width=0.45\linewidth]{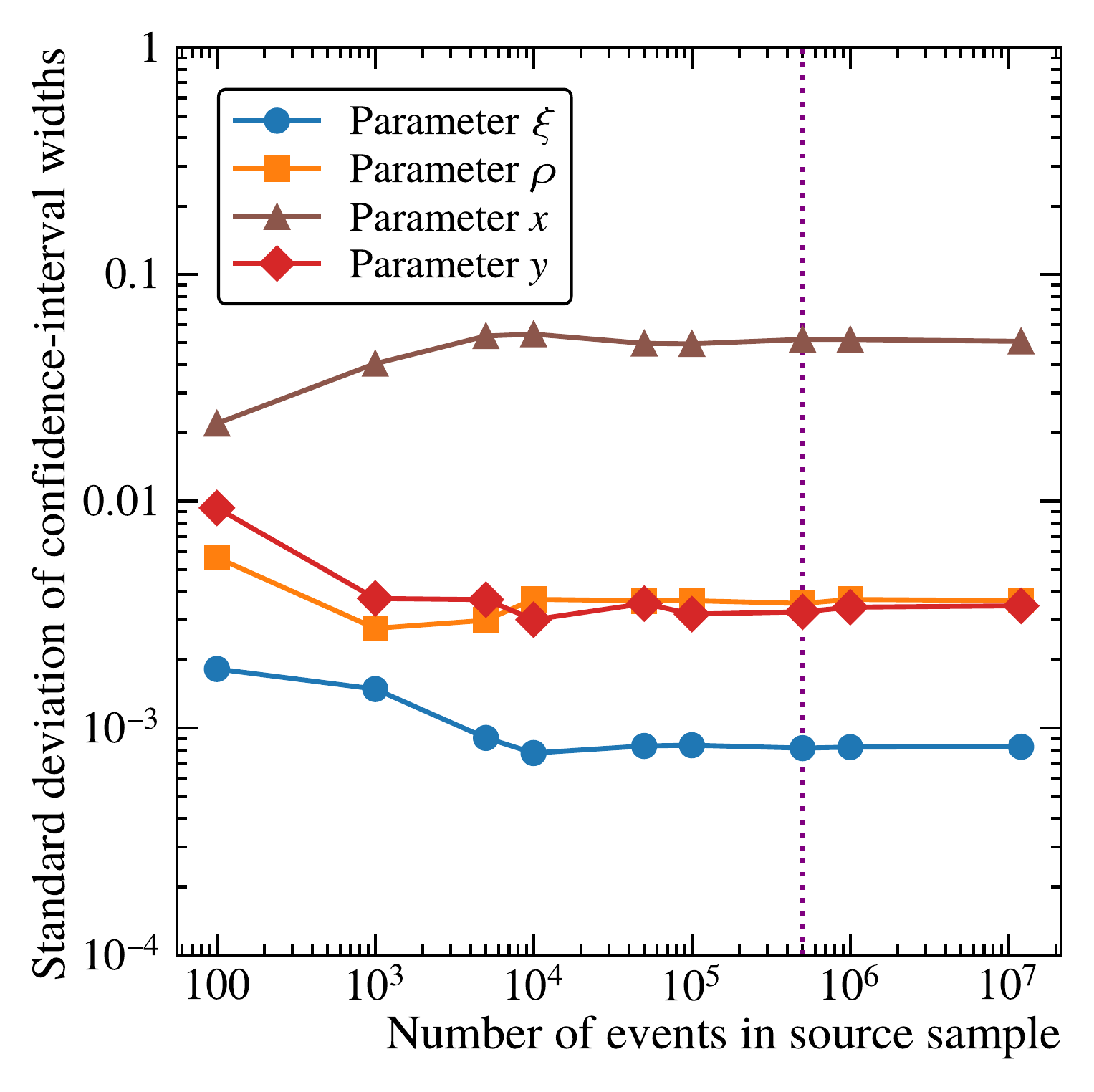}
    \includegraphics[width=0.45\linewidth]{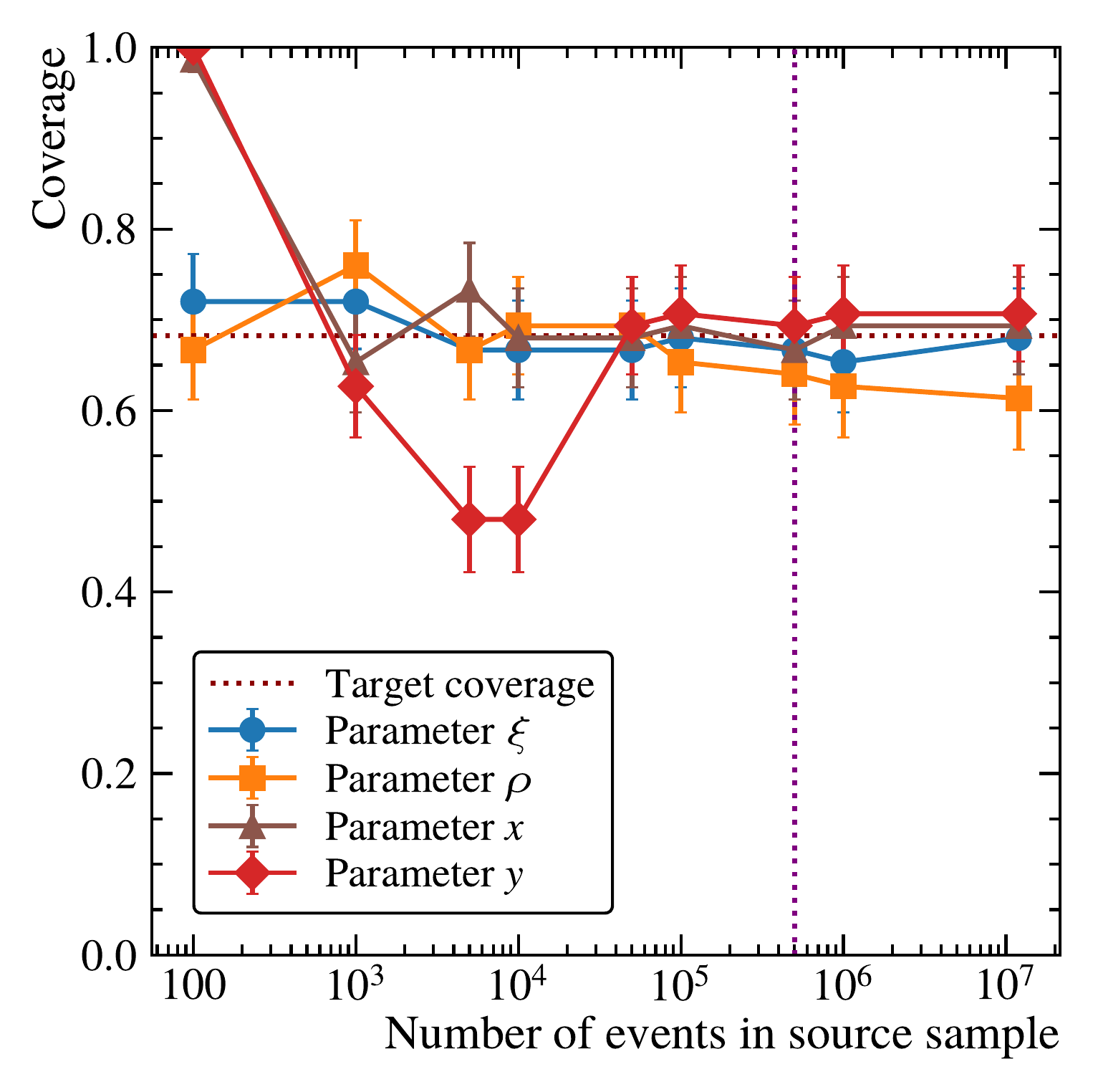}
    \caption{
        The mean (top left) and standard deviation (top right) of the confidence interval width, as well as the coverage (bottom) for each parameter across applications of \themethod to the same \nCoverage independent target samples as in \cref{fig:data_coverage_ind}, shown as a function of source sample size.
        Parameters $\xi$, $\rho$, $x$, and $y$ are shown as blue circles, orange squares, brown triangles, and red diamonds, respectively.
        Between points on a given curve, the same artificial data samples and pseudo-experiments are used, and each larger sample of source events contains the same events from the smaller source sample.
        Points are not, therefore, completely statistically independent from one another.
        The horizontal dotted red line in the bottom panel shows the target coverage of \tbeta, and the vertical dotted purple lines show the number of events in the source sample used in \cref{fig:data_coverage_ind}.
    }
    \label{fig:data_source_averages_ind}
\end{figure}

\begin{figure}[tp]
    \centering
    \includegraphics[width=0.45\linewidth]{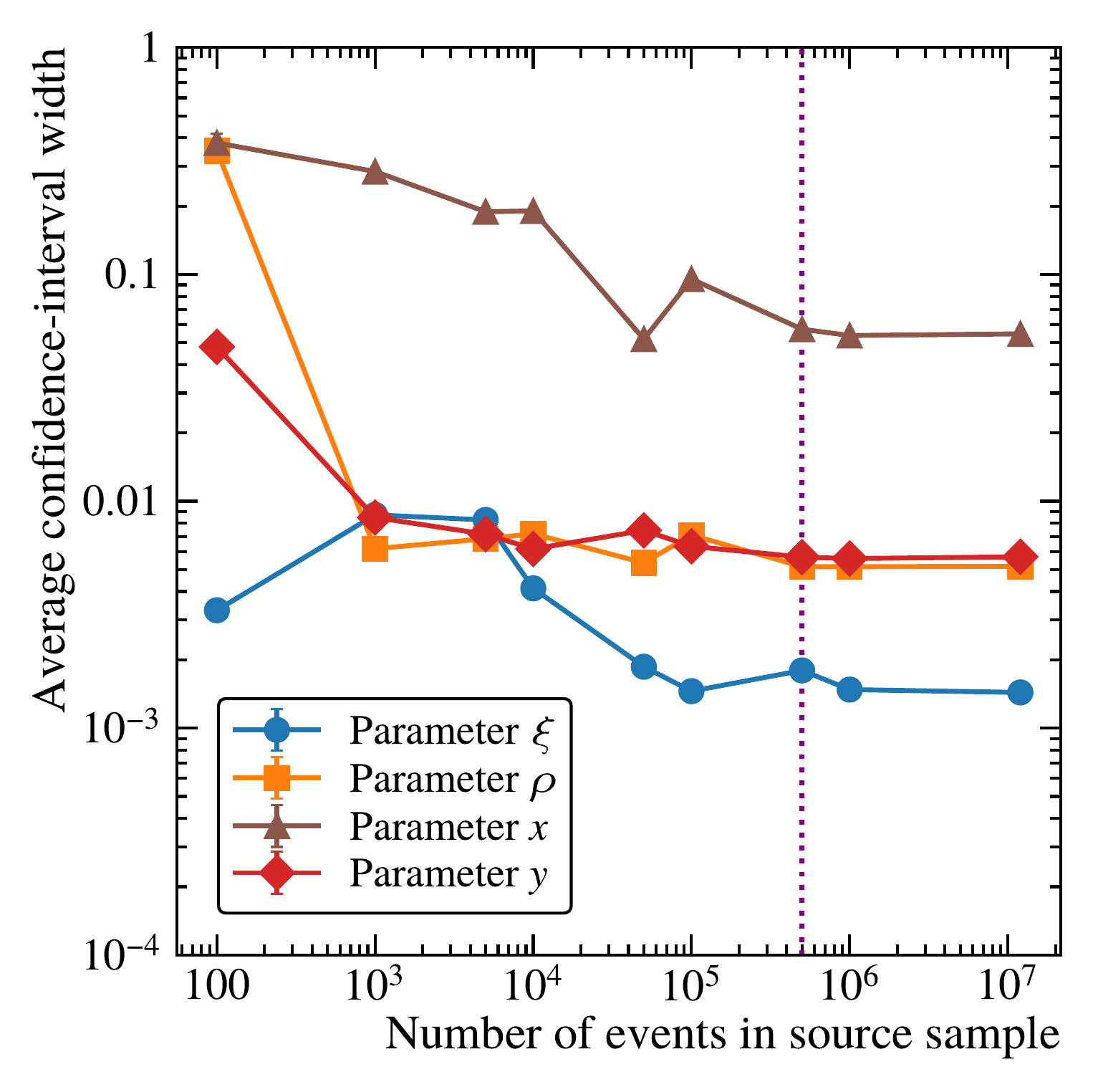}
    \includegraphics[width=0.45\linewidth]{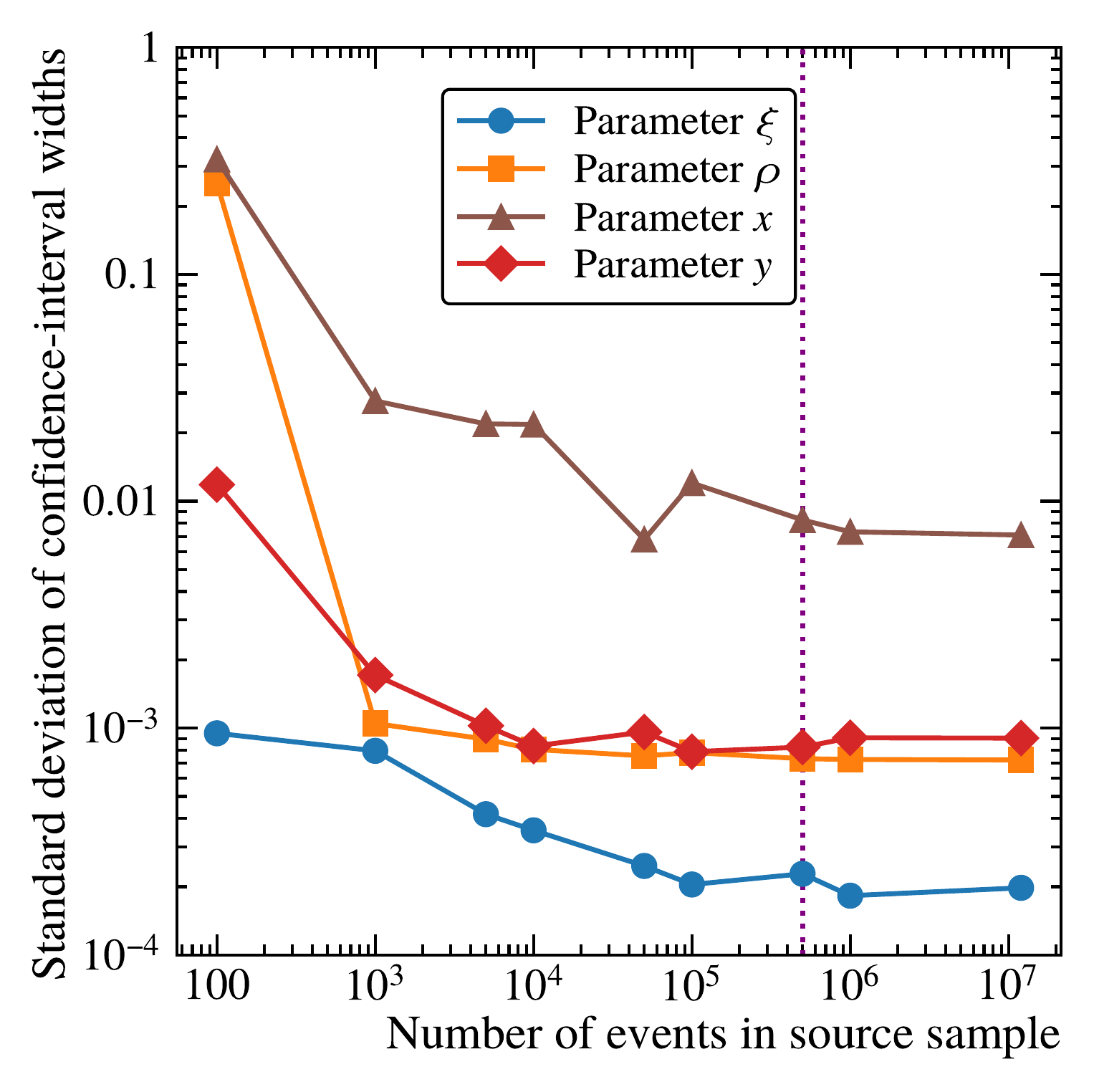}
    \includegraphics[width=0.45\linewidth]{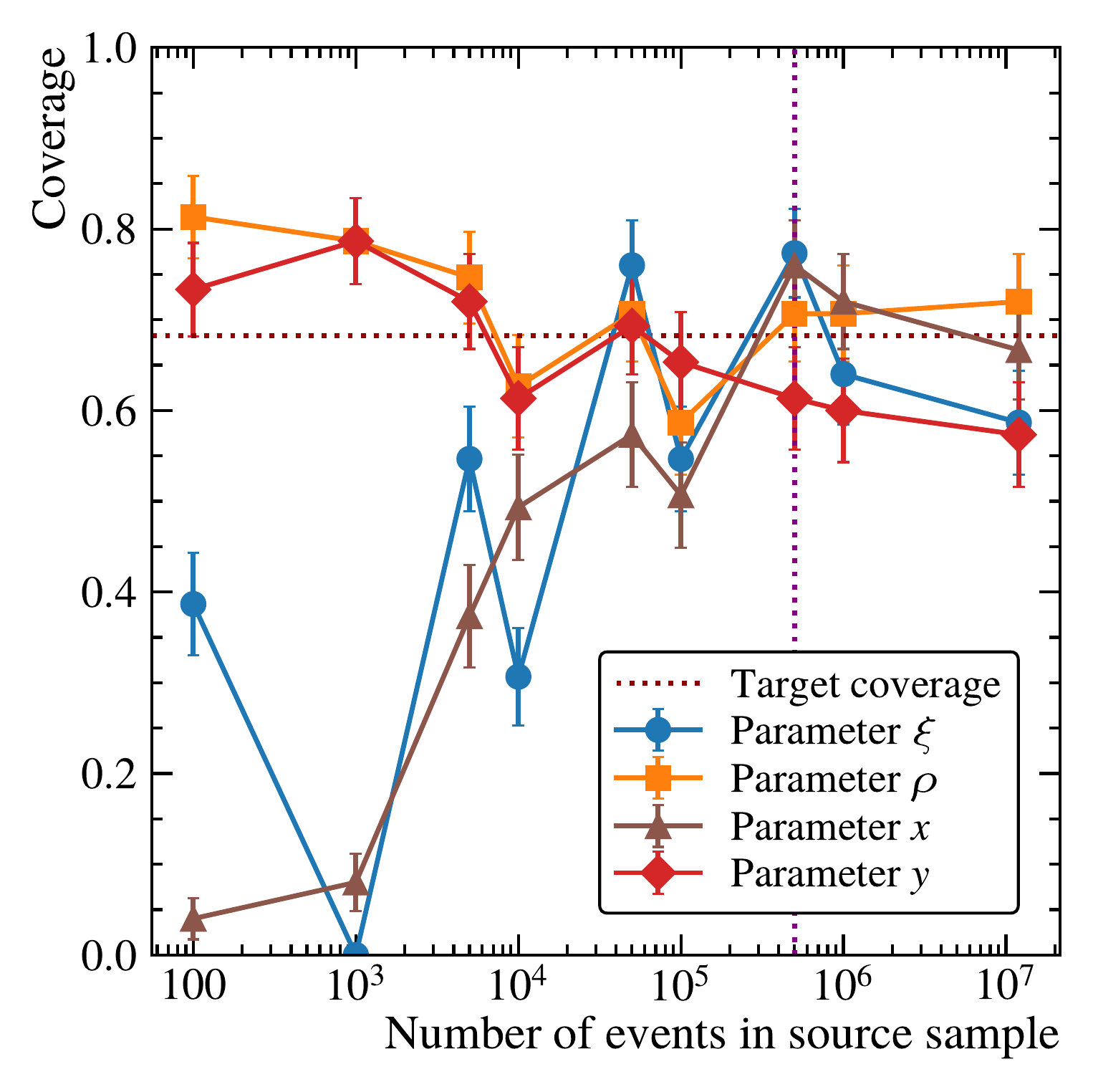}
    \caption{
        As \cref{fig:data_source_averages_ind}, but for the alternative fit, corresponding to the coverage check shown in \cref{fig:data_coverage_cov}.
    }
    \label{fig:data_source_averages_cov}
\end{figure}

We perform a coverage check with samples generated at the midpoints of the confidence intervals presented in \cref{tab:results}, showing the results in \cref{fig:data_coverage_ind,fig:data_coverage_cov} and finding that the coverage is satisfactory.
The confidence interval properties in this coverage check are shown as functions of pseudo-experiment (\cref{fig:data_pseudo_averages_ind,fig:data_pseudo_averages_cov}) and source (\cref{fig:data_source_averages_ind,fig:data_source_averages_cov}) samples.

\clearpage

\section{Calculated correlations in \texorpdfstring{\pythia}{Pythia 8} samples}
\label{app:pythiacorr}

\subsection{Calculating particle multiplicity moments and correlations}
\label{app:moments}

We define the total particle count of a given species in a sample of events as
\begin{equation}
    C_i\equiv \sum_{m=1}^M w_m n_{i,m},
\end{equation}
where $M$ is the number of events in the sample, $w_m$ is the weight of the $m$-th event (calculated using the \pythia class \texttt{FlavorVariations} when reweighting from the base hadronization-flavor parameter values to alternative ones in the main text), and $n_{i,m}$ is the number of particles of species $i$ in the $m$-th event.\footnote{
    The total event count is here denoted as $M$ and indexed by $m$, rather than $N$ and $n$ as elsewhere in the text, to avoid confusion with the per-event number of particles, here denoted $n_{i,m}$.
} The mean particle multiplicity of species $i$ in the sample is then given by
\begin{equation}
    \label{eq:countavg}
    \langle n_i\rangle = \frac{\sum_{m=1}^M w_m n_{i,m}}{\sum_{m=1}^M w_m} = \frac{C_i}{\sum_{m=1}^M w_m},
\end{equation}
the first moment of the particle multiplicity.

Consider the covariance matrix for per-event particle counts among different events, $\mathrm{cov}[n_{i,m'}, n_{j,m}]$. Since events are independent the covariance matrix is nonzero only for particle counts in the same event,
\begin{equation}
    \mathrm{cov}[n_{i,m'}, n_{j,m}] = \mathrm{cov}[n_{i}, n_{j}]  \delta_{m',m},
\end{equation}
where $\delta_{m',m}$ is the Kronecker delta and $\mathrm{cov}[n_{i}, n_{j}]$ is the covariance of the per-event particle counts of species $i$ and $j$, identical for all events.
The covariance matrix for total particle counts is thus given by,
\begin{equation}
    \label{eq:cov:Ni:Nj}
    \mathrm{cov}[C_i, C_j] = \mathrm{cov} \left[ \sum_{m=1}^M w_m n_{i,m}, \sum_{m'=1}^M w_{m'} n_{j,m'} \right] =  \mathrm{cov}[ n_{i}, n_{j}] \times \sum_{m=1}^M w_m^2.
\end{equation}
That is, the covariance of the total particle counts in a sample is equal to the covariance of the per-event particle counts times the sum of the squares of the event weights.

The per-event covariance between species $i$ and $j$ is
\begin{equation}
    \begin{split}
        \mathrm{cov}[n_i,n_j] & = \langle n_i n_j\rangle - \langle n_i \rangle \langle n_j \rangle
        \\
                              & =\frac{\sum_{m=1}^M w_m n_{i,m} n_{j,m}}{\sum_{m=1}^M w_m} - \left(\frac{\sum_{m=1}^M w_m n_{i,m}}{\sum_{m=1}^M w_m}\right) \left(\frac{\sum_{m=1}^M w_m n_{j,m}}{\sum_{m=1}^M w_m}\right),
    \end{split}
\end{equation}
and therefore, using \cref{eq:cov:Ni:Nj},
\begin{equation}
    \label{eq:cov:Ni:Nj:expr}
    \mathrm{cov}[C_i, C_j] = \left[ \frac{\sum_{m=1}^M w_m n_{i,m} n_{j,m}}{\sum_{m=1}^M w_m} - \left(\frac{\sum_{m=1}^M w_m n_{i,m}}{\sum_{m=1}^M w_m}\right) \left(\frac{\sum_{m=1}^M w_m n_{j,m}}{\sum_{m=1}^M w_m}\right) \right] \times \sum_{m=1}^M w_m^2.
\end{equation}
Since $\langle n_i\rangle = C_i/\sum_{m=1}^M w_m$, we then have
\beq
\begin{split}
    \mathrm{cov}[\langle n_i\rangle, \langle n_j\rangle ] & =  \frac{\mathrm{cov}[C_i, C_j]}{\left(\sum_{m=1}^M w_m\right)^2}                                                                                                                                                                                                                                                          \\
                                                          & =  \frac{\sum_m w_m^2}{\left(\sum_m w_m\right)^2}  \left[  \frac{\sum_m w_m n_{i,m} n_{j,m}}{\sum_m w_m}                                                                                                    - \left(\frac{\sum_m w_m n_{i,m}}{\sum_m w_m}\right) \left(\frac{\sum_m w_m n_{j,m}}{\sum_m w_m}\right)\right]
    \label{eq:countcov},
\end{split}
\eeq
and thus the variances are given by
\begin{equation}
    \label{eq:countvar}
    \mathrm{var}[\langle n_i\rangle] = \frac{\sum_m w_m^2}{\left(\sum_m w_m\right)^2} \times \left[\frac{\sum_m w_m n_{i,m}^2}{\sum_m w_m} - \left(\frac{\sum_m w_m n_{i,m}}{\sum_m w_m}\right)^2\right],
\end{equation}
the second moment of the particle multiplicity.
For samples in which the weights are all $w_m=1$ (such as the base data sample evaluated using the same parameter values used during generation in the main text), the above expression simplifies to the expected result, $\mathrm{var}[\langle n_i\rangle] =\left(\langle n_i ^2\rangle - \langle n_i \rangle^2\right)/M$.

Normalizing the covariance matrix by the corresponding variances gives a correlation matrix
\begin{equation}
    \label{eq:corr:def}
    \mathrm{corr}[\langle n_i\rangle, \langle n_j\rangle]=\frac{ \mathrm{cov}[\langle n_i\rangle, \langle n_j\rangle] }{ \sqrt{\mathrm{var}[\langle n_i\rangle]} \sqrt{\mathrm{var}[\langle n_j\rangle]}}.
\end{equation}
By definition, the diagonal elements of the correlation matrix are 1, while the off-diagonal elements lie on the interval $[-1,1]$, with $+1(-1)$ denoting completely correlated (anti-correlated) quantities.

\subsection{Particle multiplicity correlations in \texorpdfstring{\pythia}{Pythia 8}}
\label{app:covariance:means}

Consider a vector of mean particle multiplicities
\begin{equation}
    \begin{split}
        \label{eq:X:definition}
        \mathbf{V}^\mathrm{T} =
        \big(  \langle n_{\pi^\pm}\rangle        ,
         & \langle n_{\pi^0}\rangle        ,
        \langle n_{K^\pm}\rangle          ,
        \langle n_{\eta}\rangle         ,
        \langle n_{\eta'}\rangle        ,
        \langle n_{\rho^\pm}\rangle       ,
        \langle n_{\rho^0}\rangle       ,
        \langle n_{K^{*\pm}}\rangle       ,
        \langle n_{\omega}\rangle       ,
        \langle n_{\phi}\rangle         ,
        \\
         & \langle n_{p}\rangle            ,
        \langle n_{\Lambda}\rangle      ,
        \langle n_{\Sigma^\pm}\rangle     ,
        \langle n_{\Sigma^0}\rangle     ,
        \langle n_{\Delta^{++}}\rangle  ,
        \langle n_{\Sigma^{*\pm}}\rangle     ,
        \langle n_{\Xi^-}\rangle        ,
        \langle n_{\Xi^{*0}}\rangle     ,
        \langle n_{\Omega^-}\rangle       ,
        \langle n_{\mathrm{ch.}}\rangle
        \big)
    \end{split}
\end{equation}
(corresponding to the multiplicities used in \cref{tab:monash_data} with the anti-baryons suppressed in the notation for brevity), where $\langle n_i \rangle$ is the mean number of particles of species $i$ in a given event, and $n_\mathrm{ch.}$ is the total number of charged particles in an event, $n_\mathrm{ch.}=n_{\pi^\pm}+n_{K^\pm}+\cdots$.
The mean particle multiplicity for each species, their covariance, their variances, and their correlations are given in appendix~\ref{app:moments}, by \cref{eq:countavg,eq:countcov,eq:countvar,eq:corr:def}, respectively.

Next, let us consider the correlations among particle multiplicities measured in a concrete physical process, $Z\to $jets. Even in the limit of ideal detectors, there are several physical effects that result in nonzero correlations between particle multiplicities.
The first is straightforward: the total number of charged particles $n_\mathrm{ch.}$ includes other charged multiplicities and is almost fully predicted by the other multiplicities in the vector $\mathbf{V}$, at least for events where charged pions and kaons account for a large fraction of the total charged multiplicity. Another set of correlations is induced by conserved quantum numbers: for instance, a conservation of strangeness requires that the net strangeness in the $Z\to $jets event is zero. Thus, if an event contains a $K^+$ meson, there should also at least be one other hadron with nonzero negative strangeness such as a $K^-$ meson, $K^{*-}$ meson, \etc\ Similarly, if string breaking resulted in a $\pi^+$ emission, one of the endpoints of the remaining string has either a $u$ or $d$ quark, increasing the likelihood that the hadron in the next emission will also be composed of light quarks. We thus expect that events that have an upward fluctuation in the number of $\pi^\pm$ mesons will, on average, also have an upward fluctuation in the multiplicity of $\pi^0$ mesons, $\rho^0$ mesons, \etc\ in the event.

In an experiment, these correlations can, at least in principle, be measured by evaluating the expression for the covariance matrix in \cref{eq:countcov} with weights set to 1. To extract hadronization parameters with correct confidence intervals, it is important that any such correlations be appropriately accounted for in the test-statistic and pseudo-experiments used in \themethod, as demonstrated in \cref{sec:correlationdemo} of the main text.

\begin{figure}[tp]
    \centering
    \begin{tikzpicture}
    \begin{axis}[
            width=0.5\linewidth,
            height=0.5\linewidth,
            axis on top,
            xlabel={Observable},
            ylabel={Observable},
            xmin=0.5, xmax=20.5,
            ymin=0.5, ymax=20.5,
            y dir=reverse,
            xtick={1,...,20},
            ytick={1,...,20},
            xticklabels={$\pi^\pm$,$\pi^0$,$K^\pm$,$\eta$,$\eta'$,$\rho^\pm$,$\rho^0$,$K^{*\pm}$,$\omega$,$\phi$,$p$,$\Lambda$,$\Sigma^\pm$,$\Sigma^0$,$\Delta^{++}$,$\Sigma^{*\pm}$,$\Xi^-$,$\Xi^{*0}$,$\Omega^-$,$\mathrm{ch.}$},
            yticklabels={$\pi^\pm$,$\pi^0$,$K^\pm$,$\eta$,$\eta'$,$\rho^\pm$,$\rho^0$,$K^{*\pm}$,$\omega$,$\phi$,$p$,$\Lambda$,$\Sigma^\pm$,$\Sigma^0$,$\Delta^{++}$,$\Sigma^{*\pm}$,$\Xi^-$,$\Xi^{*0}$,$\Omega^-$,$\mathrm{ch.}$},
            xticklabel style={font=\tiny, rotate=90},
            yticklabel style={font=\tiny},
            point meta min=-100,
            point meta max=100,
            colorbar horizontal,
            colorbar style={
                    title={Correlation [\%]},
                    at={(0.5,1.15)},
                    anchor=south,
                    width=0.35\linewidth
                },
            colormap={corrmap}{
                    rgb255(0cm)=(49,54,149)
                    rgb255(1cm)=(255,255,255)
                    rgb255(2cm)=(165,0,38)
                }
        ]
        \addplot[matrix plot*, mesh/cols=20, point meta=explicit]
        table[x=x, y=y, meta=z] {figs/pythiacorr_means.dat};
    \end{axis}
\end{tikzpicture}
    \caption{
        Heat map of the entries of the correlation matrix in \cref{tab:pythiacorr_means}.
    }
    \label{fig:pythiacorr_means_heatmap}
\end{figure}
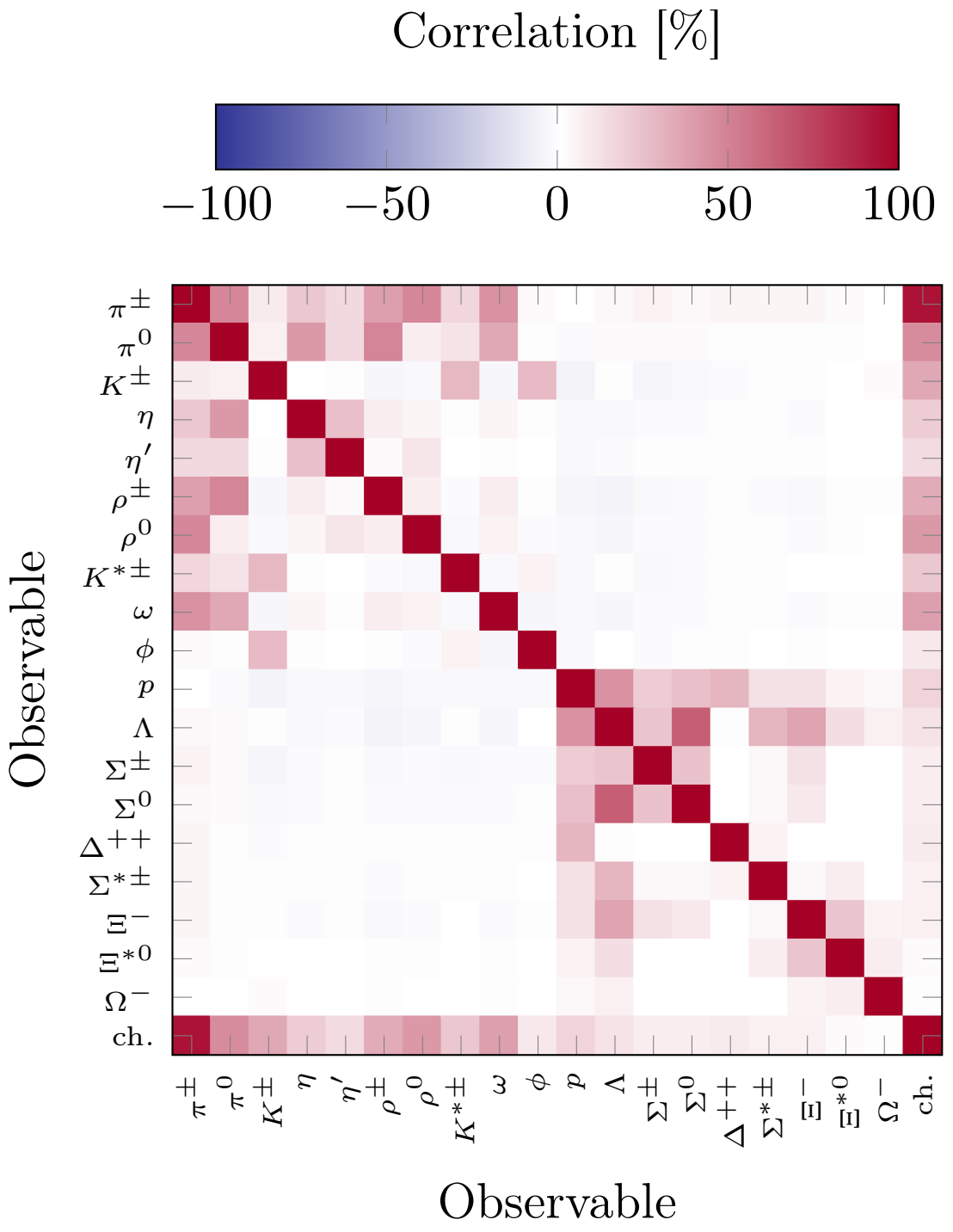

It is informative to estimate the expected size of these correlations, were the \pythia model of hadronization the true model of nature. For this, we
generated a sample of
1,000,000  
\pythia events using the parameter values in appendix~\ref{app:sim}. These were then used to calculate the covariance matrix of vector $\mathbf{V}$ using \cref{eq:countcov}, as well as the corresponding correlation matrix using \cref{eq:corr:def}. The numerical entries of the resulting $20\times 20$ correlation matrix are given in \cref{tab:pythiacorr_means}, shown also as a heat map in \cref{fig:pythiacorr_means_heatmap}. As anticipated, the charged multiplicity is highly correlated with the mean multiplicities of all the charged particles, with the main effect being that these are not independent observables. However, there are also non-negligible correlations with multiplicities of neutral hadrons such as $\langle n_{\pi^0}\rangle$ and $\langle n_{\eta}\rangle$. These reflect the fact that there are non-negligible correlations between different particle multiplicities due to conserved quantum numbers, as well as due to string hadronization-flavor selection dynamics.

\begin{table}[tp]
    \centering
    \resizebox{!}{0.6\textheight}{\MeansMatrixTableFromDat{figs/pythiacorr_means.dat}}
    \caption{
        Correlation matrix between mean particle multiplicities $\langle n_i \rangle$, calculated from a sample of 1,000,000 $Z\to$jets \pythia events.
        The values are shown in percent.
        The considered multiplicities correspond to those in \cref{tab:monash_data}; anti-baryons have been suppressed in the notation for brevity.
        The associated heat map is shown in \cref{fig:pythiacorr_means_heatmap}.
    }
    \label{tab:pythiacorr_means}
\end{table}

\subsection{Particle multiplicity ratio correlations in \texorpdfstring{\pythia}{Pythia 8}}
\label{app:covariance:ratios}

The observables that were used in the numerical examples in the main text are not the particle multiplicities themselves, but rather ratios of mean multiplicities.  Explicitly, the vector of twenty-five observables listed in \cref{tab:monash_data}, is
\begin{equation}
    \begin{split}
        \label{eq:Y:def}
        \mathbf{Y}^\mathrm{T} =
        \Bigg(
        \frac{ \langle n_{\pi^\pm}\rangle}{\langle n_\mathrm{ch.} \rangle }      ,
         & \frac{\langle n_{\pi^0}\rangle}{\langle n_\mathrm{ch.} \rangle }       ,
        \frac{\langle n_{K^\pm}\rangle}{\langle n_\mathrm{ch.} \rangle }         ,
        \frac{\langle n_{\eta}\rangle}{\langle n_\mathrm{ch.} \rangle }        ,
        \frac{\langle n_{\eta'}\rangle}{\langle n_\mathrm{ch.} \rangle }       ,
        \frac{ \langle n_{\rho^\pm}\rangle}{\langle n_\mathrm{ch.} \rangle }      ,
        \frac{\langle n_{\rho^0}\rangle}{\langle n_\mathrm{ch.} \rangle }      ,
        \frac{\langle n_{K^{*\pm}}\rangle}{\langle n_\mathrm{ch.} \rangle }      ,
        \frac{ \langle n_{\omega}\rangle}{\langle n_\mathrm{ch.} \rangle }      ,
        \frac{ \langle n_{\phi}\rangle}{\langle n_\mathrm{ch.} \rangle }        ,
        \\
         &
        \frac{ \langle n_{K^{*\pm}}\rangle}{\langle n_{K^\pm} \rangle }               ,
        \frac{ \langle n_{\phi}\rangle}{\langle n_{K^{*\pm}} \rangle }             ,
        \frac{ \langle n_{\phi}\rangle}{\langle n_{K^\pm} \rangle }                ,
        \frac{ \langle n_{\phi}\rangle}{\langle n_{\pi^\pm} \rangle }              ,
        \frac{\langle n_{p}\rangle}{\langle n_\mathrm{ch.} \rangle }           ,
        \frac{\langle n_{\Lambda}\rangle}{\langle n_\mathrm{ch.} \rangle }     ,
        \frac{\langle n_{\Lambda}\rangle}{\langle n_{p} \rangle }               ,
        \frac{\langle n_{\Lambda}\rangle}{\langle n_{K^\pm} \rangle }              ,
        \frac{ \langle n_{\Sigma^\pm}\rangle}{\langle n_\mathrm{ch.} \rangle }    ,
        \\
         &
        \frac{\langle n_{\Sigma^0}\rangle}{\langle n_\mathrm{ch.} \rangle }    ,
        \frac{ \langle n_{\Delta^{++}}\rangle}{\langle n_\mathrm{ch.} \rangle } ,
        \frac{ \langle n_{\Sigma^{*\pm}}\rangle}{\langle n_\mathrm{ch.} \rangle }    ,
        \frac{ \langle n_{\Xi^-}\rangle}{\langle n_\mathrm{ch.} \rangle }       ,
        \frac{\langle n_{\Xi^{*0}}\rangle}{\langle n_\mathrm{ch.} \rangle }    ,
        \frac{ \langle n_{\Omega^-}\rangle}{\langle n_\mathrm{ch.} \rangle }
        \Bigg),
    \end{split}
\end{equation}
constructed from the multiplicity vector $\mathbf{V}$ in \cref{eq:X:definition} (again suppressing the anti-baryons in the notation for brevity).

Any covariance matrix among multiplicities, given by \cref{eq:countcov} as
\begin{equation*}
    [\mathbf{\Sigma}_\mathbf{V}]_{ij}= \mathrm{cov}[\langle n_i\rangle,\langle n_j\rangle],
\end{equation*}
can then be translated to a covariance matrix among the derived observables $\mathbf{Y}$ via a linear transformation,\footnote{
    See, \eg \sect{3.5} of \ccite{Lyons:1986em} for a discussion of the transformation of covariance matrices.
}
\begin{equation}
    \label{eq:cov:transformation:inexact}
    \mathbf{\Sigma}_\mathbf{Y} = \mathbf{Q}^\mathrm{T} \mathbf{\Sigma}_\mathbf{V} \mathbf{Q}
\end{equation}
where
\begin{equation}
    \begin{split}
        \mathbf{Q} & =
        \begin{pmatrix}
            \frac{\partial Y_1}{\partial V_1} & \frac{\partial Y_2}{\partial V_1} & \cdots \\ \frac{\partial Y_1}{\partial V_2} & \frac{\partial Y_2}{\partial V_2} & \cdots \\ \vdots & \vdots & \ddots
        \end{pmatrix}
        = \begin{pmatrix}
              \frac{\partial }{\partial \langle n_{\pi^\pm} \rangle}\frac{ \langle n_{\pi^\pm} \rangle }{ \langle n_\mathrm{ch.} \rangle }     & 0                                                                                                                              & 0                                                                                                                              & \cdots \\
              0                                                                                                                                & \frac{\partial }{\partial \langle n_{\pi^0} \rangle }\frac{ \langle n_{\pi^0} \rangle }{ \langle n_\mathrm{ch.} \rangle }      & 0                                                                                                                              & \cdots \\
              0                                                                                                                                & 0                                                                                                                              & \frac{\partial }{\partial \langle n_{K^\pm} \rangle }\frac{ \langle n_{K^\pm} \rangle }{ \langle n_\mathrm{ch.} \rangle }      & \cdots \\
              \vdots                                                                                                                           & \vdots                                                                                                                         & \vdots                                                                                                                         & \vdots \\
              0                                                                                                                                & 0                                                                                                                              & 0                                                                                                                              & \cdots \\
              \frac{\partial }{\partial \langle n_\mathrm{ch.} \rangle }\frac{ \langle n_{\pi^\pm} \rangle }{ \langle n_\mathrm{ch.} \rangle } & \frac{\partial }{\partial \langle n_\mathrm{ch.} \rangle }\frac{ \langle n_{\pi^0} \rangle }{ \langle n_\mathrm{ch.} \rangle } & \frac{\partial }{\partial \langle n_\mathrm{ch.} \rangle }\frac{ \langle n_{K^\pm} \rangle }{ \langle n_\mathrm{ch.} \rangle } & \cdots
          \end{pmatrix},
    \end{split}
\end{equation}
and we have treated the denominators as inexact.
Note that in calculating the derivative all multiplicities need to be treated as independent variables, which then gives for the $20 \times 25$ transformation matrix
\beq
\label{eq:Q:values}
\begin{split}
    \mathbf{Q} & = \begin{pmatrix}
                       \frac{1}{ \langle n_\mathrm{ch.} \rangle }                                & 0                                                                       & 0                                                                       & \cdots \\
                       0                                                                         & \frac{1}{ \langle n_\mathrm{ch.} \rangle }                              & 0                                                                       & \cdots \\
                       0                                                                         & 0                                                                       & \frac{1}{ \langle n_\mathrm{ch.} \rangle }                              & \cdots \\
                       \vdots                                                                    & \vdots                                                                  & \vdots                                                                  & \ddots \\
                       0                                                                         & 0                                                                       & 0                                                                       & \cdots \\
                       -\frac{ \langle n_{\pi^\pm} \rangle }{ \langle n_\mathrm{ch.} \rangle ^2} & -\frac{ \langle n_{\pi^0} \rangle }{ \langle n_\mathrm{ch.} \rangle ^2} & -\frac{ \langle n_{K^\pm} \rangle }{ \langle n_\mathrm{ch.} \rangle ^2} & \cdots
                   \end{pmatrix}.
\end{split}
\eeq
Above, we do not display all elements for brevity, though one should note that the ratios not involving $\langle n_\mathrm{ch.} \rangle$, such as $\langle n_\phi \rangle/\langle n_{K^\pm} \rangle$, lead to qualitatively different entries in $\mathbf{Q}$ than those shown.

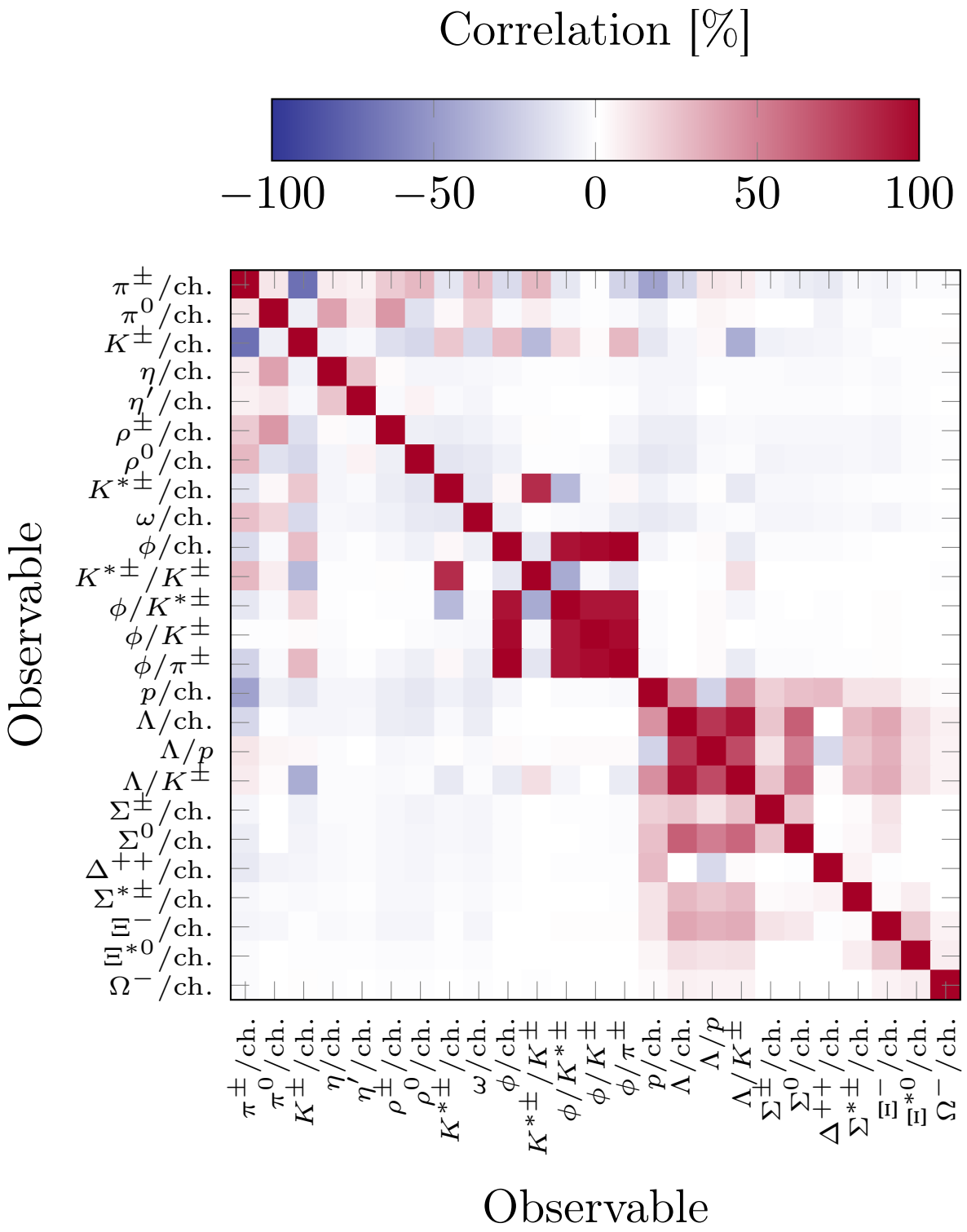
\begin{figure}[tp]
    \centering
    \begin{tikzpicture}
    \begin{axis}[
        width=0.5\linewidth,
        height=0.5\linewidth,
        axis on top,
        xlabel={Observable},
        ylabel={Observable},
        xmin=0.5, xmax=25.5,
        ymin=0.5, ymax=25.5,
        y dir=reverse,
        xtick={1,...,25},
        ytick={1,...,25},
        xticklabels={$\pi^\pm/\mathrm{ch.}$,$\pi^0/\mathrm{ch.}$,$K^\pm/\mathrm{ch.}$,$\eta/\mathrm{ch.}$,$\eta'/\mathrm{ch.}$,$\rho^\pm/\mathrm{ch.}$,$\rho^0/\mathrm{ch.}$,$K^{*\pm}/\mathrm{ch.}$,$\omega/\mathrm{ch.}$,$\phi/\mathrm{ch.}$,$K^{*\pm}/K^\pm$,$\phi/K^{*\pm}$,$\phi/K^\pm$,$\phi/\pi^\pm$,$p/\mathrm{ch.}$,$\Lambda/\mathrm{ch.}$,$\Lambda/p$,$\Lambda/K^\pm$,$\Sigma^\pm/\mathrm{ch.}$,$\Sigma^0/\mathrm{ch.}$,$\Delta^{++}/\mathrm{ch.}$,$\Sigma^{*\pm}/\mathrm{ch.}$,$\Xi^-/\mathrm{ch.}$,$\Xi^{*0}/\mathrm{ch.}$,$\Omega^-/\mathrm{ch.}$},
        yticklabels={$\pi^\pm/\mathrm{ch.}$,$\pi^0/\mathrm{ch.}$,$K^\pm/\mathrm{ch.}$,$\eta/\mathrm{ch.}$,$\eta'/\mathrm{ch.}$,$\rho^\pm/\mathrm{ch.}$,$\rho^0/\mathrm{ch.}$,$K^{*\pm}/\mathrm{ch.}$,$\omega/\mathrm{ch.}$,$\phi/\mathrm{ch.}$,$K^{*\pm}/K^\pm$,$\phi/K^{*\pm}$,$\phi/K^\pm$,$\phi/\pi^\pm$,$p/\mathrm{ch.}$,$\Lambda/\mathrm{ch.}$,$\Lambda/p$,$\Lambda/K^\pm$,$\Sigma^\pm/\mathrm{ch.}$,$\Sigma^0/\mathrm{ch.}$,$\Delta^{++}/\mathrm{ch.}$,$\Sigma^{*\pm}/\mathrm{ch.}$,$\Xi^-/\mathrm{ch.}$,$\Xi^{*0}/\mathrm{ch.}$,$\Omega^-/\mathrm{ch.}$},
        xticklabel style={font=\tiny, rotate=90},
        yticklabel style={font=\tiny},
        point meta min=-100,
        point meta max=100,
        colorbar horizontal,
        colorbar style={
                title={Correlation [\%]},
                at={(0.5,1.15)},
                anchor=south,
                width=0.35\linewidth
            },
        colormap={corrmap}{
                rgb255(0cm)=(49,54,149)
                rgb255(1cm)=(255,255,255)
                rgb255(2cm)=(165,0,38)
            }
        ]
        \addplot[matrix plot*, mesh/cols=25, point meta=explicit]
        table[x=x, y=y, meta=z] {figs/pythiacorr_ratios_inexact.dat};
    \end{axis}
\end{tikzpicture}
    \caption{
        Heat map of the entries of the correlation matrix in \cref{tab:pythiacorr_ratios_inexact}.
    }
    \label{fig:pythiacorr_ratios_inexact_heatmap}
\end{figure}

Using \cref{eq:cov:transformation:inexact}, we translate the multiplicity covariance matrix $\mathbf{\Sigma}_\mathbf{V}$, obtained in appendix~\ref{app:covariance:means}, to a ratio covariance matrix $\mathbf{\Sigma}_\mathbf{Y}$. The corresponding correlation matrix arising from the same \pythia sample as used in \cref{tab:pythiacorr_means} is shown in \cref{tab:pythiacorr_ratios_inexact,fig:pythiacorr_ratios_inexact_heatmap}. In the calculation of these, the matrix transpositions and multiplication were handled by the Matrix Linear Algebra package in \cernroot~\cite{philippe_canal_2025_17290128}.

\begin{table}[tp]
    \centering
    \resizebox{!}{0.9\textheight}{\RatioMatrixTableFromDat{figs/pythiacorr_ratios_inexact.dat}}
    \caption{
        Correlation matrix between mean particle multiplicity ratios $\langle n_i \rangle / \langle n_j \rangle$, \cref{eq:Y:def}, calculated from a sample of 1,000,000 $Z\to$jets \pythia events with the denominators treated as inexact.
        The values are shown in percent.
        Anti-baryons have been suppressed in the notation for brevity.
        The associated heat map is shown in \cref{fig:pythiacorr_ratios_inexact_heatmap}.
    }
    \label{tab:pythiacorr_ratios_inexact}
\end{table}

\begin{figure}[tp]
    \centering
    \begin{tikzpicture}
    \begin{axis}[
        width=0.5\linewidth,
        height=0.5\linewidth,
        axis on top,
        xlabel={Observable},
        ylabel={Observable},
        xmin=0.5, xmax=25.5,
        ymin=0.5, ymax=25.5,
        y dir=reverse,
        xtick={1,...,25},
        ytick={1,...,25},
        xticklabels={$\pi^\pm/\mathrm{ch.}$,$\pi^0/\mathrm{ch.}$,$K^\pm/\mathrm{ch.}$,$\eta/\mathrm{ch.}$,$\eta'/\mathrm{ch.}$,$\rho^\pm/\mathrm{ch.}$,$\rho^0/\mathrm{ch.}$,$K^{*\pm}/\mathrm{ch.}$,$\omega/\mathrm{ch.}$,$\phi/\mathrm{ch.}$,$K^{*\pm}/K^\pm$,$\phi/K^{*\pm}$,$\phi/K^\pm$,$\phi/\pi^\pm$,$p/\mathrm{ch.}$,$\Lambda/\mathrm{ch.}$,$\Lambda/p$,$\Lambda/K^\pm$,$\Sigma^\pm/\mathrm{ch.}$,$\Sigma^0/\mathrm{ch.}$,$\Delta^{++}/\mathrm{ch.}$,$\Sigma^{*\pm}/\mathrm{ch.}$,$\Xi^-/\mathrm{ch.}$,$\Xi^{*0}/\mathrm{ch.}$,$\Omega^-/\mathrm{ch.}$},
        yticklabels={$\pi^\pm/\mathrm{ch.}$,$\pi^0/\mathrm{ch.}$,$K^\pm/\mathrm{ch.}$,$\eta/\mathrm{ch.}$,$\eta'/\mathrm{ch.}$,$\rho^\pm/\mathrm{ch.}$,$\rho^0/\mathrm{ch.}$,$K^{*\pm}/\mathrm{ch.}$,$\omega/\mathrm{ch.}$,$\phi/\mathrm{ch.}$,$K^{*\pm}/K^\pm$,$\phi/K^{*\pm}$,$\phi/K^\pm$,$\phi/\pi^\pm$,$p/\mathrm{ch.}$,$\Lambda/\mathrm{ch.}$,$\Lambda/p$,$\Lambda/K^\pm$,$\Sigma^\pm/\mathrm{ch.}$,$\Sigma^0/\mathrm{ch.}$,$\Delta^{++}/\mathrm{ch.}$,$\Sigma^{*\pm}/\mathrm{ch.}$,$\Xi^-/\mathrm{ch.}$,$\Xi^{*0}/\mathrm{ch.}$,$\Omega^-/\mathrm{ch.}$},
        xticklabel style={font=\tiny, rotate=90},
        yticklabel style={font=\tiny},
        point meta min=-100,
        point meta max=100,
        colorbar horizontal,
        colorbar style={
                title={Correlation [\%]},
                at={(0.5,1.15)},
                anchor=south,
                width=0.35\linewidth
            },
        colormap={corrmap}{
                rgb255(0cm)=(49,54,149)
                rgb255(1cm)=(255,255,255)
                rgb255(2cm)=(165,0,38)
            }
        ]
        \addplot[matrix plot*, mesh/cols=25, point meta=explicit]
        table[x=x, y=y, meta=z] {figs/pythiacorr_ratios_exact.dat};
    \end{axis}
\end{tikzpicture}
    \caption{
        Heat map of the entries of the correlation matrix in \cref{tab:pythiacorr_ratios_exact}.
    }
    \label{fig:pythiacorr_ratios_exact_heatmap}
\end{figure}
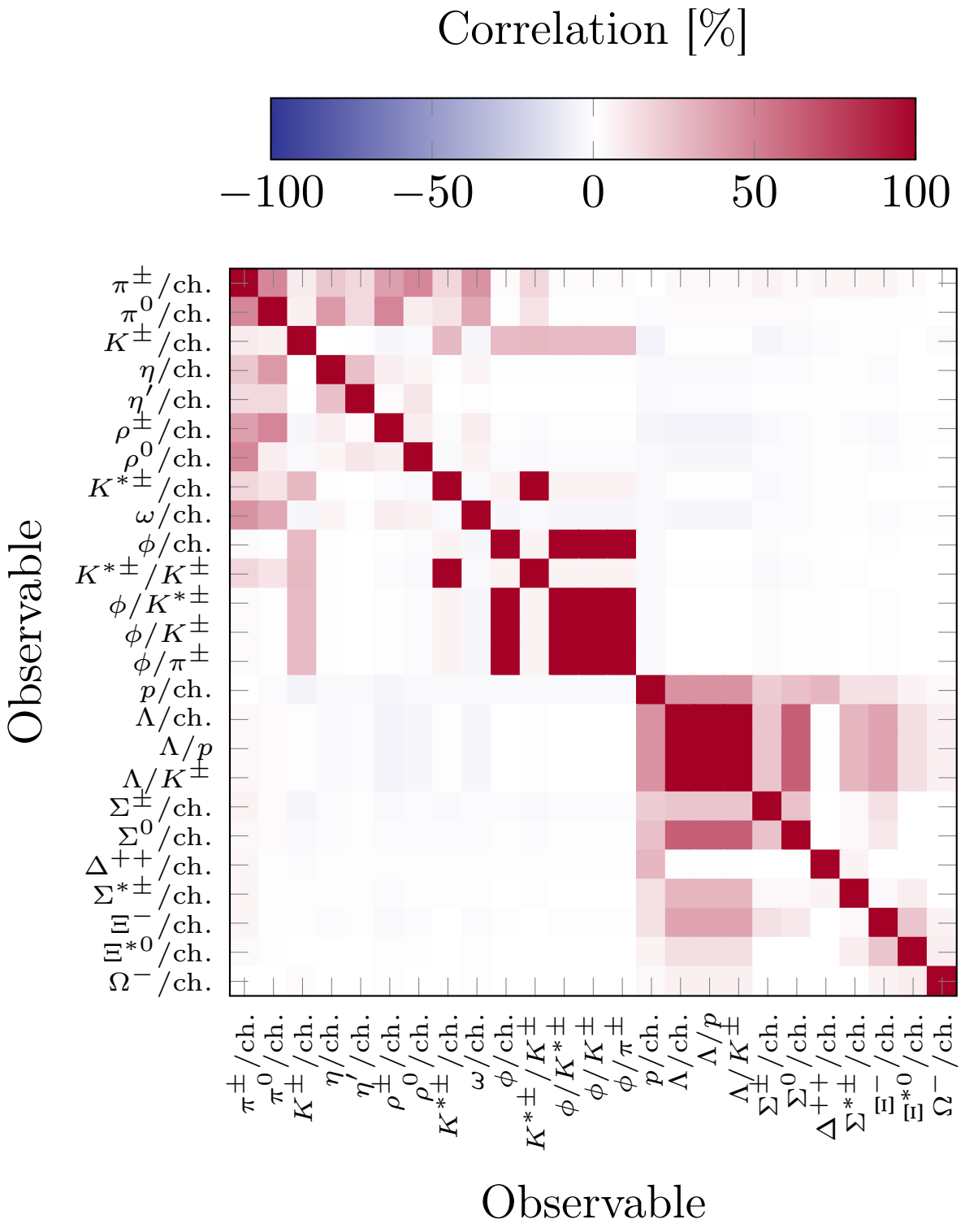

If instead, the denominators in the definitions of the observables are treated as exact, in analogy with the approach taken in the Monash tune~\cite{Skands:2014pea}, the transformation matrix between $\mathbf{V}$ and $\mathbf{Y}$ is given by
\begin{align}
    \label{eq:Q':expr}
    \mathbf{Q'} & =
    \begin{pmatrix}
        \frac{\partial }{\partial \langle n_{\pi^\pm} \rangle }\frac{ \langle n_{\pi^\pm} \rangle }{ \langle n_\mathrm{ch.} \rangle } & 0                                                                                                                        & 0                                                                                                                         & \cdots \\
        0                                                                                                                             & \frac{\partial }{\partial \langle n_{\pi^0} \rangle }\frac{\langle n_{\pi^0} \rangle }{ \langle n_\mathrm{ch.} \rangle } & 0                                                                                                                         & \cdots \\
        0                                                                                                                             & 0                                                                                                                        & \frac{\partial }{\partial \langle n_{K^\pm} \rangle }\frac{ \langle n_{K^\pm} \rangle }{ \langle n_\mathrm{ch.} \rangle } & \cdots \\
        \vdots                                                                                                                        & \vdots                                                                                                                   & \vdots                                                                                                                    & \ddots \\
        0                                                                                                                             & 0                                                                                                                        & 0                                                                                                                         & \cdots \\
        0                                                                                                                             & 0                                                                                                                        & 0                                                                                                                         & \cdots
    \end{pmatrix}
    = \begin{pmatrix}
          \frac{1}{ \langle n_\mathrm{ch.} \rangle } & 0                                          & 0                                          & \cdots \\
          0                                          & \frac{1}{ \langle n_\mathrm{ch.} \rangle } & 0                                          & \cdots \\
          0                                          & 0                                          & \frac{1}{ \langle n_\mathrm{ch.} \rangle } & \cdots \\
          \vdots                                     & \vdots                                     & \vdots                                     & \ddots \\
          0                                          & 0                                          & 0                                          & \cdots \\
          0                                          & 0                                          & 0                                          & \cdots
      \end{pmatrix},
\end{align}
even more sparse than $\mathbf{Q}$ in \cref{eq:Q:values}.
The corresponding covariance matrix is
\begin{equation}
    \label{eq:cov:transformation:exact}
    \mathbf{\Sigma}'_\mathbf{Y} = \mathbf{Q'}^\mathrm{T} \mathbf{\Sigma}_\mathbf{V} \mathbf{Q'},
\end{equation}
and the corresponding correlation matrix is shown in \cref{tab:pythiacorr_ratios_exact,fig:pythiacorr_ratios_exact_heatmap}.

\begin{table}[tp]
    \centering
    \resizebox{!}{0.9\textheight}{\RatioMatrixTableFromDat{figs/pythiacorr_ratios_exact.dat}}
    \caption{
        Correlation matrix between mean particle multiplicity ratios $\langle n_i \rangle / \langle n_j \rangle$, \cref{eq:Y:def}, calculated from a sample of 1,000,000 $Z\to$jets \pythia events with the denominators treated as exact.
        The values are shown in percent.
        Anti-baryons have been suppressed in the notation for brevity.
        The associated heat map is shown in \cref{fig:pythiacorr_ratios_exact_heatmap}.
    }
    \label{tab:pythiacorr_ratios_exact}
\end{table}

Throughout the text, whether the denominators in the ratios are treated as exact or inexact is explicitly stated.

\clearpage

\section{Estimated covariance for the Monash combination}
\label{app:monashcov}

When using \themethod on combined datasets, like those used in the Monash tune~\cite{Skands:2014pea}, some special considerations apply.

\subsection{Validity of inverse-variance--weighted means}
\label{app:invvarmean}

Suppose one wants to measure a rate $r$ of particle counts and conducts $N_\mathrm{exp}$ different counting experiments. In the $i$-th experiment ($i=1,\ldots, N_\mathrm{exp}$), one then obtains for the estimator of $r$,
\beq
r_i = C_i / N_i,
\eeq
where $C_i$ is the total particle count and $N_i$ the total number of events in the $i$-th experiment. Neglecting systematic \uncertainties, the particle counts follow Poisson statistics, \ie
\beq
C_i\sim \mathrm{Poisson}(r N_i),
\eeq
and thus variance on $C_i$ is
$  \mathrm{var}[C_i]=r N_i$.
The variance on the estimator $r_i$ is therefore
\beq
\mathrm{var}[r_i]=\frac{\mathrm{var}[C_i]}{N_i^2}=\frac{r N_i}{N_i^2}=\frac{r}{N_i}\propto\frac{1}{N_i}.
\eeq
As expected, the variance on $r_i$  is inversely-proportional to the number of events, so that $r_i$ approaches the true rate $r$ in the infinite statistics limit.

Next, let us compare the inverse-variance--weighted mean of $r_i$ with the value for the estimator that one would obtain, if all the experiments were combined into one large experiment.
The inverse-variance--weighted mean of the experiments is given by (all the summations are over the experiments)
\beq
\bar{r} = \frac{\sum r_i/\mathrm{var}[r_i]}{\sum 1/\mathrm{var}[r_i]}=\frac{\sum (C_i/N_i)/(r/N_i)}{\sum N_i/r}=\frac{\sum C_i/r}{\sum N_i/r}=\frac{\sum C_i}{\sum N_i},
\eeq
while its variance is given by
\beq
\mathrm{var}[\bar{r}] = \frac{1}{\sum 1/\mathrm{var}[r_i]}=\frac{1}{\sum N_i/r}=\frac{r}{\sum N_i}.
\eeq

If one instead conducted a single experiment measuring $\sum C_i$ particles out of $\sum N_i$ events, the value of the estimator would have been
\beq
\hat{r} = \frac{\sum C_i}{\sum N_i},
\eeq
and its variance
\beq
\mathrm{var}[\hat{r}]=\frac{\mathrm{var}[\sum C_i]}{(\sum N_i)^2}=\frac{\sum \mathrm{var}[C_i]}{(\sum N_i)^2}=\frac{\sum r N_i}{(\sum N_i)^2}=
\frac{r}{\sum N_i},
\eeq
where in the second equality we used that different experiments are independent.
As expected, the two ways of treating experimental data yield the same results for both the value of the estimator as well as its variance, \ie $\bar r=\hat r$ and
$\mathrm{var}[\bar{r}]=\mathrm{var}[\hat{r}]$.

\subsection{Simulating experimental uncertainties with MC event generators}
\label{app:simsamples}

The experimental results reported in \cref{tab:monash_data} have been unfolded, meaning that they have been corrected for detector effects and are meant to represent the true particle multiplicities in the events. Their reported \uncertainties nonetheless include effects from both finite sample sizes as well as systematic effects from detector modeling, \etc\ Samples generated with MC event generators, like \pythia, naturally include statistical fluctuations due to finite sample sizes, but do not simulate systematic effects like those from detector modeling. In order to use \themethod, however, it is often desirable
to have \pythia samples whose fluctuations are representative of the total experimental \uncertainty, both statistical and systematic.

We can overcome this difficulty by making the simplifying assumption that the statistical and systematic \uncertainties may be treated equivalently and combine the two in quadrature,
\begin{equation}
    \label{eq:delta:sum:sq}
    \delta^2 = \delta_\mathrm{stat}^2 + \delta_\mathrm{sys}^2.
\end{equation}
That is, we assume that increasing the systematic \uncertainty on a mean particle multiplicity has the same effect as decreasing the number of events used to make the measurement.
This also means that an experiment with larger systematic \uncertainty $ \delta_\mathrm{sys}$ but smaller statistical \uncertainty $\delta_\mathrm{stat}$ will be treated the same as a different experiment with smaller systematic \uncertainty $ \delta_\mathrm{sys}'$ but larger statistical \uncertainty $\delta_\mathrm{stat}'$, as long as the two combine into the same overall \uncertainty  $\delta^2 = \delta_\mathrm{stat}^2 + \delta_\mathrm{sys}^2=\delta_\mathrm{stat}'^2 + \delta_\mathrm{sys}'^2$.

We then treat the total \uncertainty $\delta$ as if it were purely statistical, and use it to determine the effective number of events to use in a \pythia sample meant to represent the statistical fluctuations on a reported mean particle multiplicity.
The reported \uncertainty $\delta$ on each mean particle multiplicity in \cref{tab:monash_data} is the standard error of the mean,
\begin{equation}
    \delta = \sqrt{\frac{\mathrm{var}[x]}{N}},
\end{equation}
where $\mathrm{var}[x]$ is the variance on the number of particles of a given species produced in each event and $N$ is the number of events.
A sample of MC events with the statistical \uncertainty $\delta$ can therefore be constructed by generating a number of events (with all event-weights set to one)
\begin{equation}
    \label{eq:nmc}
    N_\mathrm{MC} = \mathrm{var}_\mathrm{MC}[x]/\delta^2,
\end{equation}
where $\mathrm{var}_\mathrm{MC}$ can be calculated directly from a representative sample of MC events generated with the appropriate parameter values.

The results using the Monash combination described in appendix~\ref{app:monash_reproduction} are shown in \cref{tab:nmc}.
(See appendix~\ref{app:invvarmean} for a discussion of the validity of using a single sample to represent a combination.)

\begin{table}[tp]
    \centering
    \begin{tabular}{l c c c}
    \hline\hline
    & $\delta^2$ & $\mathrm{var}_\mathrm{MC}$ & $N_\mathrm{MC}$ \\
    \hline
    \multicolumn{4}{l}{\textbf{mesons}} \\
    $\langle n_{\pi^\pm} \rangle$ & $2.50 \times 10^{-2}$ & $3.35 \times 10^{1}$ & 1,338 \\
    $\langle n_{\pi^0} \rangle$ & $7.00 \times 10^{-2}$ & $1.59 \times 10^{1}$ & 227 \\
    $\langle n_{K^\pm} \rangle$ & $1.90 \times 10^{-3}$ & $2.85 \times 10^{0}$ & 1,503 \\
    $\langle n_{\eta} \rangle$ & $6.22 \times 10^{-3}$ & $1.10 \times 10^{0}$ & 177 \\
    $\langle n_{\eta'} \rangle$ & $2.19 \times 10^{-3}$ & $1.57 \times 10^{-1}$ & 72 \\
    $\langle n_{\rho^\pm} \rangle$ & $1.89 \times 10^{-1}$ & $2.61 \times 10^{0}$ & 14 \\
    $\langle n_{\rho^0} \rangle$ & $9.84 \times 10^{-3}$ & $1.30 \times 10^{0}$ & 132 \\
    $\langle n_{K^{*\pm}} \rangle$ & $2.69 \times 10^{-3}$ & $7.22 \times 10^{-1}$ & 269 \\
    $\langle n_{\omega} \rangle$ & $3.31 \times 10^{-3}$ & $1.27 \times 10^{0}$ & 384 \\
    $\langle n_{\phi} \rangle$ & $4.90 \times 10^{-5}$ & $1.07 \times 10^{-1}$ & 2,184 \\
    \hline
    \multicolumn{4}{l}{\textbf{baryons}} \\
    $\langle n_{p + \bar{p}} \rangle$ & $6.65 \times 10^{-4}$ & $1.51 \times 10^{0}$ & 2,266 \\
    $\langle n_{\Lambda + \bar{\Lambda}} \rangle$ & $1.04 \times 10^{-4}$ & $4.81 \times 10^{-1}$ & 4,628 \\
    $\langle n_{\Sigma^\pm + \bar{\Sigma}^\pm} \rangle$ & $3.06 \times 10^{-4}$ & $2.87 \times 10^{-1}$ & 939 \\
    $\langle n_{\Sigma^0 + \bar{\Sigma}^0} \rangle$ & $3.94 \times 10^{-4}$ & $1.30 \times 10^{-1}$ & 329 \\
    $\langle n_{\Delta^{++} + \bar{\Delta}^{--}} \rangle$ & $3.18 \times 10^{-4}$ & $1.80 \times 10^{-1}$ & 566 \\
    $\langle n_{\Sigma^{*\pm} + \bar{\Sigma}^{*\pm}} \rangle$ & $3.60 \times 10^{-5}$ & $6.37 \times 10^{-2}$ & 1,771 \\
    $\langle n_{\Xi^- + \bar{\Xi}^+} \rangle$ & $6.88 \times 10^{-7}$ & $3.21 \times 10^{-2}$ & 46,678 \\
    $\langle n_{\Xi^{*0} + \bar{\Xi}^{*0}} \rangle$ & $1.44 \times 10^{-6}$ & $6.27 \times 10^{-3}$ & 4,353 \\
    $\langle n_{\Omega^- + \bar{\Omega}^+} \rangle$ & $7.88 \times 10^{-8}$ & $1.53 \times 10^{-3}$ & 19,457 \\
    \hline
    $\langle n_{\mathrm{ch.}} \rangle$ & $4.39 \times 10^{-1}$ & $4.03 \times 10^{1}$ & 92 \\
    \hline\hline
\end{tabular}

    \caption{
        The number of \pythia events $N_\mathrm{MC}$ needed to reproduce the \uncertainties on the Monash combination of real data (\cref{tab:monash_data}) for mean particle multiplicities $\langle n_i \rangle$.
        From left to right, the values in the columns are
        the square of the \uncertainties on the real data combination $\delta^2$ as calculated in appendix~\ref{app:monash_reproduction} (denominators treated as exact),
        the variances on the particle counts calculated from a sample of 200,000,000 \pythia events $\mathrm{var}_\mathrm{MC}$ generated using the parameter values in appendix~\ref{app:sim}, except with $\xi,\rho,x,y$ set to the best-fit values of the initial fit using \avgchisq (see \cref{sec:results}),
        and the number of \pythia events $N_\mathrm{MC}$ required to reproduce the \uncertainty on the real data calculated using \cref{eq:nmc}.
    }
    \label{tab:nmc}
\end{table}

\subsection{Reproducing the Monash tune}
\label{app:monash_reproduction}

The mean particle multiplicities (and \uncertainties) used in the Monash tune were mostly taken from the (2012) PDG combinations~\cite{Skands:2014pea,ParticleDataGroup:2012pjm}. The combinations were inverse-variance--weighted means across experimental results, assumed to be uncorrelated. If the experimental results did not agree, the PDG rescaling prescription was applied, which increased the quoted \uncertainty without changing the central value of the combination~\cite{ParticleDataGroup:2012pjm}.
In some cases, however, the Monash tune authors did their own combinations, applying different scale factors to the systematic \uncertainties of different input measurements based on various judgments about reliability~\cite{Skands:2014pea}. Thus, both the central value and the \uncertainty of such combinations differed from those that would be obtained following the PDG averaging prescription.
While the authors presented their reasoning, they did not always provide the scale factors they used, and there is not a unique solution for these scaling factors that could be derived from the results in~\ccite{Skands:2014pea}. In order to replicate the combination, we therefore assign weights in the averaging by performing a simple minimization procedure that selects the values for the weights as close to one and as close to equal as possible while still arriving at the central value and \uncertainty on the combination obtained in~\ccite{Skands:2014pea}.\footnote{
    No \uncertainty was provided for the mean multiplicity of charged particles $\langle n_\mathrm{ch.} \rangle$ in \ccite{Skands:2014pea}, so this constraint is absent in our reproduction.
} The resulting scale factors, along with results of various combination counts, are collected in \cref{tab:adjusted_observables}.

\begin{table}[tp]
    \centering
    \renewcommand{\arraystretch}{1.2}
    \begin{tabular}{llll}
        \hline\hline
        Observable & Method   & Value               & Scale                 \\
        \hline

        \multicolumn{4}{l}{\textbf{PDG-adjusted observables}}               \\
        \hline

        $\langle n_{\eta} \rangle$
                   & Inv.var. & $1.01 \pm 0.06$     & ---                   \\
                   & PDG      & $1.01 \pm 0.08$     & 1.3                   \\

        $\langle n_{\eta'} \rangle$
                   & Inv.var. & $0.17 \pm 0.02$     & ---                   \\
                   & PDG      & $0.17 \pm 0.05$     & 2.4                   \\

        $\langle n_{\rho^0} \rangle$
                   & Inv.var. & $1.24 \pm 0.09$     & ---                   \\
                   & PDG      & $1.24 \pm 0.10$     & 1.1                   \\

        \hline
        \multicolumn{4}{l}{\textbf{Monash-adjusted observables}}            \\
        \hline

        $\langle n_{\phi} \rangle$
                   & Inv.var. & $0.098 \pm 0.003$   & ---                   \\
                   & Monash   & $0.101 \pm 0.007$   &
        ALEPH: 1.96, DELPHI: 2.36,                                          \\
                   &          &                     & OPAL: 3.23, SLD: 2.36 \\

        $\langle n_{\Delta^{++} + \bar{\Delta}^{--}} \rangle$
                   & Inv.var. & $0.087 \pm 0.014$   & ---                   \\
                   & Monash   & $0.093 \pm 0.018$   &
        DELPHI: 1.5                                                         \\

        $\langle n_{\Sigma^{*\pm} + \bar{\Sigma}^{*\pm}} \rangle$
                   & Inv.var. & $0.047 \pm 0.002$   & ---                   \\
                   & Monash   & $0.050 \pm 0.006$   &
        ALEPH: 1.53, DELPHI: 3.22,                                          \\
                   &          &                     & OPAL: 2.89            \\

        $\langle n_{\Xi^{*0} + \bar{\Xi}^{*0}} \rangle$
                   & Inv.var. & $0.0058 \pm 0.0004$ & ---                   \\
                   & Monash   & $0.0059 \pm 0.0012$ &
        ALEPH: 4.42, DELPHI: 4.88,                                          \\
                   &          &                     & OPAL: 4.37            \\

        $\langle n_\mathrm{ch.} \rangle$
                   & Inv.var. & $20.98 \pm 0.14$    & ---                   \\
                   & Monash   & $20.70 \pm 0.66$    &
        ALEPH: 6.52, DELPHI: 3.87,                                          \\
                   &          &                     & L3: 3.01, MARK-II: 1, \\
                   &          &                     & OPAL: 8.85            \\

        \hline\hline
    \end{tabular}
    \caption{
        The values of mean particle multiplicities $\langle n_i\rangle$ (see \cref{tab:monash_data}) where a rescaling method was applied, as well as the scale factors used.
        The ``PDG'' method refers to the rescaling of \uncertainties according to the PDG prescription, where a scale factor is applied evenly across all measurement \uncertainties entering the combination~\cite{ParticleDataGroup:2012pjm}, while the ``Monash'' method refers to the rescaling of only the \textit{systematic} \uncertainties from the listed experiments (see \ccite{Skands:2014pea} for the references) by the amounts shown in an attempt to match the Monash combination~\cite{Skands:2014pea}. The results obtained via (unscaled) inverse-variance--weighted averaging are also shown (``Inv.var.'') for comparison.
    }
    \label{tab:adjusted_observables}
\end{table}

The results of our combination, together with a comparison to the Monash-published values, are shown in \cref{tab:monash_reproduction}; the values published in the Monash tune appear to always treat the denominator as exact, though this is not stated explicitly, as the derived value for $\langle n_\mathrm{ch.} \rangle$, the most commonly used denominator in the Monash tune, is quoted without \uncertainties~\cite{Skands:2014pea}.
Note that the Monash tune is not reproduced exactly in every case. In addition to the complication arising from the unreported scale factors discussed above, the Monash tune values also do not always match the reported references. For example, the Monash tune reports $\langle n_{p + \bar{p}} \rangle / \langle n_\mathrm{ch.} \rangle = (5.07 \pm 0.16)\%$, explaining that this is equal to the PDG value for $\langle n_{p + \bar{p}} \rangle$ divided by $20.7$~\cite{Skands:2014pea}; since $\langle n_{p + \bar{p}} \rangle = 1.046 \pm 0.026$ according to the PDG~\cite{ParticleDataGroup:2012pjm}, one would rather expect $\langle n_{p + \bar{p}} \rangle / \langle n_\mathrm{ch.} \rangle = (1.0462 \pm 0.0258) / 20.7 = (5.05 \pm 0.12)\%$ (using the unrounded combination of the measurements listed by the PDG), the value in \cref{tab:monash_reproduction}.
We have attempted to reproduce the Monash tune approach to combination as closely as possible without insisting that we land on exactly the same values.

\begin{table}[tp]
    \centering
    \begin{tabular}{l c l c}
        \hline
        \multicolumn{4}{c}{\textbf{Monash tune}}                      \\
        \hline
        \textbf{mesons}                                             &
        $\langle n_i \rangle / \langle n_\mathrm{ch.} \rangle$ [\%] &
        \textbf{baryons}                                            &
        $\langle n_i \rangle / \langle n_\mathrm{ch.} \rangle$ [\%]   \\
        \hline

        $\pi^+ + \pi^-$                                             &
        $82.2 \pm 0.9$                                              &
        $p + \bar{p}$                                               &
        $5.07 \pm 0.16$                                               \\

        $\pi^0$                                                     &
        $45.5 \pm 1.5$                                              &
        $\Lambda + \bar{\Lambda}$                                   &
        $1.81 \pm 0.051$                                              \\

        $K^+ + K^-$                                                 &
        $10.8 \pm 0.3$                                              &
        $\Sigma^\pm + \bar{\Sigma}^\pm$                             &
        $0.942 \pm 0.087$                                             \\

        $\eta$                                                      &
        $5.06 \pm 0.38$                                             &
        $\Sigma^0 + \bar{\Sigma}^0$                                 &
        $0.459 \pm 0.096$                                             \\

        $\eta'$                                                     &
        $0.73 \pm 0.09$                                             &
        $\Delta^{++} + \bar{\Delta}^{--}$                           &
        $0.434 \pm 0.082$                                             \\

        $\rho^+ + \rho^-$                                           &
        $11.6 \pm 2.1$                                              &
        $\Sigma^{*\pm} + \bar{\Sigma}^{*\pm}$                       &
        $0.242 \pm 0.029$                                             \\

        $\rho^0$                                                    &
        $5.95 \pm 0.47$                                             &
        $\Xi^- + \bar{\Xi}^+$                                       &
        $0.125 \pm 0.0050$                                            \\

        $K^{*+} + K^{*-}$                                           &
        $3.45 \pm 0.28$                                             &
        $\Xi^{*0} + \bar{\Xi}^{*0}$                                 &
        $0.0285 \pm 0.0058$                                           \\

        $\omega$                                                    &
        $4.90 \pm 0.31$                                             &
        $\Omega^- + \bar{\Omega}^+$                                 &
        $0.0077 \pm 0.0015$                                           \\

        $\phi$                                                      &
        $0.49 \pm 0.035$                                            &
                                                                    & \\

        \hline\hline
    \end{tabular}

    \vspace{1em}

    \begin{tabular}{l c l c}
        \hline
        \multicolumn{4}{c}{\textbf{Our combination}}                  \\
        \hline
        \textbf{mesons}                                             &
        $\langle n_i \rangle / \langle n_\mathrm{ch.} \rangle$ [\%] &
        \textbf{baryons}                                            &
        $\langle n_i \rangle / \langle n_\mathrm{ch.} \rangle$ [\%]   \\
        \hline

        $\pi^+ + \pi^-$                                             &
        $82.3 \pm (0.8, 2.4)$                                       &
        $p + \bar{p}$                                               &
        $5.05 \pm (0.12, 0.16)$                                       \\

        $\pi^0$                                                     &
        $47.2 \pm (1.3, 1.0)$                                       &
        $\Lambda + \bar{\Lambda}$                                   &
        $1.81 \pm (0.049, 0.062)$                                     \\

        $K^+ + K^-$                                                 &
        $10.8 \pm (0.2, 0.3)$                                       &
        $\Sigma^\pm + \bar{\Sigma}^\pm$                             &
        $0.942 \pm (0.085, 0.074)$                                    \\

        $\eta$                                                      &
        $4.90 \pm (0.38, 0.30)$                                     &
        $\Sigma^0 + \bar{\Sigma}^0$                                 &
        $0.459 \pm (0.096, 0.093)$                                    \\

        $\eta'$                                                     &
        $0.80 \pm (0.23, 0.22)$                                     &
        $\Delta^{++} + \bar{\Delta}^{--}$                           &
        $0.449 \pm (0.086, 0.080)$                                    \\

        $\rho^+ + \rho^-$                                           &
        $11.6 \pm (2.1, 2.0)$                                       &
        $\Sigma^{*\pm} + \bar{\Sigma}^{*\pm}$                       &
        $0.242 \pm (0.029, 0.024)$                                    \\

        $\rho^0$                                                    &
        $5.98 \pm (0.48, 0.39)$                                     &
        $\Xi^- + \bar{\Xi}^+$                                       &
        $0.127 \pm (0.0040, 0.0036)$                                  \\

        $K^{*+} + K^{*-}$                                           &
        $3.45 \pm (0.25, 0.21)$                                     &
        $\Xi^{*0} + \bar{\Xi}^{*0}$                                 &
        $0.0285 \pm (0.0058, 0.0052)$                                 \\

        $\omega$                                                    &
        $4.95 \pm (0.28, 0.22)$                                     &
        $\Omega^- + \bar{\Omega}^+$                                 &
        $0.0079 \pm (0.0014, 0.0013)$                                 \\

        $\phi$                                                      &
        $0.49 \pm (0.034, 0.027)$                                   &
                                                                    & \\

        \hline\hline
    \end{tabular}

    \vspace{1em}

    \begin{tabular}{l c l c}
        \hline
        \multicolumn{4}{c}{\textbf{Our combination / Monash tune}} \\
        \hline
        \textbf{mesons}                       &
        ratio                                 &
        \textbf{baryons}                      &
        ratio                                                      \\
        \hline

        $\pi^+ + \pi^-$                       &
        $1.00\ (0.85, 2.64)$                  &
        $p + \bar{p}$                         &
        $1.00\ (0.78, 0.99)$                                       \\

        $\pi^0$                               &
        $1.04\ (0.85, 0.64)$                  &
        $\Lambda + \bar{\Lambda}$             &
        $1.00\ (0.96, 1.20)$                                       \\

        $K^+ + K^-$                           &
        $1.00\ (0.70, 1.00)$                  &
        $\Sigma^\pm + \bar{\Sigma}^\pm$       &
        $1.00\ (0.97, 0.85)$                                       \\

        $\eta$                                &
        $0.97\ (1.00, 0.78)$                  &
        $\Sigma^0 + \bar{\Sigma}^0$           &
        $1.00\ (1.00, 0.97)$                                       \\

        $\eta'$                               &
        $1.10\ (2.52, 2.39)$                  &
        $\Delta^{++} + \bar{\Delta}^{--}$     &
        $1.04\ (1.05, 0.98)$                                       \\

        $\rho^+ + \rho^-$                     &
        $1.00\ (1.00, 0.95)$                  &
        $\Sigma^{*\pm} + \bar{\Sigma}^{*\pm}$ &
        $1.00\ (1.00, 0.84)$                                       \\

        $\rho^0$                              &
        $1.01\ (1.02, 0.83)$                  &
        $\Xi^- + \bar{\Xi}^+$                 &
        $1.02\ (0.83, 0.74)$                                       \\

        $K^{*+} + K^{*-}$                     &
        $1.00\ (0.89, 0.75)$                  &
        $\Xi^{*0} + \bar{\Xi}^{*0}$           &
        $1.00\ (1.00, 0.89)$                                       \\

        $\omega$                              &
        $1.01\ (0.90, 0.71)$                  &
        $\Omega^- + \bar{\Omega}^+$           &
        $1.03\ (0.94, 0.88)$                                       \\

        $\phi$                                &
        $1.00\ (0.97, 0.77)$                  &
                                              &                    \\

        \hline\hline
    \end{tabular}
    \caption{
        Mean particle multiplicities $\langle n_i \rangle$ in $Z$-boson decays relative to the mean total number of charged particles $\langle n_\mathrm{ch.} \rangle$,
        reproduced exactly from table~1 in \ccite{Skands:2014pea} (top), for which $\langle n_\mathrm{ch.} \rangle = 20.7$;
        as determined by our minimization procedure (middle), for which $\langle n_\mathrm{ch.} \rangle = 20.7 \pm 0.66$ and where each cell gives two \uncertainties, treating $\langle n_\mathrm{ch.} \rangle$ as exact (first) and propagating its \uncertainty into the ratio in the usual way (second), where the correlations in the latter case were determined as described in appendix~\ref{app:monash_correlations} (used in \cref{tab:monash_data}); and
        as a ratio of our minimization procedure to the Monash values (bottom), given as the ratio of central values with the ratios of \uncertainties in parentheses, presented in the same order as in the middle table.
        The values in the top and middle tables are shown in percent.
    }
    \label{tab:monash_reproduction}
\end{table}

\subsection{Estimating correlations in the Monash combination}
\label{app:monash_correlations}
No correlations between the values used in the Monash tune (\cref{tab:monash_data}) have been reported. We estimate them using the following procedure, which distinguishes between statistical and systematic \uncertainties and ensures their appropriate treatment even after they are combined as detailed in appendix~\ref{app:monash_reproduction}.

We assume that results from independent experiments are uncorrelated; \eg any result from the ALEPH collaboration is statistically independent of any from the DELPHI collaboration.

We further assume that results from the same experiment have statistical \uncertainties with the same correlations as calculated from a pure \pythia simulation in appendices~\ref{app:covariance:means} and~\ref{app:covariance:ratios} and have 100\% correlated systematic \uncertainties, which is a common simplification used by experimentalists when correlations are not known.
Finally, where statistical and systematic \uncertainties are not reported separately, we assume the entire \uncertainty to be systematic in order to estimate the correlation matrix.

This set of assumptions, while not realistic, is reasonably
conservative without being completely implausible.
The covariance and correlation matrices arising from propagating the reported \uncertainties with the assumed correlations are shown in \cref{tab:monashcov_means,fig:monashcov_means_heatmap,tab:monashcorr_means,fig:monashcorr_means_heatmap} for the mean particle multiplicities enumerated in \cref{eq:X:definition}.

It is interesting to compare these with the correlation matrices in the limit of an ideal detector, \ie the correlations that are obtained from physics of $Z\to$jets and hadronization, which we simulated using \pythia in appendix~\ref{app:covariance:means}, \cref{tab:pythiacorr_means,fig:pythiacorr_means_heatmap}.
We see that the correlation matrix that we deduced for the Monash combination is significantly more correlated.
For example, the correlation between $\langle n_{\phi} \rangle$ and $\langle n_{\Sigma^{*\pm} + \bar{\Sigma}^{*\pm}} \rangle$ in \cref{tab:pythiacorr_means} is 0\%, while it is 89\% in \cref{tab:monashcorr_means}; this is because three of the four experiments that measured $\langle n_{\phi} \rangle$ also measured $\langle n_{\Sigma^{*\pm} + \bar{\Sigma}^{*\pm}} \rangle$ (see \cref{tab:adjusted_observables}), and we assumed 100\% correlation between the systematic \uncertainties on measurements coming from the same experiment.

Following the approach in appendix~\ref{app:covariance:ratios}, this covariance of mean particle multiplicities can be converted to that of their ratios, \ie the observables in \cref{eq:Y:def,tab:monash_data}, treating their denominators as exact using \cref{eq:cov:transformation:exact} or as inexact using \cref{eq:cov:transformation:inexact}. The resulting covariance matrix for exact denominators is given in \cref{tab:monashcov_ratios_exact,fig:monashcov_ratios_exact_heatmap} with its corresponding correlation matrix in \cref{tab:monashcorr_ratios_exact,fig:monashcorr_ratios_exact_heatmap}, and that for inexact denominators in \cref{tab:monashcov_ratios_inexact,fig:monashcov_ratios_inexact_heatmap} with its corresponding correlation matrix in \cref{tab:monashcorr_ratios_inexact,fig:monashcorr_ratios_inexact_heatmap}.

\begin{table}[tp]
    \centering
    \resizebox{!}{0.9\textheight}{\MeansMatrixTableFromDatFmt{figs/monashcov_means.dat}{sci,sci zerofill,precision=2,sci generic={mantissa sep=\times,exponent={10^{####1}}}}}
    \caption{
        Estimated covariance between mean particle multiplicities $\langle n_i \rangle$ according to the Monash combination of real data.
        Anti-baryons have been suppressed for brevity.
        The associated heat map is shown in \cref{fig:monashcov_means_heatmap}.
    }
    \label{tab:monashcov_means}
\end{table}

\begin{table}[tp]
    \centering
    \resizebox{!}{0.6\textheight}{\MeansMatrixTableFromDat{figs/monashcorr_means.dat}}
    \caption{
        Estimated correlations between mean particle multiplicities $\langle n_i \rangle$ according to the Monash combination of real data.
        The values are shown in percent.
        Anti-baryons have been suppressed for brevity.
        The associated heat map is shown in \cref{fig:monashcorr_means_heatmap}.
    }
    \label{tab:monashcorr_means}
\end{table}

\begin{table}[tp]
    \centering
    \resizebox{!}{0.9\textheight}{\RatioMatrixTableFromDatFmt{figs/monashcov_ratios_exact.dat}{sci,sci zerofill,precision=2,showpos,sci generic={mantissa sep=\times,exponent={10^{####1}}}}}
    \caption{
        Estimated covariance between mean particle multiplicity ratios $\langle n_i \rangle / \langle n_j \rangle$ according to the Monash combination of real data, treating the denominators as exact.
        Anti-baryons have been suppressed for brevity.
        The associated heat map is shown in \cref{fig:monashcov_ratios_exact_heatmap}.
    }
    \label{tab:monashcov_ratios_exact}
\end{table}

\begin{table}[tp]
    \centering
    \resizebox{!}{0.9\textheight}{\RatioMatrixTableFromDatFmt{figs/monashcorr_ratios_exact.dat}{showpos}}
    \caption{
        Estimated correlations between mean particle multiplicity ratios $\langle n_i \rangle / \langle n_j \rangle$ according to the Monash combination of real data, treating the denominators as exact.
        The values are shown in percent.
        Anti-baryons have been suppressed for brevity.
        The associated heat map is shown in \cref{fig:monashcorr_ratios_exact_heatmap}.
    }
    \label{tab:monashcorr_ratios_exact}
\end{table}

\begin{table}[tp]
    \centering
    \resizebox{!}{0.9\textheight}{\RatioMatrixTableFromDatFmt{figs/monashcov_ratios_inexact.dat}{sci,sci zerofill,precision=2,showpos,sci generic={mantissa sep=\times,exponent={10^{####1}}}}}
    \caption{
        Estimated covariance between mean particle multiplicity ratios $\langle n_i \rangle / \langle n_j \rangle$ according to the Monash combination of real data, treating the denominators as inexact.
        Anti-baryons have been suppressed for brevity.
        The associated heat map is shown in \cref{fig:monashcov_ratios_inexact_heatmap}.
    }
    \label{tab:monashcov_ratios_inexact}
\end{table}

\begin{table}[tp]
    \centering
    \resizebox{!}{0.9\textheight}{\RatioMatrixTableFromDatFmt{figs/monashcorr_ratios_inexact.dat}{showpos}}
    \caption{
        Estimated correlations between mean particle multiplicity ratios $\langle n_i \rangle / \langle n_j \rangle$ according to the Monash combination of real data, treating the denominators as inexact.
        The values are shown in percent.
        Anti-baryons have been suppressed for brevity.
        The associated heat map is shown in \cref{fig:monashcorr_ratios_inexact_heatmap}.
    }
    \label{tab:monashcorr_ratios_inexact}
\end{table}

\begin{figure}[tp]
    \centering
    \begin{tikzpicture}
    \begin{axis}[
            width=0.5\linewidth,
            height=0.5\linewidth,
            axis on top,
            xlabel={Observable},
            ylabel={Observable},
            xmin=0.5, xmax=20.5,
            ymin=0.5, ymax=20.5,
            y dir=reverse,
            xtick={1,...,20},
            ytick={1,...,20},
            xticklabels={$\pi^\pm$,$\pi^0$,$K^\pm$,$\eta$,$\eta'$,$\rho^\pm$,$\rho^0$,$K^{*\pm}$,$\omega$,$\phi$,$p$,$\Lambda$,$\Sigma^\pm$,$\Sigma^0$,$\Delta^{++}$,$\Sigma^{*\pm}$,$\Xi^-$,$\Xi^{*0}$,$\Omega^-$,$\mathrm{ch.}$},
            yticklabels={$\pi^\pm$,$\pi^0$,$K^\pm$,$\eta$,$\eta'$,$\rho^\pm$,$\rho^0$,$K^{*\pm}$,$\omega$,$\phi$,$p$,$\Lambda$,$\Sigma^\pm$,$\Sigma^0$,$\Delta^{++}$,$\Sigma^{*\pm}$,$\Xi^-$,$\Xi^{*0}$,$\Omega^-$,$\mathrm{ch.}$},
            xticklabel style={font=\tiny, rotate=90},
            yticklabel style={font=\tiny},
            colorbar horizontal,
            colorbar style={
                    title={Covariance},
                    at={(0.5,1.15)},
                    anchor=south,
                    width=0.35\linewidth,
                    scaled ticks=false,
                    xticklabel style={/pgf/number format/fixed,/pgf/number format/precision=3}
                },
            colormap/viridis
        ]
        \addplot[matrix plot*, mesh/cols=20, point meta=explicit]
        table[x=x, y=y, meta=z] {figs/monashcov_means.dat};
    \end{axis}
\end{tikzpicture}
    \caption{
        Heat map of the entries of the covariance matrix in \cref{tab:monashcov_means}.
    }
    \label{fig:monashcov_means_heatmap}
\end{figure}
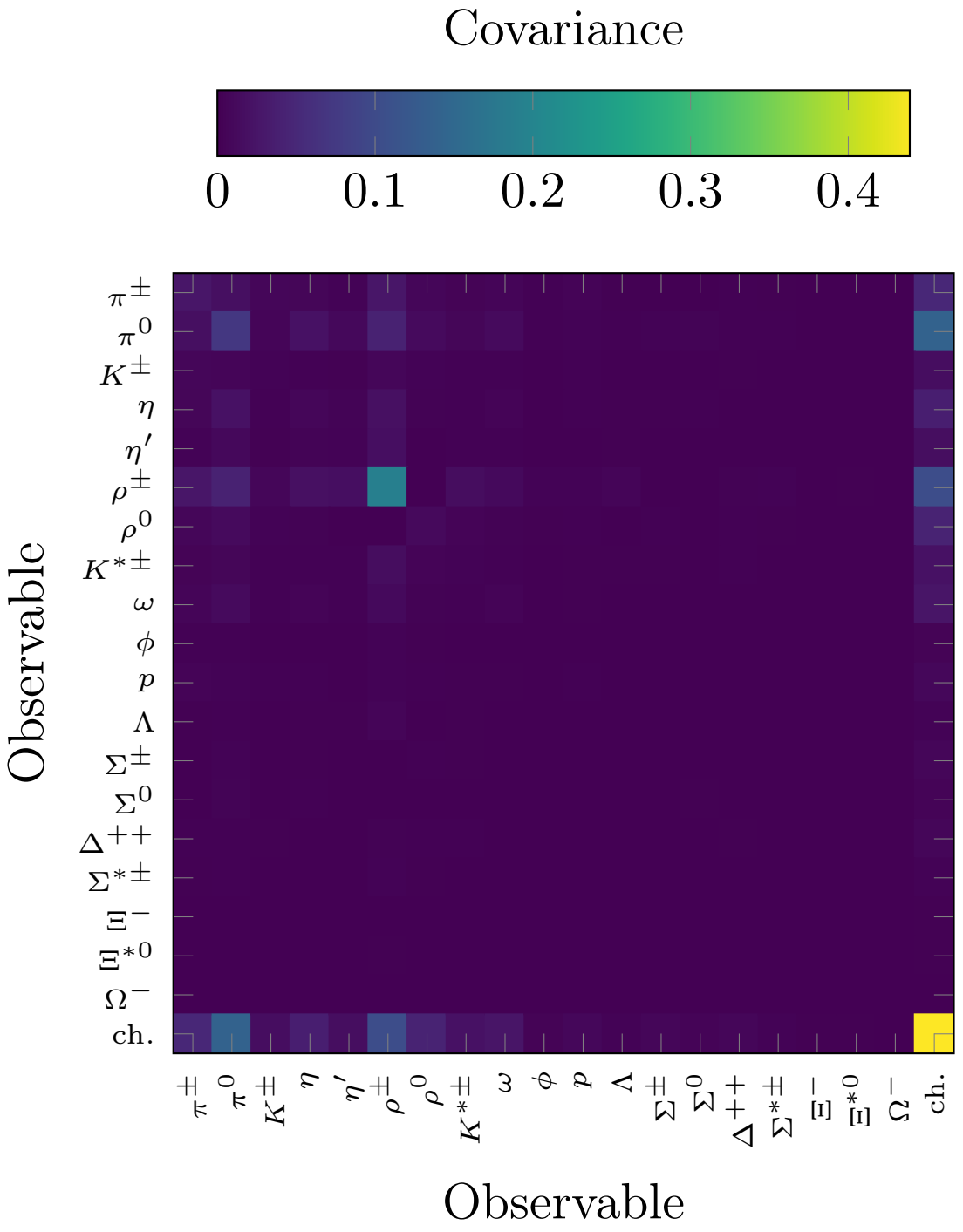

\begin{figure}[tp]
    \centering
    \begin{tikzpicture}
    \begin{axis}[
            width=0.50\linewidth,
            height=0.50\linewidth,
            axis on top,
            xlabel={Observable},
            ylabel={Observable},
            xmin=0.5, xmax=20.5,
            ymin=0.5, ymax=20.5,
            y dir=reverse,
            xtick={1,...,20},
            ytick={1,...,20},
            xticklabels={$\pi^\pm$,$\pi^0$,$K^\pm$,$\eta$,$\eta'$,$\rho^\pm$,$\rho^0$,$K^{*\pm}$,$\omega$,$\phi$,$p$,$\Lambda$,$\Sigma^\pm$,$\Sigma^0$,$\Delta^{++}$,$\Sigma^{*\pm}$,$\Xi^-$,$\Xi^{*0}$,$\Omega^-$,$\mathrm{ch.}$},
            yticklabels={$\pi^\pm$,$\pi^0$,$K^\pm$,$\eta$,$\eta'$,$\rho^\pm$,$\rho^0$,$K^{*\pm}$,$\omega$,$\phi$,$p$,$\Lambda$,$\Sigma^\pm$,$\Sigma^0$,$\Delta^{++}$,$\Sigma^{*\pm}$,$\Xi^-$,$\Xi^{*0}$,$\Omega^-$,$\mathrm{ch.}$},
            xticklabel style={font=\tiny, rotate=90},
            yticklabel style={font=\tiny},
            point meta min=-100,
            point meta max=100,
            colorbar horizontal,
            colorbar style={
                    title={Correlation [\%]},
                    at={(0.5,1.15)},
                    anchor=south,
                    width=0.35\linewidth
                },
            colormap={corrmap}{
                    rgb255(0cm)=(49,54,149)
                    rgb255(1cm)=(255,255,255)
                    rgb255(2cm)=(165,0,38)
                }
        ]
        \addplot[matrix plot*, mesh/cols=20, point meta=explicit]
        table[x=x, y=y, meta=z] {figs/monashcorr_means.dat};
    \end{axis}
\end{tikzpicture}
    \caption{
        Heat map of the entries of the correlation matrix in \cref{tab:monashcorr_means}.
    }
    \label{fig:monashcorr_means_heatmap}
\end{figure}
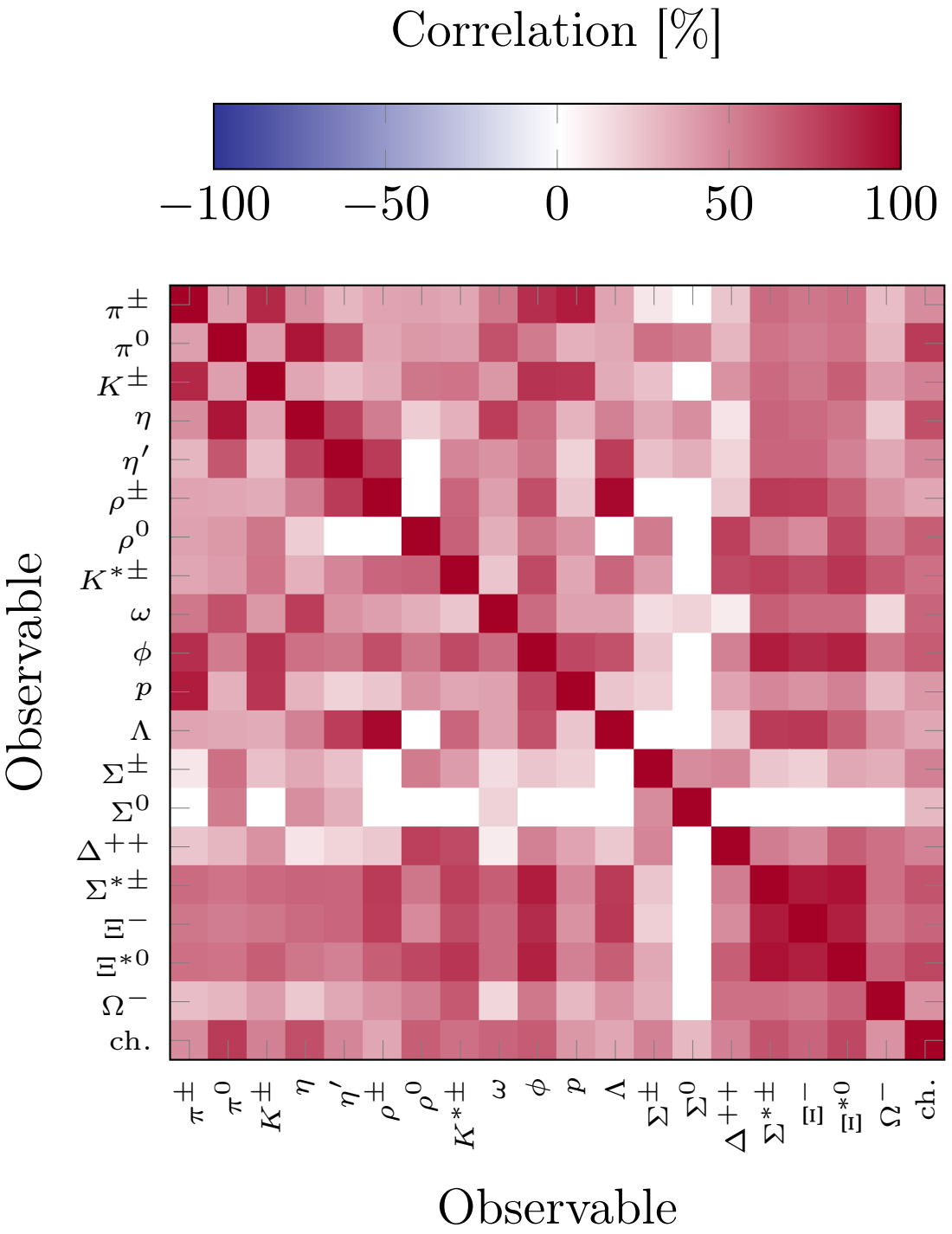

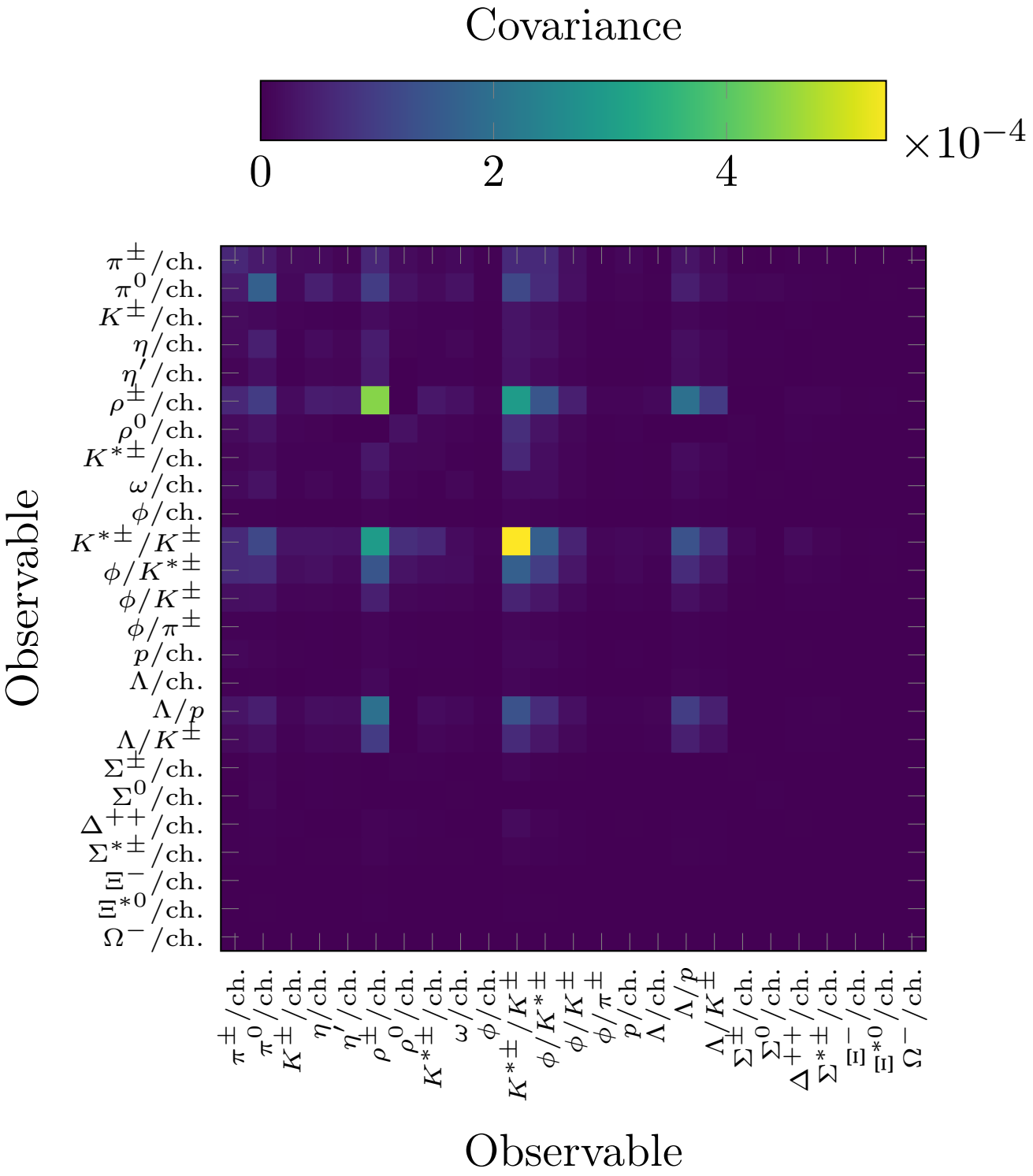
\begin{figure}[tp]
    \centering
    \begin{tikzpicture}
    \begin{axis}[
        width=0.5\linewidth,
        height=0.5\linewidth,
        axis on top,
        xlabel={Observable},
        ylabel={Observable},
        xmin=0.5, xmax=25.5,
        ymin=0.5, ymax=25.5,
        y dir=reverse,
        xtick={1,...,25},
        ytick={1,...,25},
        xticklabels={$\pi^\pm/\mathrm{ch.}$,$\pi^0/\mathrm{ch.}$,$K^\pm/\mathrm{ch.}$,$\eta/\mathrm{ch.}$,$\eta'/\mathrm{ch.}$,$\rho^\pm/\mathrm{ch.}$,$\rho^0/\mathrm{ch.}$,$K^{*\pm}/\mathrm{ch.}$,$\omega/\mathrm{ch.}$,$\phi/\mathrm{ch.}$,$K^{*\pm}/K^\pm$,$\phi/K^{*\pm}$,$\phi/K^\pm$,$\phi/\pi^\pm$,$p/\mathrm{ch.}$,$\Lambda/\mathrm{ch.}$,$\Lambda/p$,$\Lambda/K^\pm$,$\Sigma^\pm/\mathrm{ch.}$,$\Sigma^0/\mathrm{ch.}$,$\Delta^{++}/\mathrm{ch.}$,$\Sigma^{*\pm}/\mathrm{ch.}$,$\Xi^-/\mathrm{ch.}$,$\Xi^{*0}/\mathrm{ch.}$,$\Omega^-/\mathrm{ch.}$},
        yticklabels={$\pi^\pm/\mathrm{ch.}$,$\pi^0/\mathrm{ch.}$,$K^\pm/\mathrm{ch.}$,$\eta/\mathrm{ch.}$,$\eta'/\mathrm{ch.}$,$\rho^\pm/\mathrm{ch.}$,$\rho^0/\mathrm{ch.}$,$K^{*\pm}/\mathrm{ch.}$,$\omega/\mathrm{ch.}$,$\phi/\mathrm{ch.}$,$K^{*\pm}/K^\pm$,$\phi/K^{*\pm}$,$\phi/K^\pm$,$\phi/\pi^\pm$,$p/\mathrm{ch.}$,$\Lambda/\mathrm{ch.}$,$\Lambda/p$,$\Lambda/K^\pm$,$\Sigma^\pm/\mathrm{ch.}$,$\Sigma^0/\mathrm{ch.}$,$\Delta^{++}/\mathrm{ch.}$,$\Sigma^{*\pm}/\mathrm{ch.}$,$\Xi^-/\mathrm{ch.}$,$\Xi^{*0}/\mathrm{ch.}$,$\Omega^-/\mathrm{ch.}$},
        xticklabel style={font=\tiny, rotate=90},
        yticklabel style={font=\tiny},
        colorbar horizontal,
        colorbar style={
                title={Covariance},
                at={(0.5,1.15)},
                anchor=south,
                width=0.35\linewidth,
                scaled x ticks=base 10:4,
                tick scale binop=\times,
                xtick={-0.0002,0,0.0002,0.0004,0.0006},
                x tick scale label style={at={(1.02,0)},anchor=west,inner sep=0pt}
            },
        colormap/viridis
        ]
        \addplot[matrix plot*, mesh/cols=25, point meta=explicit]
        table[x=x, y=y, meta=z] {figs/monashcov_ratios_exact.dat};
    \end{axis}
\end{tikzpicture}
    \caption{
        Heat map of the entries of the covariance matrix in \cref{tab:monashcov_ratios_exact}.
    }
    \label{fig:monashcov_ratios_exact_heatmap}
\end{figure}

\begin{figure}[tp]
    \centering
    \begin{tikzpicture}
    \begin{axis}[
        width=0.5\linewidth,
        height=0.5\linewidth,
        axis on top,
        xlabel={Observable},
        ylabel={Observable},
        xmin=0.5, xmax=25.5,
        ymin=0.5, ymax=25.5,
        y dir=reverse,
        xtick={1,...,25},
        ytick={1,...,25},
        xticklabels={$\pi^\pm/\mathrm{ch.}$,$\pi^0/\mathrm{ch.}$,$K^\pm/\mathrm{ch.}$,$\eta/\mathrm{ch.}$,$\eta'/\mathrm{ch.}$,$\rho^\pm/\mathrm{ch.}$,$\rho^0/\mathrm{ch.}$,$K^{*\pm}/\mathrm{ch.}$,$\omega/\mathrm{ch.}$,$\phi/\mathrm{ch.}$,$K^{*\pm}/K^\pm$,$\phi/K^{*\pm}$,$\phi/K^\pm$,$\phi/\pi^\pm$,$p/\mathrm{ch.}$,$\Lambda/\mathrm{ch.}$,$\Lambda/p$,$\Lambda/K^\pm$,$\Sigma^\pm/\mathrm{ch.}$,$\Sigma^0/\mathrm{ch.}$,$\Delta^{++}/\mathrm{ch.}$,$\Sigma^{*\pm}/\mathrm{ch.}$,$\Xi^-/\mathrm{ch.}$,$\Xi^{*0}/\mathrm{ch.}$,$\Omega^-/\mathrm{ch.}$},
        yticklabels={$\pi^\pm/\mathrm{ch.}$,$\pi^0/\mathrm{ch.}$,$K^\pm/\mathrm{ch.}$,$\eta/\mathrm{ch.}$,$\eta'/\mathrm{ch.}$,$\rho^\pm/\mathrm{ch.}$,$\rho^0/\mathrm{ch.}$,$K^{*\pm}/\mathrm{ch.}$,$\omega/\mathrm{ch.}$,$\phi/\mathrm{ch.}$,$K^{*\pm}/K^\pm$,$\phi/K^{*\pm}$,$\phi/K^\pm$,$\phi/\pi^\pm$,$p/\mathrm{ch.}$,$\Lambda/\mathrm{ch.}$,$\Lambda/p$,$\Lambda/K^\pm$,$\Sigma^\pm/\mathrm{ch.}$,$\Sigma^0/\mathrm{ch.}$,$\Delta^{++}/\mathrm{ch.}$,$\Sigma^{*\pm}/\mathrm{ch.}$,$\Xi^-/\mathrm{ch.}$,$\Xi^{*0}/\mathrm{ch.}$,$\Omega^-/\mathrm{ch.}$},
        xticklabel style={font=\tiny, rotate=90},
        yticklabel style={font=\tiny},
        point meta min=-100,
        point meta max=100,
        colorbar horizontal,
        colorbar style={
                title={Correlation [\%]},
                at={(0.5,1.15)},
                anchor=south,
                width=0.35\linewidth
            },
        colormap={corrmap}{
                rgb255(0cm)=(49,54,149)
                rgb255(1cm)=(255,255,255)
                rgb255(2cm)=(165,0,38)
            }
        ]
        \addplot[matrix plot*, mesh/cols=25, point meta=explicit]
        table[x=x, y=y, meta=z] {figs/monashcorr_ratios_exact.dat};
    \end{axis}
\end{tikzpicture}
    \caption{
        Heat map of the entries of the correlation matrix in \cref{tab:monashcorr_ratios_exact}.
    }
    \label{fig:monashcorr_ratios_exact_heatmap}
\end{figure}
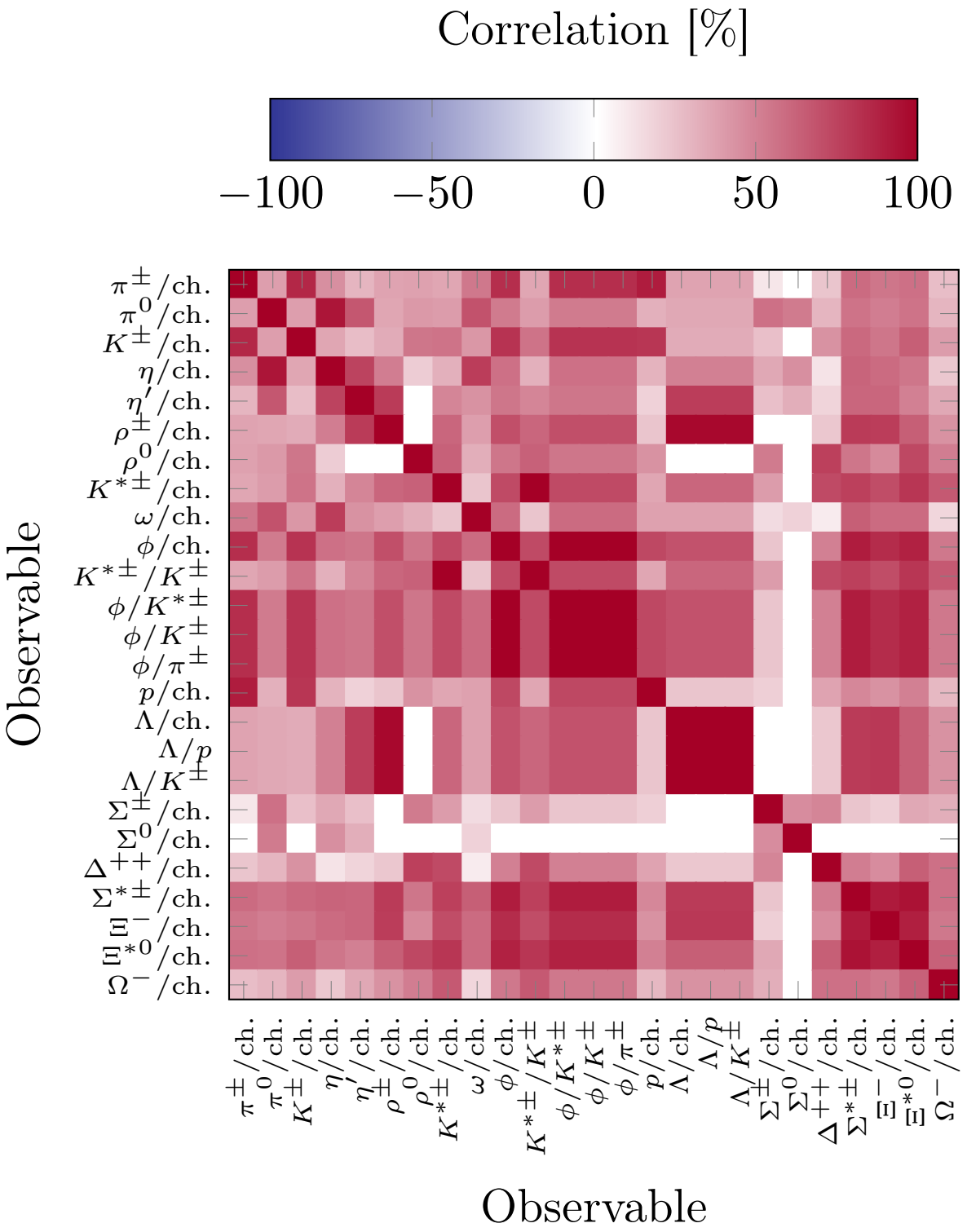

\begin{figure}[tp]
    \centering
    \begin{tikzpicture}
    \begin{axis}[
        width=0.5\linewidth,
        height=0.5\linewidth,
        axis on top,
        xlabel={Observable},
        ylabel={Observable},
        xmin=0.5, xmax=25.5,
        ymin=0.5, ymax=25.5,
        y dir=reverse,
        xtick={1,...,25},
        ytick={1,...,25},
        xticklabels={$\pi^\pm/\mathrm{ch.}$,$\pi^0/\mathrm{ch.}$,$K^\pm/\mathrm{ch.}$,$\eta/\mathrm{ch.}$,$\eta'/\mathrm{ch.}$,$\rho^\pm/\mathrm{ch.}$,$\rho^0/\mathrm{ch.}$,$K^{*\pm}/\mathrm{ch.}$,$\omega/\mathrm{ch.}$,$\phi/\mathrm{ch.}$,$K^{*\pm}/K^\pm$,$\phi/K^{*\pm}$,$\phi/K^\pm$,$\phi/\pi^\pm$,$p/\mathrm{ch.}$,$\Lambda/\mathrm{ch.}$,$\Lambda/p$,$\Lambda/K^\pm$,$\Sigma^\pm/\mathrm{ch.}$,$\Sigma^0/\mathrm{ch.}$,$\Delta^{++}/\mathrm{ch.}$,$\Sigma^{*\pm}/\mathrm{ch.}$,$\Xi^-/\mathrm{ch.}$,$\Xi^{*0}/\mathrm{ch.}$,$\Omega^-/\mathrm{ch.}$},
        yticklabels={$\pi^\pm/\mathrm{ch.}$,$\pi^0/\mathrm{ch.}$,$K^\pm/\mathrm{ch.}$,$\eta/\mathrm{ch.}$,$\eta'/\mathrm{ch.}$,$\rho^\pm/\mathrm{ch.}$,$\rho^0/\mathrm{ch.}$,$K^{*\pm}/\mathrm{ch.}$,$\omega/\mathrm{ch.}$,$\phi/\mathrm{ch.}$,$K^{*\pm}/K^\pm$,$\phi/K^{*\pm}$,$\phi/K^\pm$,$\phi/\pi^\pm$,$p/\mathrm{ch.}$,$\Lambda/\mathrm{ch.}$,$\Lambda/p$,$\Lambda/K^\pm$,$\Sigma^\pm/\mathrm{ch.}$,$\Sigma^0/\mathrm{ch.}$,$\Delta^{++}/\mathrm{ch.}$,$\Sigma^{*\pm}/\mathrm{ch.}$,$\Xi^-/\mathrm{ch.}$,$\Xi^{*0}/\mathrm{ch.}$,$\Omega^-/\mathrm{ch.}$},
        xticklabel style={font=\tiny, rotate=90},
        yticklabel style={font=\tiny},
        colorbar horizontal,
        colorbar style={
                title={Covariance},
                at={(0.5,1.15)},
                anchor=south,
                width=0.35\linewidth,
                scaled x ticks=base 10:4,
                tick scale binop=\times,
                xtick={-0.0002,0,0.0002,0.0004,0.0006},
                x tick scale label style={at={(1.02,0)},anchor=west,inner sep=0pt}
            },
        colormap/viridis
        ]
        \addplot[matrix plot*, mesh/cols=25, point meta=explicit]
        table[x=x, y=y, meta=z] {figs/monashcov_ratios_inexact.dat};
    \end{axis}
\end{tikzpicture}
    \caption{
        Heat map of the entries of the covariance matrix in \cref{tab:monashcov_ratios_inexact}.
    }
    \label{fig:monashcov_ratios_inexact_heatmap}
\end{figure}
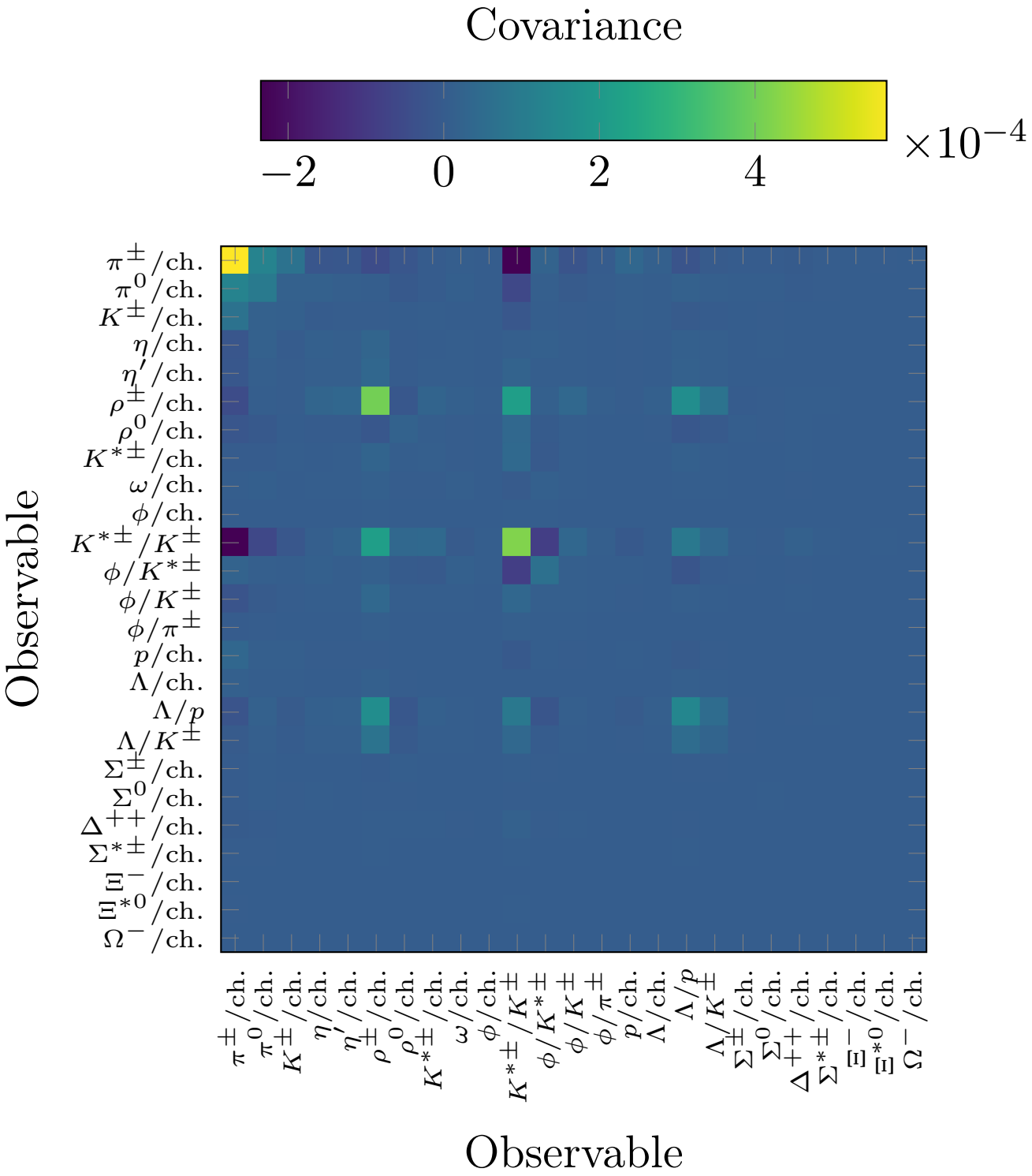

\begin{figure}[tp]
    \centering
    \begin{tikzpicture}
    \begin{axis}[
        width=0.5\linewidth,
        height=0.5\linewidth,
        axis on top,
        xlabel={Observable},
        ylabel={Observable},
        xmin=0.5, xmax=25.5,
        ymin=0.5, ymax=25.5,
        y dir=reverse,
        xtick={1,...,25},
        ytick={1,...,25},
        xticklabels={$\pi^\pm/\mathrm{ch.}$,$\pi^0/\mathrm{ch.}$,$K^\pm/\mathrm{ch.}$,$\eta/\mathrm{ch.}$,$\eta'/\mathrm{ch.}$,$\rho^\pm/\mathrm{ch.}$,$\rho^0/\mathrm{ch.}$,$K^{*\pm}/\mathrm{ch.}$,$\omega/\mathrm{ch.}$,$\phi/\mathrm{ch.}$,$K^{*\pm}/K^\pm$,$\phi/K^{*\pm}$,$\phi/K^\pm$,$\phi/\pi^\pm$,$p/\mathrm{ch.}$,$\Lambda/\mathrm{ch.}$,$\Lambda/p$,$\Lambda/K^\pm$,$\Sigma^\pm/\mathrm{ch.}$,$\Sigma^0/\mathrm{ch.}$,$\Delta^{++}/\mathrm{ch.}$,$\Sigma^{*\pm}/\mathrm{ch.}$,$\Xi^-/\mathrm{ch.}$,$\Xi^{*0}/\mathrm{ch.}$,$\Omega^-/\mathrm{ch.}$},
        yticklabels={$\pi^\pm/\mathrm{ch.}$,$\pi^0/\mathrm{ch.}$,$K^\pm/\mathrm{ch.}$,$\eta/\mathrm{ch.}$,$\eta'/\mathrm{ch.}$,$\rho^\pm/\mathrm{ch.}$,$\rho^0/\mathrm{ch.}$,$K^{*\pm}/\mathrm{ch.}$,$\omega/\mathrm{ch.}$,$\phi/\mathrm{ch.}$,$K^{*\pm}/K^\pm$,$\phi/K^{*\pm}$,$\phi/K^\pm$,$\phi/\pi^\pm$,$p/\mathrm{ch.}$,$\Lambda/\mathrm{ch.}$,$\Lambda/p$,$\Lambda/K^\pm$,$\Sigma^\pm/\mathrm{ch.}$,$\Sigma^0/\mathrm{ch.}$,$\Delta^{++}/\mathrm{ch.}$,$\Sigma^{*\pm}/\mathrm{ch.}$,$\Xi^-/\mathrm{ch.}$,$\Xi^{*0}/\mathrm{ch.}$,$\Omega^-/\mathrm{ch.}$},
        xticklabel style={font=\tiny, rotate=90},
        yticklabel style={font=\tiny},
        point meta min=-100,
        point meta max=100,
        colorbar horizontal,
        colorbar style={
                title={Correlation [\%]},
                at={(0.5,1.15)},
                anchor=south,
                width=0.35\linewidth
            },
        colormap={corrmap}{
                rgb255(0cm)=(49,54,149)
                rgb255(1cm)=(255,255,255)
                rgb255(2cm)=(165,0,38)
            }
        ]
        \addplot[matrix plot*, mesh/cols=25, point meta=explicit]
        table[x=x, y=y, meta=z] {figs/monashcorr_ratios_inexact.dat};
    \end{axis}
\end{tikzpicture}
    \caption{
        Heat map of the entries of the correlation matrix in \cref{tab:monashcorr_ratios_inexact}.
    }
    \label{fig:monashcorr_ratios_inexact_heatmap}
\end{figure}
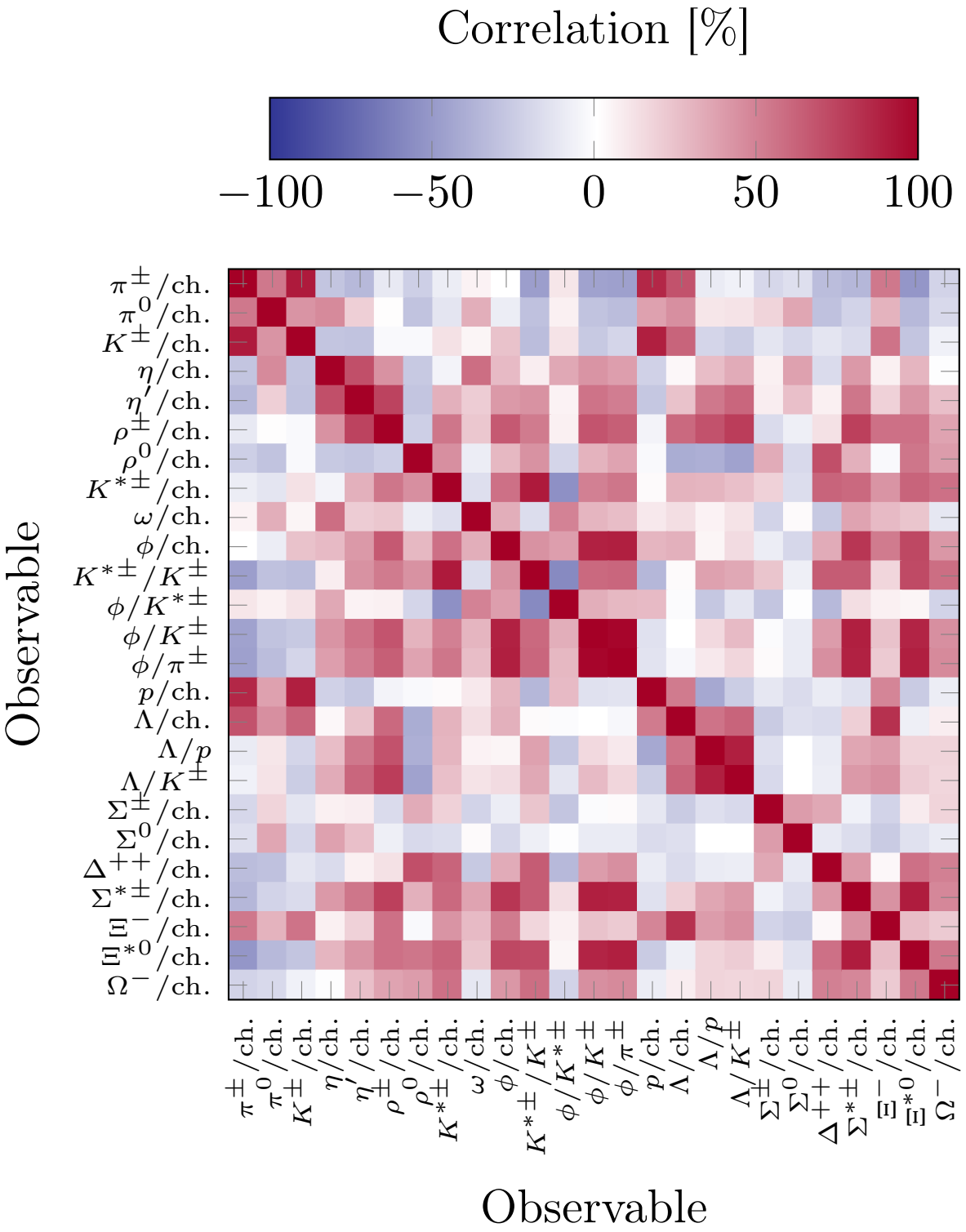

\clearpage

\subsection{Inverting the covariance matrix}
\label{app:covariance_inversion}

The covariance matrix of the ratios in \cref{eq:Y:def} is singular by construction, since we calculate twenty-five ratios from twenty mean multiplicities, and six of these can be constructed from combinations of the others: $\langle n_{K^{*\pm}} \rangle / \langle n_{K^\pm} \rangle$, $\langle n_{\phi} \rangle / \langle n_{K^{*\pm}} \rangle$, $\langle n_{\phi} \rangle / \langle n_{K^\pm} \rangle$, $\langle n_{\phi} \rangle / \langle n_{\pi^\pm} \rangle$, $\langle n_{\Lambda + \bar{\Lambda}} \rangle / \langle n_{p + \bar{p}} \rangle$, and $\langle n_{\Lambda + \bar{\Lambda}} \rangle / \langle n_{K^\pm} \rangle$.
Since the inverse does not exist, we use the Moore--Penrose pseudoinverse when calculating the \corrtchisq test-statistic using \cref{eq:corrtchisq}~\cite{Penrose_1955}.

We do this by decomposing the matrix into its eigenvalues and eigenvectors and inverting the non-zero eigenvalues as follows.
The covariance matrix $\Sigma$ can be decomposed as
\begin{equation}
    \Sigma = U \Lambda U^\mathrm{T},
\end{equation}
where $U$ is the matrix of eigenvectors and $\Lambda$ is the diagonal matrix of eigenvalues $\mathrm{diag}(\lambda_i)$. The pseudoinverse is then given by
\begin{equation}
    \Sigma^+ = U \Lambda^+ U^\mathrm{T},
\end{equation}
where $\Lambda^+$ is the pseudoinverse of the eigenvalue matrix $\Lambda$ such that
\begin{equation}
    \Lambda^+ = \mathrm{diag}(\lambda_i^+), \quad
    \lambda_i^+ =
    \begin{cases}
        1 / \lambda_i, & \text{if } \lambda_i > 0, \\
        0,             & \text{if } \lambda_i = 0.
    \end{cases}
\end{equation}
We calculate the eigenvalues and eigenvectors using the \texttt{TMatrixDSymEigen} class in \cernroot~\cite{philippe_canal_2025_17290128}.

Due to finite machine precision, the eigenvalues found in the decomposition may not be exactly zero, and using them in the inverse can lead to numerical instability. We therefore identify a cutoff threshold
\begin{equation}
    \lambda_\mathrm{cutoff} = 25\, \varepsilon\, \max_i(\lambda_i),
\end{equation}
where 25 is the number of eigenvalues, $\varepsilon$ is the machine precision reported by \texttt{std::\allowbreak numeric\_limits<double>::\allowbreak epsilon()} in \texttt{C++}, and $\lambda_i$ is a diagonal element of the (diagonal) eigenvalue matrix $\Lambda$. Eigenvalues smaller than this threshold are treated as zero.

As shown in \cref{tab:monasheig_ratios_exact,fig:monasheig_ratios_exact_heatmap,tab:monasheig_ratios_inexact,fig:monasheig_ratios_inexact_heatmap}, the covariance matrix of the ratios estimated in appendix~\ref{app:monash_correlations} (with denominators treated as exact or treated as inexact) has six eigenvalues with absolute values smaller than $10^{-20}$; the presence of negative eigenvalues is an artifact of finite machine precision, as the covariance matrix is positive semi-definite by definition. The remaining eigenvalues are all larger than $10^{-11}$, a gap of about nine orders of magnitude between the smallest eigenvalues and the remainder. We have found that the cutoff threshold $\lambda_\mathrm{cutoff}$ falls in this gap.
The eigenvalues and eigenvectors of the covariance matrix of the mean particle multiplicities, as estimated in appendix~\ref{app:monash_correlations}, are shown in \cref{tab:monasheig_means,fig:monasheig_means_heatmap} for comparison.

\begin{table}[tp]
    \centering
    \resizebox{!}{0.9\textheight}{\MeansEigenTableFromDat{figs/monasheig_means.dat}}
    \caption{
        Eigenvectors of the estimated covariance between mean particle multiplicities $\langle n_i \rangle$ (\cref{tab:monashcov_means}) according to the Monash combination of real data, used to construct its pseudoinverse.
        Each column is a unit-normalized eigenvector, headed by its eigenvalue.
        The associated heat map is shown in \cref{fig:monasheig_means_heatmap}.
    }
    \label{tab:monasheig_means}
\end{table}

\begin{figure}[tp]
    \centering
    \begin{tikzpicture}
    \begin{axis}[
            width=0.5\linewidth,
            height=0.5\linewidth,
            axis on top,
            xlabel={Eigenvector},
            ylabel={Observable},
            xmin=0.5, xmax=20.5,
            ymin=0.5, ymax=20.5,
            y dir=reverse,
            xtick={1,...,20},
            ytick={1,...,20},
            xticklabels={$3.97\times10^{-8}$,$6.69\times10^{-8}$,$1.19\times10^{-7}$,$1.80\times10^{-6}$,$2.27\times10^{-6}$,$6.61\times10^{-6}$,$7.01\times10^{-5}$,$1.12\times10^{-4}$,$1.34\times10^{-4}$,$2.39\times10^{-4}$,$2.80\times10^{-4}$,$3.29\times10^{-4}$,$3.81\times10^{-4}$,$4.73\times10^{-4}$,$1.76\times10^{-3}$,$5.92\times10^{-3}$,$2.02\times10^{-2}$,$2.81\times10^{-2}$,$1.56\times10^{-1}$,$5.37\times10^{-1}$},
            yticklabels={$\pi^\pm$,$\pi^0$,$K^\pm$,$\eta$,$\eta'$,$\rho^\pm$,$\rho^0$,$K^{*\pm}$,$\omega$,$\phi$,$p$,$\Lambda$,$\Sigma^\pm$,$\Sigma^0$,$\Delta^{++}$,$\Sigma^{*\pm}$,$\Xi^-$,$\Xi^{*0}$,$\Omega^-$,$\mathrm{ch.}$},
            xticklabel style={font=\tiny, rotate=90},
            yticklabel style={font=\tiny},
            point meta min=-1,
            point meta max=1,
            colorbar horizontal,
            colorbar style={
                    title={Eigenvector component},
                    at={(0.5,1.15)},
                    anchor=south,
                    width=0.35\linewidth,
                    xtick={-1,-0.5,0,0.5,1},
                    scaled ticks=false,
                    xticklabel style={/pgf/number format/fixed,/pgf/number format/precision=1}
                },
            colormap={corrmap}{
                    rgb255(0cm)=(49,54,149)
                    rgb255(1cm)=(255,255,255)
                    rgb255(2cm)=(165,0,38)
                }
        ]
        \addplot[matrix plot*, mesh/ordering=y varies, mesh/rows=20, mesh/cols=20, point meta=explicit]
        table[x=x, y=y, meta=z] {figs/monasheig_means.dat};
    \end{axis}
\end{tikzpicture}
    \caption{
        Heat map of the entries of the eigenvector matrix in \cref{tab:monasheig_means}, with each eigenvector labeled by its eigenvalue.
    }
    \label{fig:monasheig_means_heatmap}
\end{figure}
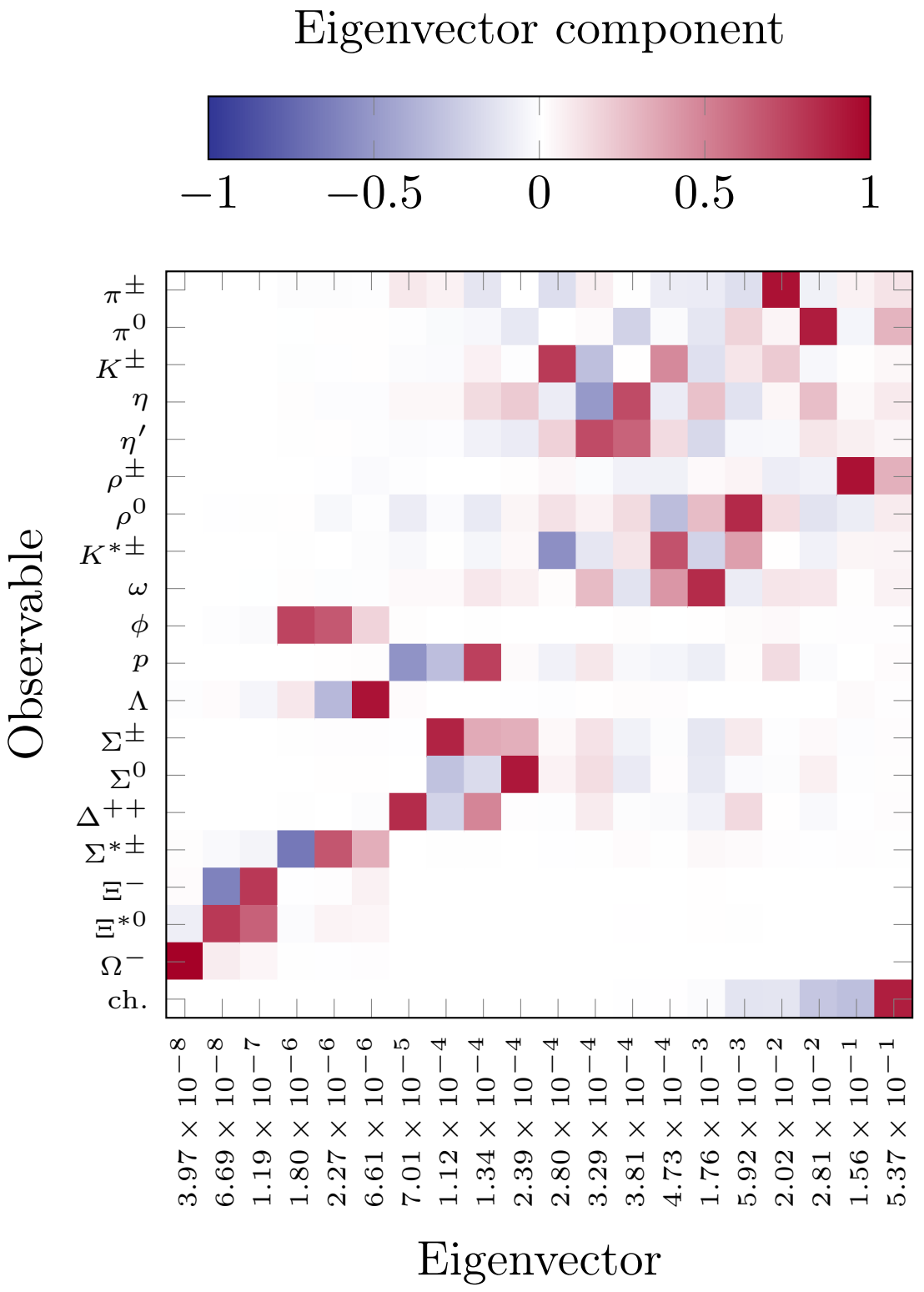

\begin{table}[tp]
    \centering
    \resizebox{!}{0.86\textheight}{\RatioEigenTableFromDat{figs/monasheig_ratios_exact.dat}}
    \caption{
        Eigenvectors of the estimated covariance between mean particle multiplicity ratios $\langle n_i \rangle / \langle n_j \rangle$ (\cref{tab:monashcov_ratios_exact}) according to the Monash combination of real data, treating the denominators as exact, used to construct its pseudoinverse.
        Each column is a unit-normalized eigenvector, headed by its eigenvalue; the first six eigenvalues are zero to within numerical precision.
        The associated heat map is shown in \cref{fig:monasheig_ratios_exact_heatmap}.
    }
    \label{tab:monasheig_ratios_exact}
\end{table}

\begin{figure}[tp]
    \centering
    \begin{tikzpicture}
    \begin{axis}[
        width=0.5\linewidth,
        height=0.5\linewidth,
        axis on top,
        xlabel={Eigenvector},
        ylabel={Observable},
        xmin=0.5, xmax=25.5,
        ymin=0.5, ymax=25.5,
        y dir=reverse,
        xtick={1,...,25},
        ytick={1,...,25},
        xticklabels={$-1.95\times10^{-23}$,$-6.54\times10^{-23}$,$1.51\times10^{-22}$,$8.54\times10^{-22}$,$3.55\times10^{-21}$,$-6.56\times10^{-21}$,$9.27\times10^{-11}$,$1.56\times10^{-10}$,$2.78\times10^{-10}$,$5.07\times10^{-9}$,$1.63\times10^{-7}$,$2.60\times10^{-7}$,$3.12\times10^{-7}$,$5.57\times10^{-7}$,$7.44\times10^{-7}$,$7.89\times10^{-7}$,$8.79\times10^{-7}$,$2.10\times10^{-6}$,$3.08\times10^{-6}$,$5.59\times10^{-6}$,$8.43\times10^{-6}$,$7.22\times10^{-5}$,$1.53\times10^{-4}$,$2.31\times10^{-4}$,$1.01\times10^{-3}$},
        yticklabels={$\pi^\pm/\mathrm{ch.}$,$\pi^0/\mathrm{ch.}$,$K^\pm/\mathrm{ch.}$,$\eta/\mathrm{ch.}$,$\eta'/\mathrm{ch.}$,$\rho^\pm/\mathrm{ch.}$,$\rho^0/\mathrm{ch.}$,$K^{*\pm}/\mathrm{ch.}$,$\omega/\mathrm{ch.}$,$\phi/\mathrm{ch.}$,$K^{*\pm}/K^\pm$,$\phi/K^{*\pm}$,$\phi/K^\pm$,$\phi/\pi^\pm$,$p/\mathrm{ch.}$,$\Lambda/\mathrm{ch.}$,$\Lambda/p$,$\Lambda/K^\pm$,$\Sigma^\pm/\mathrm{ch.}$,$\Sigma^0/\mathrm{ch.}$,$\Delta^{++}/\mathrm{ch.}$,$\Sigma^{*\pm}/\mathrm{ch.}$,$\Xi^-/\mathrm{ch.}$,$\Xi^{*0}/\mathrm{ch.}$,$\Omega^-/\mathrm{ch.}$},
        xticklabel style={font=\tiny, rotate=90},
        yticklabel style={font=\tiny},
        point meta min=-1,
        point meta max=1,
        colorbar horizontal,
        colorbar style={
                title={Eigenvector component},
                at={(0.5,1.15)},
                anchor=south,
                width=0.35\linewidth,
                xtick={-1,-0.5,0,0.5,1},
                scaled ticks=false,
                xticklabel style={/pgf/number format/fixed,/pgf/number format/precision=1}
            },
        colormap={corrmap}{
                rgb255(0cm)=(49,54,149)
                rgb255(1cm)=(255,255,255)
                rgb255(2cm)=(165,0,38)
            }
        ]
        \addplot[matrix plot*, mesh/ordering=y varies, mesh/rows=25, mesh/cols=25, point meta=explicit]
        table[x=x, y=y, meta=z] {figs/monasheig_ratios_exact.dat};
    \end{axis}
\end{tikzpicture}
    \caption{
        Heat map of the entries of the eigenvector matrix in \cref{tab:monasheig_ratios_exact}, with each eigenvector labeled by its eigenvalue.
    }
    \label{fig:monasheig_ratios_exact_heatmap}
\end{figure}
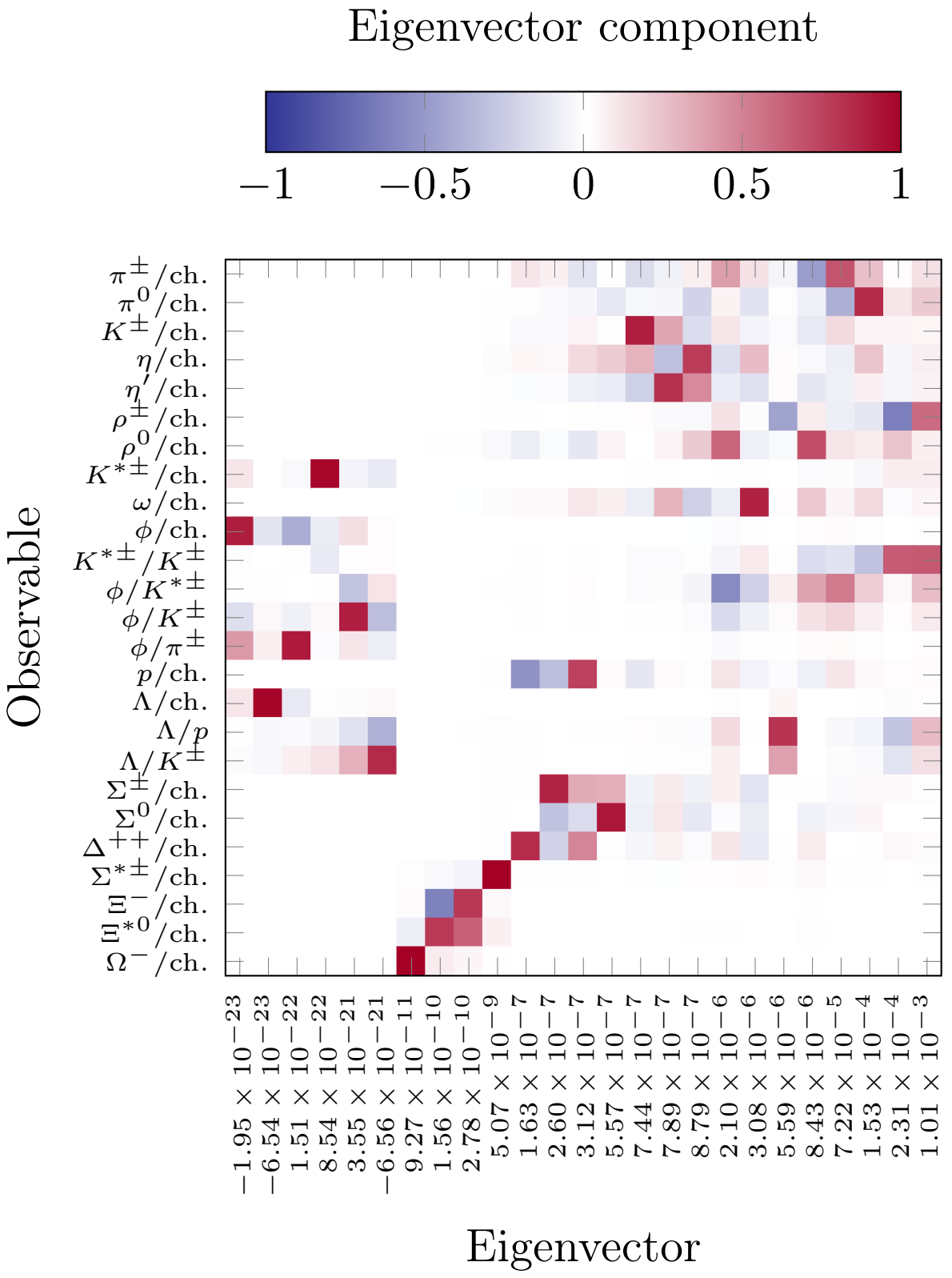

\begin{table}[tp]
    \centering
    \resizebox{!}{0.86\textheight}{\RatioEigenTableFromDat{figs/monasheig_ratios_inexact.dat}}
    \caption{
        Eigenvectors of the estimated covariance between mean particle multiplicity ratios $\langle n_i \rangle / \langle n_j \rangle$ (\cref{tab:monashcov_ratios_inexact}) according to the Monash combination of real data, treating the denominators as inexact, used to construct its pseudoinverse.
        Each column is a unit-normalized eigenvector, headed by its eigenvalue; the first six eigenvalues are zero to within numerical precision.
        The associated heat map is shown in \cref{fig:monasheig_ratios_inexact_heatmap}.
    }
    \label{tab:monasheig_ratios_inexact}
\end{table}

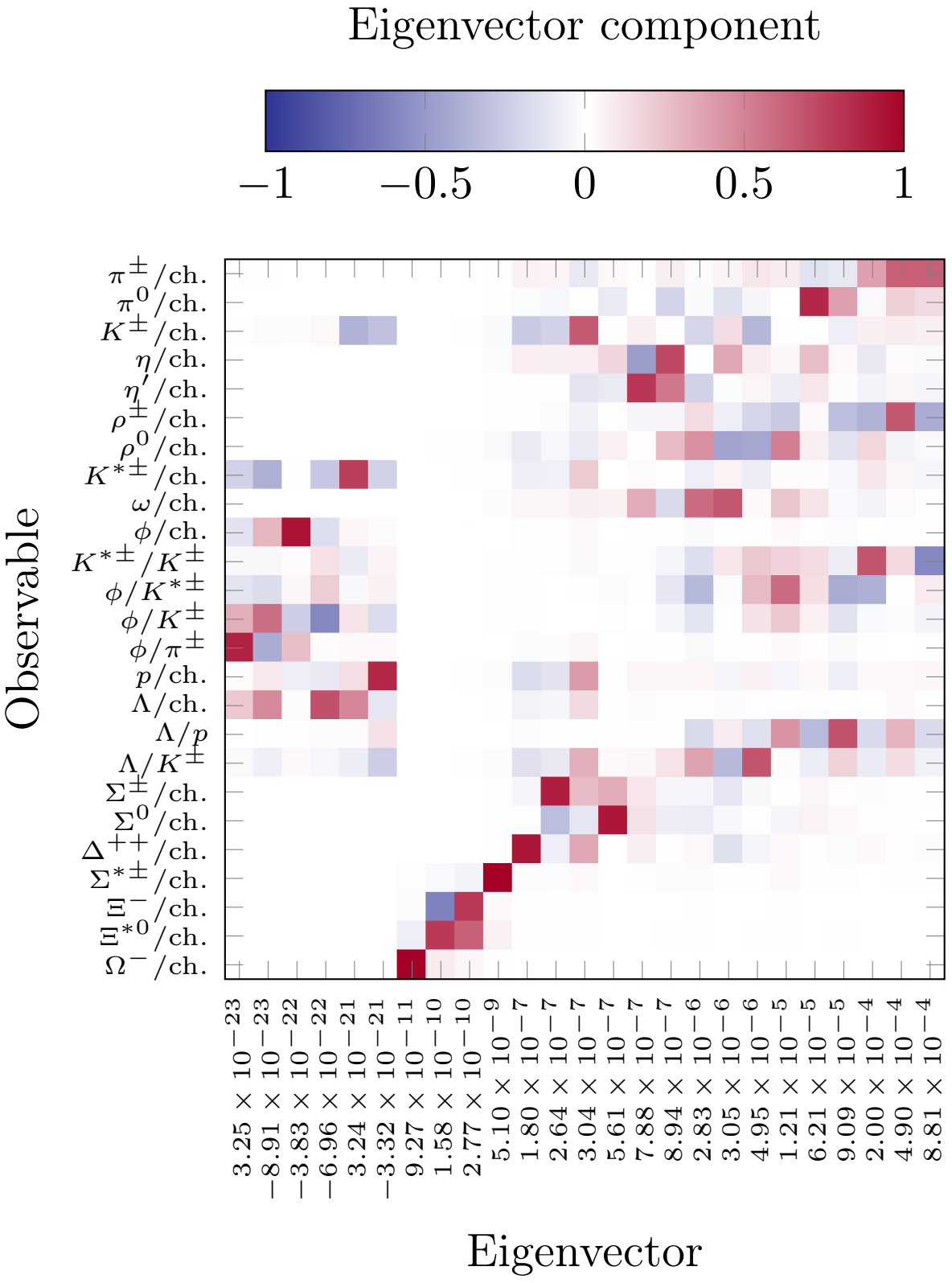
\begin{figure}[tp]
    \centering
    \begin{tikzpicture}
    \begin{axis}[
        width=0.5\linewidth,
        height=0.5\linewidth,
        axis on top,
        xlabel={Eigenvector},
        ylabel={Observable},
        xmin=0.5, xmax=25.5,
        ymin=0.5, ymax=25.5,
        y dir=reverse,
        xtick={1,...,25},
        ytick={1,...,25},
        xticklabels={$3.25\times10^{-23}$,$-8.91\times10^{-23}$,$-3.83\times10^{-22}$,$-6.96\times10^{-22}$,$3.24\times10^{-21}$,$-3.32\times10^{-21}$,$9.27\times10^{-11}$,$1.58\times10^{-10}$,$2.77\times10^{-10}$,$5.10\times10^{-9}$,$1.80\times10^{-7}$,$2.64\times10^{-7}$,$3.04\times10^{-7}$,$5.61\times10^{-7}$,$7.88\times10^{-7}$,$8.94\times10^{-7}$,$2.83\times10^{-6}$,$3.05\times10^{-6}$,$4.95\times10^{-6}$,$1.21\times10^{-5}$,$6.21\times10^{-5}$,$9.09\times10^{-5}$,$2.00\times10^{-4}$,$4.90\times10^{-4}$,$8.81\times10^{-4}$},
        yticklabels={$\pi^\pm/\mathrm{ch.}$,$\pi^0/\mathrm{ch.}$,$K^\pm/\mathrm{ch.}$,$\eta/\mathrm{ch.}$,$\eta'/\mathrm{ch.}$,$\rho^\pm/\mathrm{ch.}$,$\rho^0/\mathrm{ch.}$,$K^{*\pm}/\mathrm{ch.}$,$\omega/\mathrm{ch.}$,$\phi/\mathrm{ch.}$,$K^{*\pm}/K^\pm$,$\phi/K^{*\pm}$,$\phi/K^\pm$,$\phi/\pi^\pm$,$p/\mathrm{ch.}$,$\Lambda/\mathrm{ch.}$,$\Lambda/p$,$\Lambda/K^\pm$,$\Sigma^\pm/\mathrm{ch.}$,$\Sigma^0/\mathrm{ch.}$,$\Delta^{++}/\mathrm{ch.}$,$\Sigma^{*\pm}/\mathrm{ch.}$,$\Xi^-/\mathrm{ch.}$,$\Xi^{*0}/\mathrm{ch.}$,$\Omega^-/\mathrm{ch.}$},
        xticklabel style={font=\tiny, rotate=90},
        yticklabel style={font=\tiny},
        point meta min=-1,
        point meta max=1,
        colorbar horizontal,
        colorbar style={
                title={Eigenvector component},
                at={(0.5,1.15)},
                anchor=south,
                width=0.35\linewidth,
                xtick={-1,-0.5,0,0.5,1},
                scaled ticks=false,
                xticklabel style={/pgf/number format/fixed,/pgf/number format/precision=1}
            },
        colormap={corrmap}{
                rgb255(0cm)=(49,54,149)
                rgb255(1cm)=(255,255,255)
                rgb255(2cm)=(165,0,38)
            }
        ]
        \addplot[matrix plot*, mesh/ordering=y varies, mesh/rows=25, mesh/cols=25, point meta=explicit]
        table[x=x, y=y, meta=z] {figs/monasheig_ratios_inexact.dat};
    \end{axis}
\end{tikzpicture}
    \caption{
        Heat map of the entries of the eigenvector matrix in \cref{tab:monasheig_ratios_inexact}, with each eigenvector labeled by its eigenvalue.
    }
    \label{fig:monasheig_ratios_inexact_heatmap}
\end{figure}

\clearpage
\section{Cholesky smearing}
\label{app:cholesky}

For any symmetric, positive-definite, real matrix $\mathbf{A}$ there exists a Cholesky decomposition of the form $\mathbf{A}=\mathbf{L}\mathbf{L}^\mathrm{T}$, where $\mathbf{L}$ is a lower-triangular matrix with real positive entries on the diagonal, and $\mathbf{L}^\mathrm{T}$ its transpose~\cite{1924Note-Sur-Une-Me}. Cholesky decomposition can be used to generate a correlated MC ensemble, starting from an uncorrelated one.

To show this, consider a vector of observables $\vec{z}$ with means $\vec{z}_0$ and covariance matrix $\mathbf{\Sigma}$. The covariance matrix is symmetric, and positive-definite as long as none of the observables are completely determined by the others. It can therefore be Cholesky decomposed,  $\mathbf{\Sigma}=\mathbf{L}\mathbf{L}^\mathrm{T}.$
Now, define a vector of linearly transformed observables $\vec{u} \equiv \mathbf{L}^{-1} \vec{z}$. It is straightforward to show that $\vec{u}$ are uncorrelated observables with mean $E[\vec{u}]=\mathbf{L}^{-1} \vec{z}_0$ and variance equal to 1, \ie their covariance matrix is the identity matrix $\mathbf{I}$ ,
\beq
\begin{split}
    \mathrm{cov}[\vec{u}] = & \mathbf{L}^{-1} \mathbf{\Sigma} (\mathbf{L}^{-1})^\mathrm{T}
    =                      \mathbf{L}^{-1} (\mathbf{L}\mathbf{L}^\mathrm{T}) (\mathbf{L}^{-1})^\mathrm{T}
    =                       (\mathbf{L}^{-1} \mathbf{L}) \left[ \mathbf{L}^\mathrm{T} (\mathbf{L}^\mathrm{T})^{-1} \right]
    =                       \mathbf{I}.
\end{split}
\eeq

This is a very useful result, as we can now start with an ensemble of independent random numbers $\vec{u}'$ with mean $E[\vec{u}']=\vec{0}$ and variance 1, \ie $\mathrm{cov}[\vec{u}']= \mathbf{I}$, and then via simple linear transformation
\beq \vec{z}' = \vec{z}_0 + \mathbf{L} \vec{u}',
\eeq
obtain an ensemble of  correlated random numbers $\vec{z}'$ with means $\vec{z}_0$ and covariance $\mathbf{\Sigma}$. That is, the $\vec{z}'$ satisfy
\beq
\begin{split}
    E[\vec{z}'] =                            E[\vec{z}_0 + \mathbf{L} \vec{u}']
    =                                       E[\vec{z}_0] + E[\mathbf{L} \vec{u}']
    =                                       \vec{z}_0 + \mathbf{L} \vec{0}
    =                                       \vec{z}_0 ,
\end{split}
\eeq
and
\beq
\begin{split}
    \mathrm{cov}[\vec{z}'] = & \mathrm{cov}[\vec{z}_0 + \mathbf{L} \vec{u}']
    =                                       \mathrm{cov}[\vec{z}_0] + \mathrm{cov}[\mathbf{L} \vec{u}'] + 2 \mathrm{cov}[\vec{z}_0, \mathbf{L} \vec{u}']
    \\
    =                        & \mathbf{0} + \mathrm{cov}[\mathbf{L} \vec{u}'] + \mathbf{0}
    =                                       \mathbf{L} \mathrm{cov}[\vec{u}'] \mathbf{L}^\mathrm{T}
    =                                       \mathbf{L} \mathbf{I} \mathbf{L}^\mathrm{T}
    =                                       \mathbf{\Sigma}.
\end{split}
\eeq
The above Cholesky smearing procedure makes no assumptions about the distributions from which the random numbers $\vec{u}'$ are drawn, but does not constrain higher moments; only the desired mean and covariance are reproduced.

\section{The impact of popcorn}
\label{app:popcorn}

As described in \cref{sec:results}, we find a best-fit test-statistic \eqminL in our nominal results, lower than the value found using the Monash-tune parameter values, \eqsetL, where we have the popcorn model turned off since its rate is not reweightable in \pythia{.317}, the version used in our results.
The value in the Monash tune, $\avgchisq=0.82$, was found with the popcorn model turned on\footnote{
    The value of \texttt{StringFlav:popcornRate} is not explicitly stated in \ccite{Skands:2014pea}, but the default value in \pythia{.183}, used in \ccite{Skands:2014pea}, was 0.5~\cite{pythia8138:FlavourSelection}.
} using \pythia{.183} and the parameter values enumerated in appendix~A of \ccite{Skands:2014pea}; the number of simulated events was not reported.
Below, we investigate these discrepancies in more detail.

\begin{figure}[tp]
    \centering
    \includegraphics[width=0.49\linewidth]{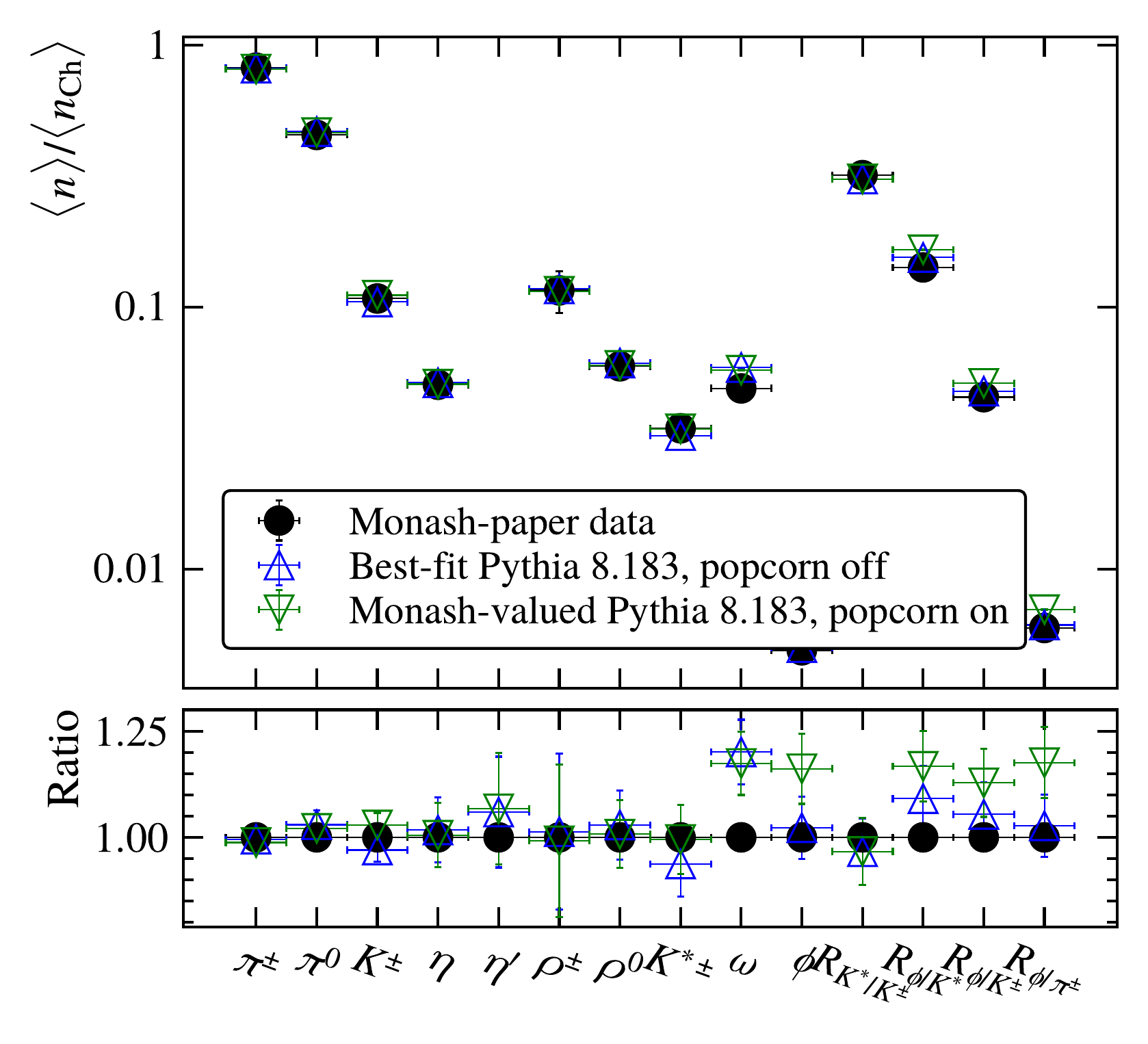}
    \includegraphics[width=0.49\linewidth]{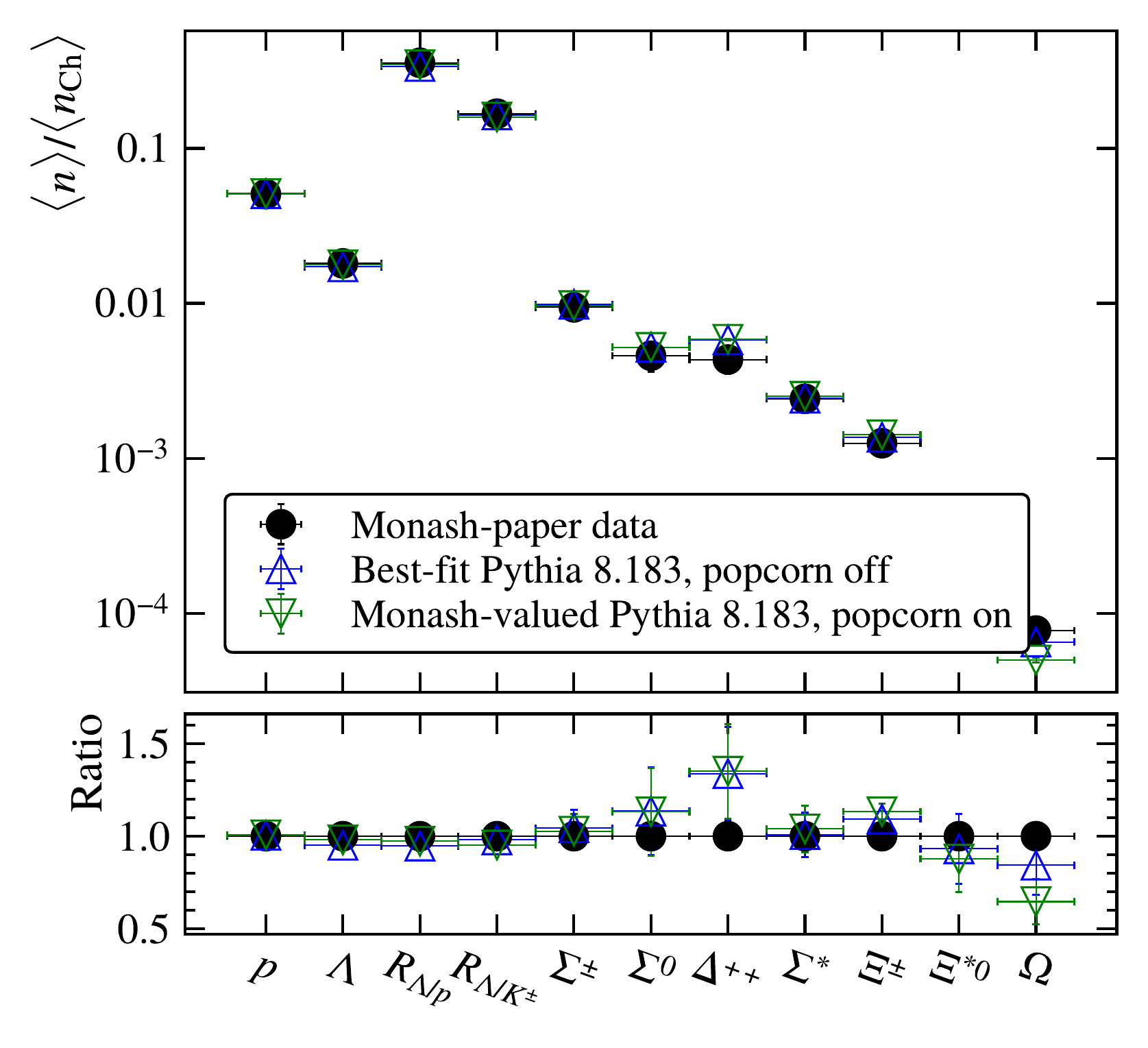}
    \caption{
        A comparison between Monash-tune values with popcorn on and best-fit values with popcorn off, against the Monash combination of real data (\cref{tab:monash_data}), with the meson (left) and baryon (right) multiplicity ratios shown separately.
        The target values (the Monash combination of real data) are shown as solid black circles.
        A sample of \pythia{.183} events generated with the Monash-tune values and the popcorn model turned on is shown as hollow green inverted triangles, while a sample of \pythia{.183} events generated with the best-fit hadronization-flavor parameter values \eqres shown in \cref{tab:results} and the popcorn model turned off is shown as hollow blue triangles; these samples are drawn from the set used to calculate the corresponding values in \cref{tab:popcorn}.
        The ratio of each to the target sample is shown in the bottom panels.
        The \uncertainties shown on each point are calculated as described in appendix~\ref{app:covariance:ratios}, treating the denominators as exact, and are propagated to the ratios in the bottom panels.
    }
    \label{fig:data_popcorn}
\end{figure}

We generate samples of 1,000,000 \pythia{.183} events with the hadronization-flavor parameters $\xi,\rho,x,y$ set either to the best-fit values in \cref{tab:results} (\eqres) or to the Monash-tune values (\eqmonash) and \texttt{StringFlav:popcornRate} set either to 0.0 (off) or 0.5 (on). We then evaluate the test-statistic \avgchisq defined in \cref{eq:avgchisq} for ten source samples generated identically but independently and take the average; the target sample is either a generated sample of 1,000,000 events or the real data listed in \cref{tab:monash_data}. The denominators are treated as exact in all cases. No reweighting or other parameter optimization is performed. The results are shown in \cref{tab:popcorn}, and certain examples are illustrated in \cref{fig:data_popcorn}.

\begin{table}[tp]
    \centering
    \begin{tabular}{l c c c c}
    \hline\hline
    \begin{tabular}{@{}l@{}}source $\rightarrow$ \\ target $\downarrow$\end{tabular} & Mon., on & Mon., off & fit, on & fit, off \\
    \hline
    Mon., on & $\mathit{0.060 \pm 0.013}$ & $22.52 \pm 0.14$ & $10.56 \pm 0.07$ & $1.48 \pm 0.04$ \\
    Mon., off & $11.49 \pm 0.05$ & $\mathit{0.040 \pm 0.010}$ & $42.78 \pm 0.17$ & $13.55 \pm 0.07$ \\
    fit, on & $9.30 \pm 0.05$ & $75.72 \pm 0.29$ & $\mathit{0.029 \pm 0.006}$ & $8.660 \pm 0.028$ \\
    fit, off & $2.22 \pm 0.07$ & $25.25 \pm 0.14$ & $9.91 \pm 0.11$ & $\mathit{0.040 \pm 0.011}$ \\
    data & $\boldsymbol{1.178 \pm 0.010}$ & $3.239 \pm 0.012$ & $3.249 \pm 0.022$ & $\boldsymbol{0.657 \pm 0.006}$ \\
    \hline\hline
\end{tabular}

    \caption{
        The average test-statistic \avgchisq defined in \cref{eq:avgchisq} with various sources and targets.
        In each case, ten independent source samples of 1,000,000 events each are compared to a single target sample and the arithmetic mean is calculated along with its standard error.
        For generated samples, the full set of parameter values from the Monash tune has been used (from appendix~A of \ccite{Skands:2014pea}) with \pythia{.183}, where the parameter \texttt{StringFlav:popcornRate} has been set to 0.5 (``on'') or 0.0 (``off'') and the hadronization-flavor parameters are either the same as those used in the Monash tune (``Mon.'') or those determined from the best-fit of test-statistic \avgchisq enumerated in \cref{tab:results} (``fit'').
        The target is either a single generated sample of 1,000,000 events or the Monash combination of real data, \cref{tab:monash_data} (``data'').
        The results where the target and source samples were generated the same way are italicized for easy identification, and the analogous results to those in the Monash tune (\ccite{Skands:2014pea}) or our fit (\cref{sec:results}) are in bold.
    }
    \label{tab:popcorn}
\end{table}

As expected, the average test-statistic \avgchisq value is quite small when the source and target samples are generated identically and significantly larger when they are generated differently, as shown in \cref{tab:popcorn}.
The average test-statistic \avgchisq value when using the Monash-tune values and the popcorn model turned on, targeting real data, is listed in the ``Mon., on'' column of the ``data'' row of \cref{tab:popcorn}; it is significantly larger than the $\avgchisq=0.82$ value reported in \ccite{Skands:2014pea}, despite being generated with the same parameter values and the same version of \pythia---a full accounting of this discrepancy is beyond the scope of this paper. By contrast, the value when using our best-fit values and the popcorn model turned off is listed in the ``fit, off'' column of the ``data'' row; it is significantly smaller than the Monash-tune value.
One therefore expects better agreement \textit{with this specific set of observables and real data} when using the best-fit values presented in this paper than when using the values from the Monash tune.

It is interesting to note that the average test-statistic \avgchisq value with the Monash-tune values and the popcorn model turned on when compared with the best-fit values and the popcorn model turned off is much smaller than the other generated-to-generated comparisons in \cref{tab:popcorn}. This supports the interpretation that the fit compensates for the absence of the popcorn model and that there are, for this particular set of target data, regions of parameter space with various popcorn rates and hadronization-flavor parameters that yield qualitatively similar levels of agreement with the target data.

Finally, we note that when repeating the coverage check shown in \cref{sec:fourexample} but with the full Monash-tune parameter values and the popcorn model turned on when generating the artificial data used as the targets,
we find coverage of $(63 \pm 6)\%$ for $\xi$, $(68 \pm 5)\%$ for $\rho$, $(17 \pm 4)\%$ for $x$, and $(0 \pm 0)\%$ for $y$.  
This indicates that, if setting \texttt{StringFlav:popcornRate} to 0.5 is a better description of nature than setting it to 0.0, then we would expect \themethod to yield improper coverage for some of the hadronization-flavor parameters if the popcorn model is not included in the pseudo-experiments or source sample, as is the case for the results in \cref{sec:results}.

These findings motivate a full hadronization-flavor parameter tune with the popcorn rate as a free parameter, which is beyond the scope of this paper.

\end{document}